\documentclass[12pt,letterpaper]{article}
\ifdefined\pdfminorversion\pdfminorversion=7\relax\fi
\usepackage[T1]{fontenc}
\usepackage{lmodern,amsmath,amssymb,mathtools,mathrsfs}
\usepackage[left=30.4mm,top=23.5mm,textwidth=160mm,textheight=240mm,footskip=30pt]{geometry}
\usepackage{microtype,graphicx,textcomp}
\usepackage{indentfirst}
\usepackage[hidelinks]{hyperref}
\hypersetup{pdftitle={Higher-spin geometry and Lagrangian distributions},pdfauthor={Arkady Y. Segal}}
\allowdisplaybreaks[1]
\AtBeginDocument{%
  \setlength{\abovedisplayshortskip}{\abovedisplayskip}%
  \setlength{\belowdisplayshortskip}{\belowdisplayskip}%
}
\newcommand{\tr}{\operatorname{tr}}
\newcommand{\dd}{d}
\newcommand{\Dt}{\mathcal D}
\newcommand{\Sig}{\int_\Sigma}
\newcommand{\Sigp}{\int'_\Sigma}
\newcommand{\Sigpp}{\int''_\Sigma}
\newcommand{\ii}{\mathbf 1}
\title{\Large\bfseries Higher-spin geometry and Lagrangian distributions}
\author{\normalsize Arkady Y. Segal\thanks{%
  \href{mailto:segalhep@gmail.com}{segalhep@gmail.com}\enspace\textperiodcentered\enspace
  ORCID~\href{https://orcid.org/0000-0002-8145-341X}{0000-0002-8145-341X}}}
\date{}
\newcommand{\adj}{\operatorname{adj}}
\newcommand{\bp}{\Box_\perp}
\newcommand{\smat}[4]{\left(\begin{smallmatrix}#1&#2\\#3&#4\end{smallmatrix}\right)}

\DeclareUnicodeCharacter{201D}{''}
\DeclareUnicodeCharacter{2013}{--}
\DeclareUnicodeCharacter{03B2}{\ensuremath{\beta}}

\begin{document}
\maketitle
\begin{abstract}
We construct, on the phase space $\mathcal M^{2d}$ of a relativistic particle, a geometric
action whose linearization about flat and constant-curvature vacua contains one massless
field of each integer spin, in Fronsdal's form. The geometric data are a Hamiltonian
constraint $H\approx 0$ and a $d$-form defining a Lagrangian distribution $J$.
Canonical transformations provide a natural gauge principle. The Euclidean action is
built from the generalized Jacobi curvature of the Hamiltonian flow relative to
$J$, integrated over the constraint surface. On a low-spin metric-only background it
reduces to the Einstein action. The double-traceless
Fronsdal fields are encoded in the infinitesimal constraint-surface shift $h_1$ and the $d$-form
rescaling $h_2$. The quadratic action splits into two gauge-invariant blocks,
$S_0[h_1,h_2]+S_{\rm extra}[h_1,k]$, with $k$ the
deformation of $J$. The first block yields a sum of Fronsdal actions and is
exactly the action of our generating formulation
(\href{https://arxiv.org/abs/hep-th/0103028}{hep-th/0103028}). The field $k$ is
non-dynamical, and once it is eliminated, the $h_1$ contribution of $S_{\rm extra}$
to the Fronsdal equations vanishes. The linearized theory thus describes free
Fronsdal fields sourced by conserved currents determined by arbitrary integration
constants, while $k$ is induced by $h_1$ up to a homogeneous solution
fixed by these constants.
We briefly discuss implications for the higher-spin interaction problem and
speculate on connections to holography and geometric quantization.
\end{abstract}

\tableofcontents
\section{Introduction}\label{introduction}

The higher-spin problem is a conceptual and technical challenge of modern theoretical physics. In particular, it is another manifestation of the difficulties of merging gravity with quantum mechanics. Indeed, free quantum theories representing higher-spin particles ($s>2$) date back to the early years of quantum field theory~\cite{fierz1939free}; however, their minimal coupling to gravity is inconsistent and cannot be cured with simple non-minimal terms, creating doubts either in the compatibility of General Relativity with higher-spin matter or in fundamental Quantum Field Theory concepts identifying particles with unitary irreducible representations of a global symmetry group~\cite{wigner1939representations}. The problem of coupling higher-spin particles to an external electromagnetic field arose just as early~\cite{fierzpauli1939em}. The higher-spin problem becomes especially transparent when dealing with massless fields formulated as gauge theories.

The literature on the higher-spin problem is extensive, and we do not attempt a survey here. For the state of the field, see the original papers and, as a starting point, reviews such as \cite{vasiliev1999,didenkoskvortsov2014,snowmass2022,ponomarev2023,giombi2016}.

We will be dealing only with fully symmetric integer-spin fields here; generalizations to other Young diagrams and non-integer ones can be developed separately.

The baseline for modern higher-spin models is the free gauge theory of Fronsdal ~\cite{fronsdal1978}. It is written in terms of a symmetric \emph{double-traceless} field
\begin{equation}\label{eq:fronsdal-split}
 h_{m(s)} = h_{1m(s)} + g_{m(2)}h_{2m(s - 2)}
\end{equation}
where \(h_{1},\ h_{2}\) are traceless and \(g_{m(2)}\) is a background metric. In this notation, a projector symmetrization over the repeated indices is implied. The field is subject to the gauge transformations
\begin{equation}\label{eq:fronsdal-gauge}
 \delta h_{m(s)} = \nabla_{m}\epsilon_{m(s - 1)}
\end{equation}
where \(\nabla_{m}\) is a covariant derivative compatible with the metric, and \(\epsilon_{m(s - 1)}\) is a traceless gauge parameter. The \(s = 0\) field is non-gauge. In the \(s = 1\) case, one recovers the \(U(1)\) transformations, with \(h_{m}\) being the \(U(1)\) potential. In the \(s = 2\) case, one recovers the metric fluctuation transformations, with the gauge parameter \(\epsilon_{m}\) representing the linearized general-coordinate transformations.
One can further derive
\begin{equation}\label{eq:p2-13}
 \delta h_{1m(s)} = \left( \nabla_{m}\epsilon_{m(s - 1)} \right)_{0}
\end{equation}
\begin{equation}\label{eq:fronsdal-traceless}
 \delta h_{2m(s-2)}=\frac{s-1}{2s+d-4}\nabla^n\epsilon_{nm(s-2)}
\end{equation}
where symmetrization is done before the contraction and the ``0'' subscript denotes the traceless projection.

In~\cite{fronsdal1978}, Fronsdal constructed a gauge-invariant action for massless fields of arbitrary integer spin in four-dimensional flat space. In~\cite{fangfronsdal1978}, Fang and Fronsdal constructed the corresponding theory for half-integer spins in four-dimensional flat space. In~\cite{fronsdal1979}, Fronsdal extended the integer-spin theory to four-dimensional anti-de Sitter space, and in~\cite{fangfronsdal1980} Fang and Fronsdal obtained gauge-invariant equations for half-integer spins on a constant-curvature background. In~\cite{vasiliev1987free}, Vasiliev developed a formulation of the actions for integer and half-integer spins in terms of linearized curvatures on (A)dS backgrounds. In~\cite{lopatin1988}, Lopatin and Vasiliev constructed the free theories for bosonic fields in (A)dS space of arbitrary dimension in the frame-like formalism. Vasiliev gave the corresponding construction for fermionic fields in~\cite{vasiliev1988fermionic}. Supersymmetric generalizations in \(4D\) have been worked out in a series of papers. In~\cite{kuzenko1993half}, Kuzenko, Postnikov and Sibiryakov constructed off-shell actions for free massless multiplets of half-integer superspin in four-dimensional $\mathcal{N}=1$ Minkowski superspace. Kuzenko and Sibiryakov constructed the corresponding actions for integer superspin in~\cite{kuzenko1993integer}. In~\cite{kuzenko1994ads}, Kuzenko and Sibiryakov extended both series to four-dimensional anti-de Sitter superspace.

Buchbinder, Pashnev and Tsulaia obtained an explicit component action for massless integer-spin fields in AdS of arbitrary dimension \cite{buchbinder2001}. For $s\geq1$, Eq.~\eqref{eq:fronsdal-action} below is simply a compact operator representation of this component action, up to an overall normalization for each spin.

Here the tensor of rank $s$ is encoded by $h_s=h^{m(s)}p_{m_1}\cdots p_{m_s}$, where $m(s)$ stands for $m_1\ldots m_s$. For two polynomials $u_s$ and $v_s$ encoding rank-$s$ symmetric tensors in the same way, define $\langle u_s,v_s\rangle_s=u^{m_1\ldots m_s}v_{m_1\ldots m_s}$. The symbols $\partial_m$, $\nabla_m$ and $\delta^m$ denote the coordinate, covariant and momentum  derivatives, specified below. Set $p^m=g^{mn}p_n$, $p^2=p^mp_m$, $T=g_{mn}\delta^m\delta^n$, $B=p^m\nabla_m$, $A=\delta^m\nabla_m$, and $\Box=\nabla^m\nabla_m$.

On a background of constant curvature (de Sitter, Minkowski, or anti-de Sitter space), $R_{abcd}(g)=\Lambda(g_{ac}g_{bd}-g_{ad}g_{bc})$ and the gauge-invariant quadratic action of second order in derivatives has the form
\begin{equation}\label{eq:fronsdal-action}
 \begin{gathered}
 \mathcal F_s=\Box-BA+\tfrac12B^2T+\Lambda\big[(s-2)(s+d-3)-s+p^2T\big],\\
 S_s=\frac12\int\dd^dx\sqrt{|g|}\,\big\langle h_s,(1-\tfrac14p^2T)\mathcal F_sh_s\big\rangle_s .
 \end{gathered}
\end{equation}
where we have used the operator representation of \cite{bekaert2015quartic}, adapted to our conventions.

For $s\geq1$ and a traceless gauge parameter $\epsilon$ ($T\epsilon=0$), the variation of the full action \eqref{eq:fronsdal-action} on a general gravitational background, with $\Lambda$ held fixed, is (Appendix~\ref{app:fronsdal-min-variation})
\begin{equation}\label{eq:min-curvature-full}
\delta_\epsilon S_s
 =\int\dd^dx\sqrt{|g|}\,\Big[
 \big\langle\bar h_s,\widehat{\mathcal R}_{ab}(p^b\nabla^a\epsilon)\big\rangle_s
 +\frac1s\big\langle(p^a A-\nabla^a)\delta^b\bar h_s,
                    \widehat{\mathcal R}_{ab}\epsilon\big\rangle_{s-1}\Big],
\end{equation}
where $\bar h_s=(1-\tfrac14p^2T)h_s$ and $\widehat{\mathcal R}_{ab}=p^m\big[R_{mnab}-\Lambda(g_{ma}g_{nb}-g_{mb}g_{na})\big]\delta^n$, with $R_{mnab}$ the full Riemann tensor of the background metric $g$. On a background of constant curvature $\Lambda$, $\widehat{\mathcal R}_{ab}=0$ and both terms vanish.

The \(s = 0,1,2\) cases represent the scalar action with curvature-dependent mass, the \(U(1)\) action and the linearized Einstein action, respectively.  Note that while the lower-spin full-order consistent nonlinear actions are known, the higher-spin ones are not.

Fradkin and Vasiliev showed that, for perturbations about four-dimensional anti-de Sitter space, gauge invariance can be restored through cubic order by supplementing the minimal gravitational coupling with nonminimal higher-derivative terms and deforming the gauge transformations to first order in the coupling \cite{fradkinvasiliev1987}. Using a higher-spin superalgebra, they constructed a cubic action for an infinite tower of massless fields \cite{fradkinvasilievcubic1987}. Vasiliev subsequently formulated closed nonlinear equations for interacting massless fields of all spins in arbitrary dimension \cite{vasiliev1999,vasiliev1990}. His solution is formulated within an ``unfolded formulation'' which, despite being highly geometrical, is not easily associated with an action principle. Another feature of the unfolded formulation is that it essentially replaces space-time with a highly algebraic representation turning every derivative of the higher-spin fields into an element of an infinite-dimensional algebra, and, as a result, it becomes nontrivial to make contact with standard spacetimes.

The author has been pursuing a formulation of higher-spin theories via generating functions associated with a relativistic particle phase space~\cite{segal2001particle,segal2002conformal,segal2001generating}. To outline the approach, begin with the symmetric tensor fields \(H^{m(s)}(x)\) that appear in the momentum expansion of the particle Hamiltonian,
\begin{equation}\label{eq:Hseries}
 H(x,p) = \sum_{s}^{}{H^{m(s)}(x)p_{m_{1}}\ldots p_{m_{s}}}
\end{equation}
where \(H(x,p)\) represents a constraint surface of a simple Hamiltonian action
\begin{equation}\label{eq:particle}
 S\lbrack x,p,\lambda\rbrack = \int d\tau\left( p_{m}{\dot{x}}^{m} - \lambda H \right)
\end{equation}
This system is obviously covariant w.r.t. canonical transformations
\begin{equation}\label{eq:gauge-H-intro}
 \delta H = \left\{ \epsilon,H \right\}
\end{equation}
\begin{equation}\label{eq:p2-27}
 \delta p_{m} = \left\{ p_{m},\epsilon \right\},\ \ \delta x^{m} = \left\{ x^{m},\epsilon \right\}
\end{equation}
\begin{equation}\label{eq:p2-28}
 S_{H + \delta H}\lbrack x + \delta x,p + \delta p,\lambda\rbrack = S_{H}\lbrack x,p,\lambda\rbrack + total\ derivative
\end{equation}
and ``hyper-Weyl'' ones
\begin{equation}\label{eq:hw-particle}
 \delta H=2a(x,p)H
\end{equation}
\begin{equation}\label{eq:p2-31}
 \delta\lambda=-2a(x,p)\lambda
\end{equation}
and thus \((\epsilon,a)\) -- transformations form an algebra. Their linearization around a low-spin background
\begin{equation}\label{eq:p2-33}
 H = H_{0} + h(x,p)
\end{equation}
\begin{equation}\label{eq:p2-34}
 H_{0} = \frac{1}{2}\left. \ g^{mn}(x)p_{m}p_{n} \right.\ 
\end{equation}
produces exactly the linearized gauge transformations of the first traceless part of the Fronsdal field \(h_{1}\):
\begin{equation}\label{eq:metric-gauge}
 \delta h=\{\epsilon,H_0\}+2aH_0=p^m\nabla_m\epsilon(x,p)+a(x,p)p^2
\end{equation}
where
\begin{equation}\label{eq:p2-38}
 \nabla_m=\partial_m+\Gamma^k_{mn}p_k\delta^n
\end{equation}
and \(\Gamma_{mn}^{k}\) is a Christoffel symbol of the Levi-Civita connection, compatible with the metric \(g_{mn}\) being the inverse of the \(g^{mn}\) of the Hamiltonian.
Indeed, \(\epsilon\) can be considered traceless as its trace is absorbed by the \(a\)-term, while \(a\) can be used to zero the trace of \(h\), resulting in the \(h_{1}\) -- gauge law in the remaining traceless sector of \(h\) \eqref{eq:p2-13}.

An important component of these formulations is starting from the Euclidean regime, where the constraint surface \(H(x,p) = 0\) is compact in \(p\)-fibers at each \(x\). In a low-spin case, we start with a non-zero scalar, \(H = \frac{1}{2}\left( p^{2} - \mu^{2} \right)\) and formulate all quantities, and the action in the first place, as finite integrals over the constraint surface, which, in the case of a general non-degenerate Euclidean metric, is an ellipsoid. The resulting models are expressed in terms of standard component contractions, well defined and gauge invariant. Then the Lorentzian theories can be obtained by analytic continuation. As the models are fully covariant, the metric signature never appears in the gauge transformations, and thus the Lorentzian models are gauge-invariant, too. The effect of \(\mu\) typically amounts to a field redefinition.

The second set of Fronsdal fields, \(h_{2m(s - 2)}\), is, however, missing from the Hamiltonian fluctuation. Without them, a possible gauge-invariant model is a conformal higher-spin theory with an action of \(d - 4 + 2s\) order in derivatives \cite{segal2002conformal,tseytlin2002limits}, which is interesting by itself, and allows a fully consistent nonlinear theory based on deforming the \((\epsilon,a)\) -- algebra to a quantum one. The conformal higher-spin theory is, however, non-unitary, and cannot replace a fully consistent higher-spin model we are after.

For spin 2, the second field \(h_{2,0}\) is naturally associated with the metric determinant, as \(\delta h_{2,0}\sim\nabla_{m}\epsilon^{m}\) term manifests. Thus a higher-spin extension of \(h_{2}\) would be a ``generalized determinant'' quantity, transforming via a divergence of the gauge parameter. In a sense, this observation leads us directly to the construction of this paper.

A quadratic theory encompassing \(h_{1},h_{2}\) and providing a generating action for all integer-spin Fronsdal fields both in flat and AdS spaces was constructed in \cite{segal2001generating}. It is based upon a natural generalization of the ``geometric'' gauge transformations \eqref{eq:metric-gauge}, expanded around a massive particle background
\begin{equation}\label{eq:bg-intro}
 H = H_{\mu} + h_{1}(x,p),\ \ H_{\mu} = \frac{1}{2}\left( g^{mn}(x)p_{m}p_{n} - \mu^{2} \right)
\end{equation}
\begin{equation}\label{eq:segal-gauge-intro}
 \delta h_1=\{\epsilon,H_\mu\}+2aH_\mu=B\epsilon(x,p)+2H_\mu a,\quad B\equiv p^m\nabla_m
\end{equation}
extended by a second field \(h_{2}\) transforming by the law
\begin{equation}\label{eq:p2-48}
 \delta h_2=A\epsilon+2a+2H_\mu c,\quad A\equiv\delta^m\nabla_m
\end{equation}
Operator \(A\) is responsible for generating the ``generalized divergence'' of the parameter \(\epsilon\), so \(h_{2}\) is a candidate for a ``generalized determinant''.

Together, \(h_{1}\) and \(h_{2}\) give rise exactly to an infinite collection of Fronsdal fields \eqref{eq:fronsdal-split}, with all integer spins. The invariant action is formulated by an integral over the constraint surface,
\begin{equation}\label{eq:segal-intro}
 S = - \frac{1}{2}\int d^{d}xd^{d}p\delta^{'}\left( H_{\mu} \right)\widetilde{h}\left( L_{11} + H_{\mu}L_{21} \right)\widetilde{h}
\end{equation}
where \(\delta^{'}\) is a derivative of the delta function,
\begin{equation}\label{eq:p2-53}
 \widetilde{h} = h_{1} - H_{\mu}h_{2}
\end{equation}
\begin{equation}\label{eq:p2-54}
 L_{11}=AB-2BA-2\Lambda(2N+d-3),\quad N\equiv p_m\delta^m
\end{equation}
\begin{equation}\label{eq:p2-55}
 L_{21}=A^2+4\Lambda T,\quad T\equiv g_{mn}\delta^m\delta^n
\end{equation}
Below $H_\mu$ is denoted by $H_0$ when there is no ambiguity with the massless background of the preceding discussion. The curvature convention is that of \eqref{eq:fronsdal-action}.
Here \(\Lambda\) is a cosmological constant. Appendix~\ref{app:generating} refines those results: an algebraic gauge fixing maps \(h_1\), \(h_2\) to the original double-traceless Fronsdal fields, and \eqref{eq:segal-intro} is then evaluated spin by spin, showing that for $d>2$ it is the diagonal sum $\sum_s\alpha_sS_s$ of the Fronsdal actions \eqref{eq:fronsdal-action} with the coefficients $\alpha_s$ in closed form. The flat-space, Lorentz-signature version of this action arose as a limit of a continuous helicity model by Schuster and Toro \cite{schustertoro2015}. See also Rivelles \cite{rivelles2015}, who calculated the component breakdown in flat space and thus revealed that this model is indeed a sum of free Fronsdal theories with proper overall signs (the correct relative signs are not guaranteed by gauge symmetry but are necessary for unitarity). Appendix~\ref{app:generating} settles the \(AdS\) case as well: the decomposition holds for every \(\Lambda\), and for \(d>2\), and the coefficients \(\alpha_s\) turn out not to depend on \(\Lambda\) at all, so the flat four-dimensional computation of \cite{rivelles2015} is recovered as a particular case. A fermionic counterpart was first constructed in flat space by Bekaert, Najafizadeh and Setare \cite{bekaert2016}, whose unconstrained continuous-spin action reduces to a tower of massless fermionic higher-spin fields. Najafizadeh subsequently extended the fermionic generating action to arbitrary-dimensional (A)dS backgrounds \cite{najafizadeh2018}. He also corrected a misprint in the AdS operators of the original action of Ref.~\cite{segal2001generating}. The bosonic and fermionic generating formulations were later used to construct an unconstrained $\mathcal N=1$ massless higher-spin supermultiplet in $\mathrm{AdS}_4$ \cite{najafizadeh2022}. An earlier $\mathcal N=2$ supersymmetric formulation of all superspins~\cite{segalsibiryakov2002} has a structure similar to \eqref{eq:segal-intro}.

We will show that the free action \eqref{eq:segal-intro} arises as part of the
quadratic approximation to a nonlinear model. The rest of the quadratic action
contains additional non-dynamical variables, fixed on the constraint surface by the
Fronsdal fields up to integration constants. Once these variables are eliminated, the Fronsdal equations acquire field-independent conserved
sources that vanish when the integration constants do. Whether, and in
what sense, the model is a physically sensible theory of interacting higher spins
requires a separate study. In any case, the model is simple and Lagrangian, which makes it
of interest in its own right.

We have checked both the full nonlinear action and its expansion to quadratic order by different methods. In each case all methods yielded exactly the same result. We plan to refine the presentation of the derivations in future versions of this paper or in subsequent publications.

The paper is organized as follows: in Section~\ref{sec:geometry} we define the geometry of the model in terms of a Hamiltonian constraint and a $d$-form.
In Section~\ref{sec:dtb-action} we construct the nonlinear action.
In Section~\ref{sec:jacobi} we express it in terms of invariants of the Jacobi curve.
In Section~\ref{sec:variation} we derive the nonlinear field equations.
In Section~\ref{sec:quadratic} we obtain the quadratic action about flat and constant-curvature backgrounds and show that it contains the Fronsdal actions for massless fields of all integer spins.
In Section~\ref{sec:branch} we derive the Fronsdal equations for individual spins and determine their sources.

In Section~\ref{sec:lowspin} we examine the low-spin sector and the sign of the Maxwell term.
In Section~\ref{sec:finsler} we discuss the relation to Finsler gravity.
In Section~\ref{sec:probe} we consider a brane as a possible probe of the geometry.
In Section~\ref{sec:ads-cft} we explore the relation to conformal higher-spin theory via AdS/CFT.
Section~\ref{sec:conclusion} contains our conclusions.

The appendices complement the main text with detailed calculations and proofs.
Appendix~\ref{app:fronsdal-min-variation} gives the gauge variation of the Fronsdal action on a general background.
Appendix~\ref{app:generating} decomposes the generating action into a sum of Fronsdal actions.
Appendix~\ref{app:lagrangian-paper2} expresses the Lagrangian condition in terms of the $d$-form.
Appendix~\ref{app:ab} computes the factor that fixes the parametrization of Hamiltonian trajectories.
Appendix~\ref{app:dtb-original-flow} expresses the curvature term in the original Hamiltonian time.
Appendix~\ref{app:jacobi-reduction} derives the formula for the Jacobi curvature on the reduced phase space.
Appendix~\ref{app:lincurv} gives its linearization.

Appendix~\ref{app:extra-inv} proves gauge invariance of the additional term in the quadratic action.
Appendix~\ref{app:frame} derives the quadratic action by direct expansion.
Appendix~\ref{app:primitive} discusses the relation between integration along Hamiltonian trajectories and gauge transformations.
Appendix~\ref{app:residue} describes the continuation to Lorentzian signature.
Appendix~\ref{app:extra-boundary} derives the boundary term in the quadratic action.

\section{Geometric data and symmetries}\label{sec:geometry}

The model is initially formulated on a symplectic manifold \(\mathcal{M}^{2d}\), in terms of a Hamiltonian constraint surface \(\Sigma \subset \mathcal{M}^{2d}\) and a decomposable Lagrangian \(d\)-form \(I\) on phase space along \(\Sigma\), or its symplectically dual \(d\)-polyvector \(J\). We also denote by \(J\) the distribution spanned by the elementary factors of this polyvector. The physical content is restricted to the physical phase space being a factor space of \(\Sigma\) by the Hamiltonian flow, so some of the components of \(I,J\) are redundant.

\subsection{The Hamiltonian constraint and the Lagrangian distribution}

Let us start with a symplectic form \(\omega = \frac{1}{2}\omega_{ij}d\Gamma^{i}d\Gamma^{j},\ \ d\omega = 0\) (\(i = 1\ldots 2d,\ \)wedge multiplication between forms is implied unless otherwise specified), where \(\Gamma^{i}\) are phase-space coordinates. It, together with its inverse \(\omega^{ij}\), can be used to lower and raise indices as
\begin{equation}\label{eq:p2-62}
 A_{i} = \omega_{ij}A^{j},\ \ A^{i} = \omega^{ij}A_{j}
\end{equation}
Introduce a skew-symmetric product
\begin{equation}\label{eq:vector-pair}
 \langle A,B\rangle=\omega_{ij}A^iB^j=A^iB_i
\end{equation}
Introduce a Hamiltonian \(H(\Gamma)\) defining a regular constraint surface \(\Sigma\) by
\begin{equation}\label{eq:base}
 \Sigma=\{H(\Gamma)=0\},\qquad \dd H|_\Sigma\ne0
\end{equation}
and a Hamiltonian flow along the vector field
\begin{equation}\label{eq:p2-68}
 X_H\equiv H^{,i}\partial_i,\qquad H^{,i}=\omega^{ij}\partial_jH,\qquad \iota_{X_H}\omega=-\dd H
\end{equation}
In Darboux coordinates $(x^a,p_a)$, write $\partial_a=\partial/\partial x^a$ and $\delta^a=\partial/\partial p_a$. Then $\omega=\dd p_a\wedge\dd x^a$, so that $X_H=\partial_{p_a}H\,\partial_a-\partial_aH\,\partial_{p_a}$.
\(X_{H}\) is of course tangent to \(\Sigma\). The Hamiltonian gives rise to a point particle action \eqref{eq:particle}, and the reduction of \(\Sigma\) by \(X_{H}\) defines the physical phase space in a standard way. 

``Hyper-Weyl'' transformations
\begin{equation}\label{eq:p2-70}
 H^{'}(\Gamma) = A(\Gamma)H(\Gamma)
\end{equation}
where \(A\) is positive on \(\Sigma\), set an equivalence relation among different Hamiltonians. This equivalence relation will be treated as a gauge symmetry, like in~\cite{segal2001particle,segal2002conformal,segal2001generating}.

\begin{figure}[!h]\centering\includegraphics[page=1,trim=184.8bp 77.4bp 188.4bp 18bp,clip,width=.52\linewidth]{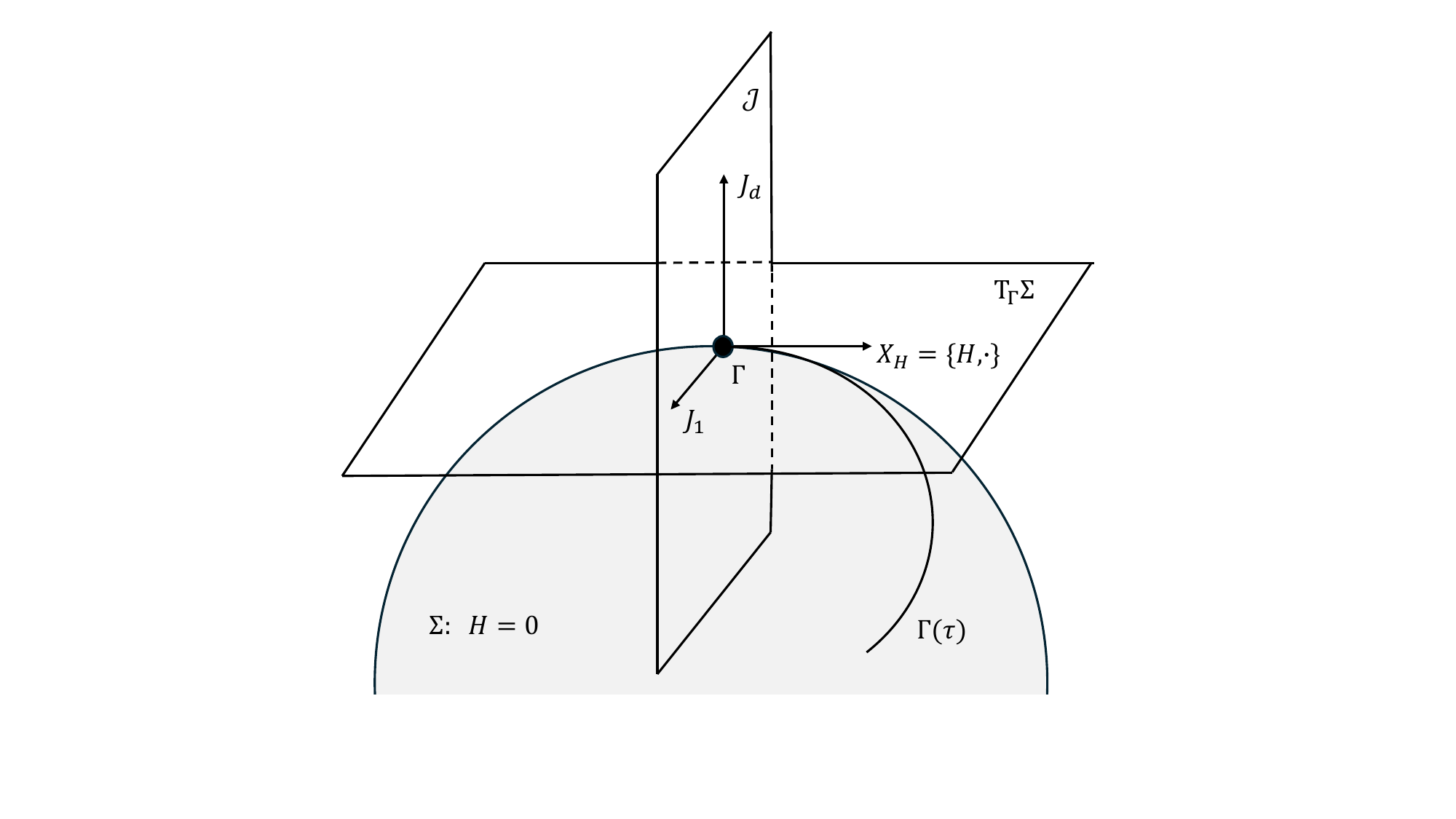}\caption{Sketch of a Lagrangian distribution \(J\) transverse to the constraint surface \(\Sigma=\{H=0\}\). At the point \(\Gamma\in\Sigma\), \(T_{\Gamma}\Sigma\) is the tangent space to \(\Sigma\). The arrows marked \(J_1\) and \(J_d\) represent two basis vectors \(J^1\) and \(J^d\), chosen tangent and transverse to \(\Sigma\) at \(\Gamma\), respectively. The curve \(\Gamma(\tau)\) is a trajectory on \(\Sigma\) through \(\Gamma\), tangent to the Hamiltonian vector field \(X_H\) of \eqref{eq:p2-68}.}\label{fig:distribution}\end{figure}

In addition to \(H(x,p)\), introduce a maximal Lagrangian distribution \(J\) locally represented by a set of \(d\) linearly independent vector fields, skew-orthogonal w.r.t. the symplectic form,
\begin{equation}\label{eq:J}
 J^{a} = J^{ai}(\Gamma)\partial_{i},\ \ a = 1\ldots d
\end{equation}
\begin{equation}\label{eq:p2-74}
 \langle J^a,J^b\rangle=0
\end{equation}
The distribution \(J\) is not supposed to have any special properties with respect to \(\Sigma\), apart from the requirement
\begin{equation}\label{eq:p2-76}
 X_{H} \notin J
\end{equation}
If all $J^a(H)$ vanished, $X_H$ would be symplectically orthogonal to $J$ and hence would belong to $J$.
Equivalently, \(J\) should contain a vector field transversal to \(\Sigma\). Equivalently, at least one of \(J^{a}\) is moving \(\Sigma\). This arrangement is illustrated in Fig.~\ref{fig:distribution}.

One can equivalently introduce the distribution-annihilating \(1\)-forms
\begin{equation}\label{eq:p2-81}
 I^a=J_i^a\,\dd\Gamma^i,\qquad (I^a\mid J^b)=J_i^aJ^{bi}=0
\end{equation}
where the round brackets denote a standard form-to-vector coupling.

In addition, define the dual distribution \(\bar{J}\) formed by the vector fields \(\bar{J}_{a} = \bar{J}_{a}^{i}\partial_{i}\) and 1-forms \(\bar{I}_{a} = \bar{J}_{ai}d\Gamma^{i}\),
\begin{equation}\label{eq:p2-84}
 \langle J^a,\bar{J}_b\rangle=\delta^a_b
\end{equation}
\(\bar{J}\) is defined by \eqref{eq:p2-84} only up to the addition of a linear combination of elements of \(J.\) It is not a dynamical field of our theory but a useful object that will be used below.

One of the configurations we will be using is a canonical \(R^{2d}\) phase space with a single Darboux chart with coordinates \(\Gamma = \left( x^{m},p_{n} \right)\), and
\begin{equation}\label{eq:p2-87}
 J^{a} = \delta^{a},\ \ \bar{J}_{a} = \partial_{a}
\end{equation}
The \(J^a\) span the tangent spaces to the fibers of the canonical projection onto configuration space.
With this convention $I^a=-\dd x^a$.

Physics will be governed by the distribution itself, not by a specific \(J^{a}\) basis, thus we will treat the natural \(GL(d)\)- transformations as gauge symmetries,
\begin{equation}\label{eq:p2-90}
 {J'}^{a} = G^{a}{}_{b}(\Gamma)J^{b},\ \ \ {I'}^{a} = G^{a}{}_{b}(\Gamma)I^{b}
\end{equation}

One can introduce the \(d\)-form
\begin{equation}\label{eq:omegaP}
 I = \frac{\rho(\Gamma)}{d!}\epsilon_{a\lbrack d\rbrack}I^{a_{1}}\ldots I^{a_{d}}
\end{equation}
where \(\rho(\Gamma)\) compensates for the determinant of the change of basis \eqref{eq:p2-90} according to
\begin{equation}\label{eq:p2-94}
 \rho'= (\det G)^{-1}\rho
\end{equation}
Thus \(I\) is a \(GL(d)\)-invariant. For the canonical basis in \eqref{eq:p2-87}, the choice \(\rho=(-1)^d\) compensates for the signs of the one-forms \(I^a=-\dd x^a\) and gives \(I=\dd^dx\). Thus, in addition to the distribution\(\ I^{a}\), \(I\) features a \(GL(d)\) density \(\rho\), which subsequently will be a container for the trace component of a double-traceless Fronsdal field, or \(h_{2}\) of the formulation of Ref.~\cite{segal2001generating}, and will contribute to the construction of the metric determinant in the low-spin case.

Since the one-forms $I^a$ are independent and $\rho\ne0$, a vector lies in the kernel of the $d$-form \eqref{eq:omegaP} precisely when all $I^a$ annihilate it. Their common kernel is $J$, so $\ker I=J$ and $\dim\ker I=d$. This kernel is Lagrangian if and only if $\omega\wedge I=0$ (Appendix~\ref{app:lagrangian-paper2}). Thus the form $I$ specifies both the distribution and the normalization supplied by $\rho$, independently of the choice of basis.

We require \(\rho\) to transform as a density w.r.t. hyper-Weyl transformations,
\begin{equation}\label{eq:hw}
 H^{'} = AH
\end{equation}
\begin{equation}\label{eq:p2-98}
 \rho^{'} = A^{- 1}\rho
\end{equation}
with the justification coming later on in Section~\ref{sec:dtb-action}.
Equivalently, $I'=A^{-1}I$. 

In Geometric Quantization \cite{woodhouse1992}, one requires \(J\) to be integrable, so that there exist functions \(c_c^{ab}\) such that
\begin{equation}\label{eq:p2-101}
 \left\lbrack J^{a},J^{b} \right\rbrack = c_{c}^{ab}J^{c}
\end{equation}
where \(\lbrack,\rbrack\) is a vector field commutator. Since the distribution is Lagrangian, the bracket condition above is equivalent to the vanishing of the Frobenius tensor
\begin{equation*}\tag{40a}\label{eq:integrability}
	c^{abc}=\langle[J^a,J^b],J^c\rangle .
\end{equation*}
 We do not require integrability \eqref{eq:p2-101} as a general case. Thus, we are dealing not with Quantum Mechanics, but with a generalization of it.

\subsection{Linearized gauge transformations and the Fronsdal fields}\label{sec:linearized-gauge}

Let us rationalize the association of \(J\) with Fronsdal fields. Assume a combination of a simple low-spin Hamiltonian
\begin{equation}\label{eq:p2-104}
 H_{0} = \frac{1}{2}\left( \eta^{ab}{(x)p}_{a}p_{b} - \mu^{2} \right)
\end{equation}
with flat \(\eta^{ab}\), and a trivial distribution
\begin{equation}\label{eq:p2-106}
 J^a=\delta^a,\quad\rho=(-1)^d\quad\Longleftrightarrow\quad I=\dd^dx
\end{equation}
is a solution of the equations of motion of a gauge theory. To linearize the canonical transformations \eqref{eq:gauge-H-intro}, the changes of basis \eqref{eq:p2-90} and the hyper-Weyl transformations \eqref{eq:hw}, \eqref{eq:p2-98} around this vacuum, as in \eqref{eq:segal-gauge-intro} and \eqref{eq:p2-48} of the Introduction, introduce the fluctuations \(h_1,l^a,h_2\) by
\begin{equation}\label{eq:flat-fluct-intro}
 H = H_{0} + h_{1}
\end{equation}
\begin{equation}\label{eq:p2-109}
 I^a=-\dd x^a+l^a
\end{equation}
\begin{equation}\label{eq:p2-110}
 \rho=(-1)^d(1-h_2)
\end{equation}
To first order these transformations are fluctuation-independent shifts calculated by applying the gauge transformations to the vacuum configuration. Let \(\epsilon\) generate the canonical transformation, write \(G^a{}_b=\delta^a_b+g^a{}_b\) to first order, and parametrize the hyper-Weyl transformation by \(A=e^{2a}\). Since \(I\) is only considered on \(\Sigma\), the extension of \(h_2\) away from \(H_0=0\) also admits the kinematical shift \(2H_0c\), with arbitrary \(c(x,p)\). One obtains
\begin{equation}\label{eq:p2-112}
 \delta h_1=\delta H_0=p^m\nabla_m\epsilon+2aH_0
\end{equation}
\begin{equation}\label{eq:p2-113}
 \delta h_2=g^a{}_a+2a+2H_0c
\end{equation}
\begin{equation}\label{eq:p2-114}
 \delta l^a=(\partial_b\delta^a\epsilon-g^a{}_b) d x^b+\delta^a\delta^b\epsilon\, d p_b + \nu^a  d H_0 +\mu^a H_0 
\end{equation}
Imposing \(\delta l^a=0\) leads to 
\begin{equation}\label{eq:p2-117}
 g^a{}_b=\partial_b\delta^a\epsilon
\end{equation}
\begin{equation}\label{eq:p2-118}
 \delta^{a}\delta^{b}\epsilon = 0
\end{equation}
where technical details related to \(\nu^a,\mu^a\) terms have been left aside for simplicity.
The second equation restricts the canonical generator to be at most of first order in \(p\), with coefficients \(\xi^a(x)\) and \(\varepsilon(x)\),
\begin{equation}\label{eq:p2-120}
 \epsilon = \xi^{a}(x)p_{a} + \varepsilon(x)
\end{equation}

Let us, however, impose only \eqref{eq:p2-117}. The equation \eqref{eq:p2-117} expresses \(gl(d)\) via canonical transformations, hence transformations of the \(I\) ``determinant'' factor fluctuation \(h_{2}\) are
\begin{equation}\label{eq:flat-gauge-intro}
 \delta h_2=\delta^a\partial_a\epsilon+2a+2H_0c
\end{equation}
Taken together, \eqref{eq:p2-112} and \eqref{eq:flat-gauge-intro} reproduce exactly the flat-space gauge transformations \eqref{eq:segal-gauge-intro} and \eqref{eq:p2-48} of $h_1$ and $h_2$ in our generating formulation.

Due to \eqref{eq:p2-118}, the distribution fluctuation \(l^a\) appears to act as a compensator for all the higher-spin gauge transformations.  One would therefore expect the linearized theory to have too little gauge symmetry to describe massless higher-spin fields. The present paper is, however, an argument in favor of the opposite. We will show that the quadratic action does describe massless higher-spin fields even in the presence of the dynamic distribution. The reason is that the action splits into two separately gauge-invariant terms. The first is the Fronsdal generating action~\eqref{eq:segal-intro}. The transformations of $h_1$ and $h_2$ alone leave it invariant for arbitrary $\epsilon$. The shift of the distribution fluctuation \(l^a\) is needed only for the invariance of the second term. Thus the Fronsdal fields retain their full gauge symmetry without any need to hold the distribution fixed. Furthermore, \(l^a\) will be shown to be non-dynamical in a way, expressed via \(h_1\) on-shell modulo integration constants \(C\) and contributing no \(h_1\)-corrections back to the Fronsdal field sector. The dynamical content of the full quadratic theory will amount to Fronsdal fields with all integer spins sourced by vast conserved currents determined by \(C\), and a distribution fluctuation \(l^a\), induced by Fronsdal fields.

\subsection{The invariant measure}

A nonlinear theory action is supposed to be constructed by finding a canonical transformation scalar \(L\) built of 
the Hamiltonian \(H\), the basis one-forms \(I^a\) representing \(J\), the density \(\rho\) and their derivatives,
\begin{equation}\label{eq:p2-126}
 L\left( I^a,\partial I^a,\partial^{2}I^a,\ldots,\ \rho,\partial\rho,\ \partial^{2}\rho,\ \ldots,H,\ \ \partial H,\ \partial^{2}H,\ \ldots \right)
\end{equation}
and integrating it over \(\Sigma\) with a natural invariant measure. The volume form on phase space is \(\dd\Gamma=\omega^d/d!\) giving rise to the integration measure \(\dd\Gamma=\dd^dx\,\dd^dp\) in Darboux coordinates. To obtain the volume form on the constraint surface \(\Sigma\), choose a vector field \(v\) with \(\dd H(v)=1\) near \(\Sigma\) and set
\begin{equation}\label{eq:p2-128}
 \Omega_{2d-1}=\left.(\iota_v\dd\Gamma)\right|_\Sigma.
\end{equation}
By \eqref{eq:p2-68}, the normalization of \(v\) is equivalent to \(\langle X_H,v\rangle=-1\). Any two such choices differ on \(\Sigma\) by a tangent vector, whose contraction with \(\dd\Gamma\) vanishes on restriction to \(\Sigma\). Hence they give the same surface form. 
As \(v\) is normalized by \(dH\), \(\Omega_{2d - 1}\) transforms in an opposite way to \(H\) w.r.t. hyper-Weyl symmetry,
\begin{equation}\label{eq:p2-132}
 \Omega_{2d - 1}^{'} = A^{- 1}\Omega_{2d - 1}
\end{equation}
and thus
\begin{equation}\label{eq:p2-134}
 S = \int_\Sigma\Omega_{2d - 1}L
\end{equation}
is hyper-Weyl invariant provided \(L\) is a density of weight \(1\):
\begin{equation}\label{eq:p2-136}
 L\left( I^a,\ A^{- 1}\rho,\ldots,\ AH,\ldots \right) = AL(I^a,\ \rho,\ H)
\end{equation}
\eqref{eq:p2-134} can be easily rewritten as
\begin{equation}\label{eq:p2-138}
 S=\int\dd\Gamma\,\delta(H)L
\end{equation}
where \(\delta(H)\) is a one-dimensional delta-function.

Let us demonstrate two ways of building such \(L\). Both are based upon considering the Hamiltonian transport of \(J\). The first uses the full \(d\)-form \(I\), the second follows the transport of the vector fields \(J^{a}\). In the second case we are led to the geometry of Jacobi curves~\cite{agrachev2005,agrachevgamkrelidze1997}. The relation between the two approaches is derived in Section~\ref{sec:jacobi}.

\section{The action from distribution transport bilinears}\label{sec:dtb-action}
Define a Hamiltonian flow in the space of all forms as
\begin{equation}\label{eq:p2-146}
 \frac{dF}{dt} = L_{H}F
\end{equation}
where \(F\) is an arbitrary form and \(L_{H}\) is a Lie derivative w.r.t. \(X_{H}\). Its solution is a family of forms \(F(t)\). As \(X_{H}\) is tangent to \(\Sigma\), \(F(t)\) can be consistently pulled back to \(\Sigma\), defining the local forms \(F_{\Sigma}(t) = \Phi^{*}\left( F(t) \right)\), where \(\Phi\) is a \(\Sigma \rightarrow \mathcal{M}\) embedding map. In what follows, we are using the same notation both for \(F\) and \(F_{\Sigma}\). Basically, we derive everything before the pull-back, and then restrict our expressions to \(\Sigma\) when defining an action principle. All such restrictions will be well defined.

The transport \eqref{eq:p2-146} is not invariant under hyper-Weyl transformations; the invariant transport is defined below.

Define the \((d-1)\)-form
\begin{equation}\label{eq:beta}
 \beta(t)=\iota_{X_H}I(t),\qquad\iota_{X_H}\beta=0,\quad \omega|_\Sigma\wedge\beta|_\Sigma=0.
\end{equation}
 Due to \(\rho\) transformation law \eqref{eq:p2-98}, \(\beta(0)\ \) is hyper-Weyl invariant.

The skew-symmetric product \eqref{eq:vector-pair} extends to a graded product in the space of all forms,
\begin{equation}\label{eq:pair}
 \langle A_k,B_k\rangle=\frac{1}{k!}\omega^{i_1j_1}\cdots\omega^{i_kj_k}A_{i_1\ldots i_k}B_{j_1\ldots j_k}
\end{equation}
For $u_i=\omega_{ij}U^j$ and $v_i=\omega_{ij}V^j$, this convention gives $\langle u,v\rangle=\langle V,U\rangle$.

One can define a kernel
\begin{equation}\label{eq:p2-154}
 K(t_1,t_2)=\langle\beta(t_1),\beta(t_2)\rangle
\end{equation}
which is fully \(GL(d)\ \)- invariant and is a scalar w.r.t. canonical transformations, by construction. The kernel \eqref{eq:p2-154} is defined on the phase-space, but descends consistently onto \(\Sigma\), since \(i_{H}\beta = 0\) and hence the transformation \(\beta_{d - 1} \rightarrow \beta_{d - 1} + \mu_{d - 2}dH\) is projected out in \eqref{eq:p2-154}.
It can be rewritten as
\begin{equation}\label{eq:DTB}
 K(t_1,t_2)=\langle e^{t_1 L_H}\beta,e^{t_2 L_H}\beta\rangle
 =\sum_{n,m\ge0}\frac{t_1^nt_2^m}{n!m!}\langle L_H^n\beta,L_H^m\beta\rangle
 =\sum_{n,m\ge0}\frac{t_1^nt_2^m}{n!m!}K_{nm}.
\end{equation}
where
\begin{equation}\label{eq:p2-159}
 K_{nm}=\langle L_H^n\beta,L_H^m\beta\rangle,\qquad K_{nm}=(-1)^{d-1}K_{mn}
\end{equation}

We call \(K_{nm}\) the Distribution Transport Bilinears, or DTB's. We write \(K_{nm}\) or \(K_{n,m}\) depending on convenience. They are related by the Hamiltonian flow,
\begin{equation}\label{eq:dtb-identities}
 X_{H}K_{nm} = K_{n + 1,m} + K_{n,m + 1}
\end{equation}
\begin{equation}\label{eq:center-main}
 K(-t/2,t/2)=e^{-tX_H/2}K(0,t).
\end{equation}\noindent The centered case in this equation follows from the product rule for the skew product under $X_H$, and has parity $(-1)^{d-1}$ under $t\mapsto-t$. We use it in Appendix~\ref{app:ab}.

An important fact is that all initial simple DTB's vanish,
\begin{equation}\label{eq:p2-163}
 K_{0n} = 0,\ \ n < d - 1
\end{equation}
Indeed, \(L_{H}I^{a} = \Gamma^a{}_bI^{b} + f^{a}\), where \(f^{a}\) represents a dual distribution, \(f \in \bar{J}\). Applying \(L_{H}\) to \(\beta\) leads to a sum of terms of the form \(c_{1,0}\left( I^{a} \right)^{d - 1} + c_{1,1}\left( I^{a} \right)^{d - 2}f^{a}\). Each subsequent application of \(L_{H}\) increases the number of dual distribution factors by at most one and leads to the structures of the form \(\sum_{l=0}^{\min(k,d-1)}c_{k,l}I^{d-1-l}f^l\) with the maximal power of the dual distribution equal to \(k\). The coupling \(K_{0n} = \langle\beta,L_H^k\beta\rangle \ \)is zero unless the number of \(f\) factors is equal to \(d - 1\), whence the formula \eqref{eq:p2-163}.

The first nontrivial DTB is
\begin{equation}\label{eq:p2-166}
 G = K_{0,d - 1}
\end{equation}
It is homogeneous w.r.t. hyper-Weyl transformations. Indeed, \(\beta\) is invariant and \(L_{AH} = AL_{H}\) on the constraint surface when acting on \(\beta\) and its successive Lie derivatives along \(X_H\). Then \(\ L_{AH}^{d - 1} = A^{d - 1}L_{H}^{d - 1} + \sum_{k = 0}^{d - 2}{a_{k}L_{H}^{k}}\), hence
\begin{equation}\label{eq:p2-168}
 G'=\langle\beta',L_{AH}^{d-1}\beta'\rangle=A^{d-1}G+\sum_{k=0}^{d-2}a_kK_{0k}=A^{d-1}G
\end{equation}
So \(G\) can be used to balance any hyper-Weyl density to form a full hyper-Weyl invariant.

It is instructive to see what \(G\) is in a lower spin case. Define the low-spin ansatz. \(J\ \)is given by the vector fields
\begin{equation}\label{eq:p2-171}
 J^{a} = \delta^{a}
\end{equation}
or the associated 1-forms
\begin{equation}\label{eq:p2-173}
 I^a=-d x^a
\end{equation}
Repeating the argument of Sec.~\ref{sec:linearized-gauge}, the most general combination of canonical and \(gl(d)\) transformations, preserving \(J\), satisfies the equation
\begin{equation}\label{eq:p2-175}
 \delta I^a=g^a{}_bI^b-L_\epsilon I^a=0
\end{equation}
where \(L_{\epsilon}\) is a Lie derivative along the vector field generated by \(\epsilon\) via the Poisson bracket.
Explicitly, one obtains
\begin{equation}\label{eq:p2-178}
 -g^a{}_b\dd x^b+\dd(\iota_{X_\epsilon}\dd x^a)=(-g^a{}_b+\partial_b\delta^a\epsilon)\dd x^b+\delta^a\delta^b\epsilon\,\dd p_b=0
\end{equation}
and hence
\begin{equation}\label{eq:p2-180}
 g^a{}_b=\partial_b\delta^a\epsilon,\qquad\delta^a\delta^b\epsilon=0
\end{equation}
The second equation restricts \(\epsilon\) to
\begin{equation}\label{eq:p2-182}
 \epsilon_{low - spin} = \xi^{a}(x)p_{a} + \varepsilon(x)
\end{equation}
giving rise to general-coordinate and \(U(1)\)-transformations, while the first one links \(gl(d)\) symmetries with general-coordinate ones, turning \(gl(d)\) -- objects into the standard world tensors.

Let us choose a low-spin Hamiltonian by restricting \(H(x,p)\) to be at most of second order in momenta, and turning off the \(U(1)\) gauge field for simplicity,
\begin{equation}\label{eq:metric-low-G}
 H(x,p) = \frac{1}{2}\left( g^{mn}(x)p_{m}p_{n} - M(x) \right)
\end{equation}
Calculate \(G\). The Hamiltonian flow can be shown to be
\begin{equation}\label{eq:p2-187}
 X_H=g^{mn}(x)p_m\nabla_n+\tfrac12\partial_m M\,\delta^m
\end{equation}
where
\begin{equation}\label{eq:p2-189}
 \nabla_m=\partial_m+\Gamma^k_{mn}p_k\delta^n
\end{equation}
The complementary-minor expansion of Appendix~\ref{app:ab}, Eq.~\eqref{ab:leading}, gives
\begin{equation}\label{eq:p2-191}
 G = (d - 1)!\rho^{2}g^{mn}p_{m}p_{n}\det g^{mn}
\end{equation}
or
\begin{equation}\label{eq:low-G}
 G\left. \  \right|_{H = 0} = (d - 1)!\rho^{2}M\det g^{mn}
\end{equation}
Thus the first nonzero DTB, \(G,\) is an analog of a metric determinant, formed as a composite object out of the Hamiltonian and the \(d\)-form \(I\).

Turning back to the main line, we can continue constructing canonical scalars \(K_{0n},\ n = 1,2,\ldots\), however, let us recall the defining equation \eqref{eq:p2-146} is not hyper-Weyl covariant, as, in contrast with a relativistic particle \eqref{eq:particle}, it has been formulated without a Lagrange multiplier. Thus all the \(K_{0n},\ n = 1,2,\ldots\) are not going to be hyper-Weyl invariant. Using \(G = K_{0,d - 1}\), however, we can redefine the flow in a manifestly hyper-Weyl covariant way. 

Introducing
\begin{equation}\label{eq:p2-196}
 \gamma=\left|\frac{G}{(d-1)!}\right|^{1/(d-1)},\qquad \sigma=\operatorname{sgn}G,\qquad G\ne0
\end{equation}
define
\begin{equation}\label{eq:D}
 \frac{\dd F}{\dd\tau}=\frac1\gamma L_H F\equiv\mathcal L_HF,\qquad\mathcal D\equiv\mathcal L_H
\end{equation}
On general tensors \eqref{eq:D} defines the weighted Lie derivative \(\mathcal D=\gamma^{-1}L_H\). For any differential form $F$ on $\Sigma$ satisfying $\iota_{X_H}F=0$, the identity $L_{fX}F=fL_XF+df\wedge\iota_XF$ implies that $\mathcal D$ coincides with the Lie derivative generated by the rescaled Hamiltonian $\mathcal H=\gamma^{-1}H$, since $X_{\mathcal H}=\gamma^{-1}X_H$ on $\Sigma$. This condition holds for $\beta$ and all its successive Lie derivatives along $X_H$. 
\begin{equation}\label{eq:p2-200}
 \frac{\dd F}{\dd\tau}=L_{\mathcal H}F=\mathcal L_HF,\quad    \iota_{X_H}F=0
\end{equation}

Then we define the new DTB's by the same rules, but with the new differentiation \(\mathcal{L}_{H} = L_{\mathcal{H}}\),
\begin{equation}\label{eq:p2-202}
 \mathcal K_{nm}=\langle\mathcal L_H^n\beta,\mathcal L_H^m\beta\rangle
\end{equation}

Calculating \(\mathcal{K}_{nm}\) is equivalent to finding specific hyper-Weyl invariant combinations of \(K_{nm}\). Indeed, repeated application of $\mathcal D=\gamma^{-1}L_H$ gives
\begin{equation}\label{eq:dtb-map}
 \mathcal D^n\beta=\sum_{j=0}^n b_{nj}L_H^j\beta,\qquad b_{00}=1,\qquad b_{n+1,j}=\gamma^{-1}\big(X_Hb_{nj}+b_{n,j-1}\big),
\end{equation}
with $b_{nj}=0$ outside $0\le j\le n$. Pairing two such expansions expresses each $\mathcal K_{nm}$ through the $K_{nm}$.

Each \(\mathcal{K}_{nm}\) gives rise to a fully canonical and hyper-Weyl invariant functional
\begin{equation}\label{eq:p2-205}
 \mathcal S_{nm}=\int\dd\Gamma\,\delta(H)\gamma\,\mathcal K_{nm}
\end{equation}
To integrate by parts in \eqref{eq:p2-205}, observe that \(\gamma\mathcal D u=X_Hu\) for a scalar \(u\). The Hamiltonian flow preserves \(\omega\) and \(H\), hence also the measure \(\dd\Gamma\,\delta(H)\). Together with \(L_H X_H=[X_H,X_H]=0\), this gives, for smooth \(u\) of compact support in the interior,
\begin{equation}\label{eq:ibpexact}
 \Dt\omega=0,\quad \Dt X_H=0,\quad
 \int\dd\Gamma\,\delta(H)\gamma\,\Dt u=0
\end{equation}
Since \(\mathcal D\omega=0\), differentiating the pairing in \eqref{eq:p2-202} gives
\begin{equation}\label{eq:dtb-product-rule}
 \mathcal D\mathcal K_{nm}=\mathcal K_{n+1,m}+\mathcal K_{n,m+1}.
\end{equation}
Integrating this identity by parts using \eqref{eq:ibpexact}, one obtains
\begin{equation}\label{eq:invariant-sequence}
 \mathcal{S}_{n + 1,m} = - \mathcal{S}_{n,m + 1} + BT
\end{equation}
\begin{equation}\label{eq:p2-208}
 \mathcal{S}_{nm} = ( - )^{n}\mathcal{S}_{0,n + m} + BT
\end{equation}
\begin{equation}\label{eq:p2-209}
 \mathcal{S}_{0,d + 2n} = BT
\end{equation}
where \(``BT"\) stands for ``boundary terms'' of the form \(\partial_{i}B^{i}\) with either regular or distributional \(B^{i}\).
One finds, by the same arguments as above,
\begin{equation}\label{eq:p2-212}
 \mathcal{K}_{0n} = 0,\ \ \ n < d - 1
\end{equation}
Hence
\begin{equation}\label{eq:p2-214}
 \mathcal{S}_{0,n} = 0,\ \ n < d - 1
\end{equation}
The first nonzero functional is thus
\begin{equation}\label{eq:p2-216}
 \mathcal S_{0,d-1}=\int\dd\Gamma\,\delta(H)\gamma\,\mathcal K_{0,d-1}
\end{equation}

The fact that we used \(K_{0d - 1}\) itself to define the new invariant flow \eqref{eq:D} leads to an effective rescaling of all invariants in the manner
\begin{equation}\label{eq:p2-218}
 \mathcal{K}_{nm} = \gamma^{- (n + m)}K_{nm} + \ldots,\ \ \gamma = \left| \frac{G}{(d - 1)!} \right|^{\frac{1}{d - 1}}
\end{equation}
and forces the first non-zero DTB to be almost trivial
\begin{equation}\label{eq:leading-invariant}
 \mathcal{K}_{0d - 1} = (d - 1)!\sigma
\end{equation}
Hence
\begin{equation}\label{eq:p2-222}
 \mathcal S_{0,d-1}=(d-1)!\int\dd\Gamma\,\delta(H)\gamma\,\sigma
\end{equation}

In the low-spin case, it does not depend on derivatives of the constituent fields and is thus a candidate for a cosmological term, however, the overall sign of the integrand is dictated by the sign of the generalized determinant \(G\). In the case \(G\) is sign-definite, as in the low-spin case, the sign factor becomes trivial.

The second invariant is
\begin{equation}\label{eq:p2-225}
 \mathcal S_{0,d}=\int\dd\Gamma\,\delta(H)\gamma\,\mathcal K_{0,d}
\end{equation}
One can show
\begin{equation}\label{eq:odd-invariant}
 \mathcal K_{0,d}=\frac d2\mathcal L_H\mathcal K_{0,d-1},\qquad
 \gamma\,\mathcal K_{0,d}=\frac{d!}{2}X_H\sigma=d!\,\delta(G)X_HG
\end{equation}
giving rise to the boundary term
\begin{equation}\label{eq:p2-229}
 \mathcal S_{0,d}=d!\int\dd\Gamma\delta(H)\delta(G)\{G,H\}=d!\int\dd\Gamma\{\theta(G),\theta(H)\}
\end{equation}
where \(\theta(x)\) is a Heaviside step-function. It features an interesting duality between \(H\) and \(G\). It is only nontrivial when \(G\) has zero loci, possibly making connection to a boundary dynamics. We leave studying this invariant for the future, and pass to the next member of the sequence \eqref{eq:p2-205}.

Consider the next invariant
\begin{equation}\label{eq:p2-232}
 \mathcal S_{0,d+1}=\int\dd\Gamma\,\delta(H)\gamma\,\mathcal K_{0,d+1}
\end{equation}
The definition of \(\mathcal K_{0,d+1}\) involves \(d+1\) successive Lie derivatives of \(\beta\). The order of the \(x\)-derivatives acting on each field in \eqref{eq:p2-232} has a bound independent of \(d\). As we show in Section~\ref{sec:reduction} using \eqref{eq:reduced-trace-order}, the integrand contains at most third derivatives of \(H\) and second derivatives of \(J\) and \(\rho\). The second derivatives of \(\rho\) enter only through a total derivative.

This functional will be shown to reproduce the Einstein action in the low-spin case and to give rise, in particular, to the Fronsdal actions in the quadratic approximation, exactly in the form of \eqref{eq:segal-intro}. It can be combined with \(\mathcal{S}_{0,d - 1}\) and one more term to generate AdS extensions (see Section~\ref{sec:quadratic}).

The action of the model is
\begin{equation}\label{eq:originalaction}
 S=-\frac{1}{\sigma(d+1)!}\mathcal S_{0,d+1}+\frac{\lambda_\delta}{6\sigma(d-1)!}\mathcal S_{0,d-1}+\lambda_\theta\int\dd\Gamma\theta(-H)
\end{equation}
Here the last term is not a DTB but is an invariant of canonical and hyper-Weyl transformations having the meaning of a volume inside the constraint surface. The quantum generalization of the last term gives rise to conformal higher-spin theory \cite{segal2002conformal,tseytlin2002limits}, but here we keep this term classical.

One could add \(\mathcal S_{0,k}\) with \(k>d+1\). These higher-spin generalizations of higher-derivative terms in gravity may arise in the quantum effective action and may modify the quadratic approximation. For even \(k-d\), however, they reduce to boundary terms. It would be interesting to see whether these terms can provide a topological characterization of the geometry and whether they can give rise to Wess--Zumino terms, by analogy with the descent from \(\tr(F\wedge F)\) through the Chern--Simons form in Yang--Mills theory.

We will show \(S\) possesses solutions with either flat or constant Riemann curvature in the metric sector.

We can also evaluate \eqref{eq:originalaction} directly in Hamiltonian time \(t\). With \(G=K_{0,d-1}\) and \(\dot f=X_H f\), Appendix~\ref{app:dtb-original-flow} gives
\begin{equation}\label{eq:dtb-hamiltonian-time}
 \mathcal K_{0,d+1}=
 \left(\frac{(d-1)!}{|G|}\right)^{\!\frac{d+1}{d-1}}
 \left[K_{0,d+1}-\frac{d(d+1)}{6}
 \left(\ddot G-\frac{d-2}{4(d-1)}\frac{\dot G^2}{G}\right)\right].
\end{equation}
In the action \eqref{eq:originalaction}, the factor \(\gamma\) in the measure \eqref{eq:p2-205} cancels one power of \(\gamma^{-1}\) in \eqref{eq:dtb-hamiltonian-time}. Since \(G=\sigma(d-1)!\gamma^{d-1}\), we have \(\gamma^{-d}/[\sigma(d+1)!]=1/[d(d+1)\gamma G]\). To integrate the term containing \(\ddot G\) by parts, we use \(\dot\gamma/\gamma=\dot G/[(d-1)G]\), which gives
\begin{equation}\label{eq:dtb-hamiltonian-ibp}
 \frac{1}{\gamma}\left[
 \frac{\ddot G}{G}-\frac{d-2}{4(d-1)}\left(\frac{\dot G}{G}\right)^2
 \right]
 =X_H\!\left(\frac{\dot G}{\gamma G}\right)
 +\frac{3d+2}{4(d-1)\gamma}\left(\frac{\dot G}{G}\right)^2 .
\end{equation}
The first term on the right integrates to zero with respect to \(\dd\Gamma\,\delta(H)\) by \eqref{eq:ibpexact} when the boundary flux vanishes. Substituting \eqref{eq:dtb-hamiltonian-time} and \eqref{eq:p2-222} into \eqref{eq:originalaction} and using \eqref{eq:dtb-hamiltonian-ibp}, we obtain
\begin{equation}\label{eq:dtb-hamiltonian-action}
 S=\frac16\int\dd\Gamma\,\frac{\delta(H)}{\gamma}
 \left[-\frac{6K_{0,d+1}}{d(d+1)G}
 +\frac{3d+2}{4(d-1)}\left(\frac{\dot G}{G}\right)^2
 +\lambda_\delta\gamma^2\right]
 +\lambda_\theta\int\dd\Gamma\,\theta(-H).
\end{equation}
Under \(H\mapsto AH\), \(I\mapsto A^{-1}I\) with constant \(A>0\), the square bracket in \eqref{eq:dtb-hamiltonian-action} scales as \(A^2\) and \(\delta(H)/\gamma\) as \(A^{-2}\).

\section{The action in terms of Jacobi curvature}\label{sec:jacobi}

In Section~\ref{sec:dtb-action} we constructed the invariants by transporting \(\beta\) along the Hamiltonian flow. We can also calculate them by transporting the individual one-forms \(I^a\). Indeed, \(L_H\) obeys the Leibniz rule and commutes with \(\iota_{X_H}\), so
\begin{equation}\label{eq:p2-235}
 I(t)=\rho(t)\,I^1(t)\wedge\cdots\wedge I^d(t),\qquad
 \beta(t)=\iota_{X_H}I(t).
\end{equation}
Since the flow preserves the symplectic form, we can follow the evolution of the dual vector fields \(J^a\) instead.

Let \(\phi_t\) be the Hamiltonian flow in phase space and \(\Gamma(t)=\phi_t(\Gamma(0))\) a trajectory on the constraint surface \(\Sigma\). The Lagrangian planes \(J_{\Gamma(t)}\) along this trajectory lie in different tangent spaces. To compare them we transport each plane back to \(\Gamma(0)\) by the inverse flow,
\begin{equation}\label{eq:jacobi-plane}
 J(t)=(\dd\phi_{-t})_{\Gamma(t)}J_{\Gamma(t)}\subset T_{\Gamma(0)}\mathcal M .
\end{equation}
The resulting one-parameter family of Lagrangian planes in \(T_{\Gamma(0)}\mathcal M\) is the \emph{Jacobi curve} of \(J\) along the trajectory. This construction is illustrated in Fig.~\ref{fig:jacobi-curve}.

\addvspace{\intextsep}
\noindent\begin{minipage}{\linewidth}
\makeatletter\def\@captype{figure}\makeatother
\setlength{\abovecaptionskip}{6pt}
\centering
\includegraphics[page=2,trim=184.8bp 0bp 188.4bp 12bp,clip,width=.52\linewidth]{figures.pdf}
\caption{Definition of the Jacobi curve. The curved blue arrow indicates the inverse Hamiltonian flow from \(\Gamma(t)\) to \(\Gamma(0)\). Its differential transports the plane \(J(\Gamma(t))\) of the Lagrangian distribution to the plane \(J_{\rm Jacobi}(t)\) in \(T_{\Gamma(0)}\mathcal M\). As \(t\) varies, these planes trace the Jacobi curve \eqref{eq:jacobi-plane}.}
\label{fig:jacobi-curve}
\end{minipage}\par
\addvspace{\intextsep}

The physical phase space \(\mathcal P\) of the particle is obtained by Hamiltonian reduction of \(\Sigma\) along the orbits of \(X_H\). We work locally and denote the projection by \(\pi\). The entire trajectory projects to a single point \(y\),
\begin{equation}\label{eq:physical-orbit}
 \pi(\Gamma(t))=\pi(\Gamma(0))=y,\qquad \dd\pi_\Gamma X_H=0 .
\end{equation}
Since \(\pi\) is defined on \(\Sigma\), we can project only those vectors in \(J_\Gamma\) that are tangent to \(\Sigma\). They form the plane
\begin{equation}\label{eq:tangent-plane}
 E_\Gamma=J_\Gamma\cap T_\Gamma\Sigma .
\end{equation}
By \eqref{eq:p2-76}, \(X_H\notin J_\Gamma\). Since \(J_\Gamma\) is Lagrangian, \(\langle J^a,X_H\rangle=J^a(H)\) must be nonzero for at least one \(a\). Tangency therefore imposes one independent condition, so \(\dim E_\Gamma=d-1\). Moreover, the kernel of \(\dd\pi_\Gamma\) is spanned by \(X_H\), so the projection is one-to-one on \(E_\Gamma\).

We can project a tangent vector \(V\) at \(\Gamma(t)\) either directly or after transporting it back to \(\Gamma(0)\). Differentiating \(\pi\circ\phi_{-t}=\pi\) at \(\Gamma(t)\) gives
\begin{equation}\label{eq:projection-flow}
 \dd\pi_{\Gamma(0)}\big((\dd\phi_{-t})_{\Gamma(t)}V\big)=\dd\pi_{\Gamma(t)}V .
\end{equation}
This identity extends to tangent polyvectors by applying it to each factor of an exterior product. Since the flow preserves \(T\Sigma\), projecting the tangent part of the Jacobi curve \eqref{eq:jacobi-plane} gives
\begin{equation}\label{eq:reduced-plane}
 J_\Sigma(t)=\dd\pi_{\Gamma(0)}\big(J(t)\cap T_{\Gamma(0)}\Sigma\big)
 =\dd\pi_{\Gamma(t)}E_{\Gamma(t)}\subset T_y\mathcal P .
\end{equation}

The restriction of \(\omega\) to \(\Sigma\) is invariant under the flow and has kernel spanned by \(X_H\). It therefore induces a symplectic form \(\omega_\Sigma\) on \(\mathcal P\),
\begin{equation}\label{eq:orbit-space}
 T_y\mathcal P\simeq T_\Gamma\Sigma/\mathbb R X_H,\qquad
 \omega_\Sigma([V],[W])=\langle V,W\rangle,\qquad [V]\equiv\dd\pi_\Gamma V ,
\end{equation}
where \(V,W\in T_\Gamma\Sigma\) and \(\pi(\Gamma)=y\). The form \(\omega_\Sigma\) vanishes on \(J_\Sigma(t)\) because \(\omega\) vanishes on \(E_{\Gamma(t)}\). Since \(J_\Sigma(t)\) has dimension \(d-1\) and \(T_y\mathcal P\) has dimension \(2(d-1)\), the projected plane is Lagrangian. We call the family \eqref{eq:reduced-plane} the \emph{reduced Jacobi curve}.

In the physical phase space the entire motion of the particle is represented by one point \(y\). The Lagrangian plane \(J_\Sigma(t)\) at that fixed point can still vary with \(t\).

We first calculate the DTB \(\mathcal K_{0,d+1}\) in the action \eqref{eq:originalaction} using the \(d\) vectors \(J^a\). In Section~\ref{sec:reduction} we express this DTB in terms of the trace of the reduced Jacobi curvature. Appendix~\ref{app:jacobi-reduction} gives the derivation.

\subsection{The Jacobi equation for the transported distribution}
For the calculations below we introduce a one-parameter family of Lagrangian distributions on the whole phase space \(\mathcal M\). It is important to distinguish this family from the Jacobi curve \eqref{eq:jacobi-plane} at a fixed point. To see how the two are related, we evolve a local basis \(J^a\) of \(J=\ker I\) by the Hamiltonian flow, using the analogue of \eqref{eq:p2-146} for vector fields,
\begin{equation}\label{eq:p2-237}
 \frac{\dd J^a(t)}{\dd t}=L_HJ^a(t)=[X_H,J^a(t)],\qquad J^a(0)=J^a .
\end{equation}
For fixed \(t\), the vector fields \(J^a(t)\) span the distribution \(\ker I(t)\) on \(\mathcal M\), with \(I(t)\) given by \eqref{eq:p2-235}.

Now fix a point \(\Gamma(0)\) and let \(t\) vary. Since \(\Gamma(t)=\phi_t(\Gamma(0))\), the solution of \eqref{eq:p2-237} at this point is \(J^a(t)|_{\Gamma(0)}=(\dd\phi_{-t})_{\Gamma(t)}J^a_{\Gamma(t)}\). These vectors span a Lagrangian plane in the fixed space \(T_{\Gamma(0)}\mathcal M\). As \(t\) varies, this plane traces precisely the Jacobi curve \(J(t)\) of \eqref{eq:jacobi-plane}.

The \(J^a\) and the vectors \(\bar J_a\) of \eqref{eq:p2-84} together span \(T_\Gamma\mathcal M\). We can therefore write
\begin{equation}\label{eq:p2-239}
 L_HJ^a=l^a{}_bJ^b+\overline l^{ab}\bar{J}_b
\end{equation}
Under a change of basis \(J\to MJ\) as in \eqref{eq:p2-90}, let \(\bar J_a\to(M^{-1})^b{}_a\bar J_b\). Then \(\overline l^{ab}\) transforms as a \(GL(d)\) tensor, while \(l^a{}_b\) acquires the inhomogeneous term \((X_HM)M^{-1}\) of a connection. The coefficients \(l^a{}_b\) still depend on the choice of transverse plane. Indeed, adding a linear combination of the \(J^b\) to \(\bar J_a\) preserves \eqref{eq:p2-84} but changes \(l^a{}_b\). There is a useful construction allowing one to rewrite \eqref{eq:p2-239} in a covariant way with a natural \(GL(d)\)-connection. It is motivated by the ``Jacobi curve'' formalism extensively developed by Agrachev and Zelenko~\cite{agrachev2005,agrachevgamkrelidze1997}. See also~\cite{ovsienko1993} for earlier work.

To identify the vectors in \(J\) tangent to \(\Sigma\), we need the derivatives of \(H\) along the \(J^a\). They define the generalized momentum
\begin{equation}\label{eq:p2-242}
 P^a=\langle J^a,X_H\rangle=J^a(H)
\end{equation}
For the low-spin fields of \eqref{eq:p2-171} and \eqref{eq:metric-low-G}, it reduces to the ordinary momentum,
\begin{equation}\label{eq:p2-244}
 P^a=\langle\delta^a,p^m\nabla_m\rangle=g^{ab}(x)p_b.
\end{equation}

The condition for \(c_aJ^a\) to lie in the plane \(E_\Gamma\) of \eqref{eq:tangent-plane} is simply \(c_aP^a=0\).
To fix the choice of \(\bar J_a\) we use the symplectic products of the \(J^a\) and their derivatives. Any point on the trajectory can serve as the initial point in \eqref{eq:p2-237}, so we write \(\dot J^a=L_HJ^a\) and define
\begin{equation}\label{eq:rawmetric}
 q^{ab}=\langle\dot J^a,J^b\rangle,\qquad q^{ab}=q^{ba}
\end{equation}
\begin{equation}\label{eq:p2-248}
 s^{ab}=\langle\dot J^a,\dot J^b\rangle,\qquad s^{ab}=-s^{ba}
\end{equation}

The symmetry of \(q^{ab}\) follows by differentiating \(\langle J^a,J^b\rangle=0\). Contracting \eqref{eq:p2-239} with \(J^b\) gives \(q^{ab}=-\overline l^{ab}\), independently of the choice of \(\bar J_a\). Under \(J\to MJ\) we have \(\dot J\to M\dot J+(X_HM)J\). Hence
\begin{equation}\label{eq:p2-250}
 q'=MqM^T,\qquad s'=MsM^T+Mq(X_HM)^T-(X_HM)qM^T .
\end{equation}

Since \(X_H H=0\), replacing \(J^a\) by \(J^a+Hb^a\) leaves \(q^{ab}\) and \(s^{ab}\) unchanged on \(\Sigma\). Under a hyper-Weyl transformation \(H\mapsto AH\), the identity \(X_{AH}=AX_H+HX_A\) gives, on \(\Sigma\),
\begin{equation}\label{eq:p2-252}
 \begin{gathered}
 q'^{ab}=Aq^{ab}+J^a(A)P^b+P^aJ^b(A),\qquad
 s'^{ab}=\big\langle [X_{AH},J^a],[X_{AH},J^b]\big\rangle,\\
 {}[X_{AH},J^a]=A\dot J^a-J^a(A)X_H-P^a X_A\quad(H=0).
 \end{gathered}
\end{equation}

Our aim is to construct a hyper-Weyl invariant geometry on \(\Sigma\) and to express the DTB \(\mathcal K_{0,d+1}\) in terms of its invariants. We first fix the parametrization of the trajectories. Since \(\gamma'=A\gamma\) by \eqref{eq:p2-196}, the vector field \(X_H/\gamma\) is invariant on \(\Sigma\). The transport of vectors transverse to \(\Sigma\) still depends on \(A\), as the last line of \eqref{eq:p2-252} shows. This dependence cancels in the final expressions for the DTB and the action.

With the parameter \(\tau\) introduced in \eqref{eq:D}, the evolution equation \eqref{eq:p2-237} takes the form
\begin{equation}\label{eq:p2-254}
 \mathcal D J^a=\frac{\dd J^a}{\dd\tau}=\gamma^{-1}L_HJ^a,\qquad
 \dd\tau=\gamma\,\dd t,\qquad
 \gamma=\left|\frac{G}{(d-1)!}\right|^{1/(d-1)} .
\end{equation}
We call the Jacobi curve \emph{regular} if the matrix \(q^{ab}\) is invertible. For now we assume regularity and denote the inverse by \(q_{ab}\). The first nonzero DTB is then given by \eqref{ab:leading} of Appendix~\ref{app:ab},
\begin{equation}\label{eq:rawleading}
 G = (d - 1)!\rho^{2}q_{ab}P^{a}P^{b}\det q
\end{equation}
Thus \(\rho\), \(\det q\) and the contraction \(q_{ab}P^aP^b\) determine the normalization of the flow.

Replacing \(\dot J^a\) by \(\mathcal D J^a\) in \eqref{eq:rawmetric} and \eqref{eq:p2-248} gives
\begin{equation}\label{eq:jsq}
 Q^{ab}=\langle\mathcal D J^a,J^b\rangle=\gamma^{-1}q^{ab},\qquad Q^{ab}=Q^{ba},
\end{equation}
\begin{equation}\label{eq:p2-262}
 S^{ab}=\langle\mathcal D J^a,\mathcal D J^b\rangle=\gamma^{-2}s^{ab},\qquad S^{ab}=-S^{ba}.
\end{equation}

Let \(V,W\) be vector fields in \(J\) tangent to \(\Sigma\). Since \(V(H)=0\) on \(\Sigma\), \eqref{eq:p2-252} gives \(\mathcal D'V=\mathcal DV-V(A)X_H/(A\gamma)\), and similarly for \(W\). Both \(\mathcal DV\) and \(\mathcal DW\) are tangent to \(\Sigma\). The extra terms are proportional to \(X_H\) and vanish under the projection \eqref{eq:orbit-space}. Hence the products \(\langle\mathcal DV,W\rangle\) and \(\langle\mathcal DV,\mathcal DW\rangle\) are hyper-Weyl invariant. We will use these two products for the reduced curve.

The symmetric form \(Q^{ab}\) defines a metric on \(J\). For \(M(x)=\mu^2\) in the low-spin example \eqref{eq:metric-low-G}, it is proportional to the inverse spacetime metric,
\begin{equation}\label{eq:p2-265}
 Q^{ab}=\left\langle\gamma^{-1}[p^m\nabla_m,\delta^a],\delta^b\right\rangle=\gamma^{-1}g^{ab}.
\end{equation}

We use \(Q^{ab}\) and its inverse \(Q_{ab}\) to raise and lower \(GL(d)\) indices.

We can now fix the transverse plane in \eqref{eq:p2-239}. With the normalized derivative we write
\begin{equation}\label{eq:p2-268}
 \mathcal D J^a=\Gamma^a{}_bJ^b+F^a,\qquad F^a=\Delta^{ab}\bar J_b .
\end{equation}
Contracting with \(J^b\) gives \(\Delta^{ab}=-Q^{ab}\). Since \(Q^{ab}\) is invertible, the \(F^a\) span a plane transverse to \(J\). Changing \(\Gamma^a{}_b\) amounts to adding a linear combination of the \(J^b\) to each \(F^a\).

Two conditions determine these coefficients. First, we require the plane spanned by the \(F^a\) to be Lagrangian,
\begin{equation}\label{eq:p2-271}
 \langle F^a,F^b\rangle=0\ \Longleftrightarrow\ S^{ab}+\Gamma^a{}_cQ^{cb}-\Gamma^b{}_cQ^{ca}=0
\end{equation}
Second, we require the connection to preserve the metric \(Q^{ab}\) along the flow,
\begin{equation}\label{eq:p2-273}
 \nabla_H Q^{ab}=\mathcal D Q^{ab}-\Gamma^a{}_cQ^{cb}-\Gamma^b{}_cQ^{ca}=0
\end{equation}
The first condition determines the antisymmetric part of \(\Gamma^a{}_cQ^{cb}\) and the second determines its symmetric part. Together they give
\begin{equation}\label{eq:connection}
 \Gamma^a{}_b=\tfrac12(\mathcal D Q^{ac}-S^{ac})Q_{cb}
\end{equation}
The transformation laws \eqref{eq:p2-250} for \(q\) and \(s\) apply to \(Q\) and \(S\) with \(X_HM\) replaced by \(\mathcal DM\). Substituting them into \eqref{eq:connection} and \eqref{eq:p2-268} gives the \(GL(d)\) transformation laws for the connection and the transverse basis,
\begin{equation}\label{eq:framechange}
 \Gamma'=(\mathcal DM)M^{-1}+M\Gamma M^{-1},\qquad F'=MF .
\end{equation}

We call a basis \emph{parallel} if \(\Gamma=0\). This makes it possible to set \(\Gamma = 0\) locally by \(GL(d)\)-transformations. Indeed, it amounts to solving \(\mathcal{D}M = - M\Gamma\) which is locally solvable along \(H\)-characteristics in the invariant parameter \(\tau\), \(\mathcal{D}\tau = 1\), by \(M=M_0\,T\exp\left(-\int_{\tau_0}^{\tau}\Gamma(\tau')\,\dd\tau'\right)\) with a \(T\)-ordered exponent. This gauge should be considered cautiously, as it may require abandoning the natural functional class of power series in momenta we are dealing with. It is still interesting to see how much further \(GL(d)\) transformations can work after setting \(\Gamma\) to zero. The remaining \(GL(d)\)-transformations satisfy \(X_{H}M = 0\) and thus are constant on each \(H -\)characteristic. As the metric is covariantly constant, in this gauge \(\nabla_H Q^{ab}=\mathcal D Q^{ab}=0\), so the normalized metric is also constant on characteristics. Thus, \(M\) can be used to trivialize the metric to \(Q^{ab} = \eta^{ab} = Const\) leaving only the local Lorentz group as a symmetry and setting the stage for a vielbein-type construction.

\(\Gamma\) can be used to covariantly differentiate \(GL(d)\)-tensors along \(H\) -- characteristics as
\begin{equation}\label{eq:p2-280}
 \nabla_H X^a=\mathcal D X^a-\Gamma^a{}_bX^b,\qquad \nabla_H Y_b=\mathcal D Y_b+\Gamma^a{}_bY_a
\end{equation}
We extend \(\nabla_H\) to tensors by the product rule and write \(\nabla\) for \(\nabla_H\) when the distinction from the spacetime covariant derivative is clear. In particular, \eqref{eq:p2-268} gives
\begin{equation}\label{eq:p2-282}
 F^{a} = \nabla_{H}J^{a}
\end{equation}
Since \(\langle J^a,J^b\rangle=0\), the definition \eqref{eq:jsq} now reads
\begin{equation}\label{eq:compat}
 Q^{ab}=\langle F^a,J^b\rangle .
\end{equation}
Differentiating and using both conditions \eqref{eq:p2-271} and \eqref{eq:p2-273}, we obtain
\begin{equation}\label{eq:p2-286}
 0=\nabla_H Q^{ab}=\langle\nabla_H F^a,J^b\rangle+\langle F^a,F^b\rangle=\langle\nabla_H F^a,J^b\rangle .
\end{equation}
Thus \(\nabla_H F^a\) is symplectically orthogonal to \(J\). Since \(J\) is Lagrangian, \(\nabla_H F^a\) belongs to \(J\) itself. We write
\begin{equation}\label{eq:struct}
 \nabla_{H}F^{a} = - \mathcal{R}_{b}^{a}J^{b}
\end{equation}
To find the coefficients \(\mathcal R^a{}_b\), we contract with \(F_b\) and use \(\langle J^a,F_b\rangle=-\delta^a_b\). This gives
\begin{equation}\label{eq:p2-290}
 \mathcal R^a{}_b=\langle\nabla_H F^a,F_b\rangle=\langle\nabla_H^2J^a,\nabla_H J_b\rangle
\end{equation}
Differentiating \(\langle F^a,F^b\rangle=0\) and using \eqref{eq:struct}, we also find
\begin{equation}\label{eq:p2-299}
 \mathcal R Q=Q\mathcal R^{T}.
\end{equation}
Equivalently, \(\mathcal R_{ab}=Q_{ac}\mathcal R^c{}_b\) is symmetric.
Substituting \eqref{eq:p2-282} into \eqref{eq:struct}, we obtain the generalized Jacobi equation
\begin{equation}\label{eq:p2-292}
 \nabla_{H}^{2}J^{a} + \mathcal{R}_{b}^{a}J^{b} = 0
\end{equation}

The construction of a canonical complementary Lagrangian distribution and its curvature operator goes back to Agrachev and Gamkrelidze~\cite{agrachevgamkrelidze1997} and was subsequently developed in the geometry of dynamical Lagrangian distributions~\cite{agrachev2005}. Here we use an explicit $GL(d)$-covariant formulation in terms of Lie derivatives of a local frame, equivalent to the moving-frame construction of Álvarez Paiva and Durán~\cite{alvarezduran2009}. Durán and Vitório~\cite[Eq.~(1.1) and Sec.~3.1]{duranvitorio2017} describe the Jacobi curve \eqref{eq:jacobi-plane} for a general symplectic flow and express its curvature in terms of Lie brackets.

The coefficients \(\mathcal R^a{}_b\) in \eqref{eq:p2-292} are the components of what is called the curvature operator in~\cite{agrachev2005,alvarezduran2009}. In the usual language of fiber bundles, curvature is defined in terms of a connection on a fibration. If \(J\) is integrable, it locally defines a fibration with \(d\)-dimensional fibers, and the transverse distribution \(\bar{I}\) provides the connection one-forms. In our case, \(J\) need not be integrable, so such a fibration need not exist. With this qualification, we shall refer to \(\mathcal R^a{}_b\) as the Jacobi curvature, or simply the curvature.

In the low-spin case \eqref{eq:p2-292} reduces to the equation of geodesic deviation for a purely metric background. 
Indeed, for \(J^a=\delta^a\), \(H=\tfrac12(g^{mn}p_mp_n-\mu^2)\) and \(I=\varrho(x)\operatorname{vol}_g\), equations \eqref{eq:low-G} and \eqref{eq:p2-196} give \(\gamma^{d-1}=\mu^2\varrho^2\) on \(\Sigma\). Taking \(I=\operatorname{vol}_g\) sets \(\varrho=1\), so \(\gamma\) is constant on \(\Sigma\). To decompose \(\mathcal D J^a\) we use \eqref{eq:p2-189} to calculate
\begin{equation}\label{eq:geodesic-bracket}
 [p^m\nabla_m,\delta^a]=-g^{ab}\nabla_b-p^m\Gamma^a_{mb}(g)\delta^b .
\end{equation}
The vectors \(\nabla_a\) span a Lagrangian plane, since \(\langle\nabla_a,\nabla_b\rangle=0\). Moreover, the Levi-Civita connection preserves \(g\). The decomposition of the commutator thus satisfies both \eqref{eq:p2-271} and \eqref{eq:p2-273} with
\begin{equation}\label{eq:metric-jacobi-frame}
 F^a=-\gamma^{-1}g^{ab}\nabla_b,\qquad
 \Gamma^a{}_b=-\gamma^{-1}p^m\Gamma^a_{mb}(g).
\end{equation}
In \(\nabla_H F^a\), metric compatibility cancels the terms proportional to \(\nabla_b\). The remaining term comes from \([\nabla_m,\nabla_b]=p_cR^c{}_{kmb}(g)\delta^k\). Comparing with \eqref{eq:struct} and using the symmetries of the Riemann tensor, we obtain
\begin{equation}\label{eq:p2-294}
 \mathcal R^a{}_b=\gamma^{-2}g^{ac}R_{cm bn}(g)p^mp^n,
\end{equation}
where \(R^a{}_{bcd}(g)\) is the Riemann tensor. In the usual geodesic deviation problem the curvature is given and one seeks the separation of neighboring trajectories of the particle with action \eqref{eq:particle}. Here the roles are reversed. Given \(H\) and the distribution \(J\), we determine the curvature from the evolution of \(J\) along a trajectory.

This construction requires no integrability assumption on \(J\). In the metric example \(J^a=\delta^a\) is integrable, yet the curvature \eqref{eq:p2-294} can be nonzero.
The trace of the Jacobi curvature is independent of the choice of basis in \(J\). We denote it by
\begin{equation}\label{eq:p2-301}
 \mathsf{R}=\mathcal R^a{}_a
\end{equation}
In the metric example \eqref{eq:p2-294}, this trace is the contraction of the Ricci tensor with two momenta,
\begin{equation}\label{eq:p2-303}
 \mathsf{R}=\gamma^{-2}\operatorname{Ric}_{mn}(g)p^mp^n
\end{equation}

The trace \(\mathsf R\) is not invariant under hyper-Weyl transformations. The full hyper-Weyl-invariant action includes terms depending on \(P^a\), which compensate the variation of \(\mathsf R\) (see~\eqref{eq:localDTB}). The generalized momentum need not be covariantly constant, but it satisfies the same Jacobi equation as \(J^a\). Indeed, since \(\mathcal D X_H=0\) and \(\mathcal D\omega=0\), contracting \eqref{eq:p2-292} and \eqref{eq:p2-282} with \(X_H\) gives
\begin{equation}\label{eq:nablaP}
 \nabla_{H}^{2}P^{a} + \mathcal{R}_{b}^{a}P^{b} = 0
\end{equation}
\begin{equation}\label{eq:aw}
 \nabla P^a=\langle F^a,X_H\rangle=F^a(H).
\end{equation}
The condition \(c_aP^a=0\) also explains why different distributions can give the same reduced Jacobi curve. Consider the transformation
\begin{equation}\label{eq:shear}
 J'^{a}=J^a+P^aY+\langle J^a,Y\rangle X_H,\qquad Y(H)|_\Sigma=0,\quad\rho'=\rho
\end{equation}
where \(Y\) is any vector field tangent to \(\Sigma\). Since \(Y(H)=0\) there, substitution into \eqref{eq:p2-74} and \eqref{eq:p2-242} gives
\begin{equation}\label{eq:preserveS}
 \langle J'^{a},J'^{b}\rangle=0,\qquad P'^{a}=P^a
\end{equation}
For \(c_aP^a=0\), the term proportional to \(Y\) in \(c_aJ'^a\) vanishes. The remaining change is a multiple of \(X_H\), so \(c_aJ'^a\) and \(c_aJ^a\) have the same projection. This holds at every point of the trajectory.

Working with the full distribution \(J\) allows us to vary \(J\) and \(H\) independently. If we used \(J\cap T\Sigma\) as a field, its variations would be constrained by tangency to the surface \(H=0\), which itself varies with \(H\). We will verify the invariance of the action under \eqref{eq:shear} directly from the expression for \(\beta\).

\subsection{DTB via Jacobi invariants}
To calculate \(\mathcal K_{0,d+1}\) we need the coefficient of \(\tau^{d+1}\) in the expansion of the kernel \eqref{eq:DTB} with \(L_H\) replaced by \(\mathcal D\). Setting the first argument equal to zero gives the generating function
\begin{equation}\label{eq:gen}
 \mathcal K(0,\tau)=\langle\beta,e^{\tau\mathcal D}\beta\rangle
 =\sum_{n\ge0}\frac{\tau^n}{n!}\mathcal K_{0,n} .
\end{equation}

The advantage of using covariant derivatives is that the Jacobi equation gives the successive derivatives of \(J^a\) and \(P^a\). Since \(\beta\) is a \(GL(d)\) scalar, \(\nabla\beta=\mathcal D\beta\). For the density \(\rho\), \eqref{eq:p2-94} gives \(\nabla\rho=(\mathcal D+\tr\Gamma)\rho\). We can thus expand the factors of the transported form as
\begin{equation}\label{eq:covariant-transport}
 J^a(\tau)=e^{\tau\nabla}J^a,\qquad P^a(\tau)=e^{\tau\nabla}P^a,\qquad \rho(\tau)=e^{\tau\nabla}\rho.
\end{equation}
In \(\rho\,I^1\wedge\cdots\wedge I^d\), the term \((\tr\Gamma)\rho\) cancels the connection terms from the \(d\) one-forms. The contraction with \(X_H\) commutes with the derivative since \(\mathcal D X_H=0\). The product rule extends this cancellation to every order in \(\tau\), so we need no special choice of basis.

Iterating \(\nabla J^a=F^a\), \(\nabla F^a=-\mathcal R^a{}_bJ^b\) and \(\nabla^2 P^a=-\mathcal R^a{}_bP^b\), we obtain
\begin{equation}\label{eq:tay}
 J^a(\tau)=J^a+\tau F^a-\tfrac{\tau^2}{2}\mathcal R^a{}_bJ^b-\tfrac{\tau^3}{6}\big[(\nabla\mathcal R^a{}_b)J^b+\mathcal R^a{}_bF^b\big]+O(\tau^4),
\end{equation}
\begin{equation}\label{eq:p2-316}
 P^{a}(\tau) = P^{a} + \tau\nabla P^{a} - \frac{\tau^{2}}{2}\mathcal{R}_{b}^{a}P^{b} + O\left( \tau^{3} \right)
\end{equation}
Quantities without a time argument are evaluated at \(\tau=0\). The contraction in \eqref{eq:gen} involves the matrix of pairwise products
\begin{equation}\label{eq:L}
 L^{ab}(\tau)=\langle I^a,I^b(\tau)\rangle=\langle J^b(\tau),J^a\rangle
\end{equation}
The order of the vectors in the last product follows from \eqref{eq:pair}. Since \(\langle J^a,J^b\rangle=0\), only the terms proportional to the \(F^a\) in \eqref{eq:tay} contribute. Using \eqref{eq:compat} and \eqref{eq:p2-299}, we obtain
\begin{equation}\label{eq:Ltay}
 L^{ab}(\tau)=\tau Q^{ab}-\tfrac{\tau^3}{6}\mathcal R^a{}_cQ^{cb}+O(\tau^4)
\end{equation}
In each term of \(\beta=\iota_{X_H}I\), one of the \(d\) one-forms is contracted with \(X_H\). If these factors have indices \(a\) and \(b\) in the two copies of \(\beta\), the remaining factors give the minor of \(L\) obtained by deleting row \(a\) and column \(b\). Including the signs of the two contractions, we find
\begin{equation}\label{eq:genadj}
 \mathcal K(0,\tau)=\langle\beta,e^{\tau\mathcal D}\beta\rangle=\rho\rho(\tau)\widetilde L_{ab}P^aP^b(\tau)
\end{equation}
where
\begin{equation}\label{eq:p2-324}
 {\widetilde{L}}_{ab} = \frac{1}{(d - 1)!}\epsilon_{ak_{1}\ldots k_{d - 1}}\epsilon_{bl_{1}\ldots l_{d - 1}}L^{k_{1}l_{1}}\ldots L^{k_{d - 1}l_{d - 1}}
\end{equation}
is the cofactor matrix of \(L\), \(\widetilde L=(\adj L)^T\). The derivation from \eqref{ab:variables} to \eqref{ab:cofactor} in Appendix~\ref{app:ab} uses the two points \(-t/2\) and \(t/2\). The same algebra applies at \(0\) and \(\tau\).

Each cofactor is homogeneous of degree \(d-1\) in the entries of \(L\), which start at order \(\tau\). To obtain the coefficient of \(\tau^{d+1}\) we therefore need \(L\) through third order and \(P^a(\tau)\) and \(\rho(\tau)\) through second order. We can find \(\rho(\tau)\) from the leading coefficient of the kernel. Writing \(\mathcal Q=\det(Q^{ab})\), we have \(\widetilde L_{ab}=\tau^{d-1}\mathcal Q Q_{ab}+O(\tau^{d+1})\). Comparing \eqref{eq:genadj} with \eqref{eq:leading-invariant} at order \(\tau^{d-1}\) gives
\begin{equation}\label{eq:leading}
 \rho^{2}\mathcal Q\,w=\sigma,\qquad w\equiv P^2=Q_{ab}P^aP^b.
\end{equation}
This is \eqref{eq:rawleading} in terms of \(Q^{ab}\). In Hamiltonian time \(t\), the cofactor expansion gives a formula valid even for singular \(q\),
\begin{equation}\label{eq:rawleading-derived}
 G=(d-1)!\rho^2 P^T\operatorname{adj}(q)P,\qquad q^{ab}=\langle [X_H,J^a],J^b\rangle.
\end{equation}
For invertible \(q\), \(\adj q=(\det q)\,q^{-1}\) gives \eqref{eq:rawleading}. The sign \(\sigma=\operatorname{sgn}G\) in \eqref{eq:leading} comes from the absolute value in \eqref{eq:p2-196}. Since \(G\ne0\), \eqref{eq:leading} implies \(w\ne0\) wherever the curve is regular.

To use \eqref{eq:leading} along the trajectory we must differentiate \(\mathcal Q\) as a density. Under \(J\to MJ\) we have \(\mathcal Q\to(\det M)^2\mathcal Q\), and \eqref{eq:p2-273} gives \(\mathcal D\mathcal Q=\mathcal Q Q_{ab}\mathcal DQ^{ab}=2(\tr\Gamma)\mathcal Q\). Hence
\begin{equation}\label{eq:p2-330}
 \nabla\mathcal Q=(\mathcal D-2\tr\Gamma)\mathcal Q=0,
 \qquad \mathcal Q(\tau)=\det(e^{\tau\nabla}Q)=\mathcal Q.
\end{equation}
The density weights of \(\rho^2\) and \(\mathcal Q\) cancel in \eqref{eq:leading}. Applying the covariant transport \eqref{eq:covariant-transport} to this identity and using \eqref{eq:p2-330}, we obtain
\begin{equation}\label{eq:rhoratio}
 \rho^{2}(\tau)w(\tau) = \rho^{2}w
\end{equation}
For the three contractions in the expansion of \(w(\tau)\) we write
\begin{equation}\label{eq:source1794}
 a_{1} = P^{a}\nabla P_{a},\ \ a_{2} = \mathcal{R}_{ab}P^{a}P^{b},\ \ a_{3} = \nabla P^{a}\nabla P_{a}
\end{equation}
Substituting \eqref{eq:p2-316} into \(w(\tau)=Q_{ab}P^a(\tau)P^b(\tau)\) gives
\begin{equation}\label{eq:source1795}
 w(\tau)=w+2\tau a_1+\tau^2(a_3-a_2)+O(\tau^3)
\end{equation}
Choosing the square root in \eqref{eq:rhoratio} that equals one at \(\tau=0\) gives
\begin{equation}\label{eq:p2-337}
 \frac{\rho(\tau)}{\rho}=\sqrt{\frac{w}{w(\tau)}}
 =1-\frac{a_1}{w}\tau+
 \left(\frac{3a_1^2}{2w^2}-\frac{a_3-a_2}{2w}\right)\tau^2+O(\tau^3).
\end{equation}
To expand the cofactors, write \eqref{eq:Ltay} in matrix form as \(L=\tau[\ii-\tau^2\mathcal R/6+O(\tau^3)]Q\). Using \(\det(\ii+B)=1+\tr B+O(B^2)\), we find
\begin{equation}\label{eq:jacobi-det}
 \det L(\tau)=\tau^d\mathcal Q\left[1-\tfrac{\tau^2}{6}\mathsf R+O(\tau^3)\right].
\end{equation}
The inverse is \(L^{-1}=\tau^{-1}Q^{-1}[\ii+\tau^2\mathcal R/6+O(\tau^3)]\). Since \(Q^{-1}\mathcal R\) is symmetric by \eqref{eq:p2-299}, the cofactor matrix \(\widetilde L=(\det L)(L^{-1})^T\) takes the form
\begin{equation}\label{eq:p2-339}
 \widetilde L=\tau^{d-1}\mathcal Q Q^{-1}\left[\ii+\tfrac{\tau^2}{6}(\mathcal R-\mathsf{R}\ii)\right]+O(\tau^{d+2})
\end{equation}
After factoring \(\tau^{d-1}\mathcal Q\) out of \(\widetilde L_{ab}P^aP^b(\tau)\), we find two contributions proportional to \(a_2\), namely \(-a_2\tau^2/2\) from \eqref{eq:p2-316} and \(a_2\tau^2/6\) from \eqref{eq:p2-339}. We then use \eqref{eq:leading} and \eqref{eq:p2-337} to write \eqref{eq:genadj} as
\begin{equation}\label{eq:gentay}
 \langle\beta,e^{\tau\mathcal D}\beta\rangle=\sigma\tau^{d-1}\sqrt{\frac w{w(\tau)}}\left[1+\frac{a_1}{w}\tau-\frac{\tau^2}{6}\left(\mathsf{R}+\frac{2a_2}{w}\right)+O(\tau^3)\right]
\end{equation}
The two linear terms cancel, but their product contributes \(-a_1^2\tau^2/w^2\) at second order. Collecting the quadratic terms gives
\begin{equation}\label{eq:p2-343}
 \langle\beta,e^{\tau\mathcal D}\beta\rangle=\sigma\tau^{d-1}\left[1-\frac{\tau^2}{6}\left(\mathsf{R}+\frac{3a_3-a_2}{w}-\frac{3a_1^2}{w^2}\right)\right]+O(\tau^{d+2})
\end{equation}
Comparing the coefficients of \(\tau^{d+1}\) in \eqref{eq:p2-343} and \eqref{eq:gen}, we find
\begin{equation}\label{eq:localDTB}
 -\frac{6\mathcal K_{0,d+1}}{\sigma(d+1)!}=\mathsf{R}+\frac{3a_3-a_2}{w}-\frac{3a_1^2}{w^2}
\end{equation}
Since the left-hand side of \eqref{eq:localDTB} is hyper-Weyl invariant, the terms involving \(P^a\) on the right cancel the variation of \(\mathsf R\) at each point of \(\Sigma\). A further simplification is possible in the integral
\begin{equation}\label{eq:p2-347}
 \mathcal S_{0,d+1}=\int\dd\Gamma\,\delta(H)\gamma\,\mathcal K_{0,d+1}
\end{equation}
We can eliminate the contraction \(a_2=\mathcal R_{ab}P^aP^b\) by differentiating \(w=P^aP_a\) twice. Metric compatibility and the Jacobi equation \eqref{eq:nablaP} give
\begin{equation}\label{eq:p2-349}
 \mathcal{D}w = 2a_{1},\ \ \mathcal{D}^{2}w = 2\left( a_{3} - a_{2} \right)
\end{equation}
Substituting \(a_2=a_3-\tfrac12\mathcal D^2w\) into \eqref{eq:localDTB} and using \(\mathcal D^2\log|w|=(\mathcal D^2w)/w-(\mathcal Dw)^2/w^2\), we obtain
\begin{equation}\label{eq:p2-351}
 -\frac{6\mathcal K_{0,d+1}}{\sigma(d+1)!}=\mathsf{R}+\frac{2a_3}{w}-\frac{a_1^2}{w^2}+\frac12\mathcal D^2\log|w|
\end{equation}
The last term in \eqref{eq:p2-351} contributes to the local invariant. Its integral vanishes under the boundary conditions of \eqref{eq:ibpexact}, so
\begin{equation}\label{eq:source-integrated}
 \mathcal S_{0,d+1}=-\frac{(d+1)!}{6}\int\dd\Gamma\,\delta(H)\gamma\,\sigma\left[\mathsf{R}+2\frac{\nabla P^a\nabla P_a}{P^2}-\frac{(P^a\nabla P_a)^2}{(P^2)^2}\right]
\end{equation}

For \(\nabla P=0\) and \(\sigma=1\) this reduces to
\begin{equation}\label{eq:p2-355}
 \mathcal S_{0,d+1}=-\frac{(d+1)!}{6}\int\dd\Gamma\,\delta(H)\gamma\,\mathsf{R}\quad(\sigma=1)
\end{equation}
Substituting the general expression \eqref{eq:source-integrated} into \eqref{eq:originalaction}, we obtain the curvature part of the action,
\begin{equation}\label{eq:action}
 S_R=\frac16\int\dd\Gamma\,\delta(H)\gamma
 \left[\mathsf{R}+2\frac{\nabla P^a\nabla P_a}{w}
 -\frac{(P^a\nabla P_a)^2}{w^2}\right].
\end{equation}

To check invariance under \eqref{eq:shear}, it suffices to examine \(\beta|_\Sigma\), since it determines both \(\gamma\) and \(\mathcal K_{0,d+1}\) in \eqref{eq:p2-347}. Using \(I^a(X_H)=-P^a\), we have
\begin{equation}\label{eq:p2-359}
 \beta = i_{X_{H}}I = - \frac{\rho}{(d - 1)!}\epsilon_{a\lbrack d\rbrack}P^{a_{1}}I^{a_{2}}\ldots I^{a_{d}}
\end{equation}
The term proportional to \(X_H\) in \eqref{eq:shear} has zero symplectic product with every vector tangent to \(\Sigma\). Thus
\begin{equation}\label{eq:p2-361}
 \left.(I'^a-I^a)\right|_\Sigma=P^a\widetilde Y,\qquad \widetilde Y(V)=\langle V,Y\rangle,\quad V\in T_\Gamma\Sigma ,
\end{equation}
while \(P^a\) remains unchanged, as shown in \eqref{eq:preserveS}. Each new term in \eqref{eq:p2-359} contains two factors of \(P\) contracted with antisymmetric indices and hence vanishes. This proves the invariance of \(\beta|_\Sigma\) and of the action.

The same DTB can be expressed in terms of the Jacobi curvature in Hamiltonian time \(t\). Define \(\nabla_t\) by replacing \(\mathcal D,Q^{ab},S^{ab}\) in \eqref{eq:connection} and \eqref{eq:p2-280} by \(L_H,q^{ab},s^{ab}\), respectively. Let \(R=(R^a{}_b)\) be the curvature matrix in \(\nabla_t^2J+RJ=0\). Substituting \(Q^{ab}=q^{ab}/\gamma\) and \(S^{ab}=s^{ab}/\gamma^2\) into \eqref{eq:connection} and using the product rule, we find for a single upper frame index
\begin{equation}\label{eq:jacobi-time-derivative}
 \gamma\nabla=\nabla_t+\frac{\dot\gamma}{2\gamma}\ii,\qquad
 \gamma^2\nabla^2=
 \left(\nabla_t-\frac{\dot\gamma}{2\gamma}\ii\right)
 \left(\nabla_t+\frac{\dot\gamma}{2\gamma}\ii\right).
\end{equation}
Applying the second identity to \(J\) and using \eqref{eq:p2-292}, we obtain
\begin{equation}\label{eq:jacobi-time-curvature}
 \gamma^2\mathcal R=R-\tfrac12\{\tau,t\}_{\rm Sch}\,\ii,\qquad
 \{\tau,t\}_{\rm Sch}=\frac{\ddot\gamma}{\gamma}
 -\frac32\left(\frac{\dot\gamma}{\gamma}\right)^2,
\end{equation}
where \(\{\tau,t\}_{\rm Sch}\) is the Schwarzian derivative of \(\tau(t)\), with \(\dd\tau=\gamma\,\dd t\).

Write \(U\cdot V=q_{ab}U^aV^b\) and \(w_t=P\cdot P=w/\gamma\). In \eqref{eq:localDTB} the combination \(a_3/w-a_1^2/w^2\) is unchanged by adding a multiple of \(P\) to \(\nabla P\). Thus the term proportional to \(P\) in \(\gamma\nabla P\) drops out. In \(\mathsf R-a_2/w\) the scalar shift in \eqref{eq:jacobi-time-curvature} contributes \(d\) times to the trace and once to \(a_2/w\). We obtain
\begin{equation}\label{eq:dtb-jacobi-hamiltonian}
 -\frac{6\gamma^2\mathcal K_{0,d+1}}{\sigma(d+1)!}
 =\tr R-\frac{P\cdot(RP)}{w_t}
 +3\left[\frac{\nabla_t P\cdot\nabla_t P}{w_t}
 -\frac{(P\cdot\nabla_t P)^2}{w_t^2}\right]
 -\frac{d-1}{2}\{\tau,t\}_{\rm Sch}.
\end{equation}
\vspace{8pt}
\subsection{The reduced Jacobi curvature and the action}\label{sec:reduction}
In \eqref{eq:action} we calculated \(S_R\) in the original phase space \(\mathcal M\). We now show why the trace \(\mathsf R\) occurs together with two terms involving \(\nabla P\). Up to a total derivative, the sum of all three terms is the trace of the curvature of the reduced Jacobi curve \eqref{eq:reduced-plane} in the physical phase space \(\mathcal P\). To vary the distribution we also need the reduced operator itself. Appendix~\ref{app:jacobi-reduction} shows how to compute it from \(\mathcal R\), \(P\) and \(\nabla P\).

Along \(\Gamma(\tau)\) the projected plane \(J_\Sigma(\tau)=\dd\pi_{\Gamma(\tau)}E_{\Gamma(\tau)}\) varies in the fixed space \(T_y\mathcal P\). For a basis \(J_\Sigma^\alpha\), \(\alpha=1,\ldots,d-1\), we define \(\nabla_\Sigma\) by \eqref{eq:p2-271} and \eqref{eq:p2-273} using \(\omega_\Sigma\) and \(\dd/\dd\tau\). The reduced curvature and its trace are defined by
\begin{equation}\label{eq:reducedstruct}
 \nabla_\Sigma J_\Sigma^\alpha=F_\Sigma^\alpha,\qquad
 \nabla_\Sigma F_\Sigma^\alpha=-\mathcal R_\Sigma^\alpha{}_\beta J_\Sigma^\beta ,
 \qquad \mathsf R_\Sigma=\tr\mathcal R_\Sigma .
\end{equation}
The hyper-Weyl transformations \eqref{eq:hw} and \eqref{eq:p2-98} preserve the projected planes and \(\dd\tau=\gamma\,\dd t\), since \(\gamma'=A\gamma\) and \(\dd t'=\dd t/A\). The \(Y\)-transformation \eqref{eq:shear} changes tangent vectors in \(J\) only by multiples of \(X_H\), which \(\dd\pi\) annihilates. It preserves \(\beta|_\Sigma\) by \eqref{eq:p2-359} and \eqref{eq:p2-361}, hence also \(\gamma\). Both transformations therefore preserve the parametrized curve and its curvature.

Appendix~\ref{app:reduced-kernel} evaluates the kernel \eqref{eq:gen} in \(T_y\mathcal P\). The coefficient of \(\tau^{d+1}\) gives \eqref{eq:geometricidentity}, allowing us to rewrite \eqref{eq:action} as
\begin{equation}\label{eq:reducedaction}
 \mathsf R_\Sigma=-\frac{6\mathcal K_{0,d+1}}{\sigma(d+1)!},\qquad
 S_R=\tfrac16\int_\Sigma\gamma\,\mathsf R_\Sigma\,\Omega_{2d-1} .
\end{equation}
Indeed, by \eqref{eq:p2-351} the sum in brackets in \eqref{eq:action} is \(\mathsf R_\Sigma-\tfrac12\mathcal D^2\log|w|\). The last term integrates to zero by \eqref{eq:ibpexact}. We integrate over \(\Sigma\) because the curvature can vary along the trajectory represented by \(y\).

Appendix~\ref{sec:jacobi-ambient} constructs the reduced operator in the original coordinates. The matrix \eqref{eq:ambient-curvature} is independent of the basis and hyper-Weyl invariant on \(\Sigma\). A \(Y\)-transformation can change the representatives in \(T_\Gamma\mathcal M\) while preserving the induced operator on \(J_\Sigma\).

For invertible \(q^{ab}\) we can use the basis \(J^a\). With \(P^a=J^a(H)\), \(w=P^aP_a\ne0\) and \(u^a=\nabla P^a\), define
\begin{equation}\label{eq:reduction-projector}
 \Pi^a{}_b=\delta^a_b-\frac{P^aP_b}{w},\qquad v^a=\Pi^a{}_b u^b .
\end{equation}
The projector \(\Pi\) selects \(E_\Gamma=J_\Gamma\cap T_\Gamma\Sigma\), which \(\dd\pi_\Gamma\) identifies with \(J_\Sigma\). Extending the reduced operator by zero on \(P_aJ^a\), we obtain from \eqref{app:red-operator}
\begin{equation}\label{lc:lemma}
 (\mathcal R_\Sigma)^a{}_b
 =\Pi^a{}_c\mathcal R^c{}_e\Pi^e{}_b+\frac{3}{w}v^av_b .
\end{equation}
The first term projects the full curvature onto \(E_\Gamma\). The second accounts for the change of the tangency condition \(c_aP^a=0\) along the trajectory. Equation~\eqref{lc:lemma} is a special case of Theorem~4.5 of Durán and Vitório~\cite{duranvitorio2017}. Here the coisotropic subspace is \(T_\Gamma\Sigma\) and the reduction is along \(\mathbb R X_H\). Taking the trace gives
\begin{equation}\label{eq:reduced-trace}
 \mathsf R_\Sigma=\mathsf R-\frac{\mathcal R_{ab}P^aP^b}{w}
 +3\left[\frac{u^au_a}{w}-\frac{(P^au_a)^2}{w^2}\right] .
\end{equation}
With \eqref{eq:source1794} this reproduces \eqref{eq:localDTB} pointwise on \(\Sigma\). The right-hand side of \eqref{eq:dtb-jacobi-hamiltonian} is therefore \(\gamma^2\mathsf R_\Sigma\). Equation~\eqref{eq:reducedaction} itself requires only \(G\ne0\), even for singular \(q^{ab}\).

As we show in Section~\ref{sec:variation}, varying the magnitude of \(I\) fixes the trace, \(\mathsf R_\Sigma=\lambda_\delta\), while varying the distribution gives \(\nabla_\Sigma\mathcal R_\Sigma=0\). Since \(\nabla P=0\) on the backgrounds of Section~\ref{sec:background}, only the first term of \eqref{lc:lemma} contributes at first order in Appendix~\ref{app:lincurv}.

\paragraph{Order of the derivatives.} The key to counting derivatives in \eqref{eq:p2-232} is that only the trace of the curvature enters the action. In the fixed space \(T_y\mathcal P\) write \(\mathcal D=\dd/\dd\tau\). Choose a local basis \(E^\alpha\) of \(J\cap T\Sigma\) algebraically from \(J^a\) and \(P^a=J^a(H)\), independently of \(\rho\), and let \(J_\Sigma^\alpha=\dd\pi(E^\alpha)\). Raising the indices of \(\beta\) with \(\omega^{ij}\) and projecting gives a multiple \(b\) of \(J_\Sigma^1\wedge\cdots\wedge J_\Sigma^{d-1}\), as in \eqref{eq:reduced-volume}. By \eqref{eq:reduced-normalization}, \(b^2\det Q_\Sigma=\sigma\). Metric compatibility therefore gives \(\tr\Gamma_\Sigma=\tfrac12\mathcal D\log|\det Q_\Sigma|=-\mathcal D\log|b|\).

Substitute \(F_\Sigma^\alpha=\mathcal D J_\Sigma^\alpha-\Gamma_\Sigma^\alpha{}_\beta J_\Sigma^\beta\) into the second equation of \eqref{eq:reducedstruct} and contract with \(F_{\Sigma\alpha}=(Q_\Sigma)_{\alpha\beta}F_\Sigma^\beta\). Since \(\omega_\Sigma(J_\Sigma^\beta,F_{\Sigma\alpha})=-\delta^\beta_\alpha\) and \(\omega_\Sigma(F_\Sigma^\beta,F_{\Sigma\alpha})=0\), the connection contributes \(\tr(\Gamma_\Sigma^2)+\mathcal D\tr\Gamma_\Sigma\). Hence
\begin{equation*}\tag{\ref*{eq:reduced-trace}a}\label{eq:reduced-trace-order}
 \mathsf R_\Sigma=
 \omega_\Sigma\big(\mathcal D^2J_\Sigma^\alpha,F_{\Sigma\alpha}\big)
 +\tr(\Gamma_\Sigma^2)-\mathcal D^2\log|b| .
\end{equation*}
The last term integrates to zero in \eqref{eq:reducedaction} under the boundary conditions of \eqref{eq:ibpexact}.

To count \(x\)-derivatives, observe that \(E^\alpha\) and \(b\) involve only first derivatives of \(H\) and no derivatives of \(J\) or \(\rho\). By \eqref{eq:ambient-bracket} and \eqref{eq:ambient-derivatives}, differentiation of \(J_\Sigma^\alpha\) amounts to projecting \(\gamma^{-1}[X_H,E^\alpha]\). The bracket \([X_H,E^\alpha]\) involves at most second derivatives of \(H\) and first derivatives of \(J\). The same bounds hold for \(\gamma\) by \eqref{ab:leading}. One more differentiation suffices for \(\mathcal D^2J_\Sigma^\alpha\), \(\Gamma_\Sigma\) and \(F_\Sigma^\alpha\) by \eqref{eq:ambient-qs}--\eqref{eq:ambient-f}. Thus the highest possible orders in \eqref{eq:reduced-trace-order} are three in \(H\) and two in \(J\). Since \(\gamma\) depends algebraically on \(\rho\), only \(\mathcal D^2\log|b|\) contains second derivatives of \(\rho\).

\section{Nonlinear field equations}\label{sec:variation}
The Hamiltonian $H$ and the form $I$ are varied independently in \eqref{eq:originalaction}. At fixed $H$, the curvature expression \eqref{eq:reducedaction} separates two variations of $I$. Its magnitude changes the rate $\dd\tau/\dd t=\gamma$ along each orbit. Its distribution changes the Lagrangian plane \eqref{eq:reduced-plane}. We can vary the plane at fixed $\gamma$ by adjusting the magnitude of $I$.

Write $\xi=\delta\log\gamma$ for a magnitude variation at fixed plane. In the reduced Jacobi basis of \eqref{eq:reducedstruct}, a variation of the plane is specified, up to a change of basis in it, by
\begin{equation}\label{eq:shapevariation}
 \delta J_\Sigma^\alpha=b^\alpha{}_\beta F_\Sigma^\beta,\qquad
 bQ_\Sigma=Q_\Sigma b^T,\qquad
 Q_\Sigma^{\alpha\beta}=\omega_\Sigma(F_\Sigma^\alpha,J_\Sigma^\beta).
\end{equation}
The symmetry condition is the variation of $\omega_\Sigma(J_\Sigma^\alpha,J_\Sigma^\beta)=0$. Each such $b$ describes an allowed local variation. Under the magnitude variation $\delta\Dt=-\xi\Dt$. At fixed $\gamma$, varying the connection \eqref{eq:connection} in a basis with vanishing unperturbed connection gives $\delta\Gamma_\Sigma=(\nabla_\Sigma^2b+[\mathcal R_\Sigma,b])/2$. Substituting in the second Jacobi equation and taking the trace of its curvature coefficient gives the change of $\mathsf R_\Sigma=\tr\mathcal R_\Sigma$ under each variation,
\begin{equation}\label{eq:mini-trace-variation}
 \delta_\xi\mathsf R_\Sigma=-2\xi\mathsf R_\Sigma-\tfrac{d-1}{2}\Dt^2\xi,\qquad
 \delta_b\mathsf R_\Sigma=\tfrac12\Dt^3\tr b+
 2\tr(\mathcal R_\Sigma\nabla_\Sigma b)+\tr(b\nabla_\Sigma\mathcal R_\Sigma).
\end{equation}
The measure in \eqref{eq:reducedaction} varies by the factor $\xi$. Integrating by parts with \eqref{eq:ibpexact} gives the form variation and its two equations,
\begin{align}
 6\,\delta_I S
 &=\int\dd\Gamma\,\delta(H)\gamma\,
 \big[\xi(\lambda_\delta-\mathsf R_\Sigma)
       -\tr(b\nabla_\Sigma\mathcal R_\Sigma)\big],\label{eq:mini-form-var}\\
 \mathsf R_\Sigma&=\lambda_\delta,\qquad
 \nabla_\Sigma\mathcal R_\Sigma=0.\label{eq:nonlinear-omega}
\end{align}
Here $\xi$ and the self-adjoint $b$ are independent, and $\nabla_\Sigma\mathcal R_\Sigma$ is self-adjoint for the Jacobi metric.

Varying $H$ changes both the Hamiltonian flow and the surface of integration. To give its equation in the original fields, write $L=-\mathcal K_{0,d+1}/[\sigma(d+1)!]+\lambda_\delta/6$ for the surface Lagrangian in \eqref{eq:originalaction}. Let $\delta_\varphi$ denote the variation $H\mapsto H+\varphi$ to first order at fixed $I$, using the same regular representatives near $\Sigma$ as in the action. The Hamiltonian Euler derivative $E_H$ is specified for every test function $\varphi$ by
\begin{equation}\label{eq:variation}
 \int\dd\Gamma\,\varphi E_H=\int\dd\Gamma\,\varphi\big[\delta'(H)\gamma L-\lambda_\theta\delta(H)\big]
 +\int\dd\Gamma\,\delta(H)\gamma
 \left[L\,\frac{\delta_\varphi G}{(d-1)G}
       -\frac{\delta_\varphi\mathcal K_{0,d+1}}{\sigma(d+1)!}\right].
\end{equation}
All variations in this expression follow by the product rule from $G=\langle\beta,L_H^{d-1}\beta\rangle$ and $\mathcal K_{0,d+1}=\langle\beta,\Dt^{d+1}\beta\rangle$. Explicitly, $\delta_\varphi\beta=\iota_{X_\varphi}I$, $\delta_\varphi L_H=\mathcal L_{X_\varphi}$, and $\delta_\varphi\Dt=\gamma^{-1}\mathcal L_{X_\varphi}-\frac{\delta_\varphi G}{(d-1)G}\Dt$. In a power of either derivative one varies each factor in turn.

On the two form equations, hyper-Weyl invariance tested with $\delta H=aH$ implies $HE_H=0$. Since $\dd H\ne0$ on $\Sigma$, this gives $E_H=\delta(H)e_H$ for a scalar $e_H$ on $\Sigma$. Canonical invariance tested with $\delta H=X_H\epsilon$ then gives $X_H e_H=0$ by integration by parts. The independent Hamiltonian equation is therefore
\begin{equation}\label{eq:H-conserved}
 e_H=0\quad\hbox{on }\Sigma,\qquad X_H e_H=0\quad\hbox{on the form equations}.
\end{equation}
It suffices to impose $e_H=0$ once on each orbit. Together, \eqref{eq:nonlinear-omega} and \eqref{eq:H-conserved} are the nonlinear equations whose constant-curvature vacua we now expand about.

The derivative count in \eqref{eq:reduced-trace-order} gives upper bounds on the order of the equations in the original fields. Varying \(H\) and integrating by parts can give up to six \(x\)-derivatives of \(H\) in \(E_H\). Varying the distribution can give up to four \(x\)-derivatives of \(J\) in \(\nabla_\Sigma\mathcal R_\Sigma\).

\section{Quadratic approximation}\label{sec:quadratic}
This section derives the quadratic action from the nonlinear equations of Section~\ref{sec:variation}. After the background and the fluctuations, we introduce two gauge-invariant functionals, compute the linearized reduced curvature, and show that the quadratic action is the sum of the two functionals.

\subsection{Background and fluctuations}\label{sec:background}
Let $g_{ab}$ be a positive-definite metric with the Riemann tensor $R_{abcd}(g)=\Lambda(g_{ac}g_{bd}-g_{ad}g_{bc})$ of \eqref{eq:fronsdal-action}. Write $p^2=g^{ab}p_ap_b$. The background and the two couplings for which it is stationary are
\begin{align}
 H_0&=\tfrac12(p^2-\mu^2),\quad I_0=\sqrt{|\det g|}\,\dd^dx,\quad
 J^a_0=\delta^a,\quad \gamma_0=(\mu^2)^{1/(d-1)},\quad \kappa=\Lambda\mu^2,
 \label{eq:vacuum-main}\\
 \lambda_\delta&=\frac{(d-1)\kappa}{\gamma_0^2},\qquad
 \lambda_\theta=-\frac{(d-1)^2\Lambda}{3\gamma_0}.\label{eq:cosmological-main}
\end{align}
Here $\mu^2>0$. Both couplings follow from the symmetry of this background. The isometries of a space of constant curvature act transitively on $\Sigma$, so the reduced curvature is covariantly constant and proportional to the identity, $\mathcal R_\Sigma=\kappa\ii/\gamma_0^2$. The second equation of \eqref{eq:nonlinear-omega} therefore holds identically, and the first reads $\lambda_\delta=\mathsf R_\Sigma$. By the same transitivity $e_H$ of \eqref{eq:H-conserved} is constant on $\Sigma$, so the Hamiltonian equation is the single condition that the action be stationary in $\mu^2$.

Both conditions are read off from a two-parameter family of such backgrounds, obtained by varying $\mu^2$ and rescaling $I_0\mapsto cI_0$. Along it $\gamma=(c^2\mu^2)^{1/(d-1)}$ and $\nabla P=0$, so $\mathsf R=(d-1)\Lambda\mu^2/\gamma^2$ in \eqref{eq:action}. With $\int\dd\Gamma\,\delta(H_0)=V\mu^{d-2}$ and $\int\dd\Gamma\,\theta(-H_0)=V\mu^d/d$, where $V$ is the coordinate volume of the unit cosphere bundle, \eqref{eq:originalaction} gives
\begin{equation}\label{eq:vacuum-family}
 \frac{6S}{V}=\mu^{d-2}\Big(\frac{(d-1)\Lambda\mu^2}{\gamma}+\lambda_\delta\gamma\Big)
 +\frac{6\lambda_\theta\mu^d}{d}.
\end{equation}
Stationarity in $c$ gives $\lambda_\delta=(d-1)\Lambda\mu^2/\gamma_0^2$, the first equation of \eqref{eq:cosmological-main}; it makes the two terms in the bracket equal in value. They still scale differently: in the variable $\mu^2$ the first is a power $d/2-1/(d-1)$ and the second a power $(d-2)/2+1/(d-1)$, so together they contribute $d-1$ times their common value, against $d/2$ for the last term. Stationarity in $\mu^2$ therefore reads $(d-1)^2\Lambda\mu^d/\gamma_0+3\lambda_\theta\mu^d=0$, the second equation of \eqref{eq:cosmological-main}.

Expand in $\lambda$ about this vacuum, varying the Hamiltonian, the magnitude of the form and its distribution independently,
\begin{equation}\label{eq:adsperturb}
 \begin{gathered}
 H=H_0+\lambda h_1,\qquad
 I=(1-\lambda h_2)\sqrt{|\det g|}\bigwedge_a(\dd x^a+\lambda k^{ab}Dp_b),\\
 Dp_b=\dd p_b-\Gamma^c_{ba}(g)p_c\dd x^a,\qquad k^{ab}=k^{ba}.
 \end{gathered}
\end{equation}
From here on $\Sigma$ denotes $H_0=0$ in all background integrals. We write $\Sig$, $\Sigp$, $\Sigpp$ for integration with $\dd\Gamma\,\delta(H_0)$, $\dd\Gamma\,\delta'(H_0)$ and $\dd\Gamma\,\delta''(H_0)$, respectively. Ordinary indices on scalar derivatives denote the derivatives $\nabla_m$ of \eqref{eq:p2-38} and underlined indices denote momentum derivatives,
\begin{equation}\label{eq:adshess}
 h_{ab}=\nabla_{(a}\nabla_{b)}h,\qquad h^{\underline a}=\delta^a h,\qquad
 h^{\underline a\underline b}=\delta^a\delta^b h,\qquad h_a{}^{\underline b}=\nabla_a h^{\underline b}.
\end{equation}
The operator $B=p^a\nabla_a$ of the Introduction acts on scalars. On tensors with free indices we write
\begin{equation}\label{eq:Bcal}
 \mathcal B=p^a\nabla_a ,
\end{equation}
where $\nabla_a$ also acts on the free indices with the Levi-Civita connection of $g$; on scalars $\mathcal B$ reduces to $B$. With $A=\delta^a\nabla_a$, $T=g_{ab}\delta^a\delta^b$ and $N=p_a\delta^a$ as in the Introduction, set
\begin{equation}\label{eq:linear-proj}
 \pi^a{}_b=\delta^a_b-\frac{p^ap_b}{\mu^2},\quad
 \Box_\perp=\Box-\frac{B^2}{\mu^2},\quad
 A_\perp=A-\frac{BN}{\mu^2},\quad \Delta_{d-1}=p^2 T-N(N+d-2).
\end{equation}
For a symmetric tensor $U^{ab}$ the tilde denotes its transverse trace-free part,
\begin{equation}\label{eq:tilde-def}
 (U^\sim)^{ab}=\pi^a{}_c\pi^b{}_dU^{cd}-\frac{\pi^{ab}}{d-1}\,\pi_{cd}U^{cd}.
\end{equation}
For momentum differentiation we extend the projector using $p^2$ in its denominator. The transverse tensors that enter the variation are
\begin{equation}\label{eq:mainqz}
 \mathring k^{ab}=(k^{ab})^\sim\big|_\Sigma,\quad
 q_1^{\sim ab}=\big((h_1)^{\underline a\underline b}+\mathcal Bk^{ab}\big)^\sim,\quad
 z^{ab}=\mathcal Bq_1^{\sim ab}
       -\big((h_1)^{a\underline b}+(h_1)^{b\underline a}\big)^\sim .
\end{equation}

\subsection{Two gauge-invariant functionals}\label{sec:two-functionals}
The first functional is the generating action \eqref{eq:segal-intro} of the Fronsdal fields. With $\widetilde h=h_1-H_0h_2$,
\begin{equation}\label{eq:gen-main}
 S_0=-\tfrac12\Sigp\widetilde h\,\mathcal O\widetilde h,\qquad \mathcal O=L_{11}+H_0L_{21},
\end{equation}
with $L_{11},L_{21}$ of \eqref{eq:p2-54}, \eqref{eq:p2-55}. At $\Lambda=0$,
\begin{equation}\label{eq:flatlimit}
 S_0=-\tfrac12\Sigp h_1\Box h_1
 +\Sig\big[\tfrac12(Ah_1-Bh_2)^2-h_2\Box h_1\big].
\end{equation}
The functional $S_0$ is invariant under the transformations \eqref{eq:segal-gauge-intro}, \eqref{eq:p2-48}~\cite{segal2001generating}; it is evaluated spin by spin in Appendix~\ref{app:generating}. To see the invariance in the present conventions, define
\begin{equation}\label{eq:Lops}
 L_{12}=B^2+4\Lambda p^2,\qquad L_{22}=BA-2AB-2\Lambda(2N+d+3).
\end{equation}
The identities $L_{11}B+L_{12}A=L_{21}B+L_{22}A=0$ follow from the constant-curvature commutators, and are proved in Section~\ref{app:gen-setup}. Commuting $H_0$ to the left using $[A,H_0]=B$ and $[T,H_0]=2N+d$ yields $\mathcal O(B-H_0 A)=-H_0^2L_{21}A$. The integrated operator $\delta'(H_0)\mathcal O$ is self-adjoint and annihilates $H_0^2$ times an arbitrary function. Thus the transformations \eqref{eq:segal-gauge-intro}, \eqref{eq:p2-48} leave $S_0$ invariant.

The second functional contains the distribution, through the transverse tensors \eqref{eq:mainqz},
\begin{equation}\label{eq:extraads}
 \begin{aligned}
 S_{\rm extra}={}&\frac{d-1}{8}\Sig\bigg[
 z^{ab}z_{ab}-4\big((h_1)_{ab}+\kappa \mathcal B\mathring k_{ab}\big)q_1^{\sim ab}\\
 &\hspace{18mm}+\frac{4(d-2)(d+1)}{(d-1)\mu^2}\,
 h_1\big[\Box_\perp+\Lambda(\Delta_{d-1}+d-1)\big]h_1\bigg].
 \end{aligned}
\end{equation}
Define $Y_\Lambda[h_1,\mathring k]$ by the variation of $S_{\rm extra}$ with respect to $h_1$ at fixed $\mathring k$; $S_{\rm extra}$ does not contain $h_2$. For variations $u=\delta h_1$ and $\ell^{ab}=\delta\mathring k^{ab}$, varying \eqref{eq:extraads} gives
\begin{align}
 \delta S_{\rm extra}
 &=\frac{d-1}{2}\Sig\big[-uY_\Lambda+\ell_{ab}\mathcal BW^{ab}\big],\label{eq:Keom}\\
 W^{ab}
 &=(\nabla^{(a}\nabla^{b)}h_1)^\sim+\tfrac12 \mathcal Bz^{ab}
    +\kappa(q_1^{\sim ab}+\mathcal B\mathring k^{ab})
 =W_h^{ab}+\tfrac12 \mathcal B(\mathcal B^2+4\kappa)\mathring k^{ab}.
 \label{eq:Wshape}
\end{align}
Here $W_h=W[h_1,0]$. In the $\ell$ variation, $\delta q_1^\sim=\mathcal B\ell$ and $\delta z=\mathcal B^2\ell$ give \eqref{eq:Keom} by characteristic integration by parts. Under the canonical transformation $\delta h_1=B\epsilon$, $\delta\mathring k=-\epsilon_{pp}$, where $\epsilon_{pp}^{ab}=(\epsilon^{\underline a\underline b})^\sim$, the functional $S_{\rm extra}$ is invariant up to total derivatives; Appendix~\ref{app:extra-inv} proves this directly. Its tensors depend on $h_1$ only through $h_1|_\Sigma$, so it is also invariant under the hyper-Weyl transformations. For $d=2$ the transverse plane is one-dimensional, so $q_1^\sim=z=0$. The scalar term also vanishes because it contains the factor $d-2$. Thus $S_{\rm extra}=0$.

\subsection{The linearized reduced curvature}\label{sec:lincurv}
At a point of $\Sigma$ the reduced curvature of \eqref{eq:reducedstruct}, built on the level set of $H$ through that point, has the expansion $\mathcal R_\Sigma=\kappa\gamma_0^{-2}\ii+\lambda\mathcal R_1+O(\lambda^2)$. At $\lambda=0$ the reduced plane at a point of $\Sigma$ is spanned by the images of the transverse vectors $\pi^a{}_b\delta^b$. Thus $\mathcal R_1$ is a transverse tensor $\mathcal R_1^{ab}$. It is symmetric, because $\mathcal R_\Sigma$ is self-adjoint for the Jacobi metric and this metric is proportional to $g$ at $\lambda=0$. Appendix~\ref{app:lincurv} computes $\mathcal R_1$ directly from the definition \eqref{eq:reducedstruct}, for arbitrary fluctuations:
\begin{equation}\label{eq:lincurv}
 \gamma_0^2\tr\mathcal R_1=(\mathcal O\widetilde h)\big|_\Sigma+2(d-3)\Lambda h_1,\qquad
 \gamma_0^2\mathcal R_1^\sim=W .
\end{equation}
Here $\mathcal O$ is the operator of \eqref{eq:gen-main} and $W$ is \eqref{eq:Wshape}. The term $2(d-3)\Lambda h_1$ is the change of the background curvature between the level set through the point and the surface $H=0$: the background trace $(d-1)\Lambda(p^2)^{(d-3)/(d-1)}$ depends on the level, and on $H=0$, $p^2=\mu^2-2\lambda h_1+O(\lambda^2)$. Restricted to $H=0$, the trace of the reduced curvature is therefore $\lambda_\delta+\lambda\gamma_0^{-2}(\mathcal O\widetilde h)|_\Sigma$ to first order.

The background curvature is proportional to the identity. The first-order change of the connection therefore drops out of $\nabla_\Sigma\mathcal R_\Sigma$, and on the background $\nabla_\Sigma=\gamma_0^{-1}\mathcal B$. With $\lambda_\delta=\tr\mathcal R_0$ by \eqref{eq:cosmological-main}, the two equations \eqref{eq:nonlinear-omega}, restricted to $H=0$, linearize to
\begin{equation}\label{eq:lin-omega}
 \begin{aligned}
 \gamma_0^2(\mathsf R_\Sigma-\lambda_\delta)\big|_{H=0}&=\lambda(\mathcal O\widetilde h)\big|_\Sigma+O(\lambda^2),\\
 \gamma_0^3\nabla_\Sigma\mathcal R_\Sigma&=\lambda\Big[\mathcal BW+\frac{\pi}{d-1}\,B(\mathcal O\widetilde h)\big|_\Sigma\Big]+O(\lambda^2).
 \end{aligned}
\end{equation}
The magnitude equation thus linearizes to $\delta(H_0)\mathcal O\widetilde h=0$, the $h_2$ equation of $S_0$. The trace-free part of the distribution equation linearizes to $\mathcal BW=0$, the $\mathring k$ equation of $S_{\rm extra}$. Its trace is the derivative $B$ of the magnitude equation and is not independent. Appendix~\ref{app:frame} reaches the trace-free half of \eqref{eq:lincurv} by a third route, from the frame in which the action is expanded.

\subsection{The quadratic action}\label{sec:quad-from-eom}
Up to integrals of total derivatives,
\begin{equation}\label{eq:splitads}
 -3(d-1)\gamma_0 S^{(2)}=S_0[h_1,h_2]+S_{\rm extra}[h_1,\mathring k].
\end{equation}
Appendix~\ref{app:frame} establishes this by expanding the action, and gives the identity in local form, with the total derivative written out. The present section does not repeat that computation. It derives the same decomposition from the field equations instead, which shows where each term comes from: why there are two, why each is separately invariant, and why each enters with coefficient one. The argument uses only the exact first variation \eqref{eq:mini-form-var}, the linearized curvature \eqref{eq:lincurv} and gauge invariance.

The splitting into two separately invariant terms has a simple origin. The background reduced curvature is proportional to the identity. By \eqref{eq:mini-trace-variation}, a change of the magnitude of $I$ then changes only the trace of $\mathcal R_\Sigma$ at first order, and a trace-free change of the plane changes only its trace-free part. The magnitude fluctuation $h_2$ therefore couples only to $\mathcal O\widetilde h$, and the distribution fluctuation $\mathring k$ only to $W$. The Hamiltonian fluctuation $h_1$ enters both.

For the quadratic coefficient $S^{(2)}$ of the action at a stationary vacuum, the Euler derivative with respect to each fluctuation is the first-order coefficient of the corresponding Euler derivative of the full action. The fluctuation $h_2$ changes only the magnitude of $I$, with $\xi=\delta\ell=-2\lambda\,\delta h_2/(d-1)$. The trace-free part of $\mathring k$ changes only the plane: on $\Sigma$, $\delta J=-\lambda\,\delta\mathring k\,u=b\,F$ with $F=-\gamma_0^{-1}u$, so $b=\gamma_0\lambda\,\delta\mathring k$. In \eqref{eq:mini-form-var} the factors $\delta(H)\gamma$ multiply quantities that vanish on the vacuum, so only their background values enter at this order. With \eqref{eq:lin-omega} and \eqref{eq:lincurv},
\begin{equation}\label{eq:quad-euler}
 \frac{\delta(-3(d-1)\gamma_0S^{(2)})}{\delta h_2}=-\delta(H_0)\,\mathcal O\widetilde h,\qquad
 \frac{\delta(-3(d-1)\gamma_0S^{(2)})}{\delta\mathring k}=\frac{d-1}{2}\,\delta(H_0)\,\mathcal BW .
\end{equation}
The trace of $k$ enters \eqref{eq:mini-form-var} through $b\propto\ii$ together with $\xi=\lambda B\tr k/(d-1)$; the two contributions cancel after one integration by parts along the flow. The components of $k$ along $p$ are removed by the completion \eqref{eq:shear}. Hence $S^{(2)}$ depends on $k$ only through $\mathring k$.

By \eqref{eq:gen-main}, $S_0$ has the same $h_2$ derivative as $-3(d-1)\gamma_0S^{(2)}$ and does not contain $\mathring k$. By \eqref{eq:Keom}, $S_{\rm extra}$ has the same $\mathring k$ derivative and does not contain $h_2$. The difference
\begin{equation}\label{eq:quad-D}
 D=-3(d-1)\gamma_0S^{(2)}-S_0-S_{\rm extra}
\end{equation}
is therefore a local quadratic functional of $h_1$ alone. The three terms on the right are invariant under the linearized symmetries: $S^{(2)}$ as the Hessian of an invariant action at a stationary point, $S_0$ by the identity $\mathcal O(B-H_0A)=-H_0^2L_{21}A$, and $S_{\rm extra}$ by Appendix~\ref{app:extra-inv}. So $D$ is invariant as well. Under the hyper-Weyl transformation $\delta h_1=2aH_0$ this means that $D$ depends only on $h_1|_\Sigma$. Under the canonical transformation $\delta h_1=B\epsilon$ it gives $\Sig(B\epsilon)\,\mathcal Kh_1=0$ for every $\epsilon$, where $D=\Sig h_1\mathcal Kh_1$, that is $B\mathcal Kh_1=0$ for every $h_1$.

That $D$ vanishes then follows if $\mathcal K$ is a local operator of finite order, which it is here, since $S^{(2)}$ is the Hessian of one fixed term of the expansion of a local action: for $h_1$ supported near a point, $\mathcal Kh_1$ is supported near the same point and is constant along the characteristics through it, which leave every neighborhood, so $\mathcal K=0$. The locality hypothesis is essential and not a technicality. Invariant quadratic functionals of $h_1$ alone do exist on this background: they were classified in~\cite{segal2001particle}, where for $\mu=0$ they are the local conformal higher-spin actions, one for each rank, while for $\mu\ne0$ each of them deforms to a unique functional that is nonlocal, carrying inverse powers of $\Box$ to all orders, and mixes all ranks. What the argument says is that no \emph{local} one survives, and $D$ is local. Taken with the expansion of Appendix~\ref{app:frame}, which settles \eqref{eq:splitads} outright, this shows in addition why the two functionals enter with coefficient one; in particular, the scalar coefficient in \eqref{eq:extraads} is fixed by the invariance of $S_{\rm extra}$.

The same argument gives the linearized equations directly. The $h_2$ and $\mathring k$ equations are the trace and the trace-free part of the linearized curvature conditions, \eqref{eq:lin-omega}. The $h_1$ equation is the $h_1$ Euler derivative of \eqref{eq:splitads}. The other two Euler derivatives and the Noether identity of the canonical symmetry determine the local Euler derivative with respect to $h_1$ uniquely as an operator. On a solution of the two form equations the identity gives only that its coefficient on the constraint surface is constant along each Hamiltonian orbit, so the vanishing of that constant has to be imposed on a transverse section, unless the boundary conditions already supply it.

For \(d>2\), \eqref{eq:splitads} shows that the bounds on the orders of the \(x\)-derivatives of \(J\) and \(H\) in Section~\ref{sec:reduction} are sharp. In flat space with \(h_1=h_2=0\), \eqref{eq:extraads} contains the square of \(\mathcal B^2\mathring k\). To test the order in \(H\), take \(H=H_0+\lambda f(x^1)\) and \(I=\bigwedge_a(\dd x^a+\alpha\,\dd p^a)\) in Cartesian coordinates, with constant \(\alpha\ne0\) and periodic boundary conditions. The canonical change \(x^{\prime a}=x^a+\alpha p^a\), \(p'_a=p_a\), brings \(I\) to \(\dd^dx'\) and gives \(h_1=f(x^{\prime 1}-\alpha p_1)\), \(h_2=k=0\). By \eqref{eq:mainqz}, the part of \(z^{ab}\) containing three derivatives of \(f\) is \(\alpha^2p_1(\delta^{a1}\delta^{b1})^\sim f'''\). Its square has a strictly positive integral for any real, smooth, nonconstant periodic \(f\). All other terms in \eqref{eq:flatlimit} and \eqref{eq:extraads} have fewer than six derivatives of \(f\) in total. Thus integration by parts cannot remove the third derivatives of \(H\) in general.

\section{The distribution response and the Fronsdal equations}\label{sec:branch}
The first term in \eqref{eq:splitads} is the generating action \eqref{eq:segal-intro}. To find the equations it actually gives in the coupled theory, we must solve the distribution equation and evaluate the $h_1$ variation of $S_{\rm extra}$ on that solution. Both fields are varied before the distribution equation is used.

The outcome of this section is that the linearized system is triangular. The distribution splits into a part induced by the Hamiltonian fluctuation and a free part,
\begin{equation}\label{eq:branch-split}
 \mathring k=\underbrace{-\psi_{pp}}_{\text{induced by }h_1}+\underbrace{C}_{\text{free data}},
\end{equation}
and the induced part is exactly a gauge variation of $S_{\rm extra}$. Therefore it produces no source: the Fronsdal fields obey their own equations with a conserved source built from $C$ alone, the free data drive the Fronsdal fields, the Fronsdal fields drive the induced part of the distribution, and that part does not act back. The four subsections establish this in turn. Section~\ref{sec:characteristic-primitive} constructs the induced part. Section~\ref{sec:cancel} proves that it does not source. Section~\ref{sec:chardata} describes the free sector, which after the cancellation is the only thing left to prescribe, and Section~\ref{sec:individual} writes the result spin by spin.

\subsection{The local primitive}\label{sec:characteristic-primitive}
For a prescribed $h_1$ we find the induced change in the distribution by solving $B\psi=h_1$ on $\Sigma$. Three words are used throughout this section. An \emph{orbit}, or characteristic, is an integral curve of $B=X_{H_0}$ in $\Sigma$; its projection to the base is a geodesic of $g$ traversed at speed $\mu$, and we parametrize it by the Hamiltonian parameter $t$ of \eqref{eq:p2-237}. A \emph{section} is a hypersurface of $\Sigma$ meeting each orbit of some neighborhood once and transversally. A \emph{tube} is the union of the orbit segments through a section.

Let $q$ lie on a section, and let $\Gamma(t,q)$ be the orbit through $q$ at $t=t_0$. At a regular point $B\ne0$, so these characteristics fill a neighborhood of the section. For arbitrary smooth data $\psi_0$ on it the solution is
\begin{equation}\label{eq:characteristic-primitive}
 \psi(\Gamma(t,q))=\psi_0(q)+\int_{t_0}^{t}h_1(\Gamma(v,q))\,\dd v .
\end{equation}
Differentiating with respect to $t$ gives $B\psi=h_1$. Conversely, two solutions differ by a function constant along each characteristic, which accounts for all of $\psi_0$. The flow is smooth in $q$, so the finite integral can also be differentiated transversely. This proves local existence for arbitrary smooth $h_1$, with no condition on its support. The same construction works in a neighborhood of $\Sigma$ if $h_1$ is given there.

This $\psi$ is what produces the induced part of \eqref{eq:branch-split}: the change of the distribution that merely follows the Hamiltonian fluctuation.

\paragraph{Why this does not make $h_1$ pure gauge.} The construction solves $B\psi=h_1$ for every $h_1$, and by \eqref{eq:segal-gauge-intro} the canonical transformation of the Hamiltonian fluctuation is $\delta h_1=B\epsilon$. Put side by side, the two statements seem to say that every $h_1$ is pure gauge, that every Fronsdal field of rank $s$ is a symmetrized gradient $\nabla^{(a_1}\epsilon^{a_2\ldots a_s)}$ of a field of rank $s-1$, and that every linearized curvature vanishes. That reading is wrong, and the point of failure is sharp: $\psi$ is not an admissible gauge parameter.

The gauge parameters of the theory are the functions whose momentum dependence is polynomial of bounded degree, since it is the rank-$(s-1)$ component of $\epsilon$ that transforms the rank-$s$ field. The primitive does not belong to that class. In flat space take a single Fourier mode, $h_1=\widetilde h(p)e^{ik\cdot x}$. Then $B$ acts as multiplication by $i\,k\cdot p$, and
\begin{equation}\label{eq:primitive-fourier}
 \psi=\frac{\widetilde h(p)}{i\,k\cdot p}\,e^{ik\cdot x}+\psi_{\rm hom},\qquad B\psi_{\rm hom}=0 .
\end{equation}
Division by $k\cdot p$ is not a polynomial operation. If $\widetilde h$ is a polynomial of degree $s$, a polynomial primitive of degree $s-1$ exists exactly when $k\cdot p$ divides $\widetilde h$, that is when $\widetilde h$ vanishes on the locus $k\cdot p=0$; and that condition is precisely the statement that the rank-$s$ field is a symmetrized gradient. For a generic field it fails, and \eqref{eq:primitive-fourier} is then a function with poles in the momenta rather than a tensor of finite rank.

What replaces the polynomial depends on the mass. On the null cone $p^2=0$ the operator $B$ still raises the degree by exactly one, so the primitive carries the right homogeneity but is not analytic at the vertex; Appendix~\ref{app:primitive} shows for a gravitational wave that no choice of $\psi_0$ gives a regular expansion in momentum tensors, and identifies the obstruction as the nonvanishing Weyl tensor of the wave. On the surface $p^2=\mu^2$ used here there is no homogeneity grading at all. By \eqref{eq:char-rank-mixing} the rank-$s$ part of $B\psi$ receives contributions from the ranks $s-1$ and $s+1$ of $\psi$, so inverting $B$ entangles all ranks, and a single-rank $h_1$ has a primitive of unbounded rank. For the same gravitational wave the nonzero Weyl tensor of the rank-two field is carried by the rank-three component of $\psi$, not by the gradient of its rank-one component.

The use made of $\psi$ in Section~\ref{sec:cancel} is unaffected by any of this, and it is worth separating the two things clearly. What is used there is \eqref{eq:kernel}: a pointwise differential identity of finite order, satisfied by the Euler derivatives of $S_{\rm extra}$ at the configuration $(B\epsilon,-\epsilon_{pp})$. It holds for every smooth $\epsilon$, because at any one point a polynomial can match the finitely many derivatives that enter it. It is a statement about the value of a local expression, not a statement that the configuration is gauge-equivalent to zero.

Two further features keep the primitive outside the gauge group even if its momentum dependence is tolerated. It is not local: its value at a point is an integral of $h_1$ along a whole characteristic. And it is therefore not compactly supported, so the transformation it would generate is a large one, and what large transformations move are charges.

The charges are built from $h_1$ and the symmetries of the background. Let $e$ be a parameter whose canonical transformation preserves the background Hamiltonian, that is a solution of
\begin{equation}\label{eq:killing-param}
 Be=0\quad\text{on }\Sigma ,
\end{equation}
which by \eqref{eq:segal-gauge-intro} is the condition $\delta h_1=0$; in components these are the Killing tensors of $g$, modulo terms proportional to $H_0$, one family for each rank. With the flow-invariant measure $\Omega_{2d-1}$ on $\Sigma$ put
\begin{equation}\label{eq:charge-def}
 Q_e[h_1]=\int_\Sigma e\,h_1\,\Omega_{2d-1} .
\end{equation}
Its behavior under the two gauge transformations is immediate. The hyper-Weyl part $\delta h_1=2aH_0$ changes nothing, since $H_0$ vanishes on $\Sigma$. For the canonical part, $B$ preserves $\Omega_{2d-1}$ and $Be=0$, so $e\,B\epsilon=B(e\epsilon)$ and
\begin{equation}\label{eq:charge-variation}
 \delta_\epsilon Q_e=\int_\Sigma B(e\epsilon)\,\Omega_{2d-1}
 =\int_{\partial} e\,\epsilon\,\iota_B\Omega_{2d-1} ,
\end{equation}
a flux through the ends of the characteristics. So $Q_e$ is invariant under every gauge transformation of compact support and is moved only by large ones. The primitive is a large parameter: setting $h_1$ to zero with it changes $Q_e$ by exactly the flux \eqref{eq:charge-variation} with $\epsilon=-\psi$, which is \eqref{eq:char-charge-flux}. Appendix~\ref{app:primitive} evaluates this on a tube and collects the remaining remarks on the relation of $\psi$ to fields of fixed spin and on these endpoint values.

Two cautions attach to the primitive. Inverting $B$ may produce momentum dependence that is not polynomial, so the field no longer has a finite spin content. And the momentum integrals in the action are computed on compact Euclidean fibers; their continuation for polynomial or admissible holomorphic fields, including canonical invariance, is given in Appendix~\ref{app:residue}. A global use of the construction requires fields and data for which the continued integrals and the integrations by parts exist.

\subsection{Cancellation of the field-dependent source}\label{sec:cancel}
For a scalar $u$ define the three transverse trace-free Hessians on $\Sigma$ by
\begin{equation}\label{eq:response-hess}
 u_{pp}^{ab}=(u^{\underline a\underline b})^\sim,\qquad
 u_{xp}^{ab}=\tfrac12(u^{a\underline b}+u^{b\underline a})^\sim,\qquad
 u_{xx}^{ab}=(\nabla^{(a}\nabla^{b)}u)^\sim .
\end{equation}
For example, adding $H_0$ times a smooth function to $u$ changes its twice-transverse momentum Hessian only by a trace on $\Sigma$. All three tensors therefore depend only on the restriction of $u$ to $\Sigma$.

Take the local primitive $\psi$ of \eqref{eq:characteristic-primitive}. It enters only through the identity below, and not as a gauge parameter; the distinction is the subject of the last part of Section~\ref{sec:characteristic-primitive}. For a quadratic functional, invariance under a gauge variation means that its Euler derivatives vanish at that variation of the origin. By the invariance of $S_{\rm extra}$ (Appendix~\ref{app:extra-inv}), applied with $\epsilon=\psi$,
\begin{equation}\label{eq:kernel}
 Y_\Lambda[B\psi,-\psi_{pp}]=0,\qquad
 \mathcal BW[B\psi,-\psi_{pp}]=0 .
\end{equation}
These are local differential identities. They hold for a smooth primitive because a polynomial parameter can match its derivatives through the required finite order at any point, and they require no field equation for $h_1$ or $h_2$. This identity concerns the two arguments of $S_{\rm extra}$. The pair $(h_1,h_2)$ retains its gauge transformations in $S_0$.

The second identity in fact holds before the derivative $\mathcal B$ is taken: the same gauge variation annihilates $W$ itself,
\begin{equation}\label{eq:Wgauge}
 W[B\epsilon,-\epsilon_{pp}]=0 ,
\end{equation}
as the variations \eqref{inv:dpp}--\eqref{inv:dxx} of Appendix~\ref{app:extra-inv} show.

Write the general distribution as the sum of this particular response and a transverse trace-free tensor $C^{ab}$. By linearity of the Euler derivatives, \eqref{eq:Keom} and \eqref{eq:kernel} give
\begin{equation}\label{eq:mini-free}
 \mathring k^{ab}=-\psi_{pp}^{ab}+C^{ab},\qquad
 \mathcal B^2(\mathcal B^2+4\kappa)C^{ab}=0,\qquad
 Y_\Lambda[h_1,\mathring k]=Y_\Lambda[0,C].
\end{equation}
Thus the $h_1$ contribution induced by the distribution cancels the entire $h_1$ variation of $S_{\rm extra}[h_1,0]$. In terms of the combination
\begin{equation}\label{eq:khat}
 \widehat k=\mathring k+\psi_{pp},
\end{equation}
which is invariant under the joint transformation of $h_1$ and $\mathring k$, \eqref{eq:Wgauge} gives $W=\tfrac12\mathcal B(\mathcal B^2+4\kappa)\widehat k$. Thus $\widehat k$ is a potential for the linearized trace-free curvature \eqref{eq:lincurv}. On solutions $\widehat k=C$, and the trace-free curvature is constant along each characteristic, $\gamma_0^2\mathcal R_1^\sim=\tfrac12\mathcal B(\mathcal B^2+4\kappa)C$. What remains can be calculated directly from $C$. With $Y_\Lambda[0,C]$ defined against an arbitrary test scalar $u$, \eqref{eq:extraads} gives
\begin{equation}\label{eq:mini-current}
 \Sig uY_\Lambda[0,C]=\Sig\!\left[
 u_{pp}^{ab}\big(\tfrac12\mathcal B^3+\kappa \mathcal B\big)C_{ab}
 +u_{xp}^{ab}\mathcal B^2C_{ab}+u_{xx}^{ab}\mathcal BC_{ab}\right].
\end{equation}
Indeed at $h_1=0$ one has $q_1^\sim=\mathcal BC$ and $z=\mathcal B^2C$. A change of primitive $\psi\mapsto\psi+c$ with $Bc=0$ shifts $C$ by $c_{pp}$ and leaves \eqref{eq:mini-current} unchanged by \eqref{eq:kernel}.

The same gauge symmetry gives conservation. In \eqref{eq:Keom} take $u=B\epsilon$ and $\ell=-\epsilon_{pp}$. On $\mathcal BW=0$, integrating $\mathcal B$ by parts against arbitrary $\epsilon$ gives $BY_\Lambda[0,C]=0$. The two remaining equations of \eqref{eq:splitads} are consequently
\begin{equation}\label{eq:linear-eq-all}
 -\delta'(H_0)\mathcal O\widetilde h=\tfrac{d-1}{2}\,\delta(H_0)Y_\Lambda[0,C],\qquad
 \delta(H_0)\mathcal O\widetilde h=0 .
\end{equation}
Only the first generating equation is sourced, and its source is built from $C$ alone. This is the triangular structure announced above: the part of the distribution induced by $h_1$ is invisible in the Fronsdal equations, because it is a gauge variation of the functional that would otherwise feel it, and what remains is a free Fronsdal system driven by a conserved current carried by the free data. If those data vanish, both generating equations are free.

The scope of this statement should be kept in view. It holds at the order considered, and it rests on the fact that the Euler derivatives of a \emph{quadratic} invariant functional vanish on the gauge orbit of the origin. At the next order that argument is unavailable, and there is no reason to expect the system to stay triangular.

The same current can be traced through the change of variables in the action. On a tube $\mathcal U\subset\Sigma$ of characteristics choose $B\psi=h_1|_\Sigma$ and take $\widehat k$ of \eqref{eq:khat}. Taking \eqref{eq:gen-main} and \eqref{eq:extraads} as the starting quadratic densities on this region, we obtain
\begin{equation*}\tag{\ref*{eq:linear-eq-all}a}\label{eq:mini-boundary-split}
 -3(d-1)\gamma_0 S^{(2)}=S_0+
 \frac{d-1}{8}\int_{\mathcal U}\!\left[(\mathcal B^2\widehat k)^{ab}(\mathcal B^2\widehat k)_{ab}
              -4\kappa(\mathcal B\widehat k)^{ab}(\mathcal B\widehat k)_{ab}\right]+S_{\partial}.
\end{equation*}
The surface term $S_{\partial}$ is given in Appendix~\ref{app:extra-boundary}. At a solution $\widehat k=C$, a variation of $h_1$ at fixed $\mathring k$ changes $\widehat k$ at the ends of the characteristics by $(\delta\psi)_{pp}$. The resulting endpoint variation of the displayed integral and that of $S_{\partial}$ sum to $-\tfrac{d-1}{2}\int_{\mathcal U}\delta h_1\,Y_\Lambda[0,C]$. Thus the two terms in \eqref{eq:mini-boundary-split} that come from $S_{\rm extra}$ reproduce the current in \eqref{eq:linear-eq-all}.

\subsection{The free data and the structure of the source}\label{sec:chardata}
After the cancellation of Section~\ref{sec:cancel} the only thing left to prescribe in the distribution sector is $C$, and the only thing it does is to source the first generating equation. We now count the independent data in $C$ and show that the trace-free part of the linearized Jacobi curvature does not determine the current.

\paragraph{The parallel basis.} Since $g$ and $p$ are both parallel along an orbit, the operator $\mathcal B$ preserves the space of transverse trace-free tensors; a \emph{parallel basis} of that space is a basis at one point of the orbit carried along it by $\mathcal B$. In the components of $C$ in such a basis, $\mathcal B$ is $\dd/\dd t$, and the \emph{characteristic derivatives} of $C$ are $\mathcal BC$, $\mathcal B^2C$, $\mathcal B^3C$.

\paragraph{The four modes.} The constants of integration of $\mathcal B^2(\mathcal B^2+4\kappa)C=0$ in \eqref{eq:mini-free} are transverse trace-free tensors on a section, four for each component. The functions multiplying them follow from the characteristic polynomial $z^2(z^2+4\kappa)$,
\begin{equation}\label{eq:mini-characteristic-modes}
 \begin{array}{c|l}
 \text{background} & \text{basis of solutions along the orbit}\\ \hline
 \text{flat }(\kappa=0) & 1,\ t,\ t^2,\ t^3\\
 \text{AdS }(\kappa<0) & 1,\ t,\ \exp(2\sqrt{-\kappa}\,t),\ \exp(-2\sqrt{-\kappa}\,t)\\
 \text{dS }(\kappa>0) & 1,\ t,\ \cos(2\sqrt{\kappa}\,t),\ \sin(2\sqrt{\kappa}\,t).
 \end{array}
\end{equation}
Two of the four are universal. The mode $\mathcal BC=0$ never sources, since every term of \eqref{eq:mini-current} carries at least one $\mathcal B$ on $C$. The mode linear in $t$ is then the lightest one that does, and it is present on all three backgrounds. Taking it alone in flat space, $C=tC_1$ with $\mathcal BC_1=0$, gives
\begin{equation}\label{eq:mini-linear-source}
 Y_0[0,C]=\partial_a\partial_b C_1^{ab},
\end{equation}
which can be nonzero when the data vary between parallel lines, as in the example at the end of Appendix~\ref{app:extra-boundary}. For this mode $\mathcal B^3C=0$, so the linearized trace-free curvature \eqref{eq:lincurv} vanishes. In general, this curvature determines only the combination $\mathcal B(\mathcal B^2+4\kappa)C$. In flat space this is $6C_3$ in the notation of \eqref{eq:mini-blocks-flat}. The same $C_3$ can also contribute to the current \eqref{eq:mini-current}, along with $C_1$ and $C_2$. The constant mode $C_0$ contributes to neither the curvature nor the current.

\paragraph{Which modes are admissible.} Nothing in the local analysis selects among the four; the selection is a boundary condition, and this is where the three backgrounds differ. For $\Lambda\le0$ the orbits are complete open curves, and every mode other than the parallel one grows without bound at one end or the other: at $\kappa=0$ the powers of $t$, at $\kappa<0$ the two exponentials with rates $\pm2\mu\sqrt{-\Lambda}$ and again $t$. Requiring $C$ to stay bounded along a complete orbit therefore leaves only $\mathcal BC=0$, and the source vanishes. For $\Lambda>0$ the Euclidean orbits are closed geodesics of the round metric, of period $2\pi/(\mu\sqrt{\Lambda})$ in $t$. The oscillation in \eqref{eq:mini-characteristic-modes} has frequency $2\sqrt\kappa=2\mu\sqrt{\Lambda}$, so it completes exactly two cycles per orbit, and the parallel transport of a transverse trace-free tensor around a closed geodesic of the round metric is the identity. Single-valuedness therefore removes only the mode linear in $t$ and leaves three, of which two do source. A nonvanishing conserved current is thus natural for $\Lambda>0$ and requires unbounded data for $\Lambda\le0$.

\paragraph{The primitive in the large.} In flat space, for a field that vanishes for $t$ below some value on each line, a primitive built from that end is $\psi(x,p)=\int_{-\infty}^{0}h_1(x+tp,p)\,\dd t$ whenever the integral converges. For $\Lambda<0$ a local primitive always exists on an orbit segment, and a global choice must respect the conditions at its two ends. For $\Lambda>0$ the orbits close, and a single-valued primitive requires $\oint h_1\,\dd t=0$ on each of them. This obstructs a single global $\psi$, but not the construction: by \eqref{eq:kernel} a change of primitive leaves \eqref{eq:mini-current} unchanged, so the source is defined globally even where the splitting \eqref{eq:branch-split} into an induced and a free part is only local. What the local cancellation does not do is fix the global data.

\paragraph{Signature.} The momentum integrals above are Euclidean: the fiber of $\Sigma$ is a sphere, the fiber decomposition into spins is a finite sum of its harmonics, and the orbits are the geodesics just described. The solutions are then read in Lorentzian signature, through the continuation of Appendix~\ref{app:residue}, which defines the continued momentum distributions by a contour prescription and shows that the canonical invariance used in the derivation survives it. The continuation is of the completed tensor identities, not of the derivation: in signature $(-,+,\ldots,+)$ with $\mu^2>0$ the constraint surface consists of spacelike covectors, the fiber is a one-sheeted hyperboloid and is not compact, and the harmonic decomposition is no longer a finite sum. This step is a real assumption of the construction and not a change of notation.

In particular, the orbits project to spacelike geodesics. This does not put physical excitations outside the light cone. The individual Fronsdal equations \eqref{eq:fourier-spin-source} obtained from \eqref{eq:linear-eq-all} are second order in spacetime derivatives. In de Donder gauge for \(s\ge1\), their principal part is \(\Box\), as it is for the scalar. Their characteristic cone is therefore the light cone of \(g\). The spacelike orbits are the characteristics of the transport equation for $C$, and by the triangular structure of Section~\ref{sec:cancel} no Fronsdal excitation is carried along them. The spacelike covector is read not as the momentum of a particle but as a normal to a timelike hypersurface, which is the reading realized by the brane coupling of Section~\ref{sec:probe}.

Boundary conditions on the original fields may relate the homogeneous data to $h_1$.

\subsection{The equations for individual spins}\label{sec:individual}
Appendix~\ref{app:generating} develops this passage in full, starting from the generating action alone: it fixes the algebraic gauge freedom so that the double-traceless Fronsdal field is one of the two generating fields, proves that the fixing is complete, and evaluates the generating action spin by spin. The present section records what is needed here. To extract the component equations for $d>2$, first take a homogeneous double-traceless field $h_s$ of rank $s$, with $Nh_s=sh_s$ and $T^2h_s=0$. Its representative is $h_1=h_s$, $h_2=Th_s/2$. For a traceless gauge parameter of rank $s-1$ this is consistent with $\delta h_s=B\epsilon_{s-1}$ because $[T,B]=2A$. The commutator $[A,B]$ above gives the first of the following identities. Applying $T$ and using $[T,p^2]=4N+2d$ gives the second,
\begin{equation}\label{eq:particle-dwf-two-rows}
 L_{11}h_s+\tfrac12L_{12}Th_s=\mathcal F_s h_s,\qquad
 L_{21}h_s+\tfrac12L_{22}Th_s=-\tfrac12T\mathcal F_s h_s .
\end{equation}
Here $\mathcal F_s$ is exactly the Fronsdal operator \eqref{eq:fronsdal-action}, with its $\Lambda$ terms. Commuting $H_0$ to the left in $\mathcal O\widetilde h$ consequently gives $(1-\tfrac12H_0 T)\mathcal F_s h_s$ modulo $H_0^2$. Only the first two coefficients of $\widetilde h$ in powers of $H_0$ enter \eqref{eq:linear-eq-all}.

To see why this gives the whole tower, decompose both of these data into traceless homogeneous pieces. Write $h_s=\phi_s+p^2 \chi_{s-2}$, with both coefficients homogeneous and traceless. For each harmonic degree $\ell$, the contributions to $\widetilde h$ from $\phi_\ell$ and the trace part $p^2 \chi_\ell$ of $h_{\ell+2}$ are
\begin{equation}\label{eq:mini-harmonic}
 (1-\tfrac12H_0T)(\phi_\ell+p^2 \chi_\ell)
 =\phi_\ell+\mu^2\chi_\ell-(2\ell+d-2)H_0 \chi_\ell .
\end{equation}
Since $2\ell+d-2\ne0$, these two coefficients give the two independent data uniquely. The same argument applies to the double-traceless tensors $\mathcal F_s h_s$. Thus for zero current the two generating equations are equivalent to $\mathcal F_s h_s=0$ at every spin, including the nongauge scalar with the curvature term specified in \eqref{eq:fronsdal-action}. This argument is algebraic for polynomials and extends to harmonic expansions on which the indicated operations are defined. At $d=2$ the two coefficients no longer determine $\phi_0$ and $\chi_0$, and not every configuration can be brought to the form $h_1=h_s$, $h_2=Th_s/2$; that case requires a separate study.

The source is built from the free data alone. Written out again, \eqref{eq:mini-current} is
\begin{equation}\label{eq:mini-current-again}
 \Sig u\,Y_\Lambda[0,C]=\Sig\Big[
 u_{pp}^{ab}\big(\tfrac12\mathcal B^3+\kappa\mathcal B\big)C_{ab}
 +u_{xp}^{ab}\mathcal B^2C_{ab}
 +u_{xx}^{ab}\mathcal BC_{ab}\Big],
\end{equation}
and $h_1$ does not occur in it: $Y_\Lambda[0,C]$ is a fixed linear expression in the characteristic derivatives of $C$.

For a nonzero current, write
\begin{equation}\label{eq:mini-source-split}
 Y_\Lambda[0,C]=\sum_{s\ge0}y_s+O(H_0),\qquad Ty_s=0,\qquad Ny_s=s\,y_s ,
\end{equation}
which is possible in one way only; the terms of order $H_0$ do not contribute, since the source enters \eqref{eq:linear-eq-all} under $\delta(H_0)$. Since $H_0\delta'(H_0)=-\delta(H_0)$, \eqref{eq:linear-eq-all} gives $\mathcal O\widetilde h=\tfrac{d-1}{2} H_0\sum_s y_s$ modulo $H_0^2$. Matching the two coefficients in \eqref{eq:mini-harmonic} now yields
\begin{equation}\label{eq:fourier-spin-source}
 \mathcal F_s h_s=\frac{d-1}{2}\left[
 \frac{\mu^2 y_s}{2s+d-2}-\frac{p^2 y_{s-2}}{2s+d-6}\right],
\end{equation}
with the second term omitted for $s=0,1$. Conservation has a direct spacetime meaning. Wherever the fiber moments exist, the tensor currents coupled to powers of momentum satisfy
\begin{equation}\label{eq:mini-spacetime-current}
 J^{a_1\ldots a_s}(x)=\frac{d-1}{2}\int\frac{\dd^dp}{\sqrt{|\det g|}}\,
 \delta(H_0)\,p^{a_1}\cdots p^{a_s}Y_\Lambda[0,C],
 \quad \nabla_{a_1}J^{a_1\ldots a_s}=0\quad(s\ge1).
\end{equation}
Conservation follows from $BY_\Lambda[0,C]=0$. The derivative passes under the fiber
integral: for any $F$,
\begin{equation}\label{eq:mini-fibre-lemma}
 \nabla_c\int\frac{\dd^dp}{\sqrt{|\det g|}}\,\delta(H_0)\,F
 =\int\frac{\dd^dp}{\sqrt{|\det g|}}\,\delta(H_0)\,\nabla_cF ,
\end{equation}
with $\nabla_c$ of \eqref{eq:p2-38} on the right. On the left the derivative reaches
$\sqrt{|\det g|}$, the raised indices and $\delta(H_0)$, the last through $g^{mn}$ at fixed
$p_m$. On the right the term $\Gamma^k_{cn}p_k\delta^n$ of \eqref{eq:p2-38}, integrated by
parts in the momenta, produces exactly those contributions, since
$\partial_c\log\sqrt{|\det g|}=\Gamma^k_{ck}$ and $\partial_cH_0=-\Gamma^k_{cn}p_kp^n$, the
latter being $\nabla_cH_0=0$. Applying \eqref{eq:mini-fibre-lemma} to
\eqref{eq:mini-spacetime-current} and using $\nabla_ap_b=0$,
\begin{equation}\label{eq:mini-conservation}
 \nabla_{a_1}J^{a_1\ldots a_s}
 =\frac{d-1}{2}\int\frac{\dd^dp}{\sqrt{|\det g|}}\,\delta(H_0)\,
 p^{a_2}\cdots p^{a_s}\,BY_\Lambda[0,C]=0 .
\end{equation}

The same moments express the current through the pieces $y_t$ of
\eqref{eq:mini-source-split}, written out as
$y_t=y_t^{m_1\ldots m_t}p_{m_1}\cdots p_{m_t}$ with a symmetric traceless coefficient.
Substituting the decomposition into \eqref{eq:mini-spacetime-current} and using
$H_0\delta(H_0)=0$ leaves the $y_t$ alone, and the radial reduction \eqref{eq:gen-radial}
together with the sphere moments \eqref{eq:gen-moments} gives
\begin{equation}\label{eq:mini-current-ys}
 J^{a_1\ldots a_s}=\frac{d-1}{2}\sum_{\substack{0\le t\le s\\ s-t\ \text{even}}}
 \frac{\mathrm A_{d-1}\,\mu^{\,d+s+t-2}}{d(d+2)\cdots(d+s+t-2)}\;
 \Pi_{(t)}^{a_1\ldots a_s},\qquad
 \mathrm A_{d-1}=\frac{2\pi^{d/2}}{\Gamma(d/2)},
\end{equation}
the product in the denominator being $1$ when $s+t=0$. Here $\Pi_{(t)}^{a_1\ldots a_s}$
collects those pairings of the $s+t$ indices in \eqref{eq:gen-moments} that leave no pair
inside $y_t$: every index of $y_t$ is joined to one of the free indices, and each pair of
free indices left over contributes $g^{a_ia_j}$. The factor $\sqrt{|\det g|}$ of the measure
in \eqref{eq:mini-spacetime-current} cancels against the one produced by the reduction. The
sum is finite, because a moment of odd total degree vanishes and because for $t>s$ some pair
closes inside $y_t$, which is traceless. At $t=s$ no metric is left and the $s!$ pairings
each give $y_s$ itself,
\begin{equation}\label{eq:mini-current-leading}
 \Pi_{(s)}^{a_1\ldots a_s}=s!\,y_s^{a_1\ldots a_s},
\end{equation}
while every term with $t<s$ carries $(s-t)/2$ metrics and so has no traceless part. Thus
$y_s$ is the traceless part of the current of rank $s$, and the traces of that current bring
in $y_{s-2}$ and below. This is the same pattern as in \eqref{eq:fourier-spin-source}, where
$\mathcal F_sh_s$ is driven by $y_s$ and by $y_{s-2}$.

The source can be written out in terms of the integration constants. Write
\begin{equation}\label{eq:mini-blocks}
 \mathcal C^{(1)}=\big(\tfrac12\mathcal B^3+\kappa\mathcal B\big)C,\qquad
 \mathcal C^{(2)}=\mathcal B^2C,\qquad
 \mathcal C^{(3)}=\mathcal BC
\end{equation}
for the three transverse trace-free tensors that appear in \eqref{eq:mini-current-again}.
Taking $u=f(x)\,p^{a_1}\cdots p^{a_s}$ there, using $\nabla_ap_b=0$ and
\eqref{eq:response-hess}, and integrating the derivatives of $f$ by parts gives
\begin{equation}\label{eq:mini-current-explicit}
 \begin{aligned}
 J^{a_1\ldots a_s}={}&\frac{d-1}{2}\int\frac{\dd^dp}{\sqrt{|\det g|}}\,\delta(H_0)\Big[
 s(s-1)\,\mathcal C^{(1)\,(a_1a_2}p^{a_3}\cdots p^{a_s)}\\
 &\qquad -s\,\nabla_c\mathcal C^{(2)\,c(a_1}p^{a_2}\cdots p^{a_s)}
 +\nabla_a\nabla_b\mathcal C^{(3)\,ab}\;p^{a_1}\cdots p^{a_s}\Big].
 \end{aligned}
\end{equation}
At $s=0$ only the last term survives, and on the linear mode it is
\eqref{eq:mini-linear-source}.

The blocks follow from the modes \eqref{eq:mini-characteristic-modes} at once, since
$\mathcal B$ is $\dd/\dd t$ in a parallel basis. For $\kappa\neq0$ write
$C=C_0+tC_1+\Psi$ with $\mathcal BC_0=\mathcal BC_1=0$ and $(\mathcal B^2+4\kappa)\Psi=0$;
then
\begin{equation}\label{eq:mini-blocks-modes}
 \mathcal C^{(1)}=\kappa\big(C_1-\mathcal B\Psi\big),\qquad
 \mathcal C^{(2)}=-4\kappa\,\Psi,\qquad
 \mathcal C^{(3)}=C_1+\mathcal B\Psi .
\end{equation}
For $\kappa=0$ write $C=C_0+tC_1+t^2C_2+t^3C_3$; then
\begin{equation}\label{eq:mini-blocks-flat}
 \mathcal C^{(1)}=3C_3,\qquad
 \mathcal C^{(2)}=2C_2+6tC_3,\qquad
 \mathcal C^{(3)}=C_1+2tC_2+3t^2C_3 .
\end{equation}
The constant mode $C_0$ occurs in neither, as it must. At $\kappa\neq0$ no third
characteristic derivative survives: the equation of the mode returns $\mathcal B^3$ to
$\mathcal B$.

The three constants that survive are independent, but the blocks they build are not three
independent functions on the orbit: by \eqref{eq:mini-free} they close under the
characteristic derivative,
\begin{equation}\label{eq:mini-blocks-system}
 \mathcal B\mathcal C^{(3)}=\mathcal C^{(2)},\qquad
 \mathcal B\mathcal C^{(2)}=2\big(\mathcal C^{(1)}-\kappa\,\mathcal C^{(3)}\big),\qquad
 \mathcal B\mathcal C^{(1)}=-\kappa\,\mathcal C^{(2)} ,
\end{equation}
the last using $\mathcal B^4C=-4\kappa\mathcal B^2C$. This is what the conservation rests on.

Here $t$ is not a label but a function on $\Sigma$: the Hamiltonian parameter, fixed by
\begin{equation}\label{eq:mini-tdef}
 Bt=1 ,
\end{equation}
to which a function constant along the orbits may be added. On a flat background one may
take $t=x^ap_a/\mu^2$, for which $Bt=p^2/\mu^2=1$ on $\Sigma$. Substituting
\eqref{eq:mini-blocks-flat} into \eqref{eq:mini-current-explicit} therefore gives the
current in terms of the integration constants themselves. Every term in which a derivative
falls on $t$ drops out, because $\nabla_at=p_a/\mu^2$ and the $C_i$ are transverse,
$p_aC_i^{ab}=0$, so that
\begin{equation}\label{eq:mini-current-flat}
 \begin{aligned}
 J^{a_1\ldots a_s}&=\frac{d-1}{2}\int\frac{\dd^dp}{\sqrt{|\det g|}}\,\delta(H_0)\Big[
 3s(s-1)\,C_3^{(a_1a_2}p^{a_3}\cdots p^{a_s)}\\
 &\quad -2s\big(\nabla_cC_2^{c(a_1}+3t\,\nabla_cC_3^{c(a_1}\big)p^{a_2}\cdots p^{a_s)}\\
 &\quad +\big(\nabla_a\nabla_bC_1^{ab}+2t\,\nabla_a\nabla_bC_2^{ab}
 +3t^2\,\nabla_a\nabla_bC_3^{ab}\big)\,p^{a_1}\cdots p^{a_s}\Big].
 \end{aligned}
\end{equation}
In this form \eqref{eq:mini-conservation} can be read off directly. By
\eqref{eq:mini-fibre-lemma} the derivative acts on the integrand through \eqref{eq:p2-38},
which annihilates the momenta, so that it reaches only the $x$ dependence of the structures
and of $t$. The free index $a_1$ is carried either by a momentum, and then
$p^{a_1}\nabla_{a_1}=B$, or by one of the structures, and then $\nabla_{a_1}$ takes its
divergence. Since $\mathcal BC_i=0$, the first case contributes only where $B$ meets a
power of $t$, and there $Bt=1$ lowers it by one, reproducing the divergence that the
preceding structure supplies with the opposite sign. For $s=2$ with $C_2$ alone, the
divergence of the second structure gives $-2\big(\nabla_a\nabla_cC_2^{ca}\big)p^{a_2}$ and
$B$ on the third gives $+2\big(\nabla_a\nabla_bC_2^{ab}\big)p^{a_2}$. This is \eqref{eq:mini-blocks-system} in its flat form: with
$\mathcal B=\dd/\dd t$ the system is nothing but the differentiation of the polynomials in
$t$ above. These expressions hold for all three backgrounds at once, since
\eqref{eq:mini-blocks-modes} uses only $(\mathcal B^2+4\kappa)\Psi=0$ and not the explicit
modes; the sign of $\kappa$ enters the local formulas nowhere except through the basis
\eqref{eq:mini-characteristic-modes}. It does decide which of the four constants are
admissible, and that is a question of the behavior along the orbit rather than of these
formulas.

 Three kinds of source remain. The constant mode $C_0$ excites nothing, and $C_1,C_2,C_3$
are independent. Each is a transverse trace-free tensor constant along the orbits,
with an arbitrary dependence on the momentum $p$, so each carries momentum harmonics of
every degree and excites the whole tower of spins. The mode index fixes the behavior along the orbit, the
harmonic content fixes the spin, and neither constrains the other.

What the mode index does fix is the channel through which a constant enters
\eqref{eq:mini-current-flat}: $C_1$ only through the scalar $\nabla_a\nabla_bC_1^{ab}$,
$C_2$ also through the vector $\nabla_cC_2^{ca}$, and $C_3$ also undifferentiated. The
weights $1$, $s$ and $s(s-1)$ open these three channels at $s=0$, $s=1$ and $s=2$. Curvature
changes the pattern: by \eqref{eq:mini-blocks-modes}, $C_1$ reaches the undifferentiated
channel too, with a factor $\kappa$.

A point source behaves the same way, and the analogy is worth keeping in mind: one
worldline carries a single set of data and excites the spin-one and the spin-two field
together. Here a single set of characteristic constants excites every spin, and $C_1$,
$C_2$ and $C_3$ differ not in which spins they reach, but in how many divergences stand
between them and the current.

\section{The low-spin restriction and the Maxwell sign}\label{sec:lowspin}
A restriction of the fields is a consistent truncation only if solutions of the retained equations also satisfy the omitted equations. Here this criterion can be tested directly. First evaluate the nonlinear action on the usual metric and vector ansatz with the distribution $J=\operatorname{span}\{\delta^a\}$ held fixed,
\begin{equation}\label{eq:low-spin}
 H=\tfrac12\big[g^{ab}(p_a-A_a)(p_b-A_b)-\mu^2\big],\qquad
 I=\varrho(x)\operatorname{vol}_g,\qquad \varrho>0 .
\end{equation}
Here $A_a$ is a spacetime potential. Put $v_a=p_a-A_a$ and $\mathsf F_{ab}=2\partial_{[a}A_{b]}$. Equation~\eqref{eq:rawleading} gives $\gamma=(\mu^2\varrho^2)^{1/(d-1)}$ on $\Sigma$. In Hamiltonian time the curvature trace contains $R_{ab}v^av^b$. With $\nabla_t$ the Levi-Civita derivative of $g$ along the orbit in the Hamiltonian parameter $t$, the velocity equation $\nabla_t v^a=\mathsf F^a{}_b v^b$ replaces $\nabla_t$ by $\nabla_t-\mathsf F/2$ in the Jacobi equation. Completing this derivative contributes $-\tr(\mathsf F^2)/4$ to the trace, and the transverse correction in \eqref{eq:action} contributes $(\mathsf Fv)^2/(2\mu^2)$. Terms in $\nabla\mathsf F$ are odd in $v$. Passing to $\dd\tau=\gamma\,\dd t$ in the two Jacobi equations adds $-(d-1)(X_H\log\gamma)^2/4$ to the trace integrand with weight $1/\gamma$, after one integration by parts.

Let $\omega_{d-1}$ be the area of the unit sphere $S^{d-1}$. The zeroth Euclidean fiber moment is $\omega_{d-1}\mu^{d-2}\sqrt{|\det g|}$, and the normalized second moment is $\langle v^av^b\rangle=\mu^2 g^{ab}/d$. Since $-\tr(\mathsf F^2)=\mathsf F_{ab}\mathsf F^{ab}$ and $X_H\log\gamma=v^a\partial_a\log\gamma$, angular integration gives, up to a boundary term,
\begin{equation}\label{eq:low-action}
 \begin{aligned}
 S\big|_{\rm low}=\frac{\omega_{d-1}\mu^d}{6d}\int\dd^dx\sqrt{|\det g|}\bigg\{&
 \gamma^{-1}\left[R(g)-\frac{d-1}{4}(\nabla\log\gamma)^2
 +\frac{d+2}{4\mu^2}\mathsf F_{ab}\mathsf F^{ab}\right]\\
 &+\frac{d}{\mu^2}\lambda_\delta\gamma+6\lambda_\theta\bigg\}.
 \end{aligned}
\end{equation}
For $d>2$, with signature $(-,+,\ldots,+)$ and a positive Einstein coefficient, the Maxwell term has the wrong sign. The omitted distribution equation explains why this sign cannot be assigned to the massless sector. For example, about flat space with $h_1=V_a p^a$ and $\mathring k=0$, \eqref{eq:Wshape} gives
\begin{equation}\label{eq:low-W}
 W_{h,ab}=\big[p^c\partial_{(a}F_{b)c}[V]\big]^\sim,\qquad
 F_{ab}[V]=2\partial_{[a}V_{b]} .
\end{equation}
A transverse Maxwell plane wave with null wave vector $q$ solves the restricted vector equation. For generic $p$ with $p\cdot q\ne0$, it has $\mathcal BW_h=i(p\cdot q)W_h\ne0$. Thus fixing the distribution before variation already fails the truncation test at linear order.

In the coupled theory one first varies the distribution. For vanishing homogeneous data, \eqref{eq:kernel} leaves the generating equations. Their relative signs can be read from \eqref{eq:flatlimit}. Take a transverse vector $V_a$, a transverse traceless inverse-metric perturbation $h_{ab}$, and fix $\varrho$ to its background value. Then $h_1=V_ap^a+h_{ab}p^ap^b/2$ and $h_2=0$. The second moment above and the fourth moment $\langle p^ap^bp^cp^e\rangle=\mu^4(g^{ab}g^{ce}+g^{ac}g^{be}+g^{ae}g^{bc})/[d(d+2)]$ give
\begin{equation}\label{eq:mini-low-kinetic}
 \frac{S_0}{\omega_{d-1}\mu^{d-2}}
 =\int\dd^dx\left[\tfrac12 V_a\Box V^a+\frac{\mu^2}{4d}h_{ab}\Box h^{ab}\right].
\end{equation}
The vector and transverse traceless metric kinetic terms have the same sign in this normalization. This conclusion concerns the quadratic equations with the characteristic data specified above. Nonlinear consistency of an Einstein--Maxwell truncation would require the higher-spin equations to hold as well.

\section{Relation to Finsler gravity}\label{sec:finsler}
The action considered in this paper is closely related to the action of Finsler gravity \cite{pfeiferwohlfarth2012,hohmannpfeifervoicu2019}. To establish this relation, recall the point particle in general background fields considered in \cite{segal2000equivalence}, generalizing the earlier construction of de Wit and Freedman \cite{dewitfreedman1980}. Eliminating the momenta and the Lagrange multiplier from the particle action
\begin{equation}\label{eq:finsler-particle}
 S_{\mathrm p}=\int\dd\tau\,(p_a\dot x^a-eH(x,p))
\end{equation}
one obtains a Lagrangian $F(x,\dot x)$ homogeneous of degree one in the velocities, i.e., a Finsler function, on a regular branch of the elimination. This correspondence is not restricted to Hamiltonians quadratic in momenta. Suppose that the resulting function is positive and its metric $g^F_{ab}=\tfrac12\partial_{y^a}\partial_{y^b}F^2$, $y^a=\dot x^a$, is nondegenerate. Its Legendre map $p_a=\tfrac12\partial_{y^a}F^2$ identifies $F=1$ with the original constraint surface, locally on the branch. By hyper-Weyl invariance we may use the representative $H=\tfrac12(L^*-1)$, where $L^*$ is the degree-two homogeneous function dual to $F^2$.

The integration prescriptions are closely related as well. The action in \cite[Eq.~(30)]{pfeiferwohlfarth2012} is defined on the unit tangent hypersurface $F=1$, while \cite[Eqs.~(38)--(44), (69)]{hohmannpfeifervoicu2019} uses the space of positive velocity rays, $y\sim a y$, $a>0$. Both have dimension $2d-1$, not $d$. In four dimensions the latter action uses the measure
\begin{equation}\label{eq:finsler-measure}
 S_F=\int_{D^+}\frac{R_F}{F^2}\,\dd V_F,\qquad
 \dd V_F=\frac1{3!}\vartheta\wedge(\dd\vartheta)^3,\quad
 \vartheta=F_{y^a}\dd x^a,
\end{equation}
where $R_F$ is the Finsler Ricci scalar and $D^+$ is a domain of positive rays. On $F=1$, $\vartheta=p_a\dd x^a$ and $\dd\vartheta=\omega$. Since $p_a\delta^a H=1$ on the chosen constraint surface, contraction of the Liouville volume with $p_a\delta^a$ gives precisely its measure on the constraint surface $\delta(H)\dd\Gamma$ (with the induced orientation). In Lorentzian signature the local identification does not equate the global integration prescriptions: \cite{hohmannpfeifervoicu2019} uses compact non-lightlike domains, whereas we use the residue continuation described in Appendix~\ref{app:residue}.

For $J^a=\delta^a$ as in \eqref{eq:p2-106}, the Legendre map identifies the Hamiltonian flow of this representative with the Finsler geodesic flow and the unnormalized reduced Jacobi curvature with the Jacobi endomorphism of the spray, up to curvature sign conventions. Durán and Vitório~\cite[Eq.~(3.17)]{duranvitorio2017} describe this identification on the \(g^F\)-orthogonal complement of \(y\). Taking $I=\sqrt{|\det g^F|}\,\dd^dx$, with $g^F$ evaluated at the corresponding velocity, gives $q^{ab}=(g^F)^{ab}$ and $q_{ab}P^aP^b=1$; hence \eqref{eq:rawleading} gives $\gamma=1$. Our curvature action then coincides with the Finsler action up to an overall coefficient and sign. The prescribed vertical polarization singles out the spacetime fibration; general canonical transformations do not preserve it.

In the Riemannian metric sector with the same $J^a$, the curvature entering our action \eqref{eq:reducedaction} can also be read from the volume of a small geodesic ball studied by Ponomarev \cite{ponomarev2013symplectic}. At metric distance $\ell$ along a unit direction $n$, the relative correction to the transverse volume in \eqref{eq:reducedgen} is $-\ell^2\operatorname{Ric}(n,n)/6$. Averaging over directions and integrating from the center to radius $\ell$ gives Ponomarev's relative volume correction $-\ell^2 R/[6(d+2)]$ (his Eq.~(6.2)), where $R$ is the scalar curvature of the metric. In the ball construction the projection onto spacetime fixes the vertical distribution. In our action the form $I$ makes the distribution dynamical. Ponomarev discusses higher-spin backgrounds in the particle Hamiltonian and their linearized gauge transformations. His geodesic-ball calculation gives a field action for the metric, vector and scalar backgrounds (his Eq.~(6.6)). A derivation of the Fronsdal actions for spins $s>2$ lies outside that calculation.

The possible interpretation of Finsler gravity as a higher-spin theory was investigated by Tomasiello \cite{tomasiello2024}. The linearized Finsler curvature contains the Fronsdal operators, but the usual higher-spin gauge transformations are not realized and the non-transverse modes are not eliminated in the versions of the dynamics studied there. In the concluding discussion the author suggested reconsidering the Hamiltonian formulation of \cite{segal2000equivalence}. From the point of view developed here, the essential difference is that Finsler gravity has no independent field corresponding to $I$: both the polarization and its magnitude are prescribed rather than varied independently. In particular, the magnitude fluctuation supplies the second generating field $h_2$ in the two-field formulation of the Fronsdal actions. Although the deformation of the plane can be expressed through $h_1$ under the characteristic initial conditions discussed above, this is not equivalent to fixing it in the action. Its response is essential for the recovery of the generating equations, while the magnitude fluctuation remains independent. Thus it is the additional geometrical field, rather than a different choice of curvature functional, that distinguishes our construction from Finsler gravity. The equality of restricted actions does not imply equality of the unrestricted equations.

\section{A possible probe of the geometry}\label{sec:probe}
The higher-spin fields are encoded in the Hamiltonian $H$ and the $(d-1)$-form $\beta=\iota_{X_H}I$. We can therefore couple a brane to these fields simply by integrating $\beta$ over the brane on the constraint surface $H=0$, as in \eqref{eq:brane} below.

The point particle probes $H$ and not $I$. Its action is the phase-space action with the constraint enforced by a multiplier $\lambda$,
\begin{equation}\label{eq:particle-action}
 S_{\rm p}=\int\dd\tau\big[\,p_m\dot x^m-\lambda\,H(x,p)\,\big],\qquad H=H_0+h_1 ,
\end{equation}
so the probe reads $h_1$ alone. To obtain the source for the linearized field equations, we evaluate the particle current on an unperturbed characteristic of $H_0$. On this trajectory $H_0=0$ and $\widetilde h=h_1$. Under \eqref{eq:segal-gauge-intro} the variation of the linear coupling in \eqref{eq:particle-action} reduces to an endpoint term, since $\dot\epsilon=\lambda B\epsilon$ along the unperturbed trajectory. Varying $h_1$ in $S_0+S_{\rm p}$ at fixed trajectory gives the source
\begin{equation}\label{eq:particle-source}
 \delta(H_0)\,Y_{\rm p}=\frac{2}{d-1}\int\dd\tau\;\lambda(\tau)\,
 \delta^d\big(x-x(\tau)\big)\,\delta^d\big(p-p(\tau)\big),
\end{equation}
which satisfies $BY_{\rm p}=0$ away from the endpoints. Substituting it into \eqref{eq:mini-spacetime-current} gives the worldline current $\int\dd\tau\,\lambda\,p^{a_1}\cdots p^{a_s}\delta^d(x-x(\tau))/\sqrt{|\det g|}$. The probe is a limited one: $h_1$ enters \eqref{eq:particle-action} through the single multiplier $\lambda$, so the currents of all ranks carry one and the same weight, and $h_2$ and $I$ are untouched. A problem of particles interacting through the Fronsdal fields is therefore not posed until data are given for those two as well. For scalar matter exchanging conformal higher-spin fields the tree-level four-point amplitude vanishes after the sum over spins \cite{joung2016scalar}, which concerns the $S$-matrix alone.

An object that couples to $I$ is a $(d-1)$-dimensional brane constrained to lie on the constraint surface,
\begin{equation}\label{eq:brane}
 S_{\mathscr B}=T_{\mathscr B}\int_{\mathscr B}\beta,\qquad H|_{\mathscr B}=0 .
\end{equation}
This is the general coupling, built from $H$ and $I$ alone, hence invariant under canonical transformations of the fields and of the embedding and under $H\mapsto AH$, $I\mapsto A^{-1}I$. In the flat metric vacuum \eqref{eq:p2-106}, the contraction $\iota_{X_{H_0}}I$ gives $p^an_a$ with $n_a$ the normal density of the spacetime image of the brane, and eliminating $p$ together with the multiplier for $H_0=0$,
\begin{equation}\label{eq:NG}
 S_{\mathscr B}=\pm\mu T_{\mathscr B}\int\dd^{d-1}\xi\,\sqrt{-\det g^{\rm ind}} ,
\end{equation}
with $g^{\rm ind}$ the induced metric. For a general distribution the coupling also contains momentum derivatives along the brane.

A volume term can be added. The invariant combination is not $I$, of hyper-Weyl weight $-1$, but
\begin{equation}\label{eq:brane-volumeform}
 \widehat I=\gamma I|_\Sigma,
 \qquad \mathcal X=\gamma^{-1}X_H,
 \qquad \iota_{\mathcal X}\widehat I=\beta .
\end{equation}
Transport an oriented $(d-1)$-dimensional $\mathscr B_-\subset\Sigma$, transverse to $\mathcal X$, over an interval $\ell$ of invariant characteristic time to $\mathscr B_+$, and let $\mathcal W_\ell$ be the tube swept out, with $\partial\mathcal W_\ell=\mathscr B_+-\mathscr B_-$. Then
\begin{equation}\label{eq:brane-pair}
 S_{\rm pair}=T_{\mathscr B}\left(\int_{\mathscr B_-}\beta+\int_{\mathscr B_+}\beta\right)
       +Q_{\mathscr B}\int_{\mathcal W_\ell}\widehat I
\end{equation}
keeps the invariances of \eqref{eq:brane} and those under the $Y$-transformations \eqref{eq:shear}, explicit for $\beta$ in \eqref{eq:p2-361}. The volume term is the transport of the end term,
\begin{equation}\label{eq:brane-flow-integrals}
 \int_{\mathcal W_\ell}\widehat I=\int_0^\ell\dd\tau\int_{\mathscr B_\tau}\beta ,
\end{equation}
so both terms are built from $\beta$. By \eqref{eq:p2-200}, $\int_{\mathscr B_+}\beta=\int_{\mathscr B_-}e^{\ell\mathcal D}\beta$, where $\ell$ is the invariant time. The kernel \eqref{eq:DTB} pairs two transports of the same form $\beta$ in Hamiltonian time.

What the volume term should be is open. The tube enters \eqref{eq:brane-pair}, and unless its integral is fixed by the two ends alone the connector carries data of its own, so that \eqref{eq:brane-pair} describes two branes and a further sector. Fixing the connector by the characteristic flow removes that freedom but makes $\mathscr B_+$ the flow image of $\mathscr B_-$; a Lagrangian tube is no alternative, being the same object: $\omega(X_H,v)=-\dd H(v)=0$ for $v$ tangent to the constraint surface, and a Lagrangian plane is its own skew-orthogonal complement, so $X_H$ lies in the tangent plane of such a tube and sweeps it. Independent ends need $\widehat I$ closed, which an integrable distribution makes reachable by a leafwise rescaling of the magnitude $\rho$ of $I$ but does not supply, and that case requires a separate study.

With $\widehat I$ closed on a patch one has $\widehat I=\dd_\Sigma\mathcal A_{\partial}$ there, and Stokes' theorem turns \eqref{eq:brane-pair} into two ends of equal tension and opposite charge,
\begin{equation}\label{eq:brane-charges}
 S_{\rm pair}=\int_{\mathscr B_+}(T_{\mathscr B}\beta+Q_{\mathscr B}\mathcal A_{\partial})
              +\int_{\mathscr B_-}(T_{\mathscr B}\beta-Q_{\mathscr B}\mathcal A_{\partial}).
\end{equation}
In a fixed background the two terms depend separately on the two embeddings.

In the AdS metric vacuum $\gamma=\gamma_0$ and $\widehat I=\gamma_0\operatorname{vol}_g$ is closed. In Poincar\'e coordinates with $L=(-\Lambda)^{-1/2}$, boundary coordinates $x^i$ and $\operatorname{vol}_g=(L/z)^d\dd z\wedge\dd^{d-1}x$,
\begin{equation}\label{eq:brane-AdS-potential}
 \mathcal A_{\partial}=-\frac{\gamma_0 L^d}{(d-1)z^{d-1}}\dd^{d-1} x ,
\end{equation}
where we have used Cartan's identity $\mathcal L_V\widehat I=\dd_\Sigma(\iota_V\widehat I)$. Any vector field $V$ tangent to $\Sigma$ with $\mathcal L_V\widehat I=c\,\widehat I$ for a nonzero constant $c$ supplies the potential $c^{-1}\iota_V\widehat I$. In the AdS vacuum we lift the radial vector field $z\partial_z$ to $V=z\partial_z-p_a\delta^a$. Since $z\partial_z H_0=p_a\delta^a H_0=2H_0+\mu^2$, this lift is tangent to $\Sigma$. The momentum component of $V$ drops out of $\iota_V\widehat I$ because $\widehat I=\gamma_0\operatorname{vol}_g$ contains only spacetime differentials. Thus $c$ is the spacetime divergence of $z\partial_z$, namely $1-d$, which gives \eqref{eq:brane-AdS-potential}. For either end we can now write
\begin{equation}\label{eq:brane-W}
 S_{\rm end}=\int_{\mathscr B}\iota_W\widehat I,\qquad
 W=T_{\rm end}\,\mathcal X-\frac{q_{\rm end}}{d-1}\,V ,
\end{equation}
and $W$ decides which term is which: $\mathcal L_W\widehat I=0$ gives a closed form and an integral depending only on the homology class of the brane, $\mathcal L_W\widehat I=c\,\widehat I$ gives, for a brane bounding a region, $c$ times the volume of that region, and $\mathcal X$ is in neither class, since $\mathcal L_{\mathcal X}\widehat I=\dd_\Sigma\beta$, which is why $\beta$ gives \eqref{eq:NG}.

In worldvolume variables, for a timelike brane $z=z(x)$ with the momentum eliminated as in \eqref{eq:NG} and induced metric $(L/z)^2(\eta_{ij}+\partial_iz\partial_jz)$, on the positive-tension branch with $T_{\rm end}>0$ and signed charge $q_{\rm end}$,
\begin{equation}\label{eq:brane-end-action}
 S_{\rm end}=-\int\dd^{d-1}x\,z^{1-d}\left[T_{\rm end}\mu L^{d-1}\sqrt{1+\eta^{ij}\partial_i z\partial_j z}
             +\frac{q_{\rm end}\gamma_0 L^d}{d-1}\right],
\end{equation}
which is the action of a brane at the end of the universe in a fixed AdS background \cite{BergshoeffDuffPopeSezgin1987}. The first term is proportional to the area of the brane. The second is its coupling to the potential \eqref{eq:brane-AdS-potential}. At the critical charge
\begin{equation}\label{eq:brane-critical-end}
 q_{\rm end}=-\frac{(d-1)T_{\rm end}\mu}{\gamma_0 L}
\end{equation}
the static potential cancels and any plane $z=z_0$, $z_0>0$, is a solution. The remaining integrand is proportional to $z^{1-d}(\sqrt{1+(\partial z)^2}-1)$. For $d>3$ let $\varphi=z^{-(d-3)/2}$. In terms of this field the two-derivative part of \eqref{eq:brane-end-action} is
\begin{equation}\label{eq:brane-scalar}
 S_{\rm end}^{(2\,\mathrm{der})}=-\frac{2T_{\rm end}\mu L^{d-1}}{(d-3)^2}
       \int\dd^{d-1}x\,\eta^{ij}\partial_i\varphi\partial_j\varphi ,
\end{equation}
whereas for $d=3$ the kinetic term is proportional to $(\partial\log z)^2$. Thus, in the linear approximation, the transverse fluctuation of the brane about $z=z_0$ is a free massless scalar. The full action \eqref{eq:brane-end-action} contains higher powers of $(\partial z)^2$.

For $d>3$ the field $\varphi$ has the weight $(d-3)/2$ of a free conformal scalar in $d-1$ dimensions under the AdS dilatation $x\mapsto sx$, $z\mapsto sz$. This dilatation also changes the position $z_0$ of the unperturbed brane.

Recall the one-to-one correspondence between massless Fronsdal gauge fields in AdS and conserved bilinear currents of a free massless complex scalar on the boundary~\cite{giombi2016,flatofronsdal1978}. The boundary value of each field couples to the current of the same spin built from the scalar singleton and its complex conjugate~\cite[Sec.~13.2, Eqs.~(504)--(505) of the arXiv version]{segal2002conformal}.

Our construction suggests a geometric origin for this correspondence. The same integral \eqref{eq:brane} that couples the brane to the Fronsdal fields supplies the area term in the nonlinear action \eqref{eq:brane-end-action}. At the critical charge, linearizing this action about a planar brane gives the free massless scalar of \eqref{eq:brane-scalar}. It remains to establish whether the transverse mode of the brane describes a singleton in a suitable boundary limit.

There is a difficulty with odd spins. Interchanging the two scalar arguments of a spin-$s$ current gives a factor $(-1)^s$. Since $\varphi$ is real, it gives rise only to even-spin currents, although the brane action \eqref{eq:brane} also contains couplings to fields of odd spin. For a complex scalar the odd-spin currents are antisymmetric bilinears in its real and imaginary parts.

One might therefore try to identify these two parts with the transverse fluctuations of two branes. The charges in \eqref{eq:brane-charges} are opposite, whereas for positive tensions in a single Poincar\'e patch the critical charge has a definite sign. Thus at most one of the two branes can be critical. How to obtain a complex singleton from the brane dynamics remains an open question.

\section{AdS/CFT}\label{sec:ads-cft}
Having constructed the bulk action one may be interested in what action it induces on the boundary in the holographic framework.  
In the classical limit of AdS/CFT~\cite{maldacena1998ads,gubser1998correlators,witten1998holography}, the bulk action evaluated on a solution of the Dirichlet problem generates boundary correlators. For higher spins, Klebanov and Polyakov~\cite{klebanov2002vector} conjectured that the critical $O(N)$ vector model is dual to a theory of massless fields of even spins in AdS.

Technically, we are interested in the coefficient of the logarithmically divergent term in the action evaluated on solutions of the Dirichlet problem. Following a remark by Tseytlin~\cite{tseytlin2002limits}, we argued in~\cite{segal2002conformal} that for free massless fields this coefficient is the quadratic conformal higher-spin action. This was computed, in particular, by Metsaev~\cite{metsaev2010shadow} and by Joung and Mourad~\cite{joung2012boundary}. 

We also conjectured in~\cite{segal2002conformal} that the same prescription gives the full nonlinear conformal higher-spin action. We can now test this conjecture using the action \eqref{eq:originalaction}. We take the bulk dimension $d$ odd, with $d-1>2$.

The Fefferman--Graham expansion~\cite{fefferman1985invariants} provides a natural way to extract the logarithmically divergent term from the on-shell bulk action. In Einstein gravity its coefficient defines a Weyl-invariant action for the metric on the even-dimensional boundary~\cite{henningson1998weyl,deharo2001holographic}. For higher spins, Bekaert and Grigoriev~\cite{bekaertgrigoriev2013boundary} showed that the expansion of a free Fronsdal field near the boundary requires logarithmic terms unless its boundary value satisfies the Fradkin--Tseytlin equations~\cite{segal2002conformal,fradkintseytlin1985conformal}. Bekaert, Grigoriev and Skvortsov~\cite{bekaertgrigorievskvortsov2018fg} extended the Fefferman--Graham construction to higher spins and recovered the gauge symmetries of conformal higher-spin theory~\cite{segal2002conformal} on the boundary.

\paragraph{The on-shell action.}
Let us first recall the calculation for Einstein gravity. The Fefferman--Graham expansion applies to both Euclidean and Lorentzian AdS. We work in Euclidean AdS and write the bulk metric $g_{\rm bulk}$ in the form
\begin{equation}\label{ads:metric}
 \dd s^2=\frac{L^2}{z^2}\big[\dd z^2+g_{ij}(z,x)\,\dd x^i\dd x^j\big],\qquad i,j=1,\ldots,d-1 ,
\end{equation}
where $L$ is the AdS radius. With $\Lambda=-1/L^2$ the cosmological constant in the Einstein action is $\Lambda_{\rm E}=(d-1)(d-2)\Lambda/2$. The trace of the Einstein equation gives $R=d(d-1)\Lambda$. Thus, disregarding the overall coefficient, the bulk action on solutions is
\begin{equation}\label{ads:einstein}
 \int_{z>\epsilon}\dd^d x\,\sqrt{\det g_{\rm bulk}}\,(R-2\Lambda_{\rm E})
 =2(d-1)\Lambda L^d\int_\epsilon\frac{\dd z}{z^d}\int\dd^{d-1}x\,\sqrt{\det g(z,x)} .
\end{equation}
We need only expand the volume element. Let $[z^m]$ denote the coefficient of $z^m$ without a factor of $\log(z/L)$. The coefficient of $\log(L/\epsilon)$ is then
\begin{equation}\label{ads:einstein-log}
 S_{{\rm E},\log}=2(d-1)\Lambda L^d\int\dd^{d-1}x\,[z^{d-1}]\sqrt{\det g(z,x)} .
\end{equation}
Indeed, precisely this term multiplies $\dd z/z$ in \eqref{ads:einstein}. Henningson and Skenderis~\cite{henningson1998weyl} showed that evaluating \eqref{ads:einstein-log} on solutions of the Einstein equations gives, up to normalization, the integrated Weyl anomaly of the boundary theory. For a four-dimensional boundary, the result is proportional to the integral of $R_{ij}R^{ij}-\tfrac13 R^2$ computed with the boundary metric $g_{ij}(0,x)$. This is the action of Weyl gravity up to the Euler term.

In applying the Fefferman--Graham construction to our theory, we could take the spacetime projection of the brane $\mathscr B\subset\Sigma$ introduced in Section~\ref{sec:probe} as a dynamical boundary. The same canonical geometry would then describe the bulk fields, the boundary, and their interaction. It remains to determine whether the brane action \eqref{eq:brane} supplies the boundary term needed for a well-posed variational principle.

In our case it is the scalar curvature $\mathsf R_\Sigma$ of the reduced Jacobi curve that is constant on solutions. Substituting $\mathsf R_\Sigma=\lambda_\delta$ from \eqref{eq:nonlinear-omega} into \eqref{eq:reducedaction} and adding the two volume terms of \eqref{eq:originalaction}, we find
\begin{equation}\label{ads:volume}
 S_{\rm sol}=\frac{\lambda_\delta}{3}\int\dd\Gamma\,\delta(H)\gamma
             +\lambda_\theta\int\dd\Gamma\,\theta(-H) .
\end{equation}
Here $S_{\rm sol}$ denotes the bulk action with the cutoff $z>\epsilon$. For a bounded region $H<0$ in each momentum space, the integral of $\delta^a(p_a\theta(-H))=d\,\theta(-H)-\delta(H)NH$ over all momenta vanishes. Hence
\begin{equation}\label{ads:surface}
 S_{\rm sol}=\int\dd\Gamma\,\delta(H)
 \left(\frac{\lambda_\delta}{3}\gamma+\frac{\lambda_\theta}{d}NH\right).
\end{equation}

Expand about the AdS vacuum \eqref{eq:vacuum-main} in the Poincar\'e patch. At fixed $x$, we introduce spherical coordinates for the rescaled variables $zp_a/L$ by writing $zp_a/L=\mu r u_a$, where $u_a$ is a unit vector, $u^2=1$, and $r$ is the dimensionless radial coordinate. Since $H_0=\mu^2(r^2-1)/2$, the vacuum constraint surface is the unit sphere $r=1$. In each direction $u$, the equation $H(x,(\mu L/z)r u)=0$ determines the perturbed radius $r=1/w(u)$ near $r=1$. In the notation of Appendix~\ref{af:s-surface}, $w(u)$ stands for $w(x,(\mu L/z)u)$. A star denotes evaluation at the perturbed radius. With the notation of \eqref{af:radius} and \eqref{af:norm}, for any function $F$ we have
\begin{equation}\label{ads:scale}
 a=\frac{(NH)_*}{\mu^2},\qquad \hat{\gamma}=\frac{\gamma_*}{a\gamma_0},\qquad
 \int\dd^dp\,\delta(H)F
 =\frac{L^d\mu^{d-2}}{z^d}\int_{S^{d-1}}\dd\Omega\,w^{-d}\frac{F_*}{a} .
\end{equation}
Indeed, $r\partial_r H=NH$, so $\int r^{d-1}\dd r\,\delta(H)F=w^{-d}F_*/(NH)_*$. Using $\mu^2\lambda_\theta=-(d-1)\gamma_0\lambda_\delta/3$ from \eqref{eq:cosmological-main}, we obtain
\begin{equation}\label{ads:solution}
 S_{\rm sol}=
 \frac{\lambda_\delta\gamma_0 L^d\mu^{d-2}}{3}
 \int_\epsilon\frac{\dd z}{z^d}\int\dd^{d-1}x\int_{S^{d-1}}\dd\Omega\,
 w^{-d}\left(\hat{\gamma}-\frac{d-1}{d}\right).
\end{equation}
Comparing \eqref{ads:solution} with \eqref{ads:einstein}, we see that the effective volume element which replaces $\sqrt{\det g(z,x)}$ is
\begin{equation}\label{ads:log}
 \mathcal V(z,x)=\int_{S^{d-1}}\dd\Omega\,w^{-d}\left(\hat{\gamma}-\frac{d-1}{d}\right) .
\end{equation}
We need the coefficient $[z^{d-1}]\mathcal V(z,x)$. The function $w$ describes the constraint surface, while $\hat{\gamma}$ also depends on the Lagrangian distribution through $I$. In particular, the response of the distribution involves the integration constants $C^{ab}$ of \eqref{eq:mini-free}. We assume that the boundary conditions fix these constants without introducing independent sources.

\paragraph{The vertices.}
We can determine the form of the local vertices by power counting without solving the nonlinear equations for $H$ and $I$. For a flat boundary, let us first find the leading power of $z$ for a field of spin $s$.

Take the branch with vanishing current in \eqref{eq:linear-eq-all}. For a tangential, transverse and traceless solution of the spin-$s$ Fronsdal equation we have $Ah_s=Th_s=0$. In the orthonormal frame
\begin{equation}\label{ads:laplace}
 L^2\Box h_s=\big[(z\partial_z)^2-(d-1)z\partial_z+z^2\partial_i\partial_i-s\big]h_s .
\end{equation}
The last term comes from the connection acting on the $s$ tangential indices. It cancels the term $-\Lambda s$ in \eqref{eq:fronsdal-action}, leaving
\begin{equation}\label{ads:indicial}
 \big[(z\partial_z+s-2)(z\partial_z-d-s+3)+z^2\partial_i\partial_i\big]h_s=0 .
\end{equation}
The homogeneous equation \eqref{ads:indicial} has two characteristic exponents, $2-s$ and $d+s-3$. In the Dirichlet problem we prescribe the coefficient of $z^{2-s}$ in the expansion of $h_s$ near $z=0$~\cite{joung2012boundary,metsaev1999lightcone}. We denote this boundary field by $\varphi_s$, with components $\varphi^{i(s)}(x)$. When the two exponents coincide, $\varphi_s$ is the coefficient of $z^{2-s}\log(z/L)$. In the boundary theory $\varphi_s$ serves as an external source for the corresponding operator, which for $s\geq1$ is the conserved current of spin $s$. Since $2-s<0$ for $s>2$, we expand in the boundary fields before taking the limit $z\to0$.

Consider a local term in $\mathcal V$ containing $n$ fields of spins $s_1,\ldots,s_n$, with $k_\alpha$ derivatives acting on the $\alpha$th field. In the orthonormal frame a boundary derivative enters as $z\partial_i/L$, whereas $z\partial_z$ preserves the power of $z$. The same counting follows from the AdS isometry $(z,x)\mapsto(bz,bx)$, under which $\varphi_s(x)\mapsto b^{s-2}\varphi_s(x/b)$. To obtain the coefficient of $(\partial^{k_1}\varphi_{s_1})\cdots(\partial^{k_n}\varphi_{s_n})$ in the action \eqref{ads:solution}, we integrate its coefficient in $\mathcal V(z,x)$ over $z$ with the measure $\dd z/z^d$. For a term without explicit logarithms, the integrand of this radial integral is proportional to
\begin{equation}\label{ads:weight}
 \frac{\dd z}{z^d}\prod_{\alpha=1}^n z^{2-s_\alpha+k_\alpha}
 =\frac{\dd z}{z}\,z^{\,\sum_\alpha k_\alpha+2n-\sum_\alpha s_\alpha-(d-1)} .
\end{equation}
The exponent on the right must vanish for the integral to give a logarithm. Denoting the total number of derivatives by $N_{\partial}$, we obtain the general local vertex
\begin{equation}\label{ads:vertex}
 S^{\log}_{s_1\ldots s_n}=
 \sum_{\substack{k_1+\cdots+k_n=N_{\partial}\\ k_\alpha\geq0}}\ \sum_c
 A^c_{k_1\ldots k_n}\int\dd^{d-1}x\,
 \big[(\partial^{k_1}\varphi_{s_1})\cdots(\partial^{k_n}\varphi_{s_n})\big]_c ,
\end{equation}
where $\partial^k\varphi_s$ denotes the tensor of $k$ derivatives of $\varphi_s$, $c$ labels the contractions of all indices with the flat boundary metric, and
\begin{equation}\label{ads:count}
 N_{\partial}=d-1-2n+\sum_{\alpha=1}^n s_\alpha .
\end{equation}
This also explains why $d$ must be odd. The number of indices to be contracted is $N_{\partial}+\sum_\alpha s_\alpha=d-1-2n+2\sum_\alpha s_\alpha$. For even $d$ it is odd, so no local parity-even vertex of this kind can contribute to the logarithm.

\paragraph{Comparison with conformal higher-spin theory.}
Let $\pi_i$ be the boundary momenta. In~\cite{segal2002conformal} the action is the quantized phase space volume, with $\widehat H_{\partial}$ the Weyl quantization of $H_{\partial}$,
\begin{equation}\label{ads:quantum}
 H_{\partial}=D-\pi^2+e\sum_{s\geq0}\varphi^{i(s)}(x)\pi_{i_1}\cdots\pi_{i_s},
 \qquad S_{\rm CHS}=\lim_{D\to0^+}\operatorname{Tr}\theta(\widehat H_{\partial}) .
\end{equation}
The positive constant $D$ is taken to zero after expanding in $e$, which counts the fields. The expansion of the trace in~\cite[Sec.~8.1, Eq.~(298) of the arXiv version]{segal2002conformal} takes the schematic form
\begin{equation}\label{ads:chs-vertex}
 (2\pi\hbar)^{d-1}S_{\rm CHS}\sim
 \sum_{n\geq 0}e^n\sum_{s_1,\ldots,s_n}
 \int\dd^{d-1}x\,
 (\hbar\partial)^{d-1-2n+\sum_\alpha s_\alpha}
 \varphi_{s_1}\cdots\varphi_{s_n} .
\end{equation}
Here $(\hbar\partial)^{N_{\partial}}$ indicates a total of $N_{\partial}$ derivatives distributed among the fields. For fixed spins, writing out the contractions gives \eqref{ads:vertex} with $A^c_{k_1\ldots k_n}$ replaced by $e^n\hbar^{N_{\partial}}A^{c,\rm CHS}_{k_1\ldots k_n}$.

We can see directly why the two prescriptions select the same derivative orders. Rescale $\pi_i=\sqrt D\,v_i$ in the phase space trace and use $\theta(\widehat H_{\partial})=\theta(\widehat H_{\partial}/D)$ for $D>0$. The measure supplies $D^{(d-1)/2}$ and each field in $H_{\partial}/D$ supplies $D^{s_\alpha/2-1}$. Each $x$-derivative in the Weyl product is paired with a momentum derivative, which supplies $D^{-1/2}$, and carries one power of $\hbar$. The resulting factor is
\begin{equation}\label{ads:trace-count}
 D^{(d-1)/2}\prod_{\alpha=1}^n D^{(s_\alpha-2-k_\alpha)/2}
 =D^{\,\frac12(d-1-2n+\sum_\alpha s_\alpha-\sum_\alpha k_\alpha)} .
\end{equation}
For even $d-1$ the momentum integrals reduce to $D$-derivatives of polynomials~\cite[Sec.~5.4]{segal2002conformal}, since the integral of $(\pi^2)^r$ over $\pi^2<D$ is proportional to $D^{(d-1)/2+r}$ for integer $r\geq0$. Hence negative powers have zero coefficients and only the constant term survives as $D\to0^+$.

The exponent of $D$ in \eqref{ads:trace-count} is minus one half of the exponent of $z$ in \eqref{ads:weight}. Thus for any choice of spins the two prescriptions agree exactly at the level of power counting.

Conformal invariance already implies this agreement. Each source has dimension $2-s$ and the Lagrangian has dimension $d-1$. Equation~\eqref{ads:weight} shows how this result comes about in the radial integral. To identify the vertices one still has to compare the coefficients of the various contractions.

We can test the conjecture by carrying out the Fefferman--Graham expansion for $H$ and $I$ and comparing the full logarithmic term, including the boundary terms required by the Dirichlet problem, with \eqref{ads:quantum}. If the two expressions agree, a single coefficient in the radial expansion of the classical action in $d$ dimensions would reproduce the full conformal higher-spin action in $d-1$ dimensions, including the classical phase space volume and its quantum corrections to all orders in $\hbar$.
Ultimately, it would be interesting to see whether the full quantum geometry underlying the boundary dynamics arises from a purely classical description of the bulk. If so, this would give a concrete mechanism by which a quantum theory can emerge from a classical one and might shed light on the origin of quantization itself.

\section{Conclusion}\label{sec:conclusion}
We have constructed a nonlinear action on the phase space of a relativistic particle. It is invariant under canonical and hyper-Weyl transformations. Its quadratic expansion about flat and constant-curvature vacua contains the Fronsdal actions for all integer spins.

Our starting point was the free generating action. Its first field describes a displacement of the constraint surface. The spin-two sector suggested a geometric interpretation of the second field. Under a diffeomorphism, its variation contains the divergence of the gauge parameter, just as the variation of the volume element does. This led us to introduce a differential form on phase space and to identify the second field with a fluctuation of its magnitude.

We constructed the nonlinear action directly from the natural invariants of the Hamiltonian transport of this form. We then expressed the curvature term as an integral of the trace of the reduced Jacobi curvature. This representation simplifies the variation of the action. In the purely metric case, the curvature term reduces to the Einstein action.

The quadratic action splits into two separately gauge-invariant terms. The first is precisely the free generating action from which we started. In more than two spacetime dimensions, it gives a sum of Fronsdal actions with positive coefficients independent of the background curvature. The second term couples the displacement of the constraint surface to fluctuations of the Lagrangian distribution.

To determine how this coupling affects the Fronsdal equations, we solved the linearized equation for the distribution along each Hamiltonian trajectory. The displacement of the constraint surface contributes to the source in two ways, directly and through the change it induces in the distribution. We found that these two contributions cancel exactly. The free action describes the dynamics of Fronsdal fields sourced by free conserved currents of three types. Thus the Fronsdal equations remain local and reduce to the free equations when these currents vanish.

The main next step would be to study the higher-spin interactions generated by the action and to assess the consistency of the full nonlinear theory.

\section*{Author's Note}
\addcontentsline{toc}{section}{Author's Note}
 The author made extensive use of ChatGPT (OpenAI) and Claude (Anthropic) in writing parts of the manuscript and developing some of the proofs. Their assistance was especially valuable in deriving the quadratic action, both from the field equations (Section~\ref{sec:quadratic}) and by direct expansion of the nonlinear action (Appendix~\ref{app:frame}). This work included the calculation of the linearized reduced Jacobi curvature (Appendix~\ref{app:lincurv}) and the proof of gauge invariance of $S_{\rm extra}$ (Appendix~\ref{app:extra-inv}). This paper builds on ideas the author developed before the advent of Large Language Models. The author is responsible for the entire content of the paper.

\appendix
\numberwithin{equation}{section}

\section{Gauge variation of the Fronsdal action on a general background}\label{app:fronsdal-min-variation}
We vary $h_s$ in \eqref{eq:fronsdal-action} at fixed background metric $g$ and fixed $\Lambda$. First consider $S_s^{\min}$, the contribution from the derivative part $\mathcal F_{\min}=\Box-BA+\tfrac12B^2T$ of $\mathcal F_s$ in \eqref{eq:fronsdal-action}. For $s\geq1$ the field satisfies $T^2h_s=0$ and its variation is $\delta_\epsilon h_s=B\epsilon$, where $T\epsilon=0$. We use $[\nabla_b,\nabla_c]v^m=R^m{}_{n bc}v^n$ and $R_{bc}=R^a{}_{b ac}$ for the Ricci tensor. On a polynomial in the covector components $p_n$, with $\delta^n=\partial/\partial p_n$, the commutator acts on each tensor index. Its action is the contraction of the Riemann tensor with the generators of rotations in momentum space,
\begin{equation}\label{eq:min-curvature-action}
 \mathcal R_{bc}=[\nabla_b,\nabla_c]
 =p_mR^m{}_{n bc}\,\delta^n
 =\tfrac12R_{mn bc}(p^m\delta^n-p^n\delta^m).
\end{equation}
Since $[T,B]=2A$ and $T\epsilon=0$, we have $TB\epsilon=2A\epsilon$. Substitution into the Fronsdal operator gives $\mathcal F_{\min}B\epsilon=([\Box,B]-B([A,B]-\Box))\epsilon$. The second commutator gives $([A,B]-\Box)\epsilon=p^b\delta^a(\mathcal R_{ab}\epsilon)$. In the first commutator the curvature acts also on the covector index of $\nabla_a\epsilon$, giving the Ricci term below. With vanishing boundary terms the quadratic form is symmetric on doubly traceless fields. Its two variations therefore give
\begin{equation}\label{eq:min-curvature-variation}
\begin{aligned}
 \delta_\epsilon S_s^{\min}
 =\int\dd^dx\sqrt{|g|}\,\Big\langle&
 (1-\tfrac14p^2T)h_s,\;
 p^b\big[R_b{}^c\nabla_c\epsilon+2\mathcal R^a{}_b\nabla_a\epsilon
               +(\nabla^a\mathcal R_{ab})\epsilon\big]\\
 &{}-p^k\nabla_k\big[p^b\delta^a(\mathcal R_{ab}\epsilon)\big]\Big\rangle_s .
\end{aligned}
\end{equation}
The momentum derivative in the last term acts on both $p_m$ in \eqref{eq:min-curvature-action} and $\epsilon$. Its action on $p_m$ produces a second Ricci contraction,
\begin{equation}\label{eq:min-curvature-trace}
 \delta^a(\mathcal R_{ab}\epsilon)
 =R_{nb}\delta^n\epsilon+p_mR^m{}_{n ab}\,\delta^a\delta^n\epsilon .
\end{equation}
Substituting \eqref{eq:min-curvature-trace} into \eqref{eq:min-curvature-variation} and applying the product rule gives the component expansion
\begin{equation}\label{eq:min-curvature-expanded}
\begin{aligned}
 \delta_\epsilon S_s^{\min}
 ={}&\int\dd^dx\sqrt{|g|}\,\Big\langle(1-\tfrac14p^2T)h_s,\;p^b\Big[
 R_b{}^c\nabla_c\epsilon
 +2p_mR^m{}_{n ab}\,\delta^n\nabla^a\epsilon\\
 &\quad +p_m(\nabla^aR^m{}_{n ab})\,\delta^n\epsilon
 -p^k(\nabla_kR_{nb})\,\delta^n\epsilon
 -p^kR_{nb}\,\delta^n\nabla_k\epsilon\\
 &\quad -p^kp_m(\nabla_kR^m{}_{n ab})\,\delta^a\delta^n\epsilon
 -p^kp_mR^m{}_{n ab}\,\delta^a\delta^n\nabla_k\epsilon
 \Big]\Big\rangle_s .
\end{aligned}
\end{equation}
To simplify the integral, return to \eqref{eq:min-curvature-variation}. Since $\mathcal R_{ab}(p^b)=p^b R_{ab}$, the Ricci term is included when $\mathcal R_{ab}$ acts on the product $p^b\nabla^a\epsilon$. The product rule gives
\begin{equation}\label{eq:min-curvature-grouped}
 \mathcal F_{\min}B\epsilon
 =\mathcal R_{ab}(p^b\nabla^a\epsilon)
  +p^b(\nabla^a-B\delta^a)(\mathcal R_{ab}\epsilon).
\end{equation}
We now vary the term proportional to $\Lambda$ in \eqref{eq:fronsdal-action}. Write $c_s=(s-2)(s+d-3)-s$. The operator $c_s+p^2T$ is self-adjoint in the rank-$s$ pairing and commutes with $1-\tfrac14p^2T$. Varying the two fields therefore gives equal contributions. With $TB\epsilon=2A\epsilon$, their sum is
\begin{equation}\label{eq:fronsdal-lambda-variation}
 \delta_\epsilon(S_s-S_s^{\min})
 =\Lambda\int\dd^dx\sqrt{|g|}\,
 \big\langle\bar h_s,(c_s B+2p^2A)\epsilon\big\rangle_s .
\end{equation}
To identify the part of \eqref{eq:min-curvature-grouped} canceled by this term, insert the constant-curvature tensor $\Lambda(g_{ma}g_{nb}-g_{mb}g_{na})$ into \eqref{eq:min-curvature-action}. It gives $\mathcal R^{(\Lambda)}_{ab}=\Lambda(p_a\delta_b-p_b\delta_a)$, where $\delta_a=g_{ab}\delta^b$. This operator is covariantly constant for every $g$ by metric compatibility. Write $r=s-1$ for the degree of $\epsilon$ in $p$. Using $p_a\delta^a\epsilon=r\epsilon$ gives
\begin{equation}\label{eq:fronsdal-lambda-contractions}
 \mathcal R^{(\Lambda)}_{ab}(p^b)=(d-1)\Lambda p_a,\qquad
 p^b\mathcal R^{(\Lambda)}_{ab}\epsilon=\Lambda(rp_a\epsilon-p^2\delta_a\epsilon).
\end{equation}
Contracting the second identity with $\delta^a$, and using antisymmetry in $a,b$ and $T\epsilon=0$, gives
\begin{equation}\label{eq:fronsdal-lambda-trace}
 p^b\delta^a(\mathcal R^{(\Lambda)}_{ab}\epsilon)
 =\delta^a(p^b\mathcal R^{(\Lambda)}_{ab}\epsilon)
 =\Lambda\big[r(d+r)-2r\big]\epsilon .
\end{equation}
In \eqref{eq:min-curvature-grouped} the term in which $\mathcal R^{(\Lambda)}_{ab}$ acts on $p^b$ gives $(d-1)\Lambda B\epsilon$. The two terms in which $\nabla^a$ acts on $\epsilon$ give $2\Lambda(rB-p^2A)\epsilon$. The remaining term is $-B$ applied to \eqref{eq:fronsdal-lambda-trace}. Their sum is
\begin{equation}\label{eq:fronsdal-lambda-cancellation}
 \Lambda\big[(d-1+2r-r(r+d-2))B-2p^2A\big]\epsilon
 =-\Lambda(c_sB+2p^2A)\epsilon .
\end{equation}
This cancels the operator in \eqref{eq:fronsdal-lambda-variation}. Since the right-hand side of \eqref{eq:min-curvature-grouped} is linear in $\mathcal R_{ab}$, the full $\mathcal F_s B\epsilon$ is given by that expression with $\widehat{\mathcal R}_{ab}=\mathcal R_{ab}-\mathcal R^{(\Lambda)}_{ab}$ in both terms. Its first term gives the first pairing in \eqref{eq:min-curvature-full}. For the second, the normalization of the rank-$s$ contraction gives
\begin{equation}\label{eq:min-curvature-adjoint}
 \langle\bar h_s,p^b v_{s-1}\rangle_s
 =\frac1s\langle\delta^b\bar h_s,v_{s-1}\rangle_{s-1}
\end{equation}
for any polynomial $v_{s-1}$ of degree $s-1$. Under the spacetime integral, $\nabla^a$ has adjoint $-\nabla^a$. The adjoint of $B\delta^a=p^c\delta^a\nabla_c$ is $-p^a A$, since the adjoint of $p^c\delta^a$ on tensors of a fixed rank is $p^a\delta^c$. Thus transferring $\nabla^a-B\delta^a$ to $\delta^b\bar h_s$ gives the second pairing in \eqref{eq:min-curvature-full}. No spacetime derivative acts on the curvature in the resulting integral.

For $s=1$, $\widehat{\mathcal R}_{ab}\epsilon=0$ and the first pairing in \eqref{eq:min-curvature-full} reduces to $h^b[R_{ba}-(d-1)\Lambda g_{ba}]\nabla^a\epsilon$. This is the variation density of \eqref{eq:fronsdal-action} continued to a general metric at fixed $\Lambda$. In the Maxwell operator on a general metric the algebraic term is $-R_a{}^b h_b$, which cancels the Ricci contribution for every $g$.

\section{The generating action and the Fronsdal fields}\label{app:generating}
The present appendix is a refinement of the results of \cite{segal2001generating}. It gives a
further way of reaching the Fronsdal fields from the generating formulation, carried out
explicitly in the basis of double-traceless fields and up to the form in which the
generating action is diagonal in spin.

It is about the generating action \eqref{eq:segal-intro}, \eqref{eq:gen-main} alone. It does not use the
distribution sector, the additional functional, or any result of Sections
\ref{sec:quadratic}--\ref{sec:branch}; the only things taken from the main text are the
action itself, the conventions of Section \ref{introduction} for the momentum operators, and
the Fronsdal action \eqref{eq:fronsdal-action} that the final result is compared with.
Everything else is built here.

The purpose is to carry the passage from the two generating fields to the individual
Fronsdal fields through to the end. Four things are done in turn. The algebraic part of the
gauge freedom is fixed so that the double-traceless Fronsdal field becomes one of the two
generating fields; the fixing is shown to be reachable from any configuration and to leave
no algebraic freedom behind. The two generating field equations then become, at each spin,
the Fronsdal equation of that spin. The two data carried by the action on the constraint
surface are shown to be in one-to-one correspondence with the tower of double-traceless
fields, so that nothing of it is lost. Finally the action itself is evaluated rank by rank:
it is diagonal in spin, and the coefficient of each Fronsdal action is obtained in
closed form.

\subsection{The formulation}\label{app:gen-setup}
The fields are two polynomials in the momenta, of arbitrary finite degree and with smooth
coefficients on the base, on the phase space of the massive particle,
\begin{equation}\label{eq:gen-fields}
 h_{1}(x,p)=\sum_{k\geq0}h_{1}^{m(k)}(x)\,p_{m_1}\cdots p_{m_k},
\end{equation}
and likewise for $h_2$, the coefficients being symmetric tensor fields on a background of
constant curvature $R_{abcd}=\Lambda(g_{ac}g_{bd}-g_{ad}g_{bc})$, with compact support in $x$.
For such fields the sum over spins is finite. An extension to infinitely many nonzero spins
requires conditions that justify termwise differentiation and integration. The momentum operators are
those of Section \ref{introduction},
\begin{equation}\label{eq:gen-ops}
 A=\delta^m\nabla_m,\; B=p^m\nabla_m,\; T=g_{mn}\delta^m\delta^n,\;
 N=p_m\delta^m,\; \Box=g^{mn}\nabla_m\nabla_n,\; \delta^m=\frac{\partial}{\partial p_m},
\end{equation}
with $\nabla_m$ of \eqref{eq:p2-38} acting on the coefficient tensors. The curvature enters
only through $[\nabla_m,\nabla_n]F=\Lambda(p_m\delta_n-p_n\delta_m)F$, and the relations used
below are
\begin{equation}\label{eq:gen-comm}
 [A,B]=\Box+\Lambda\big[N(N+d-2)-p^2T\big],\;
 [T,B]=2A,\; [T,p^2]=4N+2d,\; [T,A]=0 .
\end{equation}
The relations of \eqref{eq:gen-comm} give $[T,\Box]=0$: by the Jacobi identity $[T,[A,B]]=[A,[T,B]]=2[A,A]=0$, while
$[T,N(N+d-2)-p^2T]=0$ by direct substitution.

The constraint function and its surface are
\begin{equation}\label{eq:gen-H0}
 H_0=\tfrac12\big(p^2-\mu^2\big),\qquad \Sigma=\{H_0=0\},
\end{equation}
and the gauge transformations are \eqref{eq:segal-gauge-intro} and \eqref{eq:p2-48},
\begin{equation}\label{eq:gen-gauge}
 \delta h_1=B\epsilon+2H_0a,\qquad \delta h_2=A\epsilon+2a+2H_0c,
\end{equation}
with $\epsilon,a,c$ polynomials in the momenta of compact support in $x$, the same class as
the fields. The operators $A$ and $B$ differentiate the parameter $\epsilon$; $a$ and $c$
enter without derivatives, and act on the coefficient tensors by multiplication and traces
alone. We call them the algebraic parameters. The combination
\begin{equation}\label{eq:gen-tilde}
 \widetilde h=h_1-H_0h_2
\end{equation}
satisfies $\delta_a\widetilde h=2H_0a-H_0\,(2a)=0$ identically, and
$\delta_c\widetilde h=-2H_0^2c$. The action is \eqref{eq:segal-intro}, \eqref{eq:gen-main},
\begin{equation}\label{eq:gen-action}
 S_0=-\tfrac12\Sigp\widetilde h\,\mathcal O\widetilde h,\qquad
 \mathcal O=L_{11}+H_0L_{21},\qquad
 \Sigp=\int\dd\Gamma\,\delta'(H_0),
\end{equation}
where $\dd\Gamma=\dd^dx\,\dd^dp$ is the phase-space measure and $\delta'$ the derivative of
the delta function. Here $L_{11},L_{21}$ are those of \eqref{eq:p2-54}, \eqref{eq:p2-55} and
$L_{12},L_{22}$ those of \eqref{eq:Lops}:
\begin{equation}\label{eq:gen-Lops}
 \begin{gathered}
 L_{11}=AB-2BA-2\Lambda(2N+d-3),\qquad L_{12}=B^2+4\Lambda p^2,\\
 L_{21}=A^2+4\Lambda T,\qquad L_{22}=BA-2AB-2\Lambda(2N+d+3).
 \end{gathered}
\end{equation}
The theory is Euclidean, so $\Sigma$ is a sphere bundle: at each
point of the base, $p^2=\mu^2$ is a sphere in the momentum space. The invariance of the action under
\eqref{eq:gen-gauge} is recorded in Section \ref{sec:two-functionals}; the two operator facts it
rests on are established next.

The first is the pair of identities $L_{11}B+L_{12}A=L_{21}B+L_{22}A=0$. They are the one place
where the curvature enters beyond \eqref{eq:gen-comm}.
Write $K=[A,B]$. What is needed in addition is the commutator of $\Box$ with $B$. To get it,
commute $\nabla_n$ through the two derivatives of $\Box$. Each commutation contributes the
curvature acting on the momenta; the second contributes in addition its action on the covector
index of $\nabla_mF$, which is the Ricci contraction. Since the curvature is parallel,
\begin{equation}\label{eq:gen-box-gradient}
 \begin{aligned}
 [\Box,\nabla_n]F
 &=\nabla^m\big([\nabla_m,\nabla_n]F\big)+[\nabla^m,\nabla_n]\nabla_mF\\
 &=(d-1)\Lambda\nabla_nF+2\Lambda\big(p^m\delta_n-p_n\delta^m\big)\nabla_mF .
 \end{aligned}
\end{equation}
Contracting with $p^n$ and using $BN=(N-1)B$,
\begin{equation}\label{eq:gen-boxB}
 [\Box,B]=\Lambda\big[(2N+d-3)B-2p^2A\big].
\end{equation}
With $[N,B]=B$ and $[p^2,B]=0$ this gives $[K,B]=2\Lambda[(2N+d-3)B-2p^2A]$, while expanding
the operators of \eqref{eq:gen-Lops} gives
$L_{11}B+L_{12}A=[K,B]-2\Lambda(2N+d-3)B+4\Lambda p^2A$. The two agree, so the first identity
holds. Taking the commutator with $T$ and using $[T,B]=2A$, $[T,A]=0$ and $[T,K]=0$ carries the
first identity into $-2(L_{21}B+L_{22}A)$, which gives the second.

The second is the symmetry of the weighted operator, which rests on the same commutators. For $\dd\Gamma$ with
vanishing boundary fluxes the adjoints are $A^\dagger=A$, $B^\dagger=-B$, $T^\dagger=T$ and
$N^\dagger=-N-d$, so that $L_{11}^\dagger=-L_{22}$ and $L_{21}^\dagger=L_{21}$: the operator
by itself is not symmetric. What is symmetric is the operator together with its weight.
From $[B,H_0]=0$, $[A,H_0]=B$, $[N,H_0]=p^2$ and $[T,H_0]=2N+d$,
\begin{equation}\label{eq:gen-LH0}
 [L_{11},H_0]=[L_{22},H_0]=-L_{12},\qquad [L_{12},H_0]=0,\qquad
 [L_{21},H_0]=-(L_{11}+L_{22}),
\end{equation}
and writing $\delta_j=\delta^{(j)}(H_0)$ these give
$L_{22}\delta_1=\delta_1L_{22}-\delta_2L_{12}$ and
$L_{21}\delta_0=\delta_0L_{21}-\delta_1(L_{11}+L_{22})+\delta_2L_{12}$, the coefficient of
$\delta_2$ in the second being $\tfrac12[[L_{21},H_0],H_0]=L_{12}$. Since $H_0\delta_1=-\delta_0$,
the weighted operator is $\delta_1\mathcal O=\delta_1L_{11}-\delta_0L_{21}$, and the two terms
in $\delta_2$ cancel in
\begin{equation}\label{eq:gen-symm}
 (\delta_1\mathcal O)^\dagger=-L_{22}\delta_1-L_{21}\delta_0
 =\delta_1L_{11}-\delta_0L_{21}=\delta_1\mathcal O .
\end{equation}
One factor of \eqref{eq:gen-action} may therefore be varied and the result doubled.

The three invariances follow. For $a$ it is $\delta_a\widetilde h=0$, shown under
\eqref{eq:gen-tilde}. For $\epsilon$ the same substitution leaves
$\delta_\epsilon\widetilde h=(B-H_0A)\epsilon$, and the two identities remove from
$\mathcal O\,\delta_\epsilon\widetilde h$ everything except $-H_0^2L_{21}A\epsilon$, which the weight
annihilates. For $c$, by \eqref{eq:gen-symm},
$\delta_cS_0=-\Sigp(\mathcal O\widetilde h)\,\delta_c\widetilde h
=2\Sigp H_0^2c\,\mathcal O\widetilde h=0$, again by $\delta'(H_0)H_0^2=0$.

Because $a$ and $c$ are algebraic, they may be fixed by algebraic conditions on the fields,
and that is what is done next.

\subsection{The double-traceless representative}\label{app:gen-rep}
The freedom to be fixed is that of the algebraic parameters $a$ and $c$ of
\eqref{eq:gen-gauge}. To see how they act it is convenient to grade the fields by powers of
the constraint function. Splitting each coefficient tensor into its traceless part and its
traces, and resumming the traces into powers of $p^2$, gives for every polynomial a
decomposition
\begin{equation}\label{eq:gen-expand}
 F=\sum_{l\geq0}F_{(l)}\,H_0^{\,l},\qquad TF_{(l)}=0,
\end{equation}
which is unique once $\mu^2$ is fixed. We call $F_{(0)}$ the traceless part of $F$ and the
remaining terms its traceful part. Multiplication by $H_0$ merely shifts the grading,
\begin{equation}\label{eq:gen-shift}
 \big(H_0F\big)_{(l)}=F_{(l-1)},
\end{equation}
so that in this grading the algebraic transformations of \eqref{eq:gen-gauge} read
\begin{equation}\label{eq:gen-ac-components}
 \delta h_{1(l)}=2a_{(l-1)},\qquad
 \delta h_{2(l)}=2a_{(l)}+2c_{(l-1)},\qquad a_{(-1)}=c_{(-1)}=0 .
\end{equation}
What $a$ and $c$ do, then, is to shift definite powers of $H_0$ in the two fields, and it is
this that makes algebraic gauge conditions on those powers reachable. The same grading shows
that the traceful part of $\epsilon$ can be absorbed into $a$ and $c$: by \eqref{eq:gen-gauge} the
piece $H_0u$ of $\epsilon$ changes the fields by $(H_0Bu,\,Bu+H_0Au)$, which is what the
algebraic parameters $a=\tfrac12Bu$ and $c=\tfrac12Au$ give. So $\epsilon$ may
be taken traceless with no loss of generality~\cite{segal2001generating}; this is assumed
from here on.

Fix the algebraic freedom by the two conditions
\begin{equation}\label{eq:gen-rep-1}
 T^2h_1=0
\end{equation}
and
\begin{equation}\label{eq:gen-rep-2}
 h_2=\tfrac12\,Th_1 .
\end{equation}
Both are exact equalities in the original class of functions, not restrictions to the
constraint surface.

These conditions are reachable, and they leave nothing of $a$ and $c$ behind. Since $T$
lowers the degree in $p^2$ by one, \eqref{eq:gen-rep-1} states that $h_1$ is at most of the
first degree in $p^2$ within the decomposition \eqref{eq:gen-expand}, its rank being
unrestricted apart from being finite,
\begin{equation}\label{eq:gen-rep-solved}
 h_1=\phi+p^2\chi,\qquad T\phi=T\chi=0 ,
\end{equation}
the traceless field $\phi$ and its trace part $\chi$ being the two components of a Fronsdal
field, collected here over all ranks. Adding and subtracting $\mu^2$ in the second term
turns this into the grading
\eqref{eq:gen-expand},
\begin{equation}\label{eq:gen-rep-graded}
 h_{1(0)}=\phi+\mu^2\chi,\qquad h_{1(1)}=2\chi,\qquad h_{1(l)}=0\quad(l\geq2).
\end{equation}
By \eqref{eq:gen-ac-components} the choice $a_{(l-1)}=-\tfrac12h_{1(l)}$ for $l\geq2$
imposes \eqref{eq:gen-rep-graded} and fixes $a_{(l)}$ for every $l\geq1$. Free at this stage
are $a_{(0)}$, which shifts $\chi$ by $a_{(0)}$ and $\phi$ by $-\mu^2a_{(0)}$, so that $\phi+\mu^2\chi$ is unchanged, and the whole of $c$,
which does not act on $h_1$.

For the second condition, $Th_1=T(p^2\chi)=(4N+2d)\chi$, so that $\tfrac12Th_1=(2N+d)\chi$ is
traceless and \eqref{eq:gen-rep-2} reads $h_{2(0)}=(2N+d)\chi$ together with $h_{2(l)}=0$ for
$l\geq1$. The latter are removed by $c_{(l-1)}=-\tfrac12h_{2(l)}$, in which $h_{2(l)}$ is the coefficient
after the shift by $a_{(l)}$ already made; in terms of the coefficients $h^{\rm in}_{i(l)}$ of the
original fields the two parameters are chosen at once by
$a_{(l)}=-\tfrac12h^{\rm in}_{1(l+1)}$ and $c_{(l-1)}=-\tfrac12h^{\rm in}_{2(l)}-a_{(l)}$ for $l\geq1$. For the former, $a_{(0)}$
shifts $h_{2(0)}$ by $2a_{(0)}$ and $(2N+d)\chi$ by $(2N+d)a_{(0)}$, hence moves their
difference by $(2N+d-2)a_{(0)}$ and removes it rank by rank through
\begin{equation}\label{eq:gen-a0}
 a_{(0)k}=-\frac{\big[(2N+d)\chi-h_{2(0)}\big]_k}{2k+d-2},
\end{equation}
which is possible for every $k\geq0$ provided $d\geq3$. Both parameters are thereby
determined completely: the representative exists, and on it no algebraic gauge freedom
survives, so that what is left of \eqref{eq:gen-gauge} is the $\epsilon$ transformation
alone. The single obstruction, $2k+d-2=0$, occurs only at $k=0$ in $d=2$; it is the same
factor that obstructs \eqref{eq:gen-inversion} below.

On configurations satisfying \eqref{eq:gen-rep-1} and \eqref{eq:gen-rep-2}, write $h_s$ for
the rank-$s$ coefficient of $h_1$, that is, the part of $h_1$ homogeneous of degree $s$ in
the momenta,
\begin{equation}\label{eq:gen-hs}
 Nh_s=s\,h_s,\qquad T^2h_s=0 .
\end{equation}
This is exactly a Fronsdal field: a symmetric tensor of rank $s$ whose double trace
vanishes. Condition \eqref{eq:gen-rep-2} then makes $h_2$ a dependent quantity, equal to
half the trace of $h_1$; no independent field is left in it.

The residual gauge freedom is Fronsdal's. Taking $\epsilon=\epsilon_{s-1}$ of rank $s-1$ and
traceless, $T\epsilon_{s-1}=0$, the first law of \eqref{eq:gen-gauge} gives
\begin{equation}\label{eq:gen-res}
 \delta h_s=B\epsilon_{s-1},
\end{equation}
which in components is the symmetrized gradient of a traceless parameter, and which for $s=0$
is empty, there being no parameter of rank $-1$. Both conditions
\eqref{eq:gen-rep-1} and \eqref{eq:gen-rep-2} are preserved. So the gauge fixing is
consistent, and what survives of \eqref{eq:gen-gauge} is the Fronsdal gauge transformation
of each $h_s$ with its own traceless parameter $\epsilon_{s-1}$.

\subsection{The Fronsdal operator}\label{app:gen-fronsdal}
The Fronsdal operator of spin $s$ on a background of constant curvature is, in the same
operator form as \eqref{eq:fronsdal-action},
\begin{equation}\label{eq:gen-F}
 \mathcal F_s=\Box-BA+\tfrac12B^2T+\Lambda\big[(s-2)(s+d-3)-s+p^2T\big].
\end{equation}
Evaluated on the representative \eqref{eq:gen-rep-1}, \eqref{eq:gen-rep-2}, the two
generating expressions $L_{1i}h_i$ and $L_{2i}h_i$ reduce to this operator: for any $h_s$
obeying \eqref{eq:gen-hs},
\begin{equation}\label{eq:gen-two-rows}
 L_{11}h_s+\tfrac12L_{12}Th_s=\mathcal F_sh_s,\qquad
 L_{21}h_s+\tfrac12L_{22}Th_s=-\tfrac12\,T\mathcal F_sh_s .
\end{equation}

For the first identity, substitute \eqref{eq:gen-Lops} and move one $A$ past one $B$ with
\eqref{eq:gen-comm}:
\begin{equation}\label{eq:gen-first-step}
 ABh_s=BAh_s+\Box h_s+\Lambda\big[s(s+d-2)-p^2T\big]h_s .
\end{equation}
Collecting,
\begin{equation}\label{eq:gen-first-collect}
 L_{11}h_s+\tfrac12L_{12}Th_s
 =\Box h_s-BAh_s+\tfrac12B^2Th_s+\Lambda p^2Th_s
 +\Lambda\big[s(s+d-2)-2(2s+d-3)\big]h_s ,
\end{equation}
where the $\Lambda p^2T$ terms have combined as $-1+2=+1$. The bracket is the Fronsdal mass
term, since
\begin{equation}\label{eq:gen-mass-identity}
 s(s+d-2)-2(2s+d-3)=s^2+(d-6)s-2d+6=(s-2)(s+d-3)-s .
\end{equation}
This proves the first identity.

For the second, apply $T$ to \eqref{eq:gen-F} acting on $h_s$. Using $TB=BT+2A$ twice,
\begin{equation}\label{eq:gen-TB2}
 TB^2=B^2T+2BA+2AB,
\end{equation}
and using $[T,\Box]=0$, $[T,A]=0$ and $T^2h_s=0$,
\begin{equation}\label{eq:gen-TF}
 T\mathcal F_sh_s=\Box Th_s-2A^2h_s+ABTh_s
 +\Lambda\big[(s-2)(s+d-3)+3s+2d-8\big]Th_s ,
\end{equation}
where $Tp^2Th_s=(4N+2d)Th_s=(4s+2d-8)Th_s$ was used. On the other side,
\begin{equation}\label{eq:gen-L2}
 L_{21}h_s+\tfrac12L_{22}Th_s
 =A^2h_s+\tfrac12BATh_s-ABTh_s+\Lambda(5-2s-d)Th_s ,
\end{equation}
the scalar coming from $4\Lambda-\Lambda(2N+d+3)$ on $Th_s$, which has degree $s-2$. The
terms $A^2h_s$ cancel against $-\tfrac12\cdot(-2A^2h_s)$, and the remainder is
\begin{equation}\label{eq:gen-L2rem}
 \tfrac12BATh_s-\tfrac12ABTh_s+\tfrac12\Box Th_s
 =-\tfrac12[A,B]Th_s+\tfrac12\Box Th_s
 =-\tfrac{\Lambda}{2}(s-2)(s+d-4)Th_s ,
\end{equation}
by \eqref{eq:gen-comm} on a function of degree $s-2$ with $T^2h_s=0$. The $\Lambda$
coefficients then cancel identically,
\begin{equation}\label{eq:gen-second-identity}
 -\tfrac12(s-2)(s+d-4)+(5-2s-d)+\tfrac12\big[(s-2)(s+d-3)+3s+2d-8\big]=0 ,
\end{equation}
which proves the second identity.

There are two consequences. First, the Fronsdal operator preserves double
tracelessness: applying $T$ to \eqref{eq:gen-TF} and using \eqref{eq:gen-TB2} again,
\begin{equation}\label{eq:gen-TTF}
 T\big(-2A^2h_s\big)+T\big(ABTh_s\big)=-2A^2Th_s+2A^2Th_s=0
 \quad\Longrightarrow\quad T^2\mathcal F_sh_s=0 .
\end{equation}
Second, neither $L_{11}$ nor $L_{21}$ commutes with multiplication by $H_0$, and the
commutators have to be carried along. By \eqref{eq:gen-LH0}, for any $f$ and $g$,
\begin{equation}\label{eq:gen-Osplit}
 \mathcal O\big(f-H_0g\big)=L_{11}f+L_{12}g+H_0\big(L_{21}f+L_{22}g\big)-H_0^2L_{21}g .
\end{equation}
Putting $f=h_s$ and $g=\tfrac12Th_s$, the two rows of \eqref{eq:gen-two-rows} are exactly the
two brackets, and $\widetilde h=h_s-\tfrac12H_0Th_s$ gives the exact identity
\begin{equation}\label{eq:gen-Oh}
 \mathcal O\widetilde h=\big(1-\tfrac12H_0T\big)\mathcal F_sh_s-\tfrac12H_0^2L_{21}Th_s .
\end{equation}
Since $\delta'(H_0)H_0^2=0$, the last term does not contribute to \eqref{eq:gen-action} and
is dropped from here on.

\subsection{The two data and the tower}\label{app:gen-complete}
Under $\Sigp$ the integrand is determined by the first two coefficients $\widetilde h_{(0)}$
and $\widetilde h_{(1)}$ of the grading \eqref{eq:gen-expand}. On the output side this is
$\delta'(H_0)H_0^2=0$; on the input side it needs the ideal generated by $H_0^2$ to be
preserved, which \eqref{eq:gen-Osplit} gives at once, since putting $f=0$ and $g=-H_0u$
there leaves
\begin{equation}\label{eq:gen-ideal}
 \mathcal O H_0^2=H_0^2\big(L_{21}H_0-L_{22}\big).
\end{equation}
So these are the two data the action sees. Section \ref{app:gen-rep} has already shown that every configuration can be
brought to the representative \eqref{eq:gen-rep-1}, \eqref{eq:gen-rep-2}; what is shown here is that the two data
are in one-to-one correspondence with the tower $\{h_s\}_{s\geq0}$ of double-traceless
fields, so that the action loses nothing of it.

At rank $s$ the decomposition \eqref{eq:gen-rep-solved} reads, with the convention that
$\chi_{s-2}$ is absent for $s=0$ and $s=1$,
\begin{equation}\label{eq:gen-split}
 h_s=\phi_s+p^2\chi_{s-2},\qquad T\phi_s=0,\qquad T\chi_{s-2}=0 ,
\end{equation}
which is the generating form of the component decomposition of a Fronsdal field into a
traceless field and its trace part. Applying $T$ and using $[T,p^2]=4N+2d$ on a function of
degree $s-2$,
\begin{equation}\label{eq:gen-Ths}
 Th_s=2(2s+d-4)\,\chi_{s-2},
\end{equation}
so the two descriptions are equivalent whenever $2s+d-4\neq0$, that is, for all $s\geq2$ in
$d\geq2$.

Now gather the tower, using the grading \eqref{eq:gen-expand}. For the representative
\eqref{eq:gen-rep-1}, \eqref{eq:gen-rep-2}, substituting \eqref{eq:gen-split} and \eqref{eq:gen-Ths} into
$\widetilde h=h_s-\tfrac12H_0Th_s$ and writing $p^2=2H_0+\mu^2$,
\begin{equation}\label{eq:gen-expansion}
 \widetilde h^{(s)}=\big(\phi_s+\mu^2\chi_{s-2}\big)+H_0\,(6-2s-d)\,\chi_{s-2},
\end{equation}
the superscript recording the spin whose representative is being expanded. Summing over $s$
and reading off the coefficient of a given rank $\ell$, the datum $\widetilde h_{(0)}$
carries $\phi_\ell+\mu^2\chi_\ell$ and the datum $\widetilde h_{(1)}$ carries
$(2-2\ell-d)\chi_\ell$, where $\chi_\ell$ belongs to the field of spin $\ell+2$. Equivalently,
in the form used in Section \ref{sec:individual},
\begin{equation}\label{eq:gen-inversion}
 \big(1-\tfrac12H_0T\big)\big(\phi_\ell+p^2\chi_\ell\big)
 =\phi_\ell+\mu^2\chi_\ell-(2\ell+d-2)H_0\chi_\ell .
\end{equation}
The two coefficients determine $\phi_\ell$ and $\chi_\ell$ uniquely precisely when
$2\ell+d-2\neq0$, which holds for every $\ell\geq0$ in every $d\geq3$. Hence the map from the
tower of double-traceless fields to the two data is a bijection, and the field content the
action sees is exactly that tower. The obstruction is the one met in \eqref{eq:gen-a0}: at
$d=2$ the two coefficients fail to determine $\phi_0$ and $\chi_0$, just as
\eqref{eq:gen-rep-2} cannot be imposed at rank $0$ there.

Combining this with \eqref{eq:gen-Oh}, for a source-free system the two generating field
equations are equivalent, spin by spin, to
\begin{equation}\label{eq:gen-fronsdal-eq}
 \mathcal F_sh_s=0\qquad\text{for every }s\geq0 ,
\end{equation}
each on a double-traceless field with a traceless gauge parameter, the parameter being present
for $s\geq1$ only.

The passage to \eqref{eq:gen-fronsdal-eq} uses the variation twice, with $h_1$ and $h_2$ varied
independently, before \eqref{eq:gen-rep-1} and \eqref{eq:gen-rep-2} are imposed. Write
$\mathcal O\widetilde h=R_{(0)}+H_0R_{(1)}$ modulo $H_0^2$ in the decomposition
\eqref{eq:gen-expand}, which \eqref{eq:gen-ideal} shows is all that the weight sees. Varying
$h_2$ alone contributes $-\int\dd\Gamma\,\delta(H_0)\,\delta h_2\,R_{(0)}$, so $R_{(0)}$
vanishes on the sphere, and a traceless polynomial vanishing on $p^2=\mu^2$ with $\mu>0$
vanishes identically, its homogeneous parts restricting to different spherical harmonics.
Varying $h_1$ then leaves $\int\dd\Gamma\,\delta(H_0)\,\delta h_1\,R_{(1)}$, and the same
argument gives $R_{(1)}=0$. By \eqref{eq:gen-TTF} each $\mathcal F_sh_s$ is doubly
traceless, and \eqref{eq:gen-Oh} maps the tower $\{\mathcal F_sh_s\}_{s\geq0}$ to the pair
$(R_{(0)},R_{(1)})$ by the same invertible map as \eqref{eq:gen-inversion}, so the two data vanish
exactly when the whole tower does.

\subsection{The measure}\label{app:gen-measure}
Evaluating \eqref{eq:gen-action} rank by rank takes three steps: the momentum integral is
reduced radially, its angular part is computed, and the trace parts of the two factors are
contracted.

Begin with the radial reduction. Introduce a vielbein $e^a_m$, so that
$g_{mn}=\delta_{ab}e^a_me^b_n$ and $\det e^a_m=\sqrt{|g|}$, and set $p_m=e^a_m\bar p_a$.
Then $\dd^dp=\sqrt{|g|}\,\dd^d\bar p$, and the two quadratic forms agree,
$p^2\equiv g^{mn}p_mp_n=\delta^{ab}\bar p_a\bar p_b\equiv\bar p^{\,2}$, the first square
taken with the spacetime metric and the second with the flat one. Hence for $F$ homogeneous
of degree $2k$ in the momenta,
\begin{equation}\label{eq:gen-radial}
 \int\dd^dp\,\delta(H_0)F=\sqrt{|g|}\;\mu^{\,d+2k-2}\,\mathcal I[F],\qquad
 \mathcal I[F]\equiv\int_{S^{d-1}}\dd\Omega\;F(\hat p),
\end{equation}
the power of $\mu$ coming from the radial integration: writing $\bar p=t\hat p$ with $t\geq0$ one has
$\dd^d\bar p=t^{d-1}\dd t\,\dd\Omega$, $\delta(H_0)=2\delta(t^2-\mu^2)=\delta(t-\mu)/\mu$
and $F=t^{2k}F(\hat p)$, so that $\int_0^\infty t^{d-1+2k}\,\delta(t-\mu)\,\dd t/\mu
=\mu^{\,d+2k-2}$. Differentiating with respect to $\mu^2$, and using
$\partial H_0/\partial\mu^2=-\tfrac12$, so that
$\partial_{\mu^2}\delta(H_0)=-\tfrac12\delta'(H_0)$,
\begin{equation}\label{eq:gen-radial-prime}
 \int\dd^dp\,\delta'(H_0)F=-\,(d+2k-2)\,\sqrt{|g|}\;\mu^{\,d+2k-4}\,\mathcal I[F] .
\end{equation}
Odd-degree integrands give zero in both cases. The same integrals are given in
generating form in~\cite{segal2002conformal}, where the moments of all ranks are packed
into $\int\dd^dp\,\theta^{(k)}(\mu^2-p^2)e^{ip_ml^m}$ and summed into a Bessel function
$J_{d/2-k}(\mu l)$; with $\theta^{(k)}$ the $k$-th derivative of the step function, the
dictionary is $\delta(H_0)=2\theta^{(1)}(\mu^2-p^2)$ and
$\delta'(H_0)=-4\theta^{(2)}(\mu^2-p^2)$.

The angular part is an integral over the unit sphere of a product of two traceless
polynomials. With
\begin{equation}\label{eq:gen-moments}
 \begin{gathered}
 \int_{S^{d-1}}\dd\Omega\;\hat p_{m_1}\cdots\hat p_{m_{2n}}
 =\frac{\mathrm A_{d-1}}{d(d+2)\cdots(d+2n-2)}
 \sum_{\text{pairings}}g_{m_{i_1}m_{j_1}}\cdots g_{m_{i_n}m_{j_n}},\\
 \mathrm A_{d-1}=\frac{2\pi^{d/2}}{\Gamma(d/2)},
 \end{gathered}
\end{equation}
the sum running over the $(2n-1)!!$ ways of pairing the $2n$ indices, contract with
$u^{m(s)}v^{m(s')}$ for traceless $u_s,v_{s'}$. A pairing contributes only if every pair
joins an index of $u$ to an index of $v$, since any pair internal to $u$ or to $v$ produces a
trace. If $s\neq s'$ no pairing has that property, and if $s=s'$ there are exactly $s!$ of
them, each giving the full contraction. Hence
\begin{equation}\label{eq:gen-angular}
 \mathcal I\big[u_sv_{s'}\big]=\delta_{ss'}\;
 \mathrm A_{d-1}\,\frac{s!}{2^{s}(d/2)_{s}}\,\langle u_s,v_s\rangle_s,\qquad
 (d/2)_s=\tfrac d2\big(\tfrac d2+1\big)\cdots\big(\tfrac d2+s-1\big),
\end{equation}
with $\langle u_s,v_s\rangle_s=u^{m(s)}v_{m(s)}$ as in Section \ref{introduction}, and
$2^{s}(d/2)_{s}=d(d+2)\cdots(d+2s-2)$, equal to $1$ at $s=0$. The
pairing is diagonal in the rank. The ratio that will be needed, for $s\geq2$, is
\begin{equation}\label{eq:gen-ratio}
 \frac{(s-2)!\,\big/\,2^{s-2}(d/2)_{s-2}}{s!\,\big/\,2^{s}(d/2)_{s}}
 =\frac{(d+2s-2)(d+2s-4)}{s(s-1)} .
\end{equation}

It remains to contract the two trace parts. In \eqref{eq:gen-split} the rank-$s$ coefficient
tensor of $p^2\chi_{s-2}$ is the symmetrized product $g_{(m\,m}\chi_{m(s-2))}$, the
symmetrization being a projector, so that the $\binom{s}{2}$ distinct terms carry weight
$\binom{s}{2}^{-1}$. Again $s\geq2$. Contracting two such tensors, built from any two traceless
$\chi_{s-2}$ and $\chi'_{s-2}$, a term survives only if the two metrics contract with each
other, giving $d$, or if each metric contracts one index of the other metric and one index
of the opposite traceless factor, giving $1$ in each of the $2(s-2)$ such terms; all
remaining terms produce a trace and vanish. Hence
\begin{equation}\label{eq:gen-gg}
 \big\langle g\chi_{s-2},\,g\chi'_{s-2}\big\rangle_s
 =\frac{d+2(s-2)}{\binom{s}{2}}\,\langle\chi_{s-2},\chi'_{s-2}\rangle_{s-2}
 =\frac{2(d+2s-4)}{s(s-1)}\,\langle\chi_{s-2},\chi'_{s-2}\rangle_{s-2} .
\end{equation}
\subsection{Diagonality in spin}\label{app:gen-diagonal}
Throughout this subsection and the next, $\widetilde h^{(s)}=h_s-\tfrac12H_0Th_s$ denotes
the contribution of the spin-$s$ representative to $\widetilde h$, expanded in
\eqref{eq:gen-expansion}, and $\widetilde h=\sum_s\widetilde h^{(s)}$.

Write the trace split of the Fronsdal expression as in \eqref{eq:gen-split},
\begin{equation}\label{eq:gen-Fsplit}
 \mathcal F_sh_s=\widehat\phi_s+p^2\widehat\chi_{s-2},\qquad
 T\widehat\phi_s=0,\qquad T\widehat\chi_{s-2}=0,
\end{equation}
which is possible by \eqref{eq:gen-TTF}. The same algebra that produced
\eqref{eq:gen-expansion} gives
\begin{equation}\label{eq:gen-Oexpansion}
 \mathcal O\widetilde h^{(s)}
 =\big(\widehat\phi_s+\mu^2\widehat\chi_{s-2}\big)
 +H_0\,(6-2s-d)\,\widehat\chi_{s-2}\qquad(\mathrm{mod}\ H_0^2).
\end{equation}
Both \eqref{eq:gen-expansion} and \eqref{eq:gen-Oexpansion} are supported on the two ranks
$s$ and $s-2$ only.

Substituting $\widetilde h=\sum_s\widetilde h^{(s)}$ into \eqref{eq:gen-action} produces one
term for each ordered pair of spins $(s',s)$. In each of them one power of $H_0$ may be
traded for a lower derivative of the delta function, $\delta'(H_0)H_0=-\delta(H_0)$, while two powers annihilate the measure,
$\delta'(H_0)H_0^2=0$. Hence for any two functions $F$ and $G$, graded as in
\eqref{eq:gen-expand} and taken modulo $H_0^2$,
\begin{equation}\label{eq:gen-bilinear}
 \int\dd^dp\,\delta'(H_0)\,FG
 =\int\dd^dp\Big\{\delta'(H_0)\,F_{(0)}G_{(0)}
 -\delta(H_0)\big(F_{(0)}G_{(1)}+F_{(1)}G_{(0)}\big)\Big\},
\end{equation}
to be used with $F=\widetilde h^{(s')}$ and $G=\mathcal O\widetilde h^{(s)}$, whose gradings
are \eqref{eq:gen-expansion} and \eqref{eq:gen-Oexpansion}.
By \eqref{eq:gen-angular} two traceless factors pair only when their ranks are equal. Now
$\widetilde h^{(s')}$ is supported on the ranks $s'$ and $s'-2$, and
$\mathcal O\widetilde h^{(s)}$ on the ranks $s$ and $s-2$. The two sets of ranks meet only when
$s'-s\in\{0,2,-2\}$, which already removes every odd difference; otherwise no rank is common
to the two and every term of \eqref{eq:gen-bilinear} vanishes. The neighboring
cases $|s-s'|=2$ have to be computed.

Take $s'=s+2$. The only rank common to the two is $s$. From
\eqref{eq:gen-expansion}, the rank-$s$ parts of $\widetilde h^{(s+2)}$ are $\mu^2\chi_s$ at
order $H_0^0$ and $(2-2s-d)\chi_s$ at order $H_0$, while on the other side only the order
$H_0^0$ part reaches rank $s$, with $\widehat\phi_s$. Of the second term of
\eqref{eq:gen-bilinear} only the product $F_{(0)}G_{(1)}$ has no matching ranks. With
\eqref{eq:gen-radial} and \eqref{eq:gen-radial-prime} at $2k=2s$, the two surviving
contributions are
\begin{equation}\label{eq:gen-cross-up}
 \sqrt{|g|}\,\mu^{\,d+2s-2}\,\mathcal I\big[\chi_s\widehat\phi_s\big]
 \Big\{-(d+2s-2)-(2-2s-d)\Big\}=0 .
\end{equation}
Take $s'=s-2$. The only shared rank is $s-2$. There $\widetilde h^{(s-2)}$ contributes
$\phi_{s-2}$ at order $H_0^0$ and nothing at order $H_0$, whose rank is $s-4$; the other
side contributes $\mu^2\widehat\chi_{s-2}$ at order $H_0^0$ and $(6-2s-d)\widehat\chi_{s-2}$
at order $H_0$. At $2k=2(s-2)$,
\begin{equation}\label{eq:gen-cross-down}
 \sqrt{|g|}\,\mu^{\,d+2s-6}\,\mathcal I\big[\phi_{s-2}\widehat\chi_{s-2}\big]
 \Big\{-(d+2s-6)-(6-2s-d)\Big\}=0 .
\end{equation}
Both cancellations are exact and hold for every $s$ and $d$. The generating action is
therefore a sum of decoupled contributions, one for each spin.

\subsection{The coefficients}\label{app:gen-coefficients}
It remains to evaluate the term with $s'=s$. There the shared ranks are both $s$ and
$s-2$. Collecting from \eqref{eq:gen-bilinear} the rank-$s$ pairing $\phi_s\widehat\phi_s$
and the three rank-$(s-2)$ pairings, and using \eqref{eq:gen-radial},
\eqref{eq:gen-radial-prime},
\begin{equation}\label{eq:gen-diag-raw}
 \begin{aligned}
 \int\dd^dp\,\delta'(H_0)\,\widetilde h^{(s)}\mathcal O\widetilde h^{(s)}
 =-\sqrt{|g|}\,\mu^{\,d+2s-4}\Big\{&(d+2s-2)\,\mathcal I\big[\phi_s\widehat\phi_s\big]\\
 &{}-(d+2s-6)\,\mathcal I\big[\chi_{s-2}\widehat\chi_{s-2}\big]\Big\},
 \end{aligned}
\end{equation}
the second coefficient arising as $-(d+2s-6)-2(6-2s-d)=d+2s-6$. Inserting
\eqref{eq:gen-angular} and factoring out the first term,
\begin{equation}\label{eq:gen-diag-factored}
 \begin{aligned}
 \int\dd^dp\,\delta'(H_0)\,\widetilde h^{(s)}\mathcal O\widetilde h^{(s)}
 &=-\sqrt{|g|}\,\mu^{\,d+2s-4}\,\mathrm A_{d-1}\,\frac{s!\,(d+2s-2)}{2^{s}(d/2)_{s}}\\
 &{}\times\Big\{\langle\phi_s,\widehat\phi_s\rangle_s
 -\frac{(d+2s-6)(d+2s-4)}{s(s-1)}\langle\chi_{s-2},\widehat\chi_{s-2}\rangle_{s-2}\Big\},
 \end{aligned}
\end{equation}
where \eqref{eq:gen-ratio} was used to convert the ratio of angular factors. For $s=0$ and $s=1$
there is no $\chi_{s-2}$ and the second term in the braces is absent; the identity is read with
that term removed, before any division by $s(s-1)$. The same applies to
\eqref{eq:gen-Ffactor} and \eqref{eq:gen-fronsdal-comp}.

The expression in braces is the Fronsdal Lagrangian in the same variables. Indeed, by
\eqref{eq:gen-Ths} applied to \eqref{eq:gen-Fsplit},
\begin{equation}\label{eq:gen-Ffactor}
 \big(1-\tfrac14p^2T\big)\mathcal F_sh_s
 =\widehat\phi_s+p^2\,\tfrac{6-2s-d}{2}\,\widehat\chi_{s-2},
\end{equation}
and contracting with $h_s=\phi_s+p^2\chi_{s-2}$, in which the cross terms vanish because a
traceless tensor contracted with a metric gives a trace, and using \eqref{eq:gen-gg}, one gets
for $s\geq2$
\begin{equation}\label{eq:gen-fronsdal-comp}
 \big\langle h_s,\big(1-\tfrac14p^2T\big)\mathcal F_sh_s\big\rangle_s
 =\langle\phi_s,\widehat\phi_s\rangle_s
 -\frac{(d+2s-6)(d+2s-4)}{s(s-1)}\,\langle\chi_{s-2},\widehat\chi_{s-2}\rangle_{s-2} .
\end{equation}
Comparing \eqref{eq:gen-diag-factored} with \eqref{eq:gen-fronsdal-comp} and
\eqref{eq:fronsdal-action}, and restoring the prefactor of \eqref{eq:gen-action}, the result
is
\begin{equation}\label{eq:gen-result}
 S_0=\sum_{s=0}^{\infty}\alpha_s\,S_s[h_s],\qquad
 \alpha_s=\mathrm A_{d-1}\,\mu^{\,d+2s-4}\,
 \frac{s!\,(d+2s-2)}{d(d+2)\cdots(d+2s-2)},
\end{equation}
the product in the denominator running over $s$ factors and equal to $1$ at $s=0$. The
first few coefficients are
\begin{equation}\label{eq:gen-first-coeffs}
 \begin{aligned}
 \alpha_0&=(d-2)\,\mathrm A_{d-1}\mu^{\,d-4},
 &\alpha_1&=\mathrm A_{d-1}\mu^{\,d-2},\\
 \alpha_2&=\frac{2}{d}\,\mathrm A_{d-1}\mu^{\,d},
 &\alpha_3&=\frac{6}{d(d+2)}\,\mathrm A_{d-1}\mu^{\,d+2}.
 \end{aligned}
\end{equation}

In four dimensions \eqref{eq:gen-result} reduces to $\alpha_s=4\pi^2\mu^{2s}/2^{s}$, which
may be compared with the flat-space computation of~\cite{rivelles2015}. There the component
fields are expanded with a factor $1/s!$ and $\mu^2$ is set to $1$; in that normalization
the coefficients above become proportional to $2^{-s}(s!)^{-2}$, which is the spin
dependence found there.

Three features of \eqref{eq:gen-result} are worth stating. All the coefficients are
strictly positive for $d>2$, so the whole tower enters with one and the same sign; the
relative signs are an output of the computation rather than an input, and no spin appears
with the wrong-sign kinetic term. At $d=2$ the formula returns $\alpha_0=0$, but the derivation does not apply there: the
factor $2k+d-2$ obstructs the gauge fixing \eqref{eq:gen-a0} at $k=0$ and
\eqref{eq:gen-inversion} at $\ell=0$. What degenerates is the passage to the two Fronsdal
fields, not the pairing itself, which stays nondegenerate on the data at $\ell=0$; so the
vanishing of $\alpha_0$ does not say that the scalar sector of \eqref{eq:gen-action} is
absent, and the spin-zero sector in two dimensions requires a separate study. Finally, the spin dependence is exactly
\begin{equation}\label{eq:gen-gamma-form}
 \alpha_s=\mathrm A_{d-1}\,\mu^{\,d-4}\,\Gamma\big(\tfrac d2\big)\,(d+2s-2)
 \Big(\frac{\mu^2}{2}\Big)^{\!s}\,\frac{\Gamma(s+1)}{\Gamma\big(s+\tfrac d2\big)},
\end{equation}
so the normalization of the fields implicit in \eqref{eq:gen-fields} is not the one in
which all spins are canonically normalized. Writing $h_s=\alpha_s^{-1/2}h_s^{\rm can}$ brings the
action to the canonical form, and does so by an algebraic, spin-diagonal redefinition that
changes nothing in the preceding analysis.

\section{The Lagrangian condition}\label{app:lagrangian-paper2}
Let $I$ be a nonzero decomposable $d$-form on a symplectic space of dimension $2d$. Its $d$ independent factors annihilate precisely the $d$-plane $J=\ker I$. The following conditions are equivalent to $J$ being Lagrangian,
\begin{align}
 \dim\ker I=d,\qquad &\omega\wedge I=0,\label{eq:p2-393}\\
 \dim\ker I=d,\qquad &\iota_{\omega^{-1}}I=0.\label{eq:p2-395}
\end{align}
Choose covectors spanning the annihilator of $J$ and complete them to a basis. Their exterior product is proportional to $I$. In $\omega\wedge I$ only the restriction of $\omega$ to pairs of vectors in $J$ survives, so its vanishing is equivalent to $\omega|_J=0$. Contraction of $I$ with $\omega^{-1}$ vanishes precisely when the annihilating covectors pair to zero under the inverse symplectic form. By symplectic duality their images span $J^\omega$, which is Lagrangian exactly when $J$ is Lagrangian.

\section{The leading coefficient of the kernel}\label{app:ab}

The kernel $K(t_1,t_2)$ of \eqref{eq:DTB} is built from $\beta=\iota_{X_H}I$ and the flow of $L_H$. This appendix evaluates the coefficient at which it first fails to vanish. The form $I$ is written through a basis $J^a$ of its kernel and a density $\rho$, and the momenta $P^a$ are those of \eqref{eq:p2-242}:
\begin{equation}\label{ab:variables}
 \begin{gathered}
 I=\rho\,I^1\wedge\cdots\wedge I^d,\qquad I^a(v)=\langle v,J^a\rangle,\qquad P^a=J^a(H),\\
 \beta=\iota_{X_H}I=-\rho\sum_{a}(-1)^{a-1}P^a\,I^1\wedge\cdots\wedge\widehat{I^a}\wedge\cdots\wedge I^d ,
 \end{gathered}
\end{equation}
where $\langle v,w\rangle=\omega(v,w)$, the hat marks an omitted factor, and $I^a(X_H)=-P^a$ was used. For forms $A=\frac1{k!}A_{i_1\dots i_k}\dd\Gamma^{i_1}\wedge\cdots\wedge \dd\Gamma^{i_k}$ the product \eqref{eq:pair} of two exterior products of $k$ one-forms is the determinant of their pairwise products, $\langle\alpha^1\wedge\cdots\wedge\alpha^k,\beta^1\wedge\cdots\wedge\beta^k\rangle=\det\big(\langle\alpha^i,\beta^j\rangle\big)$. We use $G=K_{0,d-1}$, $\sigma=\operatorname{sgn}G$ and $\gamma=\bigl(|G|/(d-1)!\bigr)^{1/(d-1)}$ as in \eqref{eq:p2-166}, \eqref{eq:p2-196}.

It is convenient to center the two arguments. By \eqref{eq:DTB}, $K(-t/2,t/2)=\langle\beta_-,\beta_+\rangle$ with $\beta_\pm=e^{\pm\frac t2L_H}\beta$. Since $L_H$ obeys the Leibniz rule, commutes with $\iota_{X_H}$ and annihilates $\omega$, $\beta_\pm$ is \eqref{ab:variables} built from $J^a_\pm=e^{\pm\frac t2L_H}J^a$, $P^a_\pm=J^a_\pm(H)$ and $\rho_\pm=e^{\pm\frac t2X_H}\rho$. Let
\begin{equation}\label{ab:L}
 L^{ab}(t)=\langle J_+^b,J_-^a\rangle ,
\end{equation}
so that $\langle I_-^b,I_+^c\rangle=L^{bc}$ by \eqref{eq:pair}. Pairing the two sums \eqref{ab:variables} term by term gives the minors of $L$. With the adjugate matrix, $(\adj L)^{ca}=(-1)^{a+c}\det L_{(a|c)}$, where $L_{(a|c)}$ is $L$ without row $a$ and column $c$, so that $L\adj L=(\det L)\ii$,
\begin{equation}\label{ab:cofactor}
 K(-t/2,t/2)=\rho_-\rho_+\,P_+^T(\adj L)P_- .
\end{equation}

The order in $t$ now follows from the Lagrangian condition. At $t=0$, $L=0$ because $J$ is Lagrangian. The coefficient of $t$ in $L^{ab}$ is $\tfrac12(q^{ab}+q^{ba})=q^{ab}$, where $q^{ab}=\langle[X_H,J^a],J^b\rangle$ is symmetric since $q^{ab}-q^{ba}=X_H\langle J^a,J^b\rangle=0$. Each entry of $\adj L$ has degree $d-1$ in $L$, and $K(-t/2,t/2)$ has parity $(-1)^{d-1}$ by \eqref{eq:center-main}. Hence the kernel vanishes to order $d-1$ and
\begin{equation}\label{ab:leading}
 K(-t/2,t/2)=t^{d-1}\big(c_0+t^2c_2+O(t^4)\big),\qquad
 c_0=\rho^2P^T(\adj q)P=\frac{G}{(d-1)!}=\sigma\gamma^{d-1} ,
\end{equation}
where $c_0=G/(d-1)!$ follows from \eqref{eq:center-main}. This proves \eqref{eq:rawleading-derived}; for the metric Hamiltonian \eqref{eq:metric-low-G}, $q=g^{-1}$ and $P=g^{-1}p$ give \eqref{eq:p2-191}.

\section{The invariant DTB in Hamiltonian time}\label{app:dtb-original-flow}

We will express the hyper-Weyl invariant distribution transport bilinear \(\mathcal K_{0,d+1}\) using only derivatives along the original Hamiltonian flow. Let \(t\) be its parameter, \(L_H\) the Lie derivative along \(X_H\) and \(\dot f=X_H f\) for a scalar \(f\). For \(d\ge 2\), let \(\beta=\iota_{X_H}I\) on the regular constraint surface \(\Sigma=\{H=0\}\), where \(I\) is the decomposable \(d\)-form defining the Lagrangian distribution \(J=\ker I\). We use
\begin{equation}\label{raw:definitions}
 \begin{aligned}
 K_{0,n}&=\langle\beta,L_H^n\beta\rangle, &
 G&=K_{0,d-1}\ne0, & \gamma&=\left(\frac{|G|}{(d-1)!}\right)^{1/(d-1)},\\
 \mathcal K_{0,n}&=\langle\beta,\mathcal D^n\beta\rangle, &
 \mathcal D&=\gamma^{-1}L_H, & \sigma&=\operatorname{sgn}G .
 \end{aligned}
\end{equation}
All the forms paired here annihilate \(X_H\), since \(\iota_{X_H}\beta=0\) and \(L_H\) commutes with \(\iota_{X_H}\). Their pairing is the contraction with \(d-1\) copies of the inverse symplectic form on \(T\Sigma/\mathbb R X_H\), divided by \((d-1)!\).

Since \(G\ne0\), we have \(\beta\ne0\) and \(X_H\notin J\). We can therefore choose a local basis \(\eta,b^1,\ldots,b^{d-1}\) of the one-forms annihilating \(J\) such that \(\eta(X_H)=1\), \(b^\alpha(X_H)=0\) and \(I=\eta\wedge b^1\wedge\cdots\wedge b^{d-1}\). Then \(\beta=b^1\wedge\cdots\wedge b^{d-1}\). The \(b^\alpha\) pair to zero with one another because \(J\) is Lagrangian. In every term of \(L_H^n\beta\) with \(n<d-1\), at least one factor is undifferentiated and pairs to zero with every factor of \(\beta\). Thus
\begin{equation}\label{raw:vanishing}
 K_{0,n}=0,\qquad n<d-1 .
\end{equation}

Under \(H'=AH\), \(I'=A^{-1}I\), with \(A>0\) on \(\Sigma\), we have \(X_{H'}=AX_H\) on \(\Sigma\) and \(\beta'=\beta\). For any form \(F\) on \(\Sigma\) annihilating \(X_H\),
\begin{equation}\label{raw:rescaling}
 L_{H'}F=A L_HF+\dd A\wedge\iota_{X_H}F=A L_HF .
\end{equation}
In \((A L_H)^{d-1}\beta\), each term containing a derivative of \(A\) has fewer than \(d-1\) derivatives on \(\beta\). By \eqref{raw:vanishing} only \(A^{d-1}L_H^{d-1}\beta\) contributes to \(G'\). Hence \(G'=A^{d-1}G\), \(\gamma'=A\gamma\), and \eqref{raw:rescaling} gives \(\mathcal D'F=\mathcal DF\). This proves the invariance of \(\mathcal K_{0,n}\) for all \(n\).

To compute \(\mathcal K_{0,d+1}\), consider the kernel
\begin{equation}\label{raw:kernel}
 K(t_1,t_2)=\langle e^{t_1 L_H}\beta,e^{t_2 L_H}\beta\rangle,\qquad
 K(0,t)=\sum_{n=0}^{d+1}\frac{t^n}{n!}K_{0,n}+O(t^{d+2}).
\end{equation}
The Hamiltonian flow preserves the pairing. Translating both arguments by \(-t/2\) and using \eqref{raw:vanishing}, we find
\begin{equation}\label{raw:center}
 K(-t/2,t/2)=e^{-tX_H/2}K(0,t)
 =\frac{t^{d-1}}{(d-1)!}\left[G+t\left(\frac{K_{0,d}}{d}
                  -\frac{\dot G}{2}\right)+O(t^2)\right].
\end{equation}
Interchanging the two \((d-1)\)-forms multiplies their pairing by \((-1)^{d-1}\). Thus the coefficient of \(t^d\) in \eqref{raw:center} vanishes, giving \(K_{0,d}=d\,\dot G/2\). It follows that
\begin{equation}\label{raw:expansion}
 K(0,t)=\frac{t^{d-1}}{(d-1)!}\left[G+\frac{t}{2}\dot G
       +\frac{t^2 K_{0,d+1}}{d(d+1)}+O(t^3)\right].
\end{equation}

Let \(\Gamma(t)\) be the orbit of \(X_H\) through the point at which the kernel is evaluated. Introduce \(\tau(0)=0\), \(\dd\tau/\dd t=\gamma(\Gamma(t))\). Since \(e^{tL_H}\) transports scalar factors by evaluation at \(\Gamma(t)\), we have at \(\Gamma(0)\)
\begin{equation}\label{raw:chain}
 \frac{\dd}{\dd\tau}\big(e^{tL_H}F\big)
 =\frac{e^{tL_H}L_HF}{\gamma(\Gamma(t))}
 =e^{tL_H}\big(\mathcal DF\big).
\end{equation}
Applying \eqref{raw:chain} successively to the second argument of the pairing in \eqref{raw:kernel} gives the expansion of the same kernel in \(\tau\),
\begin{equation}\label{raw:normalized}
 K(0,t)=\sum_{n=0}^{d+1}\frac{\tau(t)^n}{n!}\mathcal K_{0,n}+O(t^{d+2}).
\end{equation}
Since \(\tau(t)=\gamma t+O(t^2)\), comparison with \eqref{raw:expansion} gives \(\mathcal K_{0,n}=0\) for \(n<d-1\) and \(\mathcal K_{0,d-1}=G/\gamma^{d-1}=\sigma(d-1)!\). To expand the leading term \(\sigma\tau(t)^{d-1}\) through order \(t^{d+1}\), we use
\begin{equation}\label{raw:time}
 \begin{aligned}
 \tau(t)&=\gamma t+\tfrac12\dot\gamma\,t^2+\tfrac16\ddot\gamma\,t^3+O(t^4),\\
 \frac{\tau(t)^{d-1}}{(\gamma t)^{d-1}}
 &=1+\frac{(d-1)\dot\gamma}{2\gamma}t+
 \left(\frac{(d-1)\ddot\gamma}{6\gamma}
 +\frac{(d-1)(d-2)\dot\gamma^2}{8\gamma^2}\right)t^2+O(t^3).
 \end{aligned}
\end{equation}
Differentiating \(G=\sigma(d-1)!\gamma^{d-1}\) twice gives
\begin{equation}\label{raw:scale}
 \frac{\dot G}{G}=(d-1)\frac{\dot\gamma}{\gamma},\qquad
 \frac{\ddot G}{G}=(d-1)\frac{\ddot\gamma}{\gamma}
             +(d-1)(d-2)\frac{\dot\gamma^2}{\gamma^2}.
\end{equation}
Substitution in \eqref{raw:time} yields
\begin{equation}\label{raw:leading}
 \sigma\tau(t)^{d-1}=\frac{t^{d-1}}{(d-1)!}\left[G+\frac{t}{2}\dot G
 +\frac{t^2}{6}\left(\ddot G-\frac{d-2}{4(d-1)}\frac{\dot G^2}{G}\right)
 +O(t^3)\right].
\end{equation}
The terms of orders \(t^{d-1}\) and \(t^d\) agree with \eqref{raw:expansion}. Thus \(\mathcal K_{0,d}=0\), and \eqref{raw:normalized} gives
\begin{equation}\label{raw:difference}
 K(0,t)-\sigma\tau(t)^{d-1}
 =\frac{(\gamma t)^{d+1}}{(d+1)!}\mathcal K_{0,d+1}+O(t^{d+2}).
\end{equation}
Subtracting \eqref{raw:leading} from \eqref{raw:expansion} and comparing the coefficients of \(t^{d+1}\) in \eqref{raw:difference}, we obtain
\begin{equation}\label{raw:result}
 \mathcal K_{0,d+1}=
 \left(\frac{(d-1)!}{|G|}\right)^{\!\frac{d+1}{d-1}}
 \left[K_{0,d+1}-\frac{d(d+1)}{6}
 \left(\ddot G-\frac{d-2}{4(d-1)}\frac{\dot G^2}{G}\right)\right].
\end{equation}
All derivatives in \eqref{raw:result} are taken in Hamiltonian time \(t\). Since \(\mathcal K_{0,d+1}\) is invariant and \(G'=A^{d-1}G\), the expression in square brackets transforms by the factor \(A^{d+1}\).

\section{Reduction of the Jacobi curvature}\label{app:jacobi-reduction}

\subsection{The kernel of the reduced Jacobi curve}\label{app:reduced-kernel}
We first derive \eqref{eq:reducedaction} directly from the kernel of the reduced Jacobi curve. In Appendix~\ref{sec:jacobi-ambient} we compute the curvature operator \eqref{lc:lemma} and its trace \eqref{eq:reduced-trace} in the original phase-space coordinates.

Recall that the projection \(\pi\) from the constraint surface \(\Sigma\) to the physical phase space \(\mathcal P\) identifies all points of a Hamiltonian trajectory \(\Gamma(\tau)\) with a single point \(y\). Its differential maps the tangent part \(E_{\Gamma(\tau)}=J_{\Gamma(\tau)}\cap T_{\Gamma(\tau)}\Sigma\) of the Lagrangian distribution to a Lagrangian plane in \(T_y\mathcal P\). As the particle moves along the trajectory, this plane varies at the fixed point \(y\), giving the reduced Jacobi curve \(J_\Sigma(\tau)\) defined in \eqref{eq:reduced-plane}. We use the induced symplectic form \(\omega_\Sigma\) defined in \eqref{eq:orbit-space} and the invariant parameter \(\tau\) from \eqref{eq:p2-254}.

The factors of \(P^a\) in \eqref{eq:genadj} arise because \(\beta=\iota_{X_H}I\) is obtained by contracting the \(d\)-form \(I\); after projection, it has degree \(d-1\), the dimension of \(J_\Sigma\). To express the kernel through the reduced curve, we raise the indices of \(\beta\) in \eqref{eq:p2-359} with \(\omega^{ij}\). This gives
\begin{equation}\label{eq:beta-raised}
 \beta^\sharp=-\rho\sum_{a=1}^d(-1)^{a-1}P^a
 J^1\wedge\cdots\wedge\widehat{J^a}\wedge\cdots\wedge J^d .
\end{equation}
The hat denotes an omitted factor. Since \(P\ne0\), we can choose a basis in which only \(P^d\) is nonzero. Then \(\beta^\sharp\) is proportional to \(J^1\wedge\cdots\wedge J^{d-1}\). These \(d-1\) vectors span \(E_\Gamma\), since \(J^a(H)=0\) for \(a<d\).

The projection of \(\beta^\sharp\) is therefore a polyvector of maximal degree in \(J_\Sigma(\tau)\). Given a basis \(J_\Sigma^\alpha(\tau)\), \(\alpha=1,\ldots,d-1\), of this plane, we define \(b(\tau)\) by
\begin{equation}\label{eq:reduced-volume}
 [\beta^\sharp](\tau)=b(\tau)J_\Sigma^1(\tau)\wedge\cdots\wedge J_\Sigma^{d-1}(\tau).
\end{equation}
By \eqref{eq:projection-flow} we can project the two exterior products at their respective points on the trajectory. Contracting the products \eqref{eq:reduced-volume} at \(0\) and \(\tau\) according to \eqref{eq:pair}, with the arguments ordered as in \eqref{eq:L}, gives
\begin{equation}\label{eq:reduced-pairing}
 \mathcal K(0,\tau)=b(0)b(\tau)
 \det\!\left[\omega_\Sigma\big(J_\Sigma^\alpha(\tau),J_\Sigma^\beta(0)\big)\right].
\end{equation}
At \(\tau=0\) the matrix in \eqref{eq:reduced-pairing} vanishes because \(J_\Sigma(0)\) is Lagrangian. Its derivative at zero is \(Q_\Sigma^{\alpha\beta}(0)\), where \(Q_\Sigma^{\alpha\beta}=\omega_\Sigma(\dd J_\Sigma^\alpha/\dd\tau,J_\Sigma^\beta)\). The coefficient of \(\tau^{d-1}\) is therefore \(b(0)^2\det Q_\Sigma(0)\). By \eqref{eq:gen} and \eqref{eq:leading-invariant} it equals \(\sigma\). Since the initial point was arbitrary,
\begin{equation}\label{eq:reduced-normalization}
 b(\tau)^2\det Q_\Sigma(\tau)=\sigma .
\end{equation}
Thus the reduced Jacobi curve is regular wherever \(G\ne0\), even if \(q^{ab}\) is singular.
We define the connection \(\nabla_\Sigma\) by the same conditions \eqref{eq:p2-271} and \eqref{eq:p2-273}, using \(\dd/\dd\tau\) and \(\omega_\Sigma\) in place of \(\mathcal D\) and \(\omega\). The reduced Jacobi curvature \(\mathcal R_\Sigma\) and its trace \(\mathsf R_\Sigma\) are then defined as in \eqref{eq:p2-282} and \eqref{eq:struct},
\begin{equation}\label{app:red-struct}
 \nabla_\Sigma J_\Sigma^\alpha=F_\Sigma^\alpha,\qquad
 \nabla_\Sigma F_\Sigma^\alpha=-\mathcal R_\Sigma^\alpha{}_\beta J_\Sigma^\beta ,
 \qquad \mathsf R_\Sigma=\tr\mathcal R_\Sigma .
\end{equation}

Under \(H\mapsto AH\), the orbits on \(\Sigma\), the form \(\omega_\Sigma\) and the planes \eqref{eq:reduced-plane} are unchanged. Since \(\dd t'=\dd t/A\) and \(\gamma'=A\gamma\), the parameter \(\tau\) is unchanged as well. The reduced Jacobi curve, including its parametrization, is therefore hyper-Weyl invariant, as are its connection and curvature.

Choose a parallel basis of the reduced plane with \(J_\Sigma^1(0)\wedge\cdots\wedge J_\Sigma^{d-1}(0)=[\beta^\sharp](0)\). Then \(b(0)=1\). In this basis \(Q_\Sigma\) is constant, so \eqref{eq:reduced-normalization} implies \(b(\tau)^2=1\) and continuity gives \(b(\tau)=1\).

The kernel \eqref{eq:reduced-pairing} is now a single determinant of order \(d-1\). At order \(\tau^{d+1}\), one row contributes the cubic term of \eqref{eq:Ltay} and the other \(d-2\) rows contribute the linear terms. Summing over the rows, as in \eqref{eq:jacobi-det}, gives
\begin{equation}\label{eq:reducedgen}
 \mathcal K(0,\tau)=\sigma\tau^{d-1}
 \left[1-\tfrac{\tau^2}{6}\mathsf R_\Sigma(0)+O(\tau^3)\right].
\end{equation}
Comparing \eqref{eq:reducedgen} with \eqref{eq:gen} at order \(\tau^{d+1}\) gives the first equality below. The second follows from \eqref{eq:p2-351} when \(q\) is invertible,
\begin{equation}\label{eq:geometricidentity}
 \mathsf R_\Sigma= -\frac{6\mathcal K_{0,d+1}}{\sigma(d+1)!}
 = \mathsf R+2\frac{\nabla P^a\nabla P_a}{w}
    -\frac{(P^a\nabla P_a)^2}{w^2}+\tfrac12\Dt^2\log|w| .
\end{equation}
The first equality in \eqref{eq:geometricidentity} alone determines the curvature term in the action. Substitution into \eqref{eq:p2-347} and \eqref{eq:originalaction} gives
\begin{equation}\label{app:red-action}
 S_R=\tfrac16\int_\Sigma\gamma\,\mathsf R_\Sigma\,\Omega_{2d-1}
    =\tfrac16\int\dd\Gamma\,\delta(H)\gamma\,\mathsf R_\Sigma .
\end{equation}
The scalar curvature \(\mathsf R_\Sigma\) and the measure \(\gamma\,\Omega_{2d-1}\) are separately hyper-Weyl invariant. When \(q\) is invertible, the second equality in \eqref{eq:geometricidentity} reproduces \eqref{eq:action} after integration by parts using \eqref{eq:ibpexact}.

The integration in \eqref{app:red-action} is still over \(\Sigma\). A point \(y\) of the physical phase space specifies an entire trajectory. The plane \(J_\Sigma(\tau)\) and its curvature generally vary along it, so evaluating \(\mathsf R_\Sigma\) also requires a choice of point \(\Gamma\) on that trajectory.

\subsection{The reduced curvature in the original phase-space coordinates}\label{sec:jacobi-ambient}

The action depends on \(\mathcal R_\Sigma\) only through its trace. Varying the distribution, however, requires the curvature operator itself. We now express it in the original phase-space coordinates \(\Gamma^i\), \(i=1,\ldots,2d\).

By \eqref{eq:reduced-plane}, each vector of \(J_\Sigma(\tau)\) has a unique representative in \(E_\Gamma\). We choose a local basis \(E^\alpha\) of \(J\cap T\Sigma\) and use its projection as a basis of the reduced plane,
\begin{equation}\label{eq:ambient-basis}
 E^{\alpha i}=c^\alpha_a J^{ai},\qquad c^\alpha_aP^a=0,\qquad
 J_\Sigma^\alpha=[E^\alpha] .
\end{equation}
For a vector field \(V\) tangent to \(\Sigma\), differentiation of \([V]\) along the trajectory amounts to taking the Lie bracket of \(X_{\mathcal H}=X_H/\gamma\) with \(V\) on \(\Sigma\) and projecting the result,
\begin{equation}\label{eq:ambient-bracket}
 \frac{\dd[V]}{\dd\tau}=\dd\pi_{\Gamma(\tau)}[X_{\mathcal H},V],\qquad [X_{\mathcal H},V]^i=X_{\mathcal H}^j\partial_jV^i-V^j\partial_jX_{\mathcal H}^i .
\end{equation}
Indeed, let \(f\) be a function on \(\mathcal P\) and use the same letter for \(f\circ\pi\) on \(\Sigma\). Since \(X_{\mathcal H}f=0\), we have \([X_{\mathcal H},V]f=X_{\mathcal H}(Vf)=\dd(Vf)/\dd\tau\). Thus the two sides of the first equality in \eqref{eq:ambient-bracket} agree on every function \(f\). Both derivatives in the bracket are taken along \(\Sigma\), so we need no extension of either field away from \(\Sigma\). By \eqref{eq:D},
\begin{equation}\label{eq:ambient-derivatives}
 [X_{\mathcal H},V]=\Dt V+\frac{V(\gamma)}{\gamma}X_{\mathcal H},
\end{equation}
and the last term has zero symplectic product with every tangent vector. We can now evaluate the reduced metric and connection directly on \(\Sigma\). From \eqref{eq:jsq}, \eqref{eq:p2-262} and \eqref{eq:connection} we obtain
\begin{align}
 Q_\Sigma^{\alpha\beta}
 &=\langle[X_{\mathcal H},E^\alpha],E^\beta\rangle
 =c^\alpha_a Q^{ab}c^\beta_b,\qquad
 S_\Sigma^{\alpha\beta}=\langle[X_{\mathcal H},E^\alpha],[X_{\mathcal H},E^\beta]\rangle ,
 \label{eq:ambient-qs}\\
 \Gamma_\Sigma&=\tfrac12\big(X_{\mathcal H}Q_\Sigma-S_\Sigma\big)Q_\Sigma^{-1}.
 \label{eq:ambient-connection}
\end{align}
In \(Q_\Sigma^{\alpha\beta}\) the derivatives of the coefficients \(c^\alpha_a\) in \eqref{eq:ambient-basis} drop out because \(\langle J^a,J^b\rangle=0\). In \(S_\Sigma^{\alpha\beta}\) both vectors are differentiated, so we must keep these terms. The first equation in \eqref{app:red-struct} gives \(F_\Sigma^\alpha=[\widehat F_\Sigma^\alpha]\), where
\begin{equation}\label{eq:ambient-f}
 \widehat F_\Sigma^\alpha=[X_{\mathcal H},E^\alpha]
   -\Gamma_\Sigma^\alpha{}_\beta E^\beta,\qquad
 \widehat F_{\Sigma\alpha}=(Q_\Sigma)_{\alpha\beta}\widehat F_\Sigma^\beta ,
\end{equation}
and \((Q_\Sigma)_{\alpha\beta}\) is the inverse of \(Q_\Sigma^{\alpha\beta}\). We differentiate once more and take the symplectic product with \(\widehat F_{\Sigma\beta}\). The connection term vanishes because \(\langle\widehat F_\Sigma^\alpha,\widehat F_\Sigma^\beta\rangle=0\). As in \eqref{eq:p2-290}, we find
\begin{equation}\label{eq:ambient-curvature-coeff}
 \mathcal R_\Sigma^\alpha{}_\beta
 =\langle[X_{\mathcal H},\widehat F_\Sigma^\alpha],\widehat F_{\Sigma\beta}\rangle .
\end{equation}

To express this operator in the coordinates \(\Gamma^i\), consider a vector \(V\in T_\Gamma\Sigma\) with \([V]\in J_\Sigma(\tau)\). Then \(V=z_\alpha E^\alpha+\lambda X_H\). Since \(\langle\widehat F_{\Sigma\alpha},E^\beta\rangle=\delta_\alpha^\beta\) and \(\langle\widehat F_{\Sigma\alpha},X_H\rangle=0\), we have
\begin{equation}\label{eq:ambient-lift}
 z_\alpha=\widehat F_{\Sigma\alpha}^{\,k}\omega_{kj}V^j,\qquad
 V^i-\lambda X_H^i=E^{\alpha i}\widehat F_{\Sigma\alpha}^{\,k}\omega_{kj}V^j .
\end{equation}
The curvature maps \([V]=z_\alpha J_\Sigma^\alpha\) to \(z_\alpha\mathcal R_\Sigma^\alpha{}_\beta J_\Sigma^\beta\). The unique representative of the image in \(E_\Gamma\) is \(z_\alpha\mathcal R_\Sigma^\alpha{}_\beta E^\beta\). Inserting the expressions for \(z_\alpha\) and \(\mathcal R_\Sigma^\alpha{}_\beta\) from \eqref{eq:ambient-lift} and \eqref{eq:ambient-curvature-coeff}, we obtain the \(2d\times2d\) matrix
\begin{equation}\label{eq:ambient-curvature}
 \widehat{\mathcal R}_\Sigma{}^i{}_j(\Gamma)
 =E^{\beta i}\,
 \langle[X_{\mathcal H},\widehat F_\Sigma^\alpha],\widehat F_{\Sigma\beta}\rangle\,
 \widehat F_{\Sigma\alpha}^{\,k}\omega_{kj} .
\end{equation}
All factors are evaluated at \(\Gamma\in\Sigma\). The same contractions as in \eqref{eq:ambient-lift} give
\begin{equation}\label{eq:ambient-action}
 \widehat{\mathcal R}_\Sigma E^\alpha=\mathcal R_\Sigma^\alpha{}_\beta E^\beta,\qquad
 \widehat{\mathcal R}_\Sigma X_H=0,\qquad
 \tr\widehat{\mathcal R}_\Sigma=\mathsf R_\Sigma .
\end{equation}
The reduced curvature determines the action on \(E_\Gamma\). Formula~\eqref{eq:ambient-curvature} extends this action to \(T_\Gamma\mathcal M\) by annihilating every vector symplectically orthogonal to all the \(\widehat F_\Sigma^\alpha\).

By \eqref{eq:framechange}, the \(\widehat F_\Sigma^\alpha\) and the \(E^\alpha\) transform by the same matrix under a change of basis in \(E_\Gamma\). All frame indices in \eqref{eq:ambient-curvature} are contracted, so the result is independent of the basis.

A hyper-Weyl transformation leaves \(E_\Gamma\) and \(X_{\mathcal H}|_\Sigma\) unchanged. We can use the same basis \(E^\alpha\) in both calculations. Since the Lie brackets involve only derivatives along \(\Sigma\), the entire matrix \(\widehat{\mathcal R}_\Sigma{}^i{}_j\) is hyper-Weyl invariant on \(\Sigma\). The separate transformation \eqref{eq:shear} can change the representatives in phase space while preserving the reduced operator and its trace.

We have related the traces of \(\mathcal R_\Sigma\) and \(\mathcal R\) in \eqref{eq:geometricidentity}. To relate the operators, we again assume that \(q^{ab}\) is invertible and choose the \(E^\alpha\) so that their projections form a parallel basis.

The condition \(c^\alpha_aP^a=0\) must hold along the entire trajectory. Writing \(u^a=\nabla P^a\) and differentiating, we find \((\nabla c^\alpha_a)P^a=-c^\alpha_a u^a\). This fixes the component of \(\nabla c^\alpha_a\) along \(P_a\). We set the orthogonal component equal to zero, so that
\begin{equation}\label{eq:adapted-coeff}
 \nabla c^\alpha_a=-\eta^\alpha P_a,\qquad
 \eta^\alpha=\frac{c^\alpha_a u^a}{w}.
\end{equation}
This linear system has a local solution for any initial basis of \(E_\Gamma\). It preserves tangency, since \(-\eta^\alpha w+c^\alpha_a u^a=0\). It also makes \(Q_\Sigma^{\alpha\beta}=c^\alpha_a Q^{ab}c^\beta_b\) constant. Indeed, \(\nabla Q^{ab}=0\), and the other two terms in the derivative vanish by \(c^\alpha_aP^a=c^\beta_bP^b=0\).

To verify that the basis is parallel we also need \(S_\Sigma\). Set \(U=P_aJ^a\). Differentiating \(E^\alpha=c^\alpha_aJ^a\) and using \eqref{eq:p2-282} and \eqref{eq:adapted-coeff} gives
\begin{equation}\label{eq:adapted-velocity}
 T^\alpha\equiv\Dt E^\alpha=c^\alpha_aF^a-\eta^\alpha U .
\end{equation}
Since \(\langle F^a,U\rangle=P^a\) and \(c^\alpha_aP^a=0\), we have \(\langle T^\alpha,T^\beta\rangle=\langle T^\alpha,U\rangle=0\). The \(T^\alpha\) are tangent to \(\Sigma\) because \(X_H\) and \(E^\alpha\) are tangent. It follows from \eqref{eq:ambient-derivatives} that \(S_\Sigma=0\). Since \(Q_\Sigma\) is constant, \eqref{eq:ambient-connection} now gives \(\Gamma_\Sigma=0\).

In this parallel basis \(\widehat F_\Sigma^\alpha-T^\alpha\) is proportional to \(X_H\). Its derivative is also proportional to \(X_H\), since \(\Dt X_H=0\). Both terms drop out of the symplectic product in \eqref{eq:ambient-curvature-coeff}, leaving
\begin{equation}\label{eq:reduced-second}
 \mathcal R_\Sigma^{\alpha\beta}
 \equiv\mathcal R_\Sigma^\alpha{}_\lambda Q_\Sigma^{\lambda\beta}
 =\langle\Dt T^\alpha,T^\beta\rangle .
\end{equation}

Differentiating \eqref{eq:adapted-velocity} introduces \(P_aF^a\) and \(\Dt U\). To evaluate the first term we expand \(X_H\) in the basis \((J,F)\) using \eqref{eq:p2-242} and \eqref{eq:aw}. For the second we differentiate \(U=P_aJ^a\). This gives
\begin{equation}\label{eq:adapted-longitudinal}
 X_H=u_aJ^a-P_aF^a,\qquad \Dt U=u_aJ^a+P_aF^a .
\end{equation}
Hence \(P_aF^a=u_aJ^a-X_H\) and \(\Dt U=2u_aJ^a-X_H\). Substituting into the derivative of \eqref{eq:adapted-velocity}, we obtain
\begin{align}
 \Dt T^\alpha
 &=-c^\alpha_a\mathcal R^a{}_bJ^b-\eta^\alpha(P_aF^a+\Dt U)-(\Dt\eta^\alpha)U
 \label{lc:DF}\\
 &=-c^\alpha_a\mathcal R^a{}_bJ^b-\eta^\alpha(3u_aJ^a-2X_H)-(\Dt\eta^\alpha)U .
 \label{lc:DFresult}
\end{align}
The terms proportional to \(X_H\) and \(U\) vanish upon contraction with \(T^\beta\). Using \(\langle J^b,T^\beta\rangle=-Q^{bc}c^\beta_c\) and \eqref{eq:adapted-coeff} for \(\eta^\alpha\), we find from \eqref{eq:reduced-second}
\begin{equation}\label{eq:reduced-bilinear}
 \mathcal R_\Sigma^{\alpha\beta}
 =c^\alpha_a c^\beta_b\left(\mathcal R^a{}_cQ^{cb}+\frac{3}{w}u^au^b\right).
\end{equation}
The initial basis in \eqref{eq:adapted-coeff} was arbitrary. Hence \eqref{eq:reduced-bilinear} holds in any basis of the reduced plane. By \eqref{eq:adapted-velocity}, the O'Neill endomorphism of Durán and Vitório~\cite[Eq.~(4.5)]{duranvitorio2017} maps \(E^\alpha\) to \(-\eta^\alpha U\). Since \(P_aP_bQ^{ab}=w\), the correction in their Theorem~4.5 is \(3w\eta^\alpha\eta^\beta\) in our conventions, precisely the second term in \eqref{eq:reduced-bilinear}.

To express the result in the original basis \(J^a\), let \(\Pi\) project orthogonally to \(P\) with respect to \(Q\), and denote the projection of \(u=\nabla P\) by \(v\),
\begin{equation}\label{app:red-projector}
 \Pi^a{}_b=\delta^a_b-\frac{P^aP_b}{w},\qquad v^a=\Pi^a{}_b u^b .
\end{equation}
The vectors \(\Pi^a{}_bJ^b\) span \(E_\Gamma\). In terms of the basis \(E^\alpha\) we have
\begin{equation}\label{eq:transverse-resolution}
 \Pi^a{}_b=Q^{ac}c^\alpha_c(Q_\Sigma)_{\alpha\beta}c^\beta_b,\qquad
 \Pi^a{}_bJ^b=Q^{ac}c^\alpha_c(Q_\Sigma)_{\alpha\beta}E^\beta .
\end{equation}
Indeed, both sides of the first identity annihilate \(P^b\) and act as the identity on each \(Q^{bc}c^\lambda_c\) by \eqref{eq:ambient-qs}. Contracting with \(J^b\) gives the second identity. Applying \(\widehat{\mathcal R}_\Sigma\) to it and using \eqref{eq:ambient-action}, we obtain
\begin{equation}\label{eq:projected-matrix}
 \widehat{\mathcal R}_\Sigma(\Pi^a{}_bJ^b)=(\mathcal R_\Sigma)^a{}_bJ^b,\qquad
 (\mathcal R_\Sigma)^a{}_b=Q^{ac}c^\alpha_c(Q_\Sigma)_{\alpha\beta}
 \mathcal R_\Sigma^\beta{}_\lambda c^\lambda_b .
\end{equation}
We substitute \(\mathcal R_\Sigma^\beta{}_\lambda=\mathcal R_\Sigma^{\beta\delta}(Q_\Sigma)_{\delta\lambda}\) and use \eqref{eq:reduced-bilinear}. Each pair of coefficients \(c\) then gives a projector by \eqref{eq:transverse-resolution}, so
\begin{equation}\label{app:red-operator}
 (\mathcal R_\Sigma)^a{}_b
 =\Pi^a{}_c\mathcal R^c{}_e\Pi^e{}_b+\frac{3}{w}v^av_b .
\end{equation}
The \(d\times d\) matrix \eqref{app:red-operator} acts on \(J_\Gamma\) and annihilates \(U=P_aJ^a\). The \(2d\times2d\) matrix \eqref{eq:ambient-curvature} acts on \(T_\Gamma\mathcal M\). Equation~\eqref{eq:projected-matrix} shows that the two operators agree on \(E_\Gamma\).

Taking the trace of \eqref{app:red-operator} and using \(\Pi^2=\Pi\) and \(v^av_a=u^au_a-(P^au_a)^2/w\), we obtain
\begin{equation}\label{app:red-trace}
 \mathsf R_\Sigma=\mathsf R-\frac{\mathcal R_{ab}P^aP^b}{w}
 +3\left[\frac{u^au_a}{w}-\frac{(P^au_a)^2}{w^2}\right] .
\end{equation}
In the notation of \eqref{eq:source1794} the right-hand side is \(\mathsf R+(3a_3-a_2)/w-3a_1^2/w^2\). This is precisely the expression obtained in \eqref{eq:localDTB} by transporting \(\beta\). The two calculations agree pointwise on \(\Sigma\), before any integration by parts.

\section{The linearized reduced curvature}\label{app:lincurv}

We derive \eqref{eq:lincurv} for arbitrary fluctuations \(h_1,h_2,k^{ab}\) without introducing a primitive. We first compute the curvature of the full Jacobi curve, then apply the reduction formula \eqref{lc:lemma} of Section~\ref{sec:reduction} and separate the trace and trace-free parts at first order.

\subsection{The frame and its transport}\label{lc:sec-setup}
Take the frame $e^a=\delta^a$ and $u_a=\nabla_a$ of \eqref{eq:p2-38}. Since $\langle v,e^a\rangle=-\dd x^a(v)$ and $\langle v,u_b\rangle=Dp_b(v)$, the data \eqref{ab:variables} of the perturbed form \eqref{eq:adsperturb} are
\begin{equation}\label{lc:expansion}
 J^a=e^a-\lambda k^{ab}u_b,\qquad \rho=(-1)^d(1-\lambda h_2)\sqrt{|\det g|} .
\end{equation}
A dot is the derivative $\dd/\dd t$ of \eqref{eq:p2-237}: $L_H$ on vector fields, and $X_H$ on functions and on the entries of matrices of functions. Derivatives of a scalar $f$ are collected in the matrices
\begin{equation}\label{lc:matrices}
 f_x=(\nabla_af),\quad f_p=(\delta^af),\quad f_{xx}=(\nabla_{(a}\nabla_{b)}f),\quad
 f_{pp}=(\delta^a\delta^bf),\quad f_{xp}=(\nabla_a\delta^bf),
\end{equation}
which are \eqref{eq:adshess} before the projection \eqref{eq:tilde-def}; throughout this appendix $h$ abbreviates $h_1$. Indices are moved with $g$, $\ii$ denotes $g$, $U:V=U^{ab}V_{ab}$, and $U_\perp=\pi U\pi$ with $\pi$ of \eqref{eq:linear-proj}. The Levi-Civita derivative along $X_H$ is written
\begin{equation}\label{lc:BH}
 \mathcal B_HT=\big(H^{\underline c}\nabla_c-H_c\delta^c\big)T\quad(T^{ab}),
\end{equation}
so that $\mathcal B_H=X_H$ on functions and $\mathcal B_H=\mathcal B+\lambda(h^{\underline c}\nabla_c-h_c\delta^c)$.

The vectors $J^a$ and $u_a$ form a Darboux basis, $\langle u_a,u_b\rangle=0$ and $\langle J^a,u_b\rangle=\delta^a_b$. With $X_H=H^{\underline c}u_c-H_ce^c$, $[e^a,u_b]=\Gamma^a_{bc}(g)e^c$ and $[u_a,u_b]=\Lambda(p_ag_{bc}-p_bg_{ac})e^c$, their transport in this basis is
\begin{equation}\label{lc:transport}
 \dot J=(V-\Gamma_H)J-qu,\qquad \dot u=MJ-(V-\Gamma_H)^Tu,\qquad V=\lambda(h_{xp}^T-kM),
\end{equation}
where $(\Gamma_H)^a{}_b=H^{\underline c}\Gamma^a_{cb}(g)$ collects the connection terms. Here $q^{ab}=\langle[X_H,J^a],J^b\rangle$ is the matrix of \eqref{ab:leading}, so that $\gamma^{d-1}=|\rho^2P^T(\adj q)P|$, and $M_{ab}=\nabla_aH_b+\Lambda[(NH)g_{ab}-p_aH_{\underline b}]$, symmetric by the bracket $[u_a,u_b]$. To the order we need,
\begin{equation}\label{lc:qM}
 \begin{gathered}
 q=\ii+\lambda\big(h_{pp}+\mathcal B_Hk\big)+O(\lambda^2),\qquad M=M_0+\lambda M_1,\\
 M_0=\Lambda(p^2g-pp^T),\qquad
 M_1=h_{xx}+\Lambda\big((Nh)\,g-\tfrac12(ph_p^T+h_pp^T)\big).
 \end{gathered}
\end{equation}
We write $\gamma=\gamma_0e^{\varsigma}$; in the background $q=g^{-1}$, $P^a=p^a$ and $\rho^2=|\det g|$, so $\varsigma=O(\lambda)$.

\subsection{The curvature of the full plane}\label{lc:sec-full}
Transport by $\Gamma_H$ and by $V$ is a change of frame, so for frame tensors we use the derivative
\begin{equation}\label{lc:nablaframe}
 \nabla T=\mathcal B_HT-VT-TV^T\quad(T^{ab}),
\end{equation}
and the analogous rules for other index positions. Then \eqref{lc:transport} reads $\nabla J=-qu$ and $\nabla u=MJ$. Applying $\nabla$ to the first relation and eliminating $u=-q^{-1}\nabla J$ gives
\begin{equation}\label{lc:secondJ}
 \nabla^2J=(\nabla q)q^{-1}\nabla J-qMJ .
\end{equation}
In the parameter $\tau$ the derivative is $\mathcal D=\gamma^{-1}\nabla$, and with $\gamma=\gamma_0e^\varsigma$,
\begin{equation}\label{lc:fullcurv}
 \begin{gathered}
 (\mathcal D-\Gamma)^2J+\mathcal RJ=0,\qquad \Gamma=\frac1{2\gamma}Zq^{-1},\\
 Z=\nabla q-(X_H\log\gamma)\,q,\qquad \mathcal R=\mathcal D\Gamma-\Gamma^2+\gamma^{-2}qM .
 \end{gathered}
\end{equation}
The vectors $J$ and $\mathcal DJ$ span the tangent space, so the absence of a $\mathcal DJ$ term fixes $\Gamma$ uniquely. The derivative \eqref{lc:nablaframe} already carries the rotation of the frame, so in the original frame the connection matrix of \eqref{eq:connection} is $(V-\Gamma_H)/\gamma+\Gamma$, with $\Gamma$ the remaining piece written here. Either way $\mathcal D-\Gamma$ is the covariant derivative of Section~\ref{sec:jacobi} along the orbit, and $\mathcal R$ is its Jacobi curvature \eqref{eq:struct}.

\subsection{The reduced curvature to first order}\label{lc:sec-first}
We now use \eqref{lc:lemma} with the full curvature \eqref{lc:fullcurv} and the projector \(\Pi\) defined in \eqref{eq:reduction-projector}.
In the background $\nabla P=0$, so the second term of \eqref{lc:lemma} is of second order. The background curvature \eqref{lc:fullcurv} is $\mathcal R_0=\gamma_0^{-2}gM_0=\kappa\gamma_0^{-2}\pi$ on $\Sigma$. For a vector $v$ in the perturbed transverse space $p\cdot v=O(\lambda)$, and $\Pi p=O(\lambda)$, so $\Pi\mathcal R_0\Pi v=\kappa\gamma_0^{-2}v+O(\lambda^2)$. Hence
\begin{equation}\label{lc:R1}
 \mathcal R_{\Sigma,1}=\pi\mathcal R_1\pi ,
\end{equation}
where $\mathcal R_1$ is the first-order term of \eqref{lc:fullcurv} at the same point. In the background $Z=0$ and $\Gamma=0$, and $\nabla$ reduces to $\mathcal B$. With $\gamma_0=(p^2)^{1/(d-1)}$ and $\gamma=\gamma_0e^{\lambda\varsigma_1}$, \eqref{lc:fullcurv} gives, with the second index raised by $g$,
\begin{equation}\label{lc:R1full}
 \gamma_0^2\mathcal R_1=\tfrac12\mathcal BZ_1+q_1M_0+M_1-2\varsigma_1M_0 .
\end{equation}
Here $q_1=h_{pp}+\mathcal Bk$, $M_0$ and $M_1$ are those of \eqref{lc:qM}, and $\gamma^{d-1}=|\rho^2\det q\,w|/\gamma$ gives $(d-1)\varsigma_1=-2h_2+\Pi:q_1+2Nh_1/p^2$. By \eqref{lc:nablaframe} and $V=\lambda(h_{xp}^T-kM_0)+O(\lambda^2)$,
\begin{equation}\label{lc:Z1}
 Z_1=\mathcal Bq_1-h_{xp}-h_{xp}^T+kM_0+M_0k-\Big(B\varsigma_1-\frac{2Bh_1}{(d-1)p^2}\Big)g ,
\end{equation}
where the last term is the first-order part of $X_H\log\gamma$, the second piece being $X_{h_1}\log\gamma_0$.

\paragraph{Trace-free part.} The transverse parts are $(q_1M_0)_\perp=\kappa(q_1)_\perp$, $(kM_0+M_0k)_\perp=2\kappa k_\perp$ and $(M_1)_\perp=(h_{xx})_\perp+\Lambda(Nh_1)\pi$, while $M_0$ and $g$ are pure trace. Hence
\begin{equation}\label{lc:tf}
 \gamma_0^2\mathcal R_{\Sigma,1}^\sim=(h_1)_{xx}^\sim+\tfrac12\mathcal Bz+\kappa\big(q_1^\sim+\mathcal B\mathring k\big)=W ,
\end{equation}
with $z$ of \eqref{eq:mainqz} and $W$ of \eqref{eq:Wshape}.

\paragraph{Trace.} Write $K=\Pi:k$. From \eqref{lc:Z1}, $\Pi:Z_1=-2\big(A\widetilde h-Bh_1/\mu^2\big)+2\kappa K$ on $\Sigma$, where $\widetilde h=h_1-H_0h_2$ and $A\widetilde h=Ah_1-Bh_2$ there. Further $\Pi:(q_1M_0)=\kappa\Pi:q_1$, $\Pi:M_1=Oh_1+(d-1)\Lambda Nh_1$ with $O=\Box-B^2/p^2$, and $\mu^2\Pi:h_{pp}=(\Delta_{d-1}+(d-1)N)h_1$ on $\Sigma$. The terms with $K$ cancel, and
\begin{equation}\label{lc:trace}
 \gamma_0^2\tr\mathcal R_{\Sigma,1}=-BAh_1+\Box h_1-\Lambda\Delta_{d-1}h_1-4\Lambda Nh_1+B^2h_2+4\kappa h_2 .
\end{equation}
By $[A,B]=\Box-\Lambda\Delta_{d-1}$, $A(H_0f)=H_0Af+Bf$ and $NH_0=p^2$, the operator \eqref{eq:p2-54} gives $(L_{11}\widetilde h)|_\Sigma=-BAh_1+\Box h_1-\Lambda\Delta_{d-1}h_1-2\Lambda(2N+d-3)h_1+B^2h_2+4\kappa h_2$. Hence
\begin{equation}\label{lc:traceresult}
 \gamma_0^2\tr\mathcal R_{\Sigma,1}=(\mathcal O\widetilde h)\big|_\Sigma+2(d-3)\Lambda h_1 .
\end{equation}

\paragraph{The perturbed surface.} The coefficient $\mathcal R_{\Sigma,1}$ compares the curvatures at the same point of $\Sigma$, which lies on the level set $H=\lambda h_1$ of the perturbed Hamiltonian. The equations \eqref{eq:nonlinear-omega} hold on $H=0$. The background trace $\tr\mathcal R_0=(d-1)\Lambda(p^2)^{(d-3)/(d-1)}$ depends on the level, and on $H=0$ one has $p^2=\mu^2-2\lambda h_1+O(\lambda^2)$. Restricted to $H=0$ and pulled back to $\Sigma$ along the momentum rays, the trace is therefore
\begin{equation}\label{lc:onshell}
 \gamma_0^2\big(\mathsf R_\Sigma-\lambda_\delta\big)\big|_{H=0}
 =\lambda\big(\gamma_0^2\tr\mathcal R_{\Sigma,1}-2(d-3)\Lambda h_1\big)+O(\lambda^2)
 =\lambda(\mathcal O\widetilde h)\big|_\Sigma+O(\lambda^2).
\end{equation}
The background curvature is proportional to the identity at every level, so the trace-free part and $\nabla_\Sigma\mathcal R_\Sigma$ need no such correction.

\section{Gauge invariance of the additional action}\label{app:extra-inv}

This appendix proves directly that $S_{\rm extra}$ of \eqref{eq:extraads} is invariant, up to integrals of total derivatives, under
\begin{equation}\label{inv:gauge}
 \delta h_1=B\epsilon,\qquad \delta\mathring k=-\epsilon_{pp}^\sim ,
\end{equation}
for every function $\epsilon$. Neither field is represented through a primitive. We use the notation of Appendix~\ref{app:lincurv}, write $\simeq$ for equality under $\Sig$ up to total derivatives, and put
\begin{equation}\label{inv:notation}
 \begin{gathered}
 \sigma_f=(f_{xp}+f_{xp}^T)^\sim,\qquad T_f=(f_{xx}-\kappa f_{pp})^\sim,\\
 c'=\frac{2(d-2)(d+1)}{(d-1)\mu^2},\qquad O_\Lambda=\bp+\Lambda(\Delta_{d-1}+d-1)
 \end{gathered}
\end{equation}
for a function $f$, with the matrices \eqref{lc:matrices}.

\subsection{The variation of the transverse tensors}\label{inv:sec-derivs}
We need $\delta^b(Bf)=\nabla^bf+B\delta^bf$ and the commutators $[\nabla_a,\nabla_c]f=\Lambda(p_a\delta_cf-p_c\delta_af)$ on functions and $[\nabla_a,\nabla_c]V^b=\Lambda(p_a\delta_c-p_c\delta_a)V^b+\Lambda(\delta^b_ag_{dc}-\delta^b_cg_{da})V^d$ on vectors. Under the projection $\sim$ terms containing $p^a$, $p^b$ or $g^{ab}$ drop out, and $\mathcal B$ commutes with the projection. The variations of the three tensors \eqref{eq:mainqz} under \eqref{inv:gauge} follow. From $\delta^a\delta^b(B\epsilon)=\nabla^a\delta^b\epsilon+\nabla^b\delta^a\epsilon+\mathcal B\delta^a\delta^b\epsilon$ and $\delta\mathring k=-\epsilon_{pp}^\sim$,
\begin{equation}\label{inv:dpp}
 \delta q_1^\sim=\big((B\epsilon)_{pp}-\mathcal B\epsilon_{pp}\big)^\sim=\sigma_\epsilon .
\end{equation}
From $\nabla^a\delta^b(B\epsilon)=\nabla^a\nabla^b\epsilon+\mathcal B\nabla^a\delta^b\epsilon+p_c[\nabla^a,\nabla^c]\delta^b\epsilon$, whose last term projects to $-\kappa\epsilon_{pp}^{ab}$, and $\delta z=\mathcal B\,\delta q_1^\sim-\sigma_{B\epsilon}$,
\begin{equation}\label{inv:dz}
 \delta z=-2\epsilon_{xx}^\sim+2\kappa\epsilon_{pp}^\sim .
\end{equation}
From $\nabla^a\nabla^b(B\epsilon)=\mathcal B\nabla^a\nabla^b\epsilon+p_c[\nabla^a,\nabla^c]\nabla^b\epsilon+\nabla^a\big(p_c[\nabla^b,\nabla^c]\epsilon\big)$, whose last two terms project to $-\kappa\epsilon_{xp}^{ba}$ and $-\kappa\epsilon_{xp}^{ab}$,
\begin{equation}\label{inv:dxx}
 \delta (h_1)_{xx}^\sim=(B\epsilon)_{xx}^\sim=\mathcal B\epsilon_{xx}^\sim-\kappa\sigma_\epsilon .
\end{equation}
Inserted in \eqref{eq:Wshape} these three give $\delta W=0$, which is \eqref{eq:Wgauge}.

\subsection{Reduction to a bilinear identity}
The first-order change of \eqref{eq:extraads} is linear in $(h_1,\mathring k)$ and in $\epsilon$. In it the terms with $\mathring k$ combine into $4\kappa\,\sigma_\epsilon:(q_1^\sim-\mathcal B\mathring k)=4\kappa\,\sigma_\epsilon:(h_1)_{pp}^\sim$, and with $z=\mathcal Bq_1^\sim-\sigma_{h_1}$ the remaining terms give
\begin{equation}\label{inv:J}
 \delta S_{\rm extra}\simeq\frac{d-1}{2}\Big[J+c'\Sig h_1O_\Lambda B\epsilon\Big],\qquad
 J=\Sig\big[\sigma_{h_1}:T_\epsilon-\sigma_\epsilon:T_{h_1}\big].
\end{equation}
Thus $\mathring k$ drops out, and invariance is the identity $J\simeq-c'\Sig h_1O_\Lambda B\epsilon$ between the two functions $h_1$ and $\epsilon$.

\subsection{Tools}
Horizontal derivatives obey
\begin{equation}\label{eq:ads-comm-app}
 [\nabla_a,\nabla_b]f=\Lambda(p_a\delta_b-p_b\delta_a)f,\qquad [\nabla_a,\nabla_b]V^c=\Lambda(p_a\delta_b-p_b\delta_a)V^c+\Lambda(\delta^c_aV_b-\delta^c_bV_a).
\end{equation}
Horizontal derivatives are integrated by parts freely, since $\nabla_a$ annihilates $\delta(H_0)$ and $\pi$. Projected momentum derivatives are integrated by parts on the sphere of momentum directions; with $\delta_b\pi^b{}_a\,{}=-(d-1)p_a/p^2$ this gives
\begin{equation}\label{inv:adjoints}
 \begin{gathered}
 \Sig(A_\perp f)g\simeq\Sig f\Big(A_\perp-\frac{d-1}{\mu^2}B\Big)g,\\
 \Sig\,\pi\delta f\cdot\pi\nabla g\simeq-\Sig gA_\perp f,\qquad
 \Sig\,\pi\delta f\cdot\pi\delta g\simeq-\frac1{\mu^2}\Sig f\Delta_{d-1}g .
 \end{gathered}
\end{equation}
The commutators needed are
\begin{equation}\label{inv:comm}
 \begin{gathered}
 [\bp,B]=\Lambda\big[(d-1)B-2\mu^2A_\perp\big],\qquad [\bp,A_\perp]=\frac2{\mu^2}\bp B-\Lambda(d-3)A_\perp,\\
 [\Delta_{d-1},B]=-(d-1)B+2\mu^2A_\perp,\qquad [\Delta_{d-1},A_\perp]=(d-3)A_\perp-\frac2{\mu^2}B\Delta_{d-1} ,
 \end{gathered}
\end{equation}
on $\Sigma$. The first follows from $[\Box,B]=\Lambda(2BN+(d-1)B-2p^2A)$, obtained from \eqref{eq:ads-comm-app}. The second follows from $A_\perp\bp f=\Pi^{cd}\nabla_c\delta_d(\Pi^{ab}\nabla_a\nabla_bf)$: the derivative $\delta_d\Pi^{ab}$ gives $-2\bp Bf/p^2-\Lambda A_\perp f$, and the commutators of three horizontal derivatives give $\Lambda(d-2)A_\perp f$, the two curvature terms of the first commutator canceling each other. The last two are the identities $\Delta\ell=-(d-1)\ell$, $\nabla^2\ell=-\ell g$ and the Bochner formula with Ricci tensor $(d-2)g$ on the unit sphere $S^{d-1}$, applied to the first harmonic $\ell=v\cdot p/|p|$ with $v$ replaced by $\nabla$, which commutes with $\delta$.

\subsection{The two pairs of terms}
Split each trace-free contraction as $U^\sim:V^\sim=U_\perp:V_\perp-\tfrac{1}{d-1}\tr U_\perp\tr V_\perp$, with $\tr(f_{xp})_\perp=A_\perp f$, $\tr(f_{xx})_\perp=\bp f$ and $\mu^2\tr(f_{pp})_\perp=(\Delta_{d-1}+(d-1)N)f$.

\paragraph{The pair with $f_{xx}$.} Integrating the outer horizontal derivative by parts, then using $\Pi^{ce}\nabla_c\nabla_e\delta_df=\delta_d(\bp f)-(\delta_d\Pi^{ce})\nabla_c\nabla_ef$ and $\pi(f_{xx}p)=\pi\nabla(Bf)+\tfrac12\kappa\pi\delta f$,
\begin{equation}\label{inv:U}
 \Sig(f_{xp})_\perp:g_{xx}\simeq\Sig gA_\perp\bp f+\frac2{\mu^2}\Sig(Bf)\bp g+\Lambda\Sig gA_\perp f .
\end{equation}
Write $J=J_{xx}+J_{pp}$, with $J_{xx}=\Sig[\sigma_{h_1}:(\epsilon_{xx})^\sim-\sigma_\epsilon:(h_1)_{xx}^\sim]$ and $J_{pp}=-\kappa\Sig[\sigma_{h_1}:\epsilon_{pp}^\sim-\sigma_\epsilon:(h_1)_{pp}^\sim]$. Applying \eqref{inv:U} with $(f,g)=(h_1,\epsilon)$ and $(\epsilon,h_1)$, subtracting the traces, and moving all operators onto $\epsilon$ with \eqref{inv:adjoints} and \eqref{inv:comm},
\begin{equation}\label{inv:Jxx}
 J_{xx}\simeq-c'\Sig h_1\big(B\bp+(d-1)\Lambda B-\mu^2\Lambda A_\perp\big)\epsilon .
\end{equation}
In flat space this is $-c'\Sig h_1\bp B\epsilon$, and the identity follows at once.

\paragraph{The pair with $f_{pp}$.} Integrating the horizontal derivative and then one projected momentum derivative by parts,
\begin{equation}\label{inv:V}
 \begin{aligned}
 &\Sig\big[(f_{xp})_\perp:g_{pp}-(g_{xp})_\perp:f_{pp}\big]
 \simeq-\frac{d-1}{\mu^2}\Sig\big[\pi\delta f\cdot\pi\delta(Bg)-\pi\delta f\cdot\pi\nabla g\big]\\
 &\qquad -\frac1{\mu^2}\Sig\big[\pi\nabla(Ng)\cdot\pi\delta f+(Nf)A_\perp g\big].
 \end{aligned}
\end{equation}
In $J_{pp}$, \eqref{inv:V} with $(f,g)=(\epsilon,h_1)$ contributes $2\kappa\mu^{-2}\Sig[(Nh_1)A_\perp\epsilon-(N\epsilon)A_\perp h_1]$, and the traces contribute the same expression with the opposite sign, so the terms with $N$ cancel. With \eqref{inv:adjoints} and \eqref{inv:comm} the rest gives
\begin{equation}\label{inv:Jpp}
 J_{pp}\simeq-c'\Sig h_1\big(\Lambda B\Delta_{d-1}+\mu^2\Lambda A_\perp\big)\epsilon .
\end{equation}

\subsection{Result}
Adding \eqref{inv:Jxx} and \eqref{inv:Jpp}, the terms with $A_\perp$ cancel and
\begin{equation}\label{inv:Jresult}
 J\simeq-c'\Sig h_1\big(B\bp+\Lambda B\Delta_{d-1}+(d-1)\Lambda B\big)\epsilon\simeq-c'\Sig h_1O_\Lambda B\epsilon ,
\end{equation}
where the last step uses the first and third commutators in \eqref{inv:comm}: $O_\Lambda B=B\bp+\Lambda\big[(d-1)B-2\mu^2A_\perp\big]+\Lambda(B\Delta_{d-1}-(d-1)B+2\mu^2A_\perp)+(d-1)\Lambda B$. By \eqref{inv:J}, $\delta S_{\rm extra}\simeq0$. The coefficient $c'$ of the scalar term in \eqref{eq:extraads} is the only one for which this holds.

\section{The quadratic action by direct expansion}\label{app:frame}

This appendix expands the action \eqref{eq:originalaction} to second order and so proves \eqref{eq:splitads} by computation, independently of the argument of Section~\ref{sec:quad-from-eom}. On the way it re-derives the couplings \eqref{eq:cosmological-main}, reproduces the trace-free half of \eqref{eq:lincurv}, and ends with the local form of \eqref{eq:splitads}, in which the discarded total derivative is written out.

Two obstacles stand in the way of a direct expansion, and Sections~\ref{af:s-surface}--\ref{af:s-adapted} remove them.

The first is that the domain of integration moves. The surface $\Sigma=\{H=0\}$ depends on $h_1$, so the integrals in \eqref{eq:originalaction} are taken over a field-dependent set. Section~\ref{af:s-surface} replaces $\Sigma$ by the background surface $\Sigma_0=\{H_0=0\}$, by projecting radially inside each momentum fiber, and records the weight that this substitution produces.

The second is that the object whose derivatives enter the action, the plane $\ker I$, also moves, and that it moves inside a space of planes rather than along a vector field. Sections~\ref{af:s-frame} and~\ref{af:s-adapted} build a frame in two stages: first one adapted to the background, in which the transport of the planes along the flow is a matrix $\mathsf A$ computed in \eqref{af:blocks}; then a rotation of that frame whose first half spans the actual distribution. The rotation is not unique, since only the plane spanned by its first half is prescribed and the complementary plane may be chosen freely. We use that freedom to make the rotation commute with the background transport. Section~\ref{af:s-trace} shows what this buys: a trace against the background transport matrix removes the rotation entirely, and with it every second-order quantity except one scalar.

After that the computation is mechanical. Section~\ref{af:s-first} evaluates the first-order data, Section~\ref{af:s-hessian} assembles the second-order coefficient, Section~\ref{af:s-split} separates its trace and trace-free parts, and Section~\ref{af:s-radial} performs one integration in the radial direction, which converts the integral of the trace part into the generating action \eqref{eq:gen-main} together with a scalar that joins the second functional. Section~\ref{af:s-result} states the result, Section~\ref{af:s-curv} recovers the equation of the distribution as a curvature condition, and Section~\ref{af:s-local} gives the identity between densities.

\subsection{Setup}\label{af:s-sec-fields}
The fields and their fluctuations are those of \eqref{eq:adsperturb}, the background is \eqref{eq:vacuum-main}, and the notation for derivatives is that of \eqref{eq:p2-38}, \eqref{eq:adshess} and \eqref{eq:linear-proj}. We write $[\lambda^j]F$ for the coefficient of $\lambda^j$ in $F$, and $\kappa=\Lambda\mu^2$ as in \eqref{eq:vacuum-main}.

Two features of \eqref{eq:adsperturb} are worth recording, since the expansion uses them. First, a decomposable $d$-form is a product of $d$ independent one-forms, and the one-forms are determined by it only up to a linear substitution; near the background every such form can be written with the $\dd x^a$ block of the substitution equal to the identity, because the determinant of that block is nonzero there and dividing it out changes only the overall factor, which is absorbed into the amplitude. Second, the kernel of the form is the set of vectors on which $\dd x^a=-\lambda k^{ab}Dp_b$, and since the Christoffel term drops out of $\omega=Dp_a\wedge \dd x^a$ by the symmetry of $\Gamma^c_{ab}$,
\begin{equation}\label{af:lagcond}
 \omega\big|_{\ker I}=-\lambda\,k^{ab}\,Dp_a\wedge Dp_b ,
\end{equation}
which vanishes precisely when $k^{ab}=k^{ba}$. So the Lagrangian condition of Appendix~\ref{app:lagrangian-paper2} is exactly the symmetry assumed in \eqref{eq:adsperturb}, with no expansion in $\lambda$.

The action is \eqref{eq:originalaction}. With $\mathcal K_{0,n}=\langle\beta,\Dt^{n}\beta\rangle$, $\beta=(\iota_XI)|_\Sigma$, $X=X_H$ and $\Dt=\gamma^{-1}\mathsf L_H$ as in \eqref{eq:D}, and with $\gamma$ and $\sigma$ of \eqref{eq:p2-166}, \eqref{eq:p2-196}, it reads
\begin{equation}\label{af:action}
 S=\int \dd\Gamma\,\delta(H)\gamma
 \left[-\frac{\langle\beta,\Dt^{d+1}\beta\rangle}{\sigma(d+1)!}
 +\frac{\lambda_\delta}{6}\right]+\lambda_\theta\int \dd\Gamma\,\theta(-H),
\end{equation}
and the quantity to be computed is $S^{(2)}=[\lambda^2]S$. Here $\langle\,\cdot\,,\,\cdot\,\rangle$ is the pairing \eqref{eq:pair}, and $G=\langle\beta,\mathsf L_H^{d-1}\beta\rangle$ with $\gamma^{d-1}=|G|/(d-1)!$.

We work in a neighborhood of the background in which $G\ne0$, so that $\gamma$ and $\sigma$ are defined and the pairing is nondegenerate. Integrated identities are used with vanishing boundary fluxes. Momentum integrals are taken first for a positive definite metric; for Lorentzian anti-de Sitter space the resulting tensor contractions are continued, as in Appendix~\ref{app:residue}.

Matrix conventions are those of Appendix~\ref{app:lincurv}: indices are raised and lowered with $g$, transposition is written $M^T$, $\ii$ is the identity matrix, $M:Q=\tr(MQ^T)$ and $|M|^2=M:M$, a subscript $\perp$ projects every index with $\pi$ of \eqref{eq:linear-proj}, and a tilde or a superscript $\sim$ removes in addition the transverse trace, as in \eqref{eq:tilde-def}. The matrices $h_{xx}$, $h_{xp}$, $h_{pp}$ are the transverse blocks of those of \eqref{lc:matrices}, both indices projected, as set out at \eqref{af:hmatrices}. The symbol $q$ is used here, as in Appendix~\ref{app:lincurv}, for a transport matrix, but of the reduced plane rather than of the full one; the two are introduced independently and are not the same object.

\subsection{Reduction to a fixed surface}\label{af:s-surface}
The surface $\Sigma$ depends on $h_1$. This section identifies it with the fixed surface
$\Sigma_0=\{H_0=0\}=\{p^2=\mu^2\}$, which is the surface written $\Sigma$ in the background integrals of the main text, and records what the identification does to the two integrals in \eqref{af:action} and to the flow. We abbreviate $\delta_0=\delta(H_0)$, so that $\Sig F=\int\dd\Gamma\,\delta_0F$ and $\Sigp F=\int\dd\Gamma\,\delta_0'F$.

\paragraph{Momentum rays and the radial function.} By the \emph{momentum ray} through a point $(x,p)$ with $p\ne0$ we mean the set $\{(x,tp):t>0\}$, that is the ray in the fiber over $x$ through $p$. Along such a ray the background Hamiltonian has nonvanishing radial slope at $\Sigma_0$,
\[
 \partial_tH_0(x,tp)\big|_{t=1}=p^2=\mu^2 ,
\]
so by the implicit function theorem the equation $H(x,tp)=0$ has, for small $\lambda$, a unique root near $t=1$. Write it as $t=1/w(x,p)$, so that $\Sigma$ meets the ray at the point $p/w$ and $w$ is a function on $\Sigma_0$ close to one. We work with this branch of the root and assume that no other part of $\Sigma$ contributes to the integrals. The function $w$ then carries all the information about where $\Sigma$ sits. A star denotes evaluation at the displaced point: for a function $F$ on the cotangent bundle, $F_*(x,p)=F(x,p/w)$, and for a differential form the star means the pullback under $p\mapsto p/w$, which acts on the differentials as well.

Besides $w$ we need the radial slope of $H$ at the displaced point, normalized to one at the background. Set $h=h_1|_{\Sigma_0}$ and $b=h/\mu^2$. Solving $H(x,p/w)=0$ to first order and computing $NH=p^2+\lambda Nh_1$ at the displaced point gives
\begin{equation}\label{af:radius}
 w=1+\lambda b+O(\lambda^2),\qquad
 a=\frac{(NH)_*}{\mu^2}=1+\lambda\left(\frac{Nh_1}{\mu^2}-2b\right)_{\!\Sigma_0}+O(\lambda^2).
\end{equation}
The second-order coefficient of $w$ is computed later, in \eqref{af:jt}, where it is first needed.

\paragraph{The two measures.} For $p'^2>0$ insert the resolution of unity
\[
 1=\mu^2\int_0^\infty\delta\big(H_0(x,p'/t)\big)\,\frac{dt}{t}
\]
on the ray through $p'$; the integrand is supported at $t=|p'|/\mu$ and the factor $\mu^2$ makes the total equal to one. Writing $p'=tp$ with $p\in\Sigma_0$, the Jacobian of the fiber substitution is $t^d$, so $\dd^dp'$ becomes $\mu^2t^{d-1}\dd t$ times the measure that $\delta_0$ induces on $\Sigma_0$. Along the ray $\dd H(x,tp)/\dd t=(NH)(x,tp)/t$, which equals $w\mu^2a$ at the intersection point $t=1/w$. Carrying out the $t$ integral against $\delta(H)$, and separately between the radii $1$ and $1/w$, gives
\begin{equation}\label{af:measures}
 \int\dd\Gamma\,\delta(H)F=\Sig w^{-d}F_*/a,\qquad
 \int\dd\Gamma\,[\theta(-H)-\theta(-H_0)]=\frac{\mu^2}{d}\Sig(w^{-d}-1).
\end{equation}
The second formula says that the volume term in \eqref{af:action} is sensitive only to the displacement of the boundary. Its field-independent part, and all other field-independent constants, are dropped from the action from now on.

\paragraph{The flow on the fixed surface.} Under the identification the canonical one-form pulls back to $\alpha/w$, because $\alpha=p_a\,\dd x^a$ has no $dp$ component. Let $Y$ be the vector field on $\Sigma_0$ that corresponds to $X$, normalized by the factor $a$:
\begin{equation}\label{af:Ydef}
 \text{the image of }aY\text{ under }p\mapsto p/w\text{ is }X .
\end{equation}
Pairing with the pulled-back one-form gives $(\alpha/w)(aY)=\alpha(X)|_*=(NH)_*=\mu^2a$, hence $\alpha(Y)=\mu^2w$. Since $dH$ annihilates vectors tangent to $\Sigma$, the pullback of $\iota_X\omega$ vanishes on $T\Sigma_0$, that is $\iota_Yd(\alpha/w)=0$. Expanding $d(\alpha/w)$ and evaluating the result on $B$, for which $\alpha(B)=\mu^2$, yields
\begin{equation}\label{af:flow}
 \iota_Y\omega=(Y\log w)\alpha-\mu^2dw,\quad
 Y\log w=Bw,\quad Y=(w-Nw)B+\mu^2X_w+(Bw)N .
\end{equation}
The last expression requires a comment, because $w$ is a function on $\Sigma_0$ while $X_w$ needs $w$ off the surface. Extend $w$ arbitrarily. The combination $\mu^2X_w+(Bw)N$ is tangent to $\Sigma_0$, since $X_wH_0=-Bw$ and $NH_0=\mu^2$; contracting it with $\omega$ reproduces the right-hand side of the first equation in \eqref{af:flow}, because $\iota_N\omega=\alpha$ and $\iota_{X_w}\omega=-dw$. The kernel of $\omega$ restricted to $T\Sigma_0$ is spanned by $B$, so the condition $\alpha(Y)=\mu^2w$ fixes the remaining coefficient. The answer does not depend on the extension: replacing $w$ by $w+H_0f$ adds $-\mu^2fB$ to the first term and $+\mu^2fB$ to the second.

One consequence is used repeatedly. By Liouville's theorem $\int\dd\Gamma\,\delta(H)XF=0$ for any $F$. Converting this with \eqref{af:measures}, in which the factor $a$ cancels against the normalization in \eqref{af:Ydef}, gives
\begin{equation}\label{af:Yzero}
 \Sig w^{-d}\,YF_*=0 .
\end{equation}

\subsection{A frame adapted to the background}\label{af:s-frame}
The action involves derivatives of $\beta$ along the flow, and $\beta$ is built from a plane. To differentiate planes we need a frame. This section constructs one from the background data alone and computes its transport along $Y$.

\paragraph{The plane in which the computation takes place.} Since $\iota_X\beta=0$ and $\mathcal \mathsf L_X$ commutes with $\iota_X$, every derivative of $\beta$ along $X$ annihilates $X$. Therefore the value of $\beta$ and of all its derivatives on a tangent vector $v$ is unchanged if $v$ is shifted by a multiple of $Y$. Each class has exactly one representative in
\begin{equation}\label{af:Edef}
 E=\ker\alpha\cap T\Sigma_0 ,
\end{equation}
namely $v-\alpha(v)Y/(\mu^2w)$, because $\alpha(Y)=\mu^2w\ne0$. A vector of $E$ has a horizontal and a vertical component, and both are transverse to $p$: the horizontal one because $\alpha$ annihilates it, the vertical one because the vector is tangent to $\Sigma_0$. By Cartan's formula and \eqref{af:flow}, $\mathcal \mathsf L_Y(\alpha/w)=0$, so $Y$ preserves $E$ and preserves the two-form
\begin{equation}\label{af:omegaw}
 \omega_w=d(\alpha/w),\qquad \omega_w|_E=\omega/w .
\end{equation}

\paragraph{The frame.} Let $e_i$, $i=1,\dots,d-1$, be an orthonormal frame of the hyperplane $p^\perp$; it depends on $x$ and on $p$. Its \emph{projected connection} is the connection obtained by differentiating $e_i$ and projecting the result back on $p^\perp$. At the point of the calculation we choose the orthonormal frame so that the projected connection coefficients vanish there; all frame computations below are done at such a point, and the frame is fixed there, not by a condition carried to neighboring points. Put
\begin{equation}\label{af:basis}
 j_i=e_{ia}\partial_{p_a},\qquad J_i=wj_i,\qquad
 f_i=-e_i^a\nabla_a,\qquad \omega_w(f_i,J_l)=g_{il}.
\end{equation}
Thus $j_i$ and $J_i$ are vertical and $f_i$ is horizontal, and the stated pairing is a computation: $\omega(f_i,j_l)=e_{la}e_i^a=g_{il}$, and the factor $w$ in $J_i$ cancels the factor $1/w$ in \eqref{af:omegaw}. The pairings of two vertical or two horizontal frame vectors vanish, because $\omega$ pairs the $dp$ of one argument with the $dx$ of the other. The factor $w$ has a second role: the transverse part of $D(p/w)$ evaluated on $J_i$ equals $e_i$, with no $w$ left over.

The brackets of the frame follow from the constant curvature of $g$, which gives $[\nabla_a,\nabla_b]=\Lambda(p_ag_{bc}-p_bg_{ac})\partial_{p_c}$ on functions, and from differentiating $e_l\cdot p=0$ along $j_i$, which gives $j_ie_l=-g_{il}p/\mu^2$. The results are
\begin{equation}\label{af:brackets}
 [B,j_i]=f_i,\quad [B,f_i]=-\kappa j_i,\quad
 [j_i,f_l]=g_{il}B/\mu^2,\quad [j_i,j_l]=[f_i,f_l]=0 .
\end{equation}
For instance the second follows from $-p^ae_i^b[\nabla_a,\nabla_b]=-\Lambda(p^2e_{ic}-(e_i\cdot p)p_c)\partial_{p_c}=-\kappa j_i$, and the third from $-(j_ie_l)^b\nabla_b=g_{il}B/\mu^2$.

\paragraph{The flow in the frame.} The vector field $Y-wB$ lies in $E$, since $\alpha(Y)=\mu^2w=\alpha(wB)$. Its components are read off by pairing \eqref{af:flow} with $f_l$ and $j_l$, which gives $\omega(Y-wB,f_l)=-\mu^2f_lw$ and $\omega(Y-wB,j_l)=-\mu^2j_lw$:
\begin{equation}\label{af:transverse}
 Y=wB+\mu^2\big[(f^lw)j_l-(j^lw)f_l\big].
\end{equation}

\paragraph{Transport.} Apply $[\varphi Z,T]=\varphi[Z,T]-(T\varphi)Z$ to each term of \eqref{af:transverse} and use \eqref{af:brackets}:
\begin{equation}\label{af:unscaled}
 \begin{aligned}
 {}[Y,j_i]&=wf_i-(j_iw)B-\mu^2(j^lw)[f_l,j_i]
    -\mu^2 j_i(f^lw)j_l+\mu^2 j_i(j^lw)f_l,\\
 {}[Y,f_i]&=-\kappa wj_i-(f_iw)B+\mu^2(f^lw)[j_l,f_i]
    -\mu^2 f_i(f^lw)j_l+\mu^2 f_i(j^lw)f_l .
 \end{aligned}
\end{equation}
The terms containing the Lie brackets on the right equal $+(j_iw)B$ and $+(f_iw)B$ by the third relation of \eqref{af:brackets}, and cancel the explicit $B$ terms. Both transports therefore stay inside $E$, as they must, since $Y$ preserves $E$. To pass from $j_i$ to $J_i$ use $Yw=wBw$, which is the second relation of \eqref{af:flow}, and commute the mixed second derivatives once:
\begin{equation}\label{af:scale}
 [Y,J_i]=(Bw)J_i+w[Y,j_i],\qquad
 \mu^2 f_i(j_lw)=\mu^2 j_l(f_iw)-g_{il}Bw .
\end{equation}
Replacing each remaining $j_l$ on the right-hand sides by $J_l/w$ gives the transport matrix $\mathsf A$:
\begin{equation}\label{af:blocks}
 \begin{gathered}
 \mathcal \mathsf L_Y\binom{J}{f}=\mathsf A\binom{J}{f},\qquad
 \mathsf A=\smat{\mathsf U}{\mathsf V}{\mathsf W}{-\mathsf U^T},\qquad \mathsf A_0=\smat{0}{\ii}{-\kappa\ii}{0},\\
 \mathsf U_{il}=g_{il}Bw-\mu^2j_i(f_l w),\;
 \mathsf V_{il}=w^2g_{il}+\mu^2w j_i(j_l w),\;
 \mathsf W_{il}=-\kappa g_{il}-\mu^2w^{-1}f_i(f_l w).
 \end{gathered}
\end{equation}
Here $\mathsf A_0$ is the value of $\mathsf A$ at $w=1$, that is at the background. Three structural facts about \eqref{af:blocks} are used later. The matrices $\mathsf V$ and $\mathsf W$ are symmetric, because $j$ and $f$ each commute among themselves. The lower right block is exactly $-\mathsf U^T$, which is the second identity of \eqref{af:scale}; equivalently, $\mathsf A$ lies in the symplectic Lie algebra of the form $\omega_w$ restricted to $E$, as it must, since $Y$ preserves that form. Finally $\mathsf U$ is linear in $w$, while $\mathsf V$ and $\mathsf W$ are not.

\subsection{A frame adapted to the distribution}\label{af:s-adapted}
The frame of Section~\ref{af:s-frame} knows nothing about $I$. We now rotate it so that its first half spans the plane that $\beta$ is built from, and we use the freedom in the second half to simplify the transport.

\paragraph{The plane of the distribution.} The kernel of $\beta_*$ inside $E$ is the image of $\ker I\cap T\Sigma$ modulo $X$. Indeed $\iota_v\iota_XI=0$ states that $v$ and $X$ are linearly dependent modulo $\ker I$. It suffices to test tangent arguments, because near the background $\ker I$ contains a vector transverse to $\Sigma$. The intersection $\ker I\cap T\Sigma$ lies inside the Lagrangian plane $\ker I$, so $\omega$ vanishes on it, and it has dimension $d-1$. Its image in $E$ is a Lagrangian plane of the $2(d-1)$-dimensional symplectic space $(E,\omega_w)$. As the point moves along an orbit of the flow, these planes sweep out a curve of Lagrangian planes, the reduced Jacobi curve, and the whole computation is an expansion of its second-order invariants.

\paragraph{The rotation.} We look for a symplectic frame $(v,\bar f)$ of $E$ whose first half $v_i$ spans that plane. The second half is constrained only by symplecticity, so the complementary plane spanned by $\bar f_i$ is at our disposal. We fix it by requiring that the change of frame commute with the background transport $\mathsf A_0$. Concretely, for a symmetric matrix $\ell$ set
\begin{equation}\label{af:rotation}
 \mathsf L=\smat{0}{\ell}{-\kappa\ell}{0},\quad R=e^\mathsf L,\quad
 \binom{v}{\bar f}=R\binom{J}{f},\qquad
 \beta_*=\rho_\perp\bigwedge_{i=1}^{d-1} \omega_w(\,\cdot\,,v_i),
\end{equation}
the last equation being the definition of the amplitude $\rho_\perp$, which is a function, not a matrix; the frame is oriented so that $\rho_\perp>0$. Three properties make this choice work. First, $\mathsf L$ is infinitesimally symplectic when $\ell$ is symmetric, so $R$ is symplectic and $(v,\bar f)$ is again a symplectic frame. Second, $[\mathsf L,\mathsf A_0]=0$, both products being $\smat{-\kappa\ell}{0}{0}{-\kappa\ell}$; this is the property we will trade on in Section~\ref{af:s-trace}. Third, the parametrization is complete: from the exponential series the slope of the plane of $v$ over the plane of $J$ is $\ell+O(\ell^3)$, every Lagrangian plane near the latter has a symmetric slope, and the inverse function theorem produces a unique small $\ell$ for each such plane. At $\kappa=0$ the matrix $R$ is simply the shear $\binom{J+\ell f}{f}$.

Write $R_{ij}$ for the blocks of $R$. Since $\mathsf L^2=-\kappa\smat{\ell^2}{0}{0}{\ell^2}$, the diagonal blocks are even and the off-diagonal blocks odd in $\mathsf L$:
\begin{equation}\label{af:Rblocks}
 R_{11}=\ii-\tfrac{\kappa}{2}\ell^2+O(\ell^4),\qquad R_{11}^{-1}R_{12}=\ell+O(\ell^3).
\end{equation}
Evaluating \eqref{af:rotation} on the horizontal frame therefore gives $|\beta_*(f_1,\ldots,f_{d-1})|=|\rho_\perp\det R_{11}|$, in which the correction $\det R_{11}$ is of order $\lambda^2$. Hence to first order this evaluation computes $\rho_\perp$ directly.

\paragraph{First-order values of $\ell$ and $\rho_\perp$.} Evaluate $I(X,f_1,\ldots,f_{d-1})$ at the displaced point $p/w$. The component of the velocity along $p$ is $p_a\,\dd x^a(X)/\mu$ computed there, which is $\mu aw$ by \eqref{af:radius}. The differentials $D(p/w)$ vanish on $X$ and on $f_i$ at the background, so the tensor $k$ enters this determinant only at second order.

Now replace one horizontal slot by $v_l$. At first order $v_l=J_l+\ell_l{}^jf_j$, and the corresponding column of the determinant has transverse part $\lambda k_\perp e_l-\ell_l{}^je_j$. Its longitudinal part is proportional to the background velocity and drops out of the determinant. Since $v_l$ lies in the kernel of $\beta_*$, subtracting the multiple of the column along $X$ removes the longitudinal part; applying the kernel condition with each horizontal argument replaced in turn then removes the transverse part as well. Fixing the orientation, this gives $\ell$ and $\rho_\perp$ at first order:
\begin{equation}\label{af:amplitude}
 \begin{gathered}
 \ell_1=k_\perp,\qquad
 \rho_\perp=\mu aw(1-\lambda h_2|_{\Sigma_0})+O(\lambda^2),\\
 \rho_{\perp,1}=-\mu\varpi,\qquad
 \varpi=\left(h_2-\frac{(N-1)h_1}{\mu^2}\right)_{\!\Sigma_0}.
 \end{gathered}
\end{equation}
A subscript $1$ or $2$ on a field denotes its coefficient in $\lambda$, as in $\ell_1=[\lambda]\ell$. The sign in the last two equations follows from $[\lambda](aw)=(Nh_1-h_1)/\mu^2$, which is \eqref{af:radius}. The combination $\varpi$ will turn out to be the natural scalar fluctuation; \eqref{af:uchi} identifies it as $\mu^2\varpi=(1-N)u$ on $\Sigma_0$. The subscripts $1,2$ for orders in $\lambda$ are never used on $h_1$ and $h_2$, whose indices name the two fields.

\paragraph{Transport in the adapted frame.} Differentiating \eqref{af:rotation} along $Y$ gives the transport matrix of the new frame,
\begin{equation}\label{af:adapted}
 \begin{gathered}
 \mathsf A_\ell=(YR)R^{-1}+R\mathsf A R^{-1}=\smat{c}{\mathsf P}{\mathsf W_\ell}{-c^T},\\
 c_1=\mathsf U_1,\quad \mathsf P_1=\mathsf V_1+\mathcal Bk_\perp,\quad (\mathsf W_\ell)_1=\mathsf W_1-\kappa \mathcal Bk_\perp .
 \end{gathered}
\end{equation}
The displayed block form holds because $\mathsf A_\ell$ is again infinitesimally symplectic, which also makes $\mathsf P$ and $\mathsf W_\ell$ symmetric. The first-order values follow from $[\mathsf L,\mathsf A_0]=0$: the conjugation contributes nothing at first order, and $(YR)R^{-1}=\lambda\,Y\mathsf L_1+O(\lambda^2)$ contributes the off-diagonal entries $B\ell_1=\mathcal Bk_\perp$ and $-\kappa \mathcal Bk_\perp$.

\subsection{The two pairings and the raw action}\label{af:s-density}
The action \eqref{af:action} needs two pieces of the expansion of $\langle \beta,e^{t\Dt}\beta\rangle$ in $t$: the leading coefficient, which defines $\gamma$, and the next nonvanishing one, which carries the curvature. We compute both.

\paragraph{The leading coefficient.} By \eqref{eq:pair} the pairing of two wedge products of one-forms is the determinant of the matrix of pairwise products. For $\beta$ and its transport this matrix is $\omega_w((e^{t\mathcal \mathsf L_{aY}}v)_j,v_i)$ up to the amplitude; the opposite order of the two arguments multiplies the determinant by $(-1)^{d-1}$, which \eqref{af:norm} absorbs in $|G|$ and \eqref{af:jacobi} restores through $\sigma=\operatorname{sgn}G$. Every entry vanishes at $t=0$, since the plane of $v$ is Lagrangian. For the linear term use $\mathcal \mathsf L_{aY}v_i=a[Y,v_i]-(v_ia)Y$. The second piece pairs to zero because $Y$ spans the kernel of $\omega_w$ on $T\Sigma_0$, the kernel of $\omega$ there being spanned by $B$; in the first, the part $cv$ of $[Y,v]$ pairs to zero with $v$ and only $\mathsf P\bar f$ survives. So the linear term is $a\mathsf P$ up to the metric and a sign. Hence $|G_*|/(d-1)!=a^{d-1}\rho_\perp^2|\det \mathsf P|$: all $d-1$ rows contribute one factor of $t$ each, and no lower order survives. At the background $\mathsf P=\ii$ and $\rho_\perp=\mu$. Introducing the normalized transport matrix $q$ and the scale factor $\hat{\gamma}$,
\begin{equation}\label{af:norm}
 \gamma_0^{d-1}=\mu^2,\qquad \hat{\gamma}=\frac{\gamma_*}{a\gamma_0},\qquad
 q=\mathsf P/\hat{\gamma},\qquad \rho_\perp^2\det q=\mu^2.
\end{equation}
The last equality in \eqref{af:norm} restates the definition of $\gamma$ in \eqref{af:action}, and it is the only place where the amplitude of $I$ enters the computation. Two consequences are used at once. From $\mathsf P=\hat{\gamma}q$ and $q_0=\ii$ we get $q_1=\mathsf P_1-\hat{\gamma}_1\ii$. Differentiating the determinant identity and using $\rho_{\perp,1}=-\mu\varpi$ from \eqref{af:amplitude} gives $\tr q_1=2\varpi$. So the amplitude of $I$ fixes the trace of $q_1$. The trace-free part is not fixed by the tilt alone: it also receives the transverse Hessian of $h_1$ in the momenta, and for $d>2$ can be nonzero even at $k=0$.

\paragraph{The next coefficient.} On the quotient by $X$ we have $\Dt=\mathcal \mathsf L_Y/(\gamma_0\hat{\gamma})$, because $[aY,v]=a[Y,v]$ modulo $Y$ and $\gamma_*=a\gamma_0\hat{\gamma}$. We look for a derivative along the flow whose square maps $v$ back into its own plane. Since $q$ is invertible, the requirement determines $m$, and the coefficient of $v$ that is left over is minus the reduced Jacobi curvature. Subtract a matrix $c+\hat{\gamma}m$ from $\mathcal \mathsf L_Y$ before dividing, and determine $m$ by the requirement. The first derivative is $\mathfrak Dv=(q\bar f-mv)/\gamma_0$. Differentiating once more and demanding that the coefficient of $\bar f$ vanish gives $Yq-cq-qc^T=2\hat{\gamma}mq$, hence
\begin{equation}\label{af:normal}
 \begin{gathered}
 m=\frac{(Yq-cq-qc^T)q^{-1}}{2\hat{\gamma}},\qquad
 \mathfrak D=\frac{\mathcal \mathsf L_Y-c-\hat{\gamma}m}{\gamma_0\hat{\gamma}},\\
 \mathfrak D^2v=\frac{q\mathsf W_\ell-Ym+[c,m]+\hat{\gamma}m^2}{\gamma_0^2\hat{\gamma}}\,v
 \equiv-\mathcal R_\Sigma v .
 \end{gathered}
\end{equation}
In the numerator the terms $-mc$ from $\mathcal \mathsf L_Y(mv)$ and $(c+\hat{\gamma}m)m$ from the subtraction combine into $[c,m]+\hat{\gamma}m^2$. The last equality is the definition of the reduced Jacobi curvature $\mathcal R_\Sigma$. Under a rotation of the frame, each of the diagonal blocks $\mathsf U$ and $c$ transforms by conjugation with $O$ followed by addition of $(YO)O^{-1}$. That matrix is skew-symmetric, so both traces are invariant. The matrices $m$, $Yq-cq-qc^T$ and $Ym-[c,m]$ transform by conjugation, and their components are differentiated covariantly in what follows.

The matrix $m$ itself need not be symmetric. What is forced is the symmetry of $mq$: the right-hand side of $2\hat{\gamma}mq=Yq-cq-qc^T$ is symmetric because $q$ is. Two consequences follow. The plane spanned by $\mathfrak Dv$ is again Lagrangian, since $\omega_w(\mathfrak Dv_i,\mathfrak Dv_j)$ is proportional to the antisymmetric part of $mq$. And the subtracted matrix is a metric connection for $q$,
\begin{equation}\label{af:compat}
 Yq=(c+\hat{\gamma}m)q+q(c+\hat{\gamma}m)^T ,
\end{equation}
which is the same relation written without a preferred half. Of $m$ itself only $\tr m$, $\tr m^2$ and the first-order value $m_1$, at which $q=\ii$ and $m_1$ is symmetric, are used below.

\paragraph{The amplitude follows the trace.} Take the trace of the relation defining $m$. The terms $\tr(cq\,q^{-1})$ and $\tr(qc^T q^{-1})$ both equal $\tr c$, so
\begin{equation}\label{af:amplog}
 \tr(c+\hat{\gamma}m)=\tfrac12\tr[(Yq)q^{-1}]
 =\tfrac12Y\log\det q=-Y\log|\rho_\perp| ,
\end{equation}
where the last step follows from the determinant identity in \eqref{af:norm}. This says that the matrix $c+\hat{\gamma}m$, which was introduced to normalize the derivative of the plane, has exactly the trace needed to normalize the derivative of the amplitude. That is what makes the next step work.

\paragraph{Transporting the form.} For vectors $u_i\in E$ put $\zeta_i=\omega_w(\,\cdot\,,u_i)$. In the derivative of the wedge product of the $\zeta_i$ only the diagonal of a matrix acting on the index survives, since an off-diagonal term repeats a factor:
\begin{equation}\label{af:slots}
 \sum_{i,j}(c+\hat{\gamma}m)_i{}^j\,\zeta_1\wedge\cdots\wedge
 \underset{\text{slot }i}{\zeta_j}\wedge\cdots\wedge\zeta_{d-1}
 =\tr(c+\hat{\gamma}m)\,\zeta_1\wedge\cdots\wedge\zeta_{d-1} .
\end{equation}
Take $u_i=(e^{t\mathfrak D}v)_i$ and $\Xi(t)=\bigwedge_i\zeta_i(t)$. Using $\mathcal \mathsf L_Y\omega_w=0$, the definition of $\mathfrak D$, \eqref{af:slots} and then \eqref{af:amplog},
\begin{equation}\label{af:wedgeode}
 \gamma_0\hat{\gamma}\,\frac{d}{dt}(\rho_\perp\Xi)
 =\rho_\perp\mathcal \mathsf L_Y\Xi-\rho_\perp\tr(c+\hat{\gamma}m)\Xi
 =\mathcal \mathsf L_Y(\rho_\perp\Xi).
\end{equation}
The initial value of $\rho_\perp\Xi$ is $\beta_*$ by \eqref{af:rotation}, and dividing \eqref{af:wedgeode} by $\gamma_0\hat{\gamma}$ turns the right-hand side into $\Dt$. So $\rho_\perp\Xi(t)$ solves the same linear equation with the same initial value as $(e^{t\Dt}\beta)_*$:
\begin{equation}\label{af:wedge}
 (e^{t\Dt}\beta)_*=\rho_\perp\bigwedge_i\omega_w(\,\cdot\,,(e^{t\mathfrak D}v)_i).
\end{equation}
The transport of the $(d-1)$-form $\beta$ has thus been reduced to the transport of $d-1$ vectors.

\paragraph{The expansion in $t$.} By \eqref{af:normal}, $\mathfrak D^2v=-\mathcal R_\Sigma v$ lies in the plane of $v$. Differentiating once more, both $Y\mathcal R_\Sigma$ and the commutator of $\mathcal R_\Sigma$ with $c+\hat{\gamma}m$ again multiply $v$. Hence, modulo the plane of $v$, which contributes nothing to the pairing with $v$,
\begin{equation}\label{af:cubic}
 e^{t\mathfrak D}v\equiv
 t\left(\ii-\tfrac{t^2}{6}\mathcal R_\Sigma\right)\mathfrak Dv+O(t^4).
\end{equation}
Each row of the pairing matrix therefore carries one factor $t$, and the first correction comes from taking the cubic term in a single row:
\begin{equation}\label{af:rowdet}
 \det\!\left(\ii-\tfrac{t^2}{6}\mathcal R_\Sigma+O(t^3)\right)
 =1-\tfrac{t^2}{6}\tr\mathcal R_\Sigma+O(t^3).
\end{equation}
Because all pairings below order $t^{d-1}$ vanish, the terms in $\Dt^{d-1}$ that differentiate the factor $\gamma^{-1}$ drop out, and the leading coefficient is $G_*/\big[(d-1)!\gamma_*^{d-1}\big]=\sigma$. Collecting,
\begin{equation}\label{af:jacobi}
 \langle \beta,e^{t\Dt}\beta\rangle_*=\sigma t^{d-1}\big[1-\tfrac16t^2\tr\mathcal R_\Sigma+O(t^3)\big].
\end{equation}

\paragraph{The action before any expansion in $\lambda$.} The coefficient of $t^{d+1}$ in \eqref{af:jacobi} is $-\sigma\tr\mathcal R_\Sigma/6$, so the first bracket of \eqref{af:action} equals $\tfrac16(\tr\mathcal R_\Sigma+\lambda_\delta)$. The measure $\delta(H)\gamma$ contributes the weight $w^{-d}\gamma_0\hat{\gamma}$ by \eqref{af:measures} and $\gamma_*=a\gamma_0\hat{\gamma}$. Writing $c_\theta=6\gamma_0\mu^2\lambda_\theta/d$ for the volume term of \eqref{af:measures}, and using $\tr[c,m]=0$,
\begin{equation}\label{af:raw}
 6\gamma_0 S=\Sig w^{-d}\big[-\tr(q\mathsf W_\ell)-\hat{\gamma}\tr(m^2)+Y\tr m+\gamma_0^2\lambda_\delta \hat{\gamma}+c_\theta\big].
\end{equation}
This is exact in $\lambda$. Everything that follows is an expansion of \eqref{af:raw}.

\subsection{The trace identity, and the coupling $\lambda_\delta$}\label{af:s-trace}
Expanding \eqref{af:raw} naively would require the second-order parts of $q$, $\mathsf W_\ell$ and $\ell$. This section shows that a single scalar needs a second variation, and that all the matrix data are needed to first order only. The mechanism is the commutation $[\mathsf L,\mathsf A_0]=0$ arranged in \eqref{af:rotation}.

\paragraph{The coupling $\lambda_\delta$.} Consider first a fluctuation of $h_2$ alone. Then $h_1=0$, so $w=1$ and $a=1$; and $k=0$, so $\ell=0$, $R=\ii$ and $\mathsf A_\ell=\mathsf A_0$, that is $\mathsf P=\ii$, $\mathsf W_\ell=-\kappa\ii$ and $c=0$. The only variable left is $\hat{\gamma}$. At $h_1=k=0$ the form \eqref{eq:adsperturb} is $I=(1-\lambda h_2)I_0$, so that $\rho_\perp=\mu(1-\lambda h_2)$ by the definition of the amplitude in \eqref{af:rotation}; with $q=\ii/\hat{\gamma}$ the last equality in \eqref{af:norm} then gives $\hat{\gamma}^{d-1}=(1-\lambda h_2)^2$ exactly, and not only to first order as \eqref{af:amplitude} would give. In \eqref{af:raw} the term $\hat{\gamma}\tr(m^2)$ is quadratic in $Y\hat{\gamma}$ and so does not affect the first variation, and $Y\tr m$ integrates to zero by \eqref{af:Yzero}. What remains is $(d-1)\kappa/\hat{\gamma}+\gamma_0^2\lambda_\delta \hat{\gamma}$, whose stationarity at $\hat{\gamma}=1$ gives
\begin{equation}\label{af:lamdelta}
 \gamma_0^2\lambda_\delta=(d-1)\kappa ,
\end{equation}
the first equation of \eqref{eq:cosmological-main}, here from one particular variation rather than from the symmetry argument of Section~\ref{sec:background}.

\paragraph{Isolating the part that needs a second variation.} Using $\mathsf P=\hat{\gamma}q$, the first and fourth terms of \eqref{af:raw} can be rearranged into a part linear in the transport matrix and a part quadratic in the fluctuation:
\begin{equation}\label{af:splittrace}
 -\tr(q\mathsf W_\ell)+(d-1)\kappa \hat{\gamma}
 =\kappa\tr \mathsf P-\tr \mathsf W_\ell-\tr[(q-\ii)(\mathsf W_\ell+\kappa \hat{\gamma}\ii)] .
\end{equation}
This is an identity: expanding the right-hand side, the terms $\kappa\tr \mathsf P$ and $-\kappa \hat{\gamma}\tr q$ cancel. Its point is that both factors in the last product vanish at the background, so that product needs first-order data only. The first two terms on the right are exactly minus the trace of $\mathsf A_\ell$ against $\mathsf A_0$, and this is where the choice of complement pays:
\begin{equation}\label{af:commute}
 \kappa\tr \mathsf P-\tr \mathsf W_\ell=-\tr(\mathsf A_0\mathsf A_\ell)
 =\kappa\tr \mathsf V-\tr \mathsf W+2\kappa\,Y\tr \ell .
\end{equation}
The first equality is the block multiplication
\[
 \mathsf A_0\mathsf A_\ell=\smat{0}{\ii}{-\kappa\ii}{0}\smat{c}{\mathsf P}{\mathsf W_\ell}{-c^T}
 =\smat{\mathsf W_\ell}{-c^T}{-\kappa c}{-\kappa \mathsf P}.
\]
For the second, insert $\mathsf A_\ell=(YR)R^{-1}+R\mathsf A R^{-1}$ from \eqref{af:adapted}. Since $[\mathsf L,\mathsf A_0]=0$ we have $R\mathsf A_0R^{-1}=\mathsf A_0$, so cyclicity turns $\tr(\mathsf A_0R\mathsf A R^{-1})$ into $\tr(\mathsf A_0\mathsf A)=\tr \mathsf W-\kappa\tr \mathsf V$. For the remaining piece write $(YR)R^{-1}=\int_0^1e^{t\mathsf L}(Y\mathsf L)e^{-t\mathsf L}dt$; the same commutation lets cyclicity remove the conjugations under the integral, leaving $\tr(\mathsf A_0Y\mathsf L)=-2\kappa\,Y\tr\ell$. No commutator of $\ell$ with $Y\ell$ appears, so the identity is exact in $\lambda$ and not only to some order.

\paragraph{What is left.} Substituting \eqref{af:splittrace} and \eqref{af:commute} into \eqref{af:raw}, the integrand splits into three kinds of term. The products $-\tr[(q-\ii)(\mathsf W_\ell+\kappa \hat{\gamma}\ii)]$ and $-\hat{\gamma}\tr(m^2)$ are quadratic in first-order data. The derivative $Y\Phi$ with
\begin{equation}\label{af:Phidef}
 \Phi=\tr(m+2\kappa\ell)
\end{equation}
integrates to zero against the weight $w^{-d}$ by \eqref{af:Yzero}. Everything else is the scalar
\begin{equation}\label{af:scalarpart}
 w^{-d}\big(\kappa\tr \mathsf V-\tr \mathsf W+c_\theta\big),
\end{equation}
and this is the only quantity in the computation of the integrated action that must be expanded to second order; the local density of Section~\ref{af:s-local} needs $\Phi_2$ of \eqref{af:phi} as well.

\subsection{First-order data, and the coupling $\lambda_\theta$}\label{af:s-first}
\paragraph{The derivative matrices of $h_1$.} Let $h_{xx},h_{xp},h_{pp}$ be the projections, by $\pi$ of \eqref{eq:linear-proj} on both indices, of
\begin{equation}\label{af:hmatrices}
 (h_1)_{(ab)}=\nabla_{(a}\nabla_{b)}h_1,\qquad
 \nabla_a(h_1)^{\underline b},\qquad (h_1)^{\underline a\underline b}=\partial_{p_a}\partial_{p_b}h_1,
\end{equation}
all taken on $\Sigma_0$. Differentiating the frame relation $j_ie_l=-g_{il}p/\mu^2$ and using $b=h/\mu^2$ gives
\[
 \mu^2j_i(f_lb)=g_{il}Bb-(h_{xp})_{li},\qquad
 \mu^2j_i(j_lb)=(h_{pp})_{il}-g_{il}Nh_1/\mu^2 .
\]
Inserting these in \eqref{af:blocks} with $w=1+\lambda b$, the three first-order blocks are
\begin{equation}\label{af:first}
 \mathsf U_1=h_{xp}^T,\quad \mathsf V_1=h_{pp}+(2b-Nh_1/\mu^2)\ii,\quad \mathsf W_1=-h_{xx}.
\end{equation}
In $\mathsf U_1$ the two terms $g_{il}Bb$ cancel; in $\mathsf W_1$ the factor $w^{-1}$ contributes only at second order.

\paragraph{Two scalar operators.} With $A=\nabla_a\partial_{p_a}$, $T=g_{ab}\partial_{p_a}\partial_{p_b}$ and $\Box=\nabla^a\nabla_a$ define
\begin{equation}\label{af:operators}
 \begin{gathered}
 \bp=\Box-B^2/\mu^2,\qquad \Delta_{d-1}=p^2T-N(N+d-2),\\
 L_-=\bp-\Lambda(\Delta_{d-1}+2(d-1)),\qquad L_+=\bp+\Lambda(\Delta_{d-1}+d-1).
 \end{gathered}
\end{equation}
Thus $\bp$ is the horizontal Laplacian transverse to $p$ and $\Delta_{d-1}$ is the Laplacian of the momentum sphere. Both are tangent to $\Sigma_0$, and each is a divergence; for $\Delta_{d-1}$ this reads
\begin{equation}\label{af:divforms}
 \Delta_{d-1} v=\partial_{p_a}\big[(p^2g_{ab}-p_ap_b)v^{\underline b}\big],
\end{equation}
and $\bp$ is a horizontal divergence in the same sense. The two vector fields are written out in \eqref{af:grad}, where they are needed; what matters here is that integrals of $\bp v$ and of $\Delta_{d-1}v$ over $\Sigma_0$ vanish. Taking the traces in \eqref{af:blocks} with $f^if_i=\bp$ and $\mu^2j^ij_i=\Delta_{d-1}$ --- the latter including the contribution $-(d-1)N$ from differentiating the frame --- the scalar \eqref{af:scalarpart} becomes
\begin{equation}\label{af:scalar}
 \begin{aligned}
 w^{-d}(\kappa\tr \mathsf V-\tr \mathsf W+c_\theta)
 &={}\underbrace{(d-1)\kappa w^{2-d}+\big[(d-1)\kappa+c_\theta\big]w^{-d}}_{F(w)}\\
 &\quad +\kappa w^{1-d}\Delta_{d-1}w+\mu^2 w^{-1-d}\bp w .
 \end{aligned}
\end{equation}

\paragraph{The coupling $\lambda_\theta$.} At first order the last two terms of \eqref{af:scalar} are $\kappa\Delta_{d-1}b$ and $\mu^2\bp b$, which integrate to zero. The first variation is therefore $F'(1)b$, and it must vanish for every $b$. Since
\[
 F'(1)=(2-d)(d-1)\kappa-d\big[(d-1)\kappa+c_\theta\big]=-2(d-1)^2\kappa-dc_\theta ,
\]
we get $c_\theta=-2(d-1)^2\kappa/d$ and hence
\begin{equation}\label{af:lamtheta}
 \lambda_\theta=-\frac{(d-1)^2\Lambda}{3\gamma_0},
\end{equation}
the second equation of \eqref{eq:cosmological-main}. Both couplings therefore come out of the expansion as well as out of the symmetry of the background.

\paragraph{The second-order scalar.} With $F'(1)=0$, the coefficient $[\lambda^2]w$ multiplies zero in the $F$ term, and in the two derivative terms it appears only under a divergence and integrates away. What survives is the product of first-order data with the weights. Using
\[
 \tfrac12F''(1)=\tfrac12\Big[(d-2)(d-1)^2\kappa+d(d+1)\big((d-1)\kappa+c_\theta\big)\Big]=-(d-1)(d-2)\kappa
\]
and the weights $1-d$ and $-(d+1)$ in the two derivative terms, the second-order part of \eqref{af:scalar} is
\begin{equation}\label{af:surfacepart}
 -(d-1)(d-2)\kappa b^2-(d-1)\kappa b\Delta_{d-1} b-(d+1)\mu^2 b\bp b=-b(L_-+dL_+)h ,
\end{equation}
up to the two divergences $\kappa\Delta_{d-1}w_2+\mu^2\bp w_2$, which integrate away here and return in the current \eqref{af:jt}. The right-hand side is obtained by substituting $h=\mu^2b$ and $\kappa=\Lambda\mu^2$ and using $L_-+dL_+=(d+1)\bp+(d-1)\Lambda(\Delta_{d-1}+d-2)$.

\subsection{The second-order coefficient}\label{af:s-hessian}
We now have all the pieces. Collect the first-order data in the adapted frame. From \eqref{af:adapted}, \eqref{af:norm}, \eqref{af:normal} and \eqref{af:first},
\begin{equation}\label{af:jets}
 \begin{aligned}
 (d-1)\hat{\gamma}_1&=\tr \mathsf V_1+B\tr k_\perp-2\varpi,\qquad
 q_1=\widetilde{h_{pp}+\mathcal Bk_\perp}+\tfrac{2\varpi}{d-1}\ii,\\
 2m_1&=Bq_1-h_{xp}-h_{xp}^T,\qquad
 -[\,\lambda\,](\mathsf W_\ell+\kappa \hat{\gamma}\ii)=h_{xx}+\kappa \mathcal Bk_\perp-\kappa \hat{\gamma}_1\ii .
 \end{aligned}
\end{equation}
Here $B$ stands for $\mathcal B$ of \eqref{eq:Bcal}: it transports all indices. The first line is $\tr \mathsf P_1=(d-1)\hat{\gamma}_1+\tr q_1$ with $\tr q_1=2\varpi$ from \eqref{af:norm}; the second expression for $q_1$ then follows by subtracting the trace, and it displays the content of \eqref{af:norm}: the amplitude fixes the trace of $q_1$, while its trace-free part is the trace-free projection of $h_{pp}+\mathcal Bk_\perp$. The matrices $q_1$ and $m_1$ are symmetric.

Insert \eqref{af:jets} into the product $-\tr[(q-\ii)(\mathsf W_\ell+\kappa \hat{\gamma}\ii)]$ and into $-\hat{\gamma}\tr(m^2)$ of Section~\ref{af:s-trace}, and add the scalar \eqref{af:surfacepart}:
\begin{equation}\label{af:hessian}
 6\gamma_0 S^{(2)}=\Sig\big[q_1:(h_{xx}+\kappa \mathcal Bk_\perp-\kappa \hat{\gamma}_1\ii)
                  -|m_1|^2-b(L_-+dL_+)h\big].
\end{equation}
This is the whole second-order coefficient, written in the fluctuations $h_1$, $h_2$ and $k$ through $b$, $\varpi$ and $k_\perp$.

\subsection{Trace and trace-free parts}\label{af:s-split}
Equation \eqref{af:hessian} mixes the two sectors of the final answer. They are separated by splitting each matrix contraction into its trace and trace-free parts. All the dependence on $h_2$ sits in the traces, as we now check.

\paragraph{The combination $u$.} Put
\begin{equation}\label{af:udef}
 u=h_1-H_0h_2 ,
\end{equation}
so that $u|_{\Sigma_0}=h$ and, using $NH_0=p^2$ and $H_0=0$ on $\Sigma_0$,
\begin{equation}\label{af:uchi}
 (1-N)u\big|_{\Sigma_0}=\mu^2\varpi .
\end{equation}
So $\varpi$ of \eqref{af:amplitude} is the value of $(1-N)u/\mu^2$ on $\Sigma_0$, which is why it is the natural scalar. Two traces are needed. Contracting the second matrix of \eqref{af:hmatrices} with $\pi$ gives $\tr h_{xp}=(A-BN/\mu^2)u$ on $\Sigma_0$: the same expression with $h_1$ in place of $u$ is immediate, and the difference vanishes because $A(H_0h_2)=Bh_2$ and $BN(H_0h_2)=\mu^2Bh_2$ on $\Sigma_0$. Similarly $\tr \mathsf V_1=\Delta_{d-1}h/\mu^2+2(d-1)b$. Setting
\begin{equation}\label{af:Ddef}
 D=(A-B/\mu^2)u
\end{equation}
and using \eqref{af:jets}, \eqref{af:uchi} and the two traces,
\begin{equation}\label{af:traces}
 \tr m_1=B\varpi-\tr h_{xp}=-D,\qquad
 \tr(h_{xx}+\kappa \mathcal Bk_\perp-\kappa \hat{\gamma}_1\ii)=L_-h+2\kappa\varpi.
\end{equation}
The tensor $k$ drops out of the trace sector: the contribution $\kappa\tr(\mathcal Bk_\perp)$ cancels against the term $-\kappa B\tr k_\perp$ carried by $-\kappa (d-1)\hat{\gamma}_1$, by the first line of \eqref{af:jets}.

\paragraph{The three transverse tensors.} Write
\begin{equation}\label{af:tensors}
 \mathring k=\widetilde{k_\perp},\qquad q_1^\sim=\widetilde{h_{pp}}+\mathcal B\mathring k,\qquad
 z=2\widetilde{m_1}=\mathcal Bq_1^\sim-\widetilde{h_{xp}+h_{xp}^T}.
\end{equation}
Splitting $M:Q=\widetilde M:\widetilde Q+\tr M\,\tr Q/(d-1)$ in \eqref{af:hessian} and multiplying by $1-d$,
\begin{equation}\label{af:separation}
 \begin{aligned}
 -6(d-1)\gamma_0 S^{(2)}
 &=\Sig\left[\tfrac{d-1}{4}\{|z|^2-4(h_{xx}+\kappa \mathcal B\mathring k):q_1^\sim\}
        +\mathcal I+d(d-1)\,bL_+h\right],\\
 \mathcal I&=D^2+\big((d-1)b-2\varpi\big)L_-h-4\kappa\varpi^2 .
 \end{aligned}
\end{equation}
The first bracket is the trace-free sector and already has the shape of the answer. The scalar $\mathcal I$ is the trace sector, and the next section reduces its integral to twice the generating action plus a scalar term that joins the second functional.

\subsection{One integration in the radial direction}\label{af:s-radial}
The generating action is an integral against $\delta'(H_0)$, whereas $\mathcal I$ is an integral against $\delta_0$. The conversion is an integration by parts in the radial direction. Write
\begin{equation}\label{af:primed}
 \Sigp F=\int\dd\Gamma\,\delta_0'F,\qquad \delta_0'=\delta'(H_0).
\end{equation}
Since every covariant divergence integrates to zero in $\dd\Gamma$, the operator $A$ is self-adjoint and $B$ is anti-self-adjoint. Because $\nabla_aH_0=0$, moving $A$ across the delta function produces a primed integral:
\begin{equation}\label{af:Adelta}
 A(\delta_0D)=\delta_0AD+\delta_0'BD .
\end{equation}

\paragraph{The square of $D$.} Move the first factor of $D^2$ onto the second using \eqref{af:Adelta} and $B\delta_0=0$:
\begin{equation}\label{af:square}
 \Sig D^2=\Sig u\left(A^2-\frac{[A,B]}{\mu^2}-\frac{B^2}{\mu^4}\right)u+\Sigp uBD.
\end{equation}
The commutator is computed once and used throughout:
\begin{equation}\label{af:commAB}
 [A,B]=\Box+\partial_{p_a}\big(p^b[\nabla_a,\nabla_b]\big)=\Box-\Lambda\Delta_{d-1},
\end{equation}
since $p^b[\nabla_a,\nabla_b]=-\Lambda(p^2g_{ac}-p_ap_c)\partial_{p_c}$ and $\Delta_{d-1}$ is the momentum divergence of that tensor, as in \eqref{af:divforms}.

\paragraph{The radial rule.} The two terms of $\mathcal I$ containing $\varpi$ must be brought to the same measure as the primed integral in \eqref{af:square}. The tool is the divergence of $\delta_0vN$. With $\operatorname{div} N=d$ and $p^2\delta_0'=\mu^2\delta_0'-2\delta_0$, integrating that divergence to zero gives
\begin{equation}\label{af:radialrule}
 -\mu^2\Sigp v=\Sig(N+d-2)v .
\end{equation}
We must choose $v$ so that the right-hand side produces both $\varpi^2$ and $\varpi L_-h$. Since $\mu^2\varpi$ is the restriction of $(1-N)u$ by \eqref{af:uchi}, the choice is
\begin{equation}\label{af:Fminus}
 v=uF_-u,\qquad F_-=L_-+4\Lambda(1-N).
\end{equation}
Expand the two parts of $v$ separately. Writing $n=Nu$ and using $[N,\Delta_{d-1}]=0$, $[N,B]=B$, hence $[N,L_-]=-2B^2/\mu^2$,
\begin{equation}\label{af:radialfirst}
 \begin{aligned}
 \Sig (N+d-2)(uL_-u)
 &=\Sig\big[(n+(d-2)h)L_-h+hL_-n+h[N,L_-]u\big]\\
 &=\Sig\big[(2n+(d-2)h)L_-h-2hB^2h/\mu^2\big],
 \end{aligned}
\end{equation}
where $L_-$ was moved from $n$ to $h$, legitimate because both divergences in $L_-$ have symmetric coefficients. The second part is a pointwise identity on $\Sigma_0$, obtained by expanding and then recognizing $\Delta_{d-1}$:
\begin{equation}\label{af:radialsecond}
 \begin{aligned}
 (N+d-2)[u(1-N)u]
 &=(n+(d-2)h)(h-n)+h(n-N^2u)\\
 &=(d-1)h^2-hN(N+d-2)u-(h-n)^2\\
 &=h(\Delta_{d-1}+d-1-\mu^2T)u-(h-n)^2 .
 \end{aligned}
\end{equation}
Combining the two expansions in \eqref{af:radialrule},
\begin{equation}\label{af:radial}
 \begin{aligned}
 -\mu^2\Sigp uF_-u=\Sig\big\{&
 (2n+(d-2)h)L_-h-2hB^2h/\mu^2\\
 &+4\Lambda[h(\Delta_{d-1}+d-1-\mu^2T)u-(h-n)^2]\big\}.
 \end{aligned}
\end{equation}

\paragraph{Assembling $\mathcal I$.} Translate the radial quantities back: $2n+(d-2)h=\mu^2\big((d-1)b-2\varpi\big)+h$ and $h-n=\mu^2\varpi$ by \eqref{af:uchi}. Dividing \eqref{af:radial} by $\mu^2$ and isolating the two terms of $\mathcal I$ other than $D^2$,
\begin{equation}\label{af:isolate}
 \Sig(\mathcal I-D^2)=-\Sigp uF_-u+4\Lambda\Sig hTu
 -\Sig b\big[L_--2B^2/\mu^2+4\Lambda(\Delta_{d-1}+d-1)\big]h .
\end{equation}
Now add \eqref{af:square}. Both $B$ and $[A,B]$ are tangent to $\Sigma_0$, so the two operators in \eqref{af:square} other than $A^2$ add $[A,B]+B^2/\mu^2$ to the bracket multiplying $-b$, and that bracket collapses:
\begin{equation}\label{af:collect}
 \begin{aligned}
 &L_-+[A,B]-B^2/\mu^2+4\Lambda(\Delta_{d-1}+d-1)\\
 &\qquad=2\bp-\Lambda(2\Delta_{d-1}+2(d-1))+4\Lambda(\Delta_{d-1}+d-1)=2L_+ .
 \end{aligned}
\end{equation}
Hence
\begin{equation}\label{af:bridge}
 \Sig\mathcal I=\Sigp u(BD-F_-u)+\Sig\big[u(A^2+4\Lambda T)u-2bL_+h\big].
\end{equation}
In the primed integral the two terms $B^2/\mu^2$ cancel before the commutator \eqref{af:commAB} is used, and the result is $-L_{11}u$; the part $H_0L_{21}$ of $\mathcal O$ comes from the unprimed term below:
\begin{equation}\label{af:prime}
 \begin{aligned}
 BD-F_-u
 &=\big[BA-\Box+\Lambda(\Delta_{d-1}+2(d-1))-4\Lambda(1-N)\big]u\\
 &=-\big[AB-2BA-2\Lambda(2N+d-3)\big]u .
 \end{aligned}
\end{equation}
The remaining unprimed term in \eqref{af:bridge} is converted by $H_0\delta_0'=-\delta_0$. Finally the scalar coefficient in \eqref{af:separation} becomes $d(d-1)-2=(d-2)(d+1)$, since \eqref{af:bridge} contributes $-2bL_+h$.

\subsection{The quadratic action}\label{af:s-result}
Substituting \eqref{af:bridge} into \eqref{af:separation} and dividing by two gives
\begin{equation}\label{af:result}
 -3(d-1)\gamma_0S^{(2)}=S_0[h_1,h_2]+S_{\rm extra}[h_1,\mathring k],
\end{equation}
which is \eqref{eq:splitads}, and identifies the two terms.

The integral of the trace term contributes twice the generating action \eqref{eq:gen-main} and a remainder; combining that remainder with the last term of \eqref{af:separation} gives the scalar term of \eqref{eq:extraads}. Indeed $u$ of \eqref{af:udef} is $\widetilde h$, and the operator produced by \eqref{af:bridge} and \eqref{af:prime} is
\[
 AB-2BA-2\Lambda(2N+d-3)+H_0(A^2+4\Lambda T),
\]
which is $\mathcal O=L_{11}+H_0L_{21}$ of \eqref{eq:p2-54}, \eqref{eq:p2-55}.

The trace-free sector together with the leftover scalar is \eqref{eq:extraads}. The first two terms match those of \eqref{eq:extraads} directly, and the scalar term matches because $b=h/\mu^2$ and $L_+=\bp+\Lambda(\Delta_{d-1}+d-1)$, so that
\[
 \frac{(d-2)(d+1)}2\Sig bL_+h
 =\frac{d-1}{8}\Sig\frac{4(d-2)(d+1)}{(d-1)\mu^2}\,h\big[\bp+\Lambda(\Delta_{d-1}+d-1)\big]h .
\]
Neither $z$, nor $q_1^\sim$, nor the scalar term contains $h_2$, so $S_{\rm extra}$ depends only on $h_1$ and $\mathring k$, as stated in Section~\ref{sec:two-functionals}; for $d=2$ it vanishes identically, since then there is no trace-free symmetric transverse tensor and the scalar term carries a factor of $d-2$.

\paragraph{The flat limit.} At $\Lambda=0$ the commutator \eqref{af:commAB} is $[A,B]=\Box$. Applying the product rule \eqref{af:Adelta} to $A(\delta_0Au)$ gives $\Sigp u(BA-H_0A^2)u=\Sig(Au)^2$, and using it in \eqref{eq:gen-main} together with $AB=BA+\Box$,
\begin{equation}\label{af:flat}
 S_0\big|_{\Lambda=0} = -\tfrac12\Sigp u\,\Box u+\tfrac12\Sig(Au)^2 .
\end{equation}
Expanding $u=h_1-H_0h_2$ with $H_0\delta_0'=-\delta_0$ and $H_0^2\delta_0'=0$, and using $Au|_{\Sigma_0}=Ah_1-Bh_2$, this is \eqref{eq:flatlimit}.

\subsection{The curvature and the equation of the distribution}\label{af:s-curv}
The reduced Jacobi curvature $\mathcal R_\Sigma$ was defined in \eqref{af:normal}. Linearizing there at $m=c=0$, $q=\ii$, $\mathsf W_\ell=-\kappa\ii$, $\hat{\gamma}=1$, and inserting \eqref{af:jets}, its trace-free part is
\begin{equation}\label{af:curvlin}
 \gamma_0^2\widetilde{\mathcal R_{\Sigma,1}}
 =\widetilde{h_{xx}}+\kappa(\mathcal B\mathring k+q_1^\sim)+\tfrac12 \mathcal Bz,
\end{equation}
which is $W$ of \eqref{eq:Wshape}. This reproduces the second equality of \eqref{eq:lincurv}, proved in Appendix~\ref{app:lincurv} by a different route, and here it comes out of the same frame that produced the action. The same combination is what the variation of $S_{\rm extra}$ with respect to the distribution produces. At fixed $h_1$ and $h_2$ the definitions \eqref{af:tensors} give $\delta q_1^\sim=\mathcal B\delta\mathring k$ and $\delta z=\mathcal B^2\delta\mathring k$. Integrating by parts twice in the square and once in the mixed term of \eqref{eq:extraads},
\begin{equation}\label{af:variation}
 \delta_kS_{\rm extra}=\tfrac{d-1}{4}\Sig\delta\mathring k:\mathcal B\big[\mathcal Bz+2\widetilde{h_{xx}}+2\kappa(\mathcal B\mathring k+q_1^\sim)\big]
 =\tfrac{(d-1)\gamma_0^2}{2}\Sig\delta\mathring k:\mathcal B\widetilde{\mathcal R_{\Sigma,1}} ,
\end{equation}
which is the term proportional to $\ell$ in \eqref{eq:Keom}. The equation of motion of the distribution is therefore
\begin{equation}\label{af:keom}
 \mathcal B\widetilde{\mathcal R_{\Sigma,1}}=0 ,
\end{equation}
that is $\mathcal BW=0$: the trace-free linearized Jacobi curvature is parallel along the flow. It is a differential condition; no inverse of $B$ appears in it.

\subsection{The local identity}\label{af:s-local}
Equation \eqref{af:result} identifies $-3(d-1)\gamma_0S^{(2)}$ with the sum of the integrals \eqref{eq:gen-main} and \eqref{eq:extraads}. This subsection derives the corresponding identity between densities, by computing the divergence that was discarded. All densities are referred to $\dd\Gamma$, and all divergences are taken with respect to it. Write $\mathcal \mathsf L_0$ and $\mathcal \mathsf L_{\rm extra}$ for the integrands of \eqref{eq:gen-main} and \eqref{eq:extraads} including their delta distributions, $\mathcal \mathsf L^{(2)}_{\rm fix}$ for the density obtained after the substitution \eqref{af:measures} but before any integration by parts, and $\mathcal \mathsf L^{(2)}_{\rm orig}$ for the original second-order coefficient in \eqref{af:action}. The two differ because \eqref{af:measures} moves the point at which a test function is sampled. This divergence is not the surface term of \eqref{eq:mini-boundary-split}: that one arises from the change of variables to $\widehat k$ on a tube of characteristics and is computed in Appendix~\ref{app:extra-boundary}, whereas the one below accounts for the passage from \eqref{af:action} to \eqref{af:result} and involves no primitive.

\paragraph{Currents of the two scalar operators.} For a scalar $v$ define the vector fields
\begin{equation}\label{af:grad}
 \begin{aligned}
 G_x v&=(\nabla^a v)\nabla_a-\mu^{-2}(Bv)B,\qquad
 G_p v=(p^2g_{ab}-p_ap_b)v^{\underline b}\partial_{p_a},\\
 G_-&=G_x-\Lambda G_p,\qquad J_-(u,n)=u\,G_-n-n\,G_-u .
 \end{aligned}
\end{equation}
Both are tangent to $\Sigma_0$, and $\operatorname{div}(G_xv)=\bp v$ and $\operatorname{div}(G_pv)=\Delta_{d-1}v$, which is the precise form of \eqref{af:divforms}. The symmetric parts cancel in the antisymmetric combination, so
\begin{equation}\label{af:Jminus}
 \operatorname{div} J_-(u,n)=uL_-n-nL_-u .
\end{equation}

\paragraph{The current of the surface motion.} The derivatives that were discarded in \eqref{af:raw}, \eqref{af:commute} and \eqref{af:scalar} assemble into one current. Since $\operatorname{div}(\delta_0w^{-d}Y)=0$ by \eqref{af:Yzero} and $H_*=0$,
\begin{equation}\label{af:jt}
 \mathcal J_\parallel=[\lambda^2](w^{-d}\Phi Y)+(\kappa G_p+\mu^2G_x)w_2,\qquad
 w_2=[\lambda^2]w=\tfrac32b^2-bNh_1/\mu^2 ,
\end{equation}
with $\Phi$ of \eqref{af:Phidef}. The value of $w_2$ comes from the second order of $H(x,p/w)=0$, which is the continuation of \eqref{af:radius}. The second group of terms in \eqref{af:jt} is the current of $\kappa\Delta_{d-1}w_2+\mu^2\bp w_2$, the pieces of \eqref{af:scalar} that were integrated away.

To evaluate $[\lambda^2](w^{-d}\Phi Y)$ we need $\Phi$ to second order, hence $\log|\rho_\perp|$ and $\tr c$ to second order. By \eqref{af:amplog} no second variation of $q$ is needed, since $\tr m=-(Y\log|\rho_\perp|+\tr c)/\hat{\gamma}$.

\paragraph{Two minors.} Put $F_f=\beta_*(f_1,\ldots,f_{d-1})$. Evaluating \eqref{af:rotation} on the horizontal frame, and on the frame with slot $l$ replaced by $J_i$, gives in orthonormal Euclidean components
\begin{equation}\label{af:minor}
 |\rho_\perp|=\frac{|F_f|}{|\det R_{11}|},\qquad
 \ell_i{}^l = -\frac{\beta_*(f_1,\ldots,f_{l-1},J_i,f_{l+1},\ldots,f_{d-1})}{F_f}+O(\lambda^3),
\end{equation}
with $R_{11}$ and $R_{11}^{-1}R_{12}$ from \eqref{af:Rblocks}. So both second-order quantities are determinants of the explicit form \eqref{eq:adsperturb}. In this calculation $h_x$ and $h_p$ denote the full derivatives $(h_1)_a$ and $(h_1)^{\underline a}$, evaluated on $\Sigma_0$ unless starred, and we set
\begin{equation}\label{af:Kdef}
 K^a=k^{ab}p_b,\qquad \nu_h=Nh_1/\mu^2 .
\end{equation}

\paragraph{The columns.} Write $p'=p/w$ and $\tau^a=\dd x^a+\lambda k_*^{ab}Dp'_b$ for the factors of $I$ at the displaced point, so that $I=(1-\lambda h_2)_*\sqrt{|\det g|}\,\tau^1\wedge\cdots\wedge\tau^d$. The transported $X$ is $aY$ as in \eqref{af:Ydef}. Hamilton's equations give $\dd x^a(X)=p^a/w+\lambda(h_p^a)_*$ and $Dp'(X)=-\lambda(h_x)_*$, and on the transverse frame
\begin{equation}\label{af:covcol}
 Dp'(f_i)=-p(f_iw)/w^2,\qquad
 Dp'(J_i)=e_i-p(j_iw)/w,
\end{equation}
the first because $Dp$ annihilates horizontal vectors, the second because $Dp(J_i)=we_i$. Using $k_*=k-\lambda bNk+O(\lambda^2)$ and \eqref{af:radius}, the three columns are, through second order,
\begin{equation}\label{af:columns}
 \begin{gathered}
 \tau(X)=p/w+\lambda(h_p)_*-\lambda^2 k h_x+O(\lambda^3),\;
 \tau(f_i)=-e_i+\lambda^2K(e_i\cdot h_x)/\mu^2+O(\lambda^3),\\
 \tau(J_i)=\lambda k e_i-\lambda^2\big[b(Nk)e_i+K(e_i\cdot h_p)/\mu^2\big]+O(\lambda^3).
 \end{gathered}
\end{equation}

\paragraph{The slope at second order.} For the replacement minor we must subtract from the $J_i$ column its part along $\tau(X)$. Since $R_{11}^{-1}R_{12}=\ell+O(\lambda^3)$, the condition that the corresponding vector lie in the kernel reads $\tau(J_i)+\ell_i{}^j\tau(f_j)=d_i\tau(X)+O(\lambda^3)$ for some coefficients $d_i$. Contracting with $p$ and using $p\cdot\tau(f_j)=O(\lambda^2)$ gives $d_i=\lambda(e_i\cdot K)/\mu^2+O(\lambda^2)$. Projecting the same equation on $p^\perp$, where $\pi\tau(X)=\lambda(h_p)_\perp+O(\lambda^2)$, the terms linear in $\lambda$ cancel by \eqref{af:amplitude}, and at second order
\begin{equation}\label{af:slope2}
 \ell_2=-b(Nk)_\perp
 -\frac{K_\perp\otimes(h_p)_\perp+(h_p)_\perp\otimes K_\perp}{\mu^2}.
\end{equation}
Of the two tensor products, the one carrying $(h_p)_i$ on the row index comes from $\tau(J_i)$, and its transpose comes from $d_i\tau(X)$.

\paragraph{The amplitude at second order.} In $F_f$ the component of $\tau(X)$ along $p$ is $\mu aw-\lambda^2K\cdot h_x/\mu+O(\lambda^3)$. Its transverse component is of order $\lambda$, and can only multiply a longitudinal entry of $\tau(f_i)$, which is of order $\lambda^2$; so through second order the determinant factorizes into the longitudinal component times the transverse determinant. Factoring $-1$ out of each horizontal column,
\begin{equation}\label{af:ff}
 |F_f|=\mu(1-\lambda(h_2)_*)\left(aw-\lambda^2\frac{K\cdot h_x}{\mu^2}\right)
 \left(1-\lambda^2\frac{K_\perp\cdot(h_x)_\perp}{\mu^2}\right)+O(\lambda^3).
\end{equation}
The first contraction runs over all indices and so includes the longitudinal part of $K$; the transverse part therefore enters twice, once in each factor.

For the two scalar factors use $aw=w^{-1}+\lambda w(\nu_h)_*$, which is \eqref{af:radius}, and expand the stars with $(\nu_h)_*=\nu_h-\lambda bN\nu_h+O(\lambda^2)$ and $(h_2)_*=h_2-\lambda bNh_2+O(\lambda^2)$. With $w_2$ from \eqref{af:jt},
\begin{equation}\label{af:scalelog}
 \begin{gathered}
 aw=1+\lambda(\nu_h-b)+\lambda^2(b^2-w_2+b\nu_h-bN\nu_h)+O(\lambda^3),\\
 {}[\lambda^2]\log(aw)=-b^2+3b\nu_h-bN\nu_h-\tfrac12\nu_h^2,\quad
 [\lambda^2]\log(1-\lambda(h_2)_*)=bNh_2-\tfrac12 h_2^2 .
 \end{gathered}
\end{equation}
From \eqref{af:Rblocks}, $[\lambda^2]\log|\det R_{11}|=-\kappa\tr(k_\perp^2)/2$. Subtracting it as prescribed by \eqref{af:minor},
\begin{equation}\label{af:log2}
 \begin{aligned}
 t_2=[\lambda^2]\log|\rho_\perp|
 ={}&bNh_2-\tfrac12h_2^2-b^2+3b\nu_h-bN\nu_h-\tfrac12\nu_h^2\\
 &-\frac{K\cdot h_x+K_\perp\cdot(h_x)_\perp}{\mu^2}+\frac{\kappa}{2}\tr(k_\perp^2).
 \end{aligned}
\end{equation}

\paragraph{The second-order transport trace.} Write $\mathsf U(w)$ for the expression of \eqref{af:blocks}, which is linear in $w$. In $(YR)R^{-1}=Y\mathsf L+\tfrac12[\mathsf L,Y\mathsf L]+O(\lambda^3)$ the upper diagonal block of the commutator has trace $-\kappa\tr[\ell,Y\ell]=0$. In the conjugation $R\mathsf A R^{-1}$, the commutation $[\mathsf L,\mathsf A_0]=0$ kills every second-order commutator except $[\mathsf L_1,\mathsf A_1]$, whose upper left block is $k_\perp \mathsf W_1+\kappa \mathsf V_1k_\perp$, while $\mathsf A_2$ itself survives and supplies the term $\mathsf U(w_2)$. Hence
\begin{equation}\label{af:diag2}
 \tr c_2=\tr\big[\mathsf U(w_2)+k_\perp(\mathsf W_1+\kappa \mathsf V_1)\big].
\end{equation}
Now $\log|\rho_\perp|=\log\mu-\lambda\varpi+\lambda^2t_2+O(\lambda^3)$ by \eqref{af:amplitude} and \eqref{af:log2}. Substituting in $\tr m=-(Y\log|\rho_\perp|+\tr c)/\hat{\gamma}$ with $\tr m_1=-D$ gives the two orders of $\Phi$:
\begin{equation}\label{af:phi}
 \Phi_1=-D+2\kappa\tr k_\perp,\quad
 \Phi_2=Y_1\varpi-Bt_2-\tr c_2+\hat{\gamma}_1D+2\kappa\tr\ell_2 .
\end{equation}
Since $\Phi_0=0$, the first group of terms in \eqref{af:jt} is $(\Phi_2-db\Phi_1)B+\Phi_1Y_1$. The expression \eqref{af:flow} for $Y$ is linear in $w$, so
\[
 Y_1=(b-Nb)B+\mu^2X_b+(Bb)N
\]
for any extension of $b$, by the same argument that made \eqref{af:flow} independent of the extension.

\paragraph{The current of the scalar reduction.} The integrations by parts of Section~\ref{af:s-radial} produce their own current. Moving the derivatives in \eqref{af:square} gives the first two terms and the $B$ term below; the radial divergence behind \eqref{af:radial} supplies the $N$ term; and moving $L_-$ from $n$ to $u$ in \eqref{af:radialfirst} subtracts $J_-$:
\begin{equation}\label{af:ju}
 \mathcal J_u=D u^{\underline a}\nabla_a-uD_a\partial_{p_a}
 -\mu^{-2}uDB+\mu^{-2}\big[u(F_-u)N-J_-(u,n)\big].
\end{equation}
Indeed the divergence of $\delta_0$ times the first three terms is $\delta_0D^2-u(A+B/\mu^2)(\delta_0D)$, and for the last pair one uses $\operatorname{div}(\delta_0vN)=\mu^2\delta_0'v+\delta_0(N+d-2)v$, which is \eqref{af:radialrule} before integration. The outcome is the local form of \eqref{af:bridge},
\[
 \delta_0(\mathcal I+2bL_+h)=2\mathcal \mathsf L_0+\operatorname{div}(\delta_0\mathcal J_u),
\]
and hence, combining with the current \eqref{af:jt}, which carries the traces and the motion of the surface as well,
\begin{equation}\label{af:fixed}
 -3(d-1)\gamma_0\mathcal \mathsf L^{(2)}_{\rm fix}=\mathcal \mathsf L_0+\mathcal \mathsf L_{\rm extra}
 +\tfrac12\operatorname{div}[\delta_0(\mathcal J_u-(d-1)\mathcal J_\parallel)] .
\end{equation}

\paragraph{Returning to the original momentum.} It remains to undo the radial substitution \eqref{af:measures}, which samples a test function at the displaced point. Let $F$ be the factor multiplying $\delta(H)$ in \eqref{af:action}, including $\gamma$, and let $F_j=[\lambda^j](w^{-d}F_*/a)$. Removing the volume term from \eqref{af:scalar} and restoring $Y\Phi$,
\begin{equation}\label{af:fj}
 6\gamma_0F_0=2(d-1)\kappa,\qquad
 6\gamma_0F_1=-2(d-1)^2\kappa b+\kappa\Delta_{d-1}b+\bp h+B\Phi_1.
\end{equation}
For a test function $\varphi$ set $\eta=-\log w=-\lambda b+\lambda^2(b^2/2-w_2)+O(\lambda^3)$, so that the displaced point is $(x,e^\eta p)$. The surface term of \eqref{af:action} samples $\varphi$ there, while the volume difference in \eqref{af:measures} samples $\mu^2\int_0^\eta e^{dt}\varphi(x,e^tp)\,dt$ along each ray. Expanding $\varphi(x,e^tp)=\varphi+tN\varphi+t^2N^2\varphi/2+\cdots$ leaves
\begin{equation}\label{af:test}
 \begin{aligned}
 \int\dd\Gamma\,(\mathcal \mathsf L_{\rm orig}^{(2)}-\mathcal \mathsf L_{\rm fix}^{(2)})\varphi
 &=\Sig(\nu_1N\varphi+\nu_2N^2\varphi),\\
 \nu_1&=-bF_1+(b^2/2-w_2)F_0+\tfrac12\lambda_\theta\mu^2 b^2,\qquad
 \nu_2=\tfrac12 b^2F_0 .
 \end{aligned}
\end{equation}
Transferring the two derivatives onto their coefficients turns this into a divergence, with current $\mathcal J_{\rm rad}=[\operatorname{div}(\delta_0\nu_2N)-\delta_0\nu_1]N$. Combining with \eqref{af:fixed} gives the identity between densities at the same point of phase space:
\begin{equation}\label{af:local}
 -3(d-1)\gamma_0\mathcal \mathsf L_{\rm orig}^{(2)}=\mathcal \mathsf L_0+\mathcal \mathsf L_{\rm extra}
 +\operatorname{div}\!\left[\tfrac12\delta_0\big(\mathcal J_u-(d-1)\mathcal J_\parallel\big)
 -3(d-1)\gamma_0\mathcal J_{\rm rad}\right].
\end{equation}
Integrating \eqref{af:local} over $\dd\Gamma$ discards the divergence and returns \eqref{af:result}.

\section{Remarks on the characteristic primitive}\label{app:primitive}
Consider a gravitational wave in four-dimensional Minkowski space. Let $k_a$ be its null wave covector. Choose a real, constant, symmetric polarization $e_{ab}$ with $k^a e_{ab}=0$, $e^a{}_a=0$ and $e_{ab}e^{ab}\ne0$. Write $P(p)=e_{ab}p^ap^b$. The generating fields and the linearized Weyl tensor of the wave are
\begin{equation}\label{eq:char-graviton}
 \begin{aligned}
 h_{ab}(x)&=e_{ab}e^{ik\cdot x},\qquad h_1(x,p)=P(p)e^{ik\cdot x},\qquad h_2=0,\\
 C^{(1)}_{abcd}[h]&=\big(k_c k_{[a}e_{b]d}-k_d k_{[a}e_{b]c}\big)e^{ik\cdot x}\ne0 .
 \end{aligned}
\end{equation}
Indeed the linearized Ricci tensor vanishes by $k^2=0$, transversality and tracelessness, so the double curl of $h_{ab}$ is already its Weyl tensor. On a characteristic starting at $(x_*,p)$ put $\Delta t=t-t_0$, so $x=x_*+p\,\Delta t$. With $\psi_0=0$, \eqref{eq:characteristic-primitive} gives
\begin{equation}\label{eq:char-wave-integral}
 \psi(x,p)=P(p)e^{ik\cdot x_*}\int_0^{\Delta t} e^{iv k\cdot p}\,\dd v
 =P(p)e^{ik\cdot x_*}
 \begin{cases}
 (e^{i\Delta t\, k\cdot p}-1)/(i k\cdot p),& k\cdot p\ne0,\\
 \Delta t,& k\cdot p=0 .
 \end{cases}
\end{equation}
Both values follow from the same finite integral. Its derivative along the characteristic is the wave \eqref{eq:char-graviton}.

First take $p^2=0$, as a test of the transport equation. Formula~\eqref{eq:char-wave-integral} is smooth on a transverse patch of the cone away from its vertex. Suppose some choice of $\psi_0$ gave a regular expansion in homogeneous momentum tensors at $p=0$. On the cone $B=p^a\nabla_a$ raises degree by one, and multiples of $p^2$ vanish. Only the rank-one term $\xi_a(x)p^a$ could then give the quadratic term of $h_1$. A quadratic form vanishing on an open set of null directions is proportional to the metric. Hence, for some scalar $\alpha$,
\begin{equation}\label{eq:char-null-harmonic}
 (h_{ab}-\nabla_{(a}\xi_{b)})p^ap^b=0\quad(p^2=0)
 \quad\Longrightarrow\quad
 h_{ab}=\nabla_{(a}\xi_{b)}+\alpha\eta_{ab}.
\end{equation}
The linearized Weyl tensor of each term on the right vanishes on a flat background. This contradicts \eqref{eq:char-graviton} and excludes a regular tensor series for \emph{every} primitive of this wave. The obstruction enters when extracting the rank-one gauge parameter. Integration along the characteristic itself remains regular, including at $k\cdot p=0$. An expansion in angular harmonics on the cone does not supply the missing expansion in homogeneous momentum tensors.

For the background of the action, $p^2=\mu^2\ne0$, choose the section $x_*\cdot p=0$. Then $\Delta t=x\cdot p/p^2$, since $B(x\cdot p)=p^2$. On the null cone $x\cdot p$ was constant along the characteristic. On the present constraint surface it gives $\Delta t=x\cdot p/\mu^2$. To see explicitly what changes in the tensor expansion, put $\tau=x\cdot p/\mu^2$ also off the surface. The wave primitive on $\Sigma$ extends to the entire momentum function
\begin{equation}\label{eq:char-nonnull-series}
 \psi_{\rm ext}(x,p)=P(p)e^{ik\cdot x}\sum_{j=0}^{\infty}
       \frac{(-i k\cdot p)^j\,\tau^{j+1}}{(j+1)!},\quad
 B\psi_{\rm ext}=h_1+\frac{2H_0}{\mu^2}\,P(p)e^{ik\cdot(x-\tau p)} .
\end{equation}
The sum is $\int_0^\tau e^{-iv k\cdot p}\,\dd v$ and converges with its derivatives on compact sets. Differentiating its upper limit gives the second equation because $B\tau=p^2/\mu^2$. Here $\psi_{\rm ext}$ starts at degree three. At degree two on the right, the term proportional to $H_0=\tfrac12(p^2-\mu^2)$ contributes $-P(p)e^{ik\cdot x}$ and cancels $h_1$. On $\Sigma$ that same term vanishes as a whole and $B\psi_{\rm ext}=h_1$.

We can now read the same equation in traceless tensors. Let $\psi_j$ be a traceless momentum harmonic of rank $j$. Since $T(B\psi_j)=2A\psi_j$ and $T(p^2 A\psi_j)=2(d+2j-2)A\psi_j$, the trace part of $B\psi_j$ is $p^2 A\psi_j/(d+2j-2)$ for $j\ge1$. Restricting to $\Sigma$ therefore gives, with $\mathrm{tl}$ denoting the traceless part,
\begin{equation}\label{eq:char-rank-mixing}
 \begin{aligned}
 (B\psi)_s&=(B\psi_{s-1})_{\rm tl}+\frac{\mu^2}{d+2s}A\psi_{s+1},\\
 P(p)e^{ik\cdot x}&=(B\psi_1)_{\rm tl}+\frac{\mu^2}{d+4}A\psi_3 \qquad\text{for the wave}.
 \end{aligned}
\end{equation}
An absent negative rank is omitted. All other ranks of $B\psi$ vanish for the wave. In the second line the Weyl tensor of the traceless symmetrized gradient vanishes. Applying the same double curl and trace subtraction to the coefficient of $p^ap^b$ in $\mu^2 A\psi_3/(d+4)$ therefore gives precisely the nonzero Weyl tensor in \eqref{eq:char-graviton}. This conclusion can be checked at the spacetime origin using only the terms through degree three in $x$ in \eqref{eq:char-nonnull-series}. The operator $B$ takes one spacetime derivative and the curvature takes two more. At this order the momentum polynomial is finite, so the trace decomposition requires no summation over infinitely many ranks. The same argument applies about any translated origin. Thus $h_1=B\psi$ gives no fixed-spin pure-gauge condition on this background either. The usual spin decomposition of the two-field equations is known \cite{segal2001generating}. A component description of the characteristic shift of the distribution remains to be worked out. In the related one-field theory, applying the nonlocal undressing map \cite{segal2001particle} to such primitives also requires a separate analysis.

One might use $\epsilon=-\psi$ in the two-field generating equations themselves. Taking the local solution $B\psi=h_1$ in a neighborhood of $\Sigma$, the transformations \eqref{eq:segal-gauge-intro}, \eqref{eq:p2-48} with $a=c=0$ give
\begin{equation}\label{eq:char-segal-pair}
 (h'_1,h'_2)=(0,h_2-A\psi),\qquad
 \widetilde h'=-H_0(h_2-A\psi).
\end{equation}
The second field enters the equations through the first normal derivative of $\widetilde h'$ on $\Sigma$, since $H_0\delta'(H_0)=-\delta(H_0)$. A formulation in $h'_2$ alone would require identifying its admissible spin components and boundary data. On a closed characteristic a single-valued $\psi$ exists only if $\oint h_1\,\dd t=0$. On an open characteristic its values at the two ends differ by the integral of $h_1$ between them. In signature $(-,+,\ldots,+)$ with $\mu^2>0$ the characteristics are spacelike. In the quadric model the embedding position $X(t)$ satisfies $\ddot X=-\Lambda\mu^2 X$, since the acceleration is normal and $\dot X^2=\mu^2$. These orbits close in standard dS and are open on the usual AdS cover. The local construction uses a finite segment in either case.

To see what the endpoint values measure, let $e$ be the canonical parameter of a background symmetry, so $Be=0$ on $\Sigma$ by \eqref{eq:segal-gauge-intro}. On a regular characteristic tube $\mathcal U$, the Hamiltonian flow preserves the background measure $\Omega_{2d-1}$. For $h_1=B\psi$ the pairing with $e$ reduces to
\begin{equation}\label{eq:char-charge-flux}
 Q_e[h_1]\equiv\int_{\mathcal U} e h_1\,\Omega_{2d-1}
 =\int_{\mathcal U} B(e\psi)\,\Omega_{2d-1}
 =\int_{\partial\mathcal U} e\psi\,\iota_B\Omega_{2d-1}.
\end{equation}
Only the two ends contribute. A gauge parameter supported in the interior preserves $Q_e$, whereas setting $h_1$ to zero changes $Q_e$ by the negative of this flux. This applies to the global pairing whenever the integrals exist. The same endpoint issue arises in the action. At fixed incoming data, even an interior variation $\delta h_1$ gives $\delta\psi_{\rm out}=\int_{t_{\rm in}}^{t_{\rm out}}\delta h_1\,\dd t$. Dropping the surface terms after the change of variables could therefore change the first variation.

\section{Lorentzian continuation and canonical invariance}\label{app:residue}
At fixed $x$ let $H_0=(g^{ab}p_ap_b-\mu^2)/2$, $\mu>0$. The Euclidean momentum integral localizes on a sphere. To continue that integral, choose a complex matrix $E$ with $E^Tg^{-1}E=\ii$ and $\det E=i^q\sqrt{|\det g|}$, where $q$ is the number of negative metric eigenvalues. The continued sphere is $p=\mu E n$, $n\in S^{d-1}$. Let $T$ be a small tube around it, $p=\mu(1+\varepsilon e^{i\vartheta})En$, oriented by the positive normal circle followed by the sphere. For $F$ and $H$ holomorphic on the filled tube, with $H$ having one simple zero in each normal disc and none on $T$, define
\begin{equation}\label{res:def}
 \langle\delta^{(n)}(H),F\rangle_{\rm res}
 =\frac{(-1)^n n!}{2\pi i}\oint_T\frac{F\,\dd^dp}{H^{n+1}},\qquad n\ge0 .
\end{equation}
At $H_0$ use $p=\rho E n$ and $u=(\rho^2-\mu^2)/2$. Cauchy's formula gives
\begin{equation}\label{res:radial}
 \langle\delta^{(n)}(H_0),F\rangle_{\rm res}
 =(-1)^n\det E\int_{S^{d-1}}\dd\Omega\,
 \left.\frac{\dd^n}{\dd u^n}
 \big[\rho^{d-2}F(\rho En)\big]\right|_{u=0},\quad
 \rho=(\mu^2+2u)^{1/2}.
\end{equation}
After removing the common phase $i^q$, the polynomial moments are the covariant continuations of the Euclidean moments. The same radial derivative gives the distribution identities used in the action. Momentum integration by parts follows from Stokes' theorem on the closed tube. For the volume term let $\mathcal V=\{\mu E k:k\in\mathbb R^d,\ k^2\le1\}$. If $F$ is holomorphic near this ball as well, and $H/H_0$ is close to one on $T$, the continuation is
\begin{equation}\label{res:theta}
 \langle\theta(-H),F\rangle_{\rm res}
 =\int_{\mathcal V}F\,\dd^dp-\frac1{2\pi i}\oint_T F\log(H/H_0)\,\dd^dp .
\end{equation}
At fixed $F$ its variation is $-\langle\delta(H),F\delta H\rangle_{\rm res}$, as required for the independent variation of the Hamiltonian.

\subsection{Canonical invariance}\label{res:canonical}
For a canonical parameter $\epsilon$ holomorphic on the integration domain, a scalar $G$ varies by the Poisson bracket
\begin{equation}\label{res:div}
 \{\epsilon,G\}=\delta^a\big[(\partial_a\epsilon)G\big]
                -\partial_a\big[(\delta^a\epsilon)G\big].
\end{equation}
Take $G=F/H^{n+1}$ in \eqref{res:def}. The first divergence integrates to zero on the closed tube. The second is a spacetime boundary term, since the tube can be held locally fixed while no poles cross it. For the volume term, Stokes' theorem on the ball and the corresponding differentiation of the logarithm in \eqref{res:theta} give
\begin{equation}\label{res:canonical-theta}
 \int\dd^dx\,\langle\theta(-H),\{\epsilon,F\}\rangle_{\rm res}
 =\int\dd^dx\,\langle\delta(H),F\{\epsilon,H\}\rangle_{\rm res}.
\end{equation}
This cancels the variation of $H$ in the volume term. Thus the continued action has the canonical invariance used in the proof. The powers defining $\gamma$ are continued from the chosen regular branch. Existence of the contour for a distribution response containing poles in $p$ is an additional condition on that response.

\section{The boundary term in the quadratic action}\label{app:extra-boundary}

We keep the density in \eqref{eq:extraads} and the measure $\dd\Gamma\,\delta(H_0)$ on a tube $\mathcal U$ as in Section~\ref{sec:characteristic-primitive}. The integral of $Bf$ is the outgoing flux of $f$ minus its incoming flux, since $B$ preserves this measure and is tangent to the sides of the tube. Set $h=h_1|_\Sigma=B\psi$. For any scalar $f$, write $T_f=f_{xx}-\kappa f_{pp}$ with the transverse trace-free Hessians of \eqref{eq:response-hess}. A dot between two such tensors contracts their two indices.

Write $D_{x,a}=\pi_a{}^b\nabla_b$ and $D_{p,a}=\pi_a{}^b\partial_{\underline b}$ for the transverse projections of $\nabla_b$ and $\partial_{\underline b}$, with free tensor indices also projected. Commuting these derivatives with $\mathcal B$ gives $[D_{p,a},\mathcal B]=D_{x,a}$ and $[D_{x,a},\mathcal B]=-\kappa D_{p,a}$. Applying these identities to the two factors of each Hessian and removing the trace gives
\begin{equation}\label{eq:bdry-hess-transport}
 (Bf)_{pp}=\mathcal Bf_{pp}+2f_{xp},\qquad
 (Bf)_{xp}=\mathcal Bf_{xp}+T_f,\qquad T_{Bf}=\mathcal BT_f-4\kappa f_{xp}.
\end{equation}
With $\mathring k=\widehat k-\psi_{pp}$, the three tensors entering \eqref{eq:extraads} are therefore
\begin{equation}\label{eq:bdry-shifted-tensors}
 q_1^\sim=\mathcal B\widehat k+2\psi_{xp},\quad
 z=\mathcal B^2\widehat k-2T_\psi,\quad
 h_{xx}+\kappa \mathcal B\mathring k=\mathcal BT_\psi-2\kappa\psi_{xp}+\kappa \mathcal B\widehat k .
\end{equation}
The terms quadratic in $\widehat k$ give the integral in \eqref{eq:mini-boundary-split}. The mixed terms combine to $-\tfrac{d-1}{2}B[(\mathcal B\widehat k)\cdot T_\psi]$. Put $c_*=\frac{(d-2)(d+1)}{(d-1)\mu^2}$ and $\mathcal L_\Lambda=\Box_\perp+\Lambda(\Delta_{d-1}+d-1)$. The terms independent of $\widehat k$, including their coefficient, are
\begin{equation}\label{eq:bdry-pure-density}
 \frac{d-1}{2}\left[-B(\psi_{xp}\cdot T_\psi)
       +h_{xp}\cdot T_\psi-T_h\cdot\psi_{xp}+c_*h\mathcal L_\Lambda h\right].
\end{equation}
To write the last three terms as divergences, vary \eqref{eq:extraads} at $(B\psi,-\psi_{pp})$ against an arbitrary compactly supported $\delta h=u$. By \eqref{eq:kernel} the variation vanishes. Substitution of \eqref{eq:bdry-shifted-tensors} gives $(d-1)\int_{\mathcal U}(u_{xp}\cdot T_\psi-T_u\cdot\psi_{xp}+c_*u\mathcal L_\Lambda h)=0$ after one integration by parts in $B$. Two integrations by parts in the Hessians give the local identity
\begin{equation}\label{eq:bdry-scalar-adjoint}
 D_{p,b}D_{x,a}T_\psi^{ab}
 -(D_{x,b}D_{x,a}-\kappa D_{p,b}D_{p,a})\psi_{xp}^{ab}
 =-c_*\mathcal L_\Lambda h .
\end{equation}
For $i,j\in\{x,p\}$ and a transverse trace-free tensor $A^{ab}$ define the divergence
\begin{equation}\label{eq:bdry-green-flux}
 G_{ij}(h,A)=D_{i,a}(A^{ab}D_{j,b}h)-D_{j,b}(hD_{i,a}A^{ab}).
\end{equation}
The product rule gives $G_{ij}(h,A)=h_{ij}\cdot A-hD_{j,b}D_{i,a}A^{ab}$ for $ij=xp,xx,pp$. Equations \eqref{eq:bdry-pure-density} and \eqref{eq:bdry-scalar-adjoint} now give the full surface term
\begin{equation}\label{eq:bdry-exact-flux}
 S_\partial=\frac{d-1}{2}\int_{\mathcal U}\!\big\{
 -B[(\mathcal B\widehat k+\psi_{xp})\cdot T_\psi]
 +G_{xp}(h,T_\psi)
 -G_{xx}(h,\psi_{xp})+\kappa G_{pp}(h,\psi_{xp})\big\}.
\end{equation}
Each divergence in \eqref{eq:bdry-green-flux} is taken with the induced phase-space measure. In particular, for $h$ supported in the interior of $\mathcal U$, only the first flux in \eqref{eq:bdry-exact-flux} remains. This identity for the action allows arbitrary $\widehat k$.

Now hold the original $\mathring k$ fixed and vary $h$ by a smooth $u$ supported in the interior. Write $v=\delta\psi$, so $Bv=u$ and $\delta\widehat k=v_{pp}$. A primitive fixed at one end of the tube can have a nonzero variation at the other. Evaluate the first variations at $\widehat k=C$ with $\mathcal B^2(\mathcal B^2+4\kappa)C=0$. At $\widehat k=0$ the variation of \eqref{eq:extraads} vanishes by \eqref{eq:kernel}, and the quadratic integral in \eqref{eq:mini-boundary-split} also has zero first variation there. Thus only the part of $\delta S_\partial$ linear in $C$ survives. It comes from the mixed flux in \eqref{eq:bdry-exact-flux}. Denote the displayed $\widehat k$ integral in \eqref{eq:mini-boundary-split}, including its prefactor, by $S_{\widehat k}$. Integration by parts in $B$ gives its endpoint variation. The two contributions at fixed $\mathring k$ are
\begin{align}
 \delta S_\partial&=-\frac{d-1}{2}\int_{\mathcal U}B[(\mathcal BC)\cdot T_v],
       \label{eq:bdry-surface-variation}\\
 \delta S_{\widehat k}&=\frac{d-1}{4}\int_{\mathcal U}B\!\left[
 (\mathcal B^2C)\cdot \mathcal Bv_{pp}-(\mathcal \mathcal B^3C+4\kappa \mathcal \mathcal BC)\cdot v_{pp}\right].
       \label{eq:bdry-integral-variation}
\end{align}
To add them, denote the integrand on the right of \eqref{eq:mini-current} for the test scalar $v$ by
\begin{equation}\label{eq:bdry-current-flux}
 F(C,v)=\big[(\tfrac12 \mathcal B^3+\kappa \mathcal B)C\big]\cdot v_{pp}
       +(\mathcal B^2C)\cdot v_{xp}+(\mathcal BC)\cdot v_{xx}.
\end{equation}
At the boundary $u_{pp}=0$, so \eqref{eq:bdry-hess-transport} gives $\mathcal Bv_{pp}=-2v_{xp}$ there. The sum of the two variations is consequently $-\tfrac{d-1}{2}\int_{\mathcal U}BF(C,v)$. Differentiating \eqref{eq:bdry-current-flux} using the same three Hessian identities yields $BF(C,v)-F(C,Bv)=\tfrac12[\mathcal B^2(\mathcal B^2+4\kappa)C]\cdot v_{pp}$. The distribution equation and \eqref{eq:mini-current} then give
\begin{equation}\label{eq:bdry-current-variation}
 \left.\delta_{h_1}(S_{\widehat k}+S_\partial)\right|_{\widehat k=C}
 =-\frac{d-1}{2}\int_{\mathcal U} F(C,u)
 =-\frac{d-1}{2}\int_{\mathcal U}u\,Y_\Lambda[0,C].
\end{equation}
For example, in flat space $C=tC_1$ with $Bt=1$ and $\mathcal BC_1=0$ gives $\delta S_{\widehat k}=0$. The surface term alone then gives $Y_0[0,C]=\nabla_b\nabla_a C_1^{ab}$. Taking $y^a=\pi^a{}_b x^b$ and $C_1^{ab}=y^ay^b-\pi^{ab}y^2/(d-1)$ yields $Y_0[0,C]=(d-2)(d+1)$, which is nonzero for $d>2$. For general $C$ both endpoint variations enter \eqref{eq:bdry-current-variation}.

\end{document}